\documentclass
    [phd,
     smplmath]
    {iitmdissertation}

\usepackage{multirow}
\usepackage{subcaption}
\renewcommand\printTOCLists{\par\begin{singlespacing}\pagestyle{plain}\tableofcontents\listoffigures\end{singlespacing}\par}
\dissertationDepartment      {Department of Physics}
\dissertationAuthorName      {Bishal Kumar Das}
\dissertationDateOfBirth     {09 January 1997}
\dissertationDegree          {Doctor of Philosophy}
\dissertationTitle           {Quantum Pathways: From Information Dynamics to Classical Reality}
\dissertationMonth           {August}
\dissertationYear            {2026}
\dissertationCertificateDate {August 2026}
\dissertationType            {Thesis}
\dissertationGuides          {Dr. Vaibhav Madhok}
\dissertationCommitteeName   {Doctoral Committee}

\newglossaryentry
    {qchannel}
    {
        name        = {Quantum Channel},
        description = {A completely positive and trace-preserving map describing the physical evolution or transmission of quantum states through a noisy or noiseless medium},
    }

\newglossaryentry
    {capacity}
    {
        name        = {Channel Capacity},
        description = {The maximum achievable rate at which information can be reliably transmitted through a communication channel under specified physical constraints},
    }

\newglossaryentry
    {cpower}
    {
        name        = {Capacity--Power Function},
        description = {A function that quantifies the optimal information transmission rate of a channel subject to a minimum required energy constraint at the output},
    }

\newglossaryentry
    {pathint}
    {
        name        = {Path Integral Formalism},
        description = {A formulation of quantum mechanics in which the probability amplitude for a process is obtained by summing over all possible trajectories weighted by their action},
    }

\newglossaryentry
    {decoh}
    {
        name        = {Decoherence},
        description = {The dynamical suppression of quantum interference caused by interactions between a system and its environment, leading to effectively classical behavior},
    }

\newglossaryentry
    {qd}
    {
        name        = {Quantum Darwinism},
        description = {A framework explaining the emergence of classical objectivity through redundant encoding of information about preferred quantum states into the environment},
    }

\newglossaryentry
    {discord}
    {
        name        = {Quantum Discord},
        description = {A measure of non-classical correlations in a quantum state beyond entanglement, capturing the disturbance induced by local measurements},
    }

\newglossaryentry
    {concordant}
    {
        name        = {Concordant States},
        description = {Quantum states that remain diagonal in a tensor product of local bases and exhibit zero quantum discord across all subsystems},
    }

\newglossaryentry
    {simhard}
    {
        name        = {Classical Simulation Hardness},
        description = {The computational difficulty encountered when attempting to efficiently simulate the evolution of certain quantum systems using classical resources},
    }

\newglossaryentry
    {accinfo}
    {
        name        = {Accessible Information},
        description = {The maximum amount of classical information that can be extracted from a given quantum ensemble using any generalized measurement (POVM)},
    }

\newglossaryentry
    {ebc}
    {
        name        = {Entanglement-Breaking Channel (EBC)},
        description = {A quantum channel that destroys all entanglement between the system and any ancillary system, ensuring the output is always a separable state},
    }

\newglossaryentry
    {cqchannel}
    {
        name        = {Classical-Quantum (CQ) Channel},
        description = {A communication model where classical information is encoded into a fixed set of quantum states, giving the sender freedom to optimize only the probability distribution},
    }

\newglossaryentry
    {holevobound}
    {
        name        = {Holevo Bound},
        description = {The fundamental upper limit on the accessible classical information that can be retrieved from a quantum ensemble},
    }

\newglossaryentry
    {weakmeas}
    {
        name        = {Weak Measurement},
        description = {A measurement scheme that extracts only partial information from a quantum system, thereby minimizing the measurement-induced disturbance (back-action) on the state},
    }

\newglossaryentry
    {statphase}
    {
        name        = {Stationary Phase Approximation},
        description = {A mathematical limit in the path integral formalism where the dominant contribution to the quantum amplitude is dictated by trajectories near the classical path},
    }

\newglossaryentry
    {einselect}
    {
        name        = {Einselection},
        description = {Environment-induced superselection; the process by which environmental decoherence selects a robust set of preferred pointer states},
    }

\newglossaryentry
    {sbs}
    {
        name        = {Spectrum Broadcast Structure},
        description = {A specific multipartite quantum state structure that formally signifies the redundant encoding of information, acting as the mathematical signature of Quantum Darwinism},
    }

\newglossaryentry
    {lbf}
    {
        name        = {Local Basis Finder (LBF)},
        description = {An algorithmic procedure used to track and determine the local product basis that diagonalizes a concordant state after a quantum gate operation},
    }

\makeglossaries

\setglossarystyle{alttree}

\begin{document}
        \pagestyle{empty}
        \renewcommand*{\chapterpagestyle}{empty}
        \newgeometry{
    left    = 1.25in,
    right   = 0.5in,
    top     = 1in,
    bottom  = 1in,
    foot    = 0.67in,
}
\doCoverTitleBorder

\begin{minipage}{0.44\textwidth}
    \quad\includegraphics[width=0.5\textwidth]{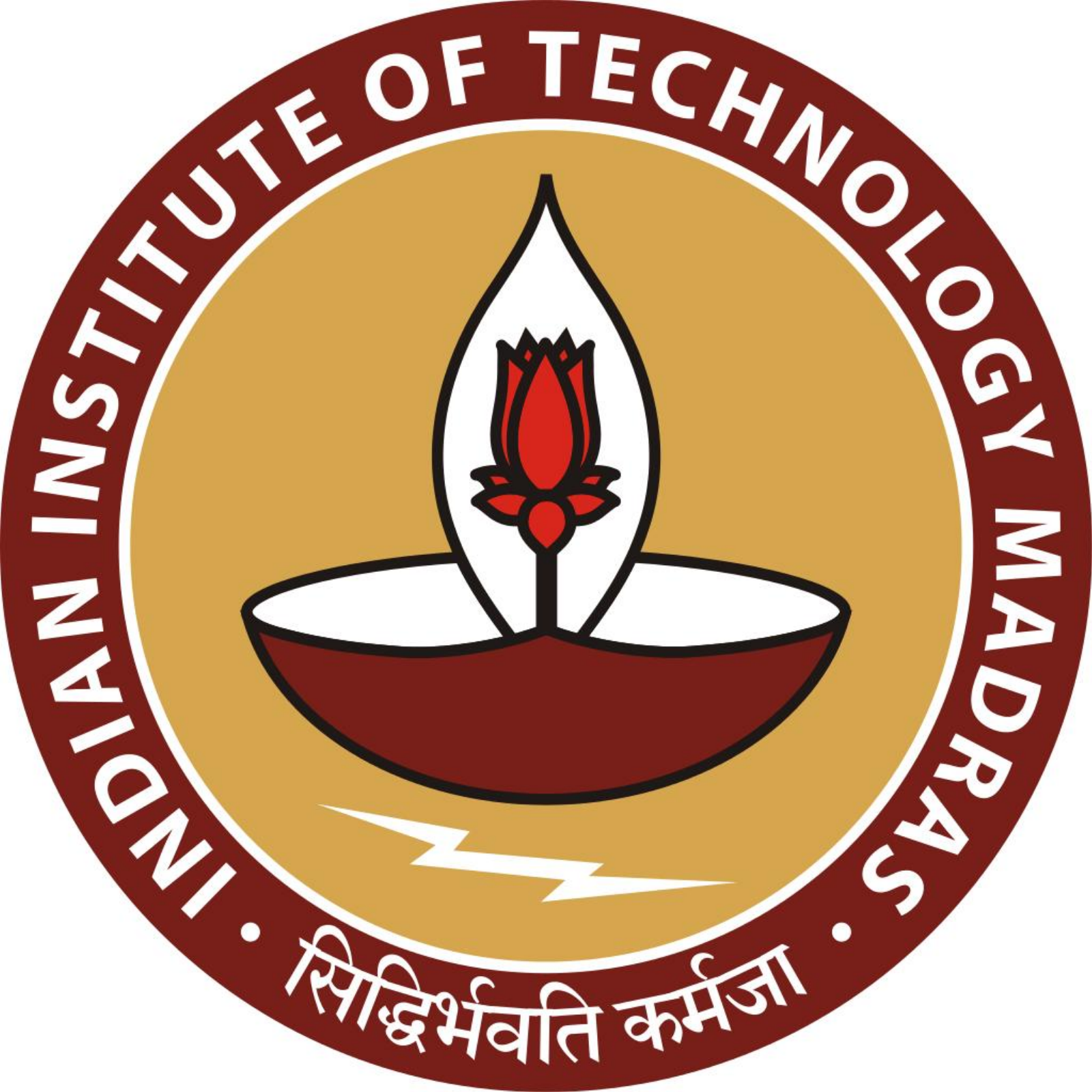}
\end{minipage}
\hfill
\begin{minipage}{0.55\textwidth}
    \setstretch{1}
    \textupper{\asserttoken{dissertationDepartment}{Department of Physics}}
    \par
    \textupper{Indian Institute of Technology Madras}
    \par
    \textupper{Chennai -- 600036}
\end{minipage}
\par
\makebox[\textwidth][l]{\rule{\paperwidth}{1mm}}

\begin{center}
\vspace*{\parskip}
\setlength{\fboxrule}{2pt}
\setlength{\fboxsep}{10pt}
        \begin{minipage}{0.75\textwidth}
        \begin{center}
            {\bfseries\LARGE\asserttoken{dissertationTitle}{Quantum Pathways: Dynamics of Transmission, Quantum to Classical Transition, and Computational Resource}}
        \end{center}
        \end{minipage}
\end{center}

\if\relax\the\dissertationImage\relax%
    \def\diss@image{nodissimageprovided}
\else
    \def\diss@image{images/\the\dissertationImage}
\fi

\vspace{\parskip}

\IfFileExists
    {\diss@image}
    {\begin{center}
        \includegraphics[width=0.5\textheight]{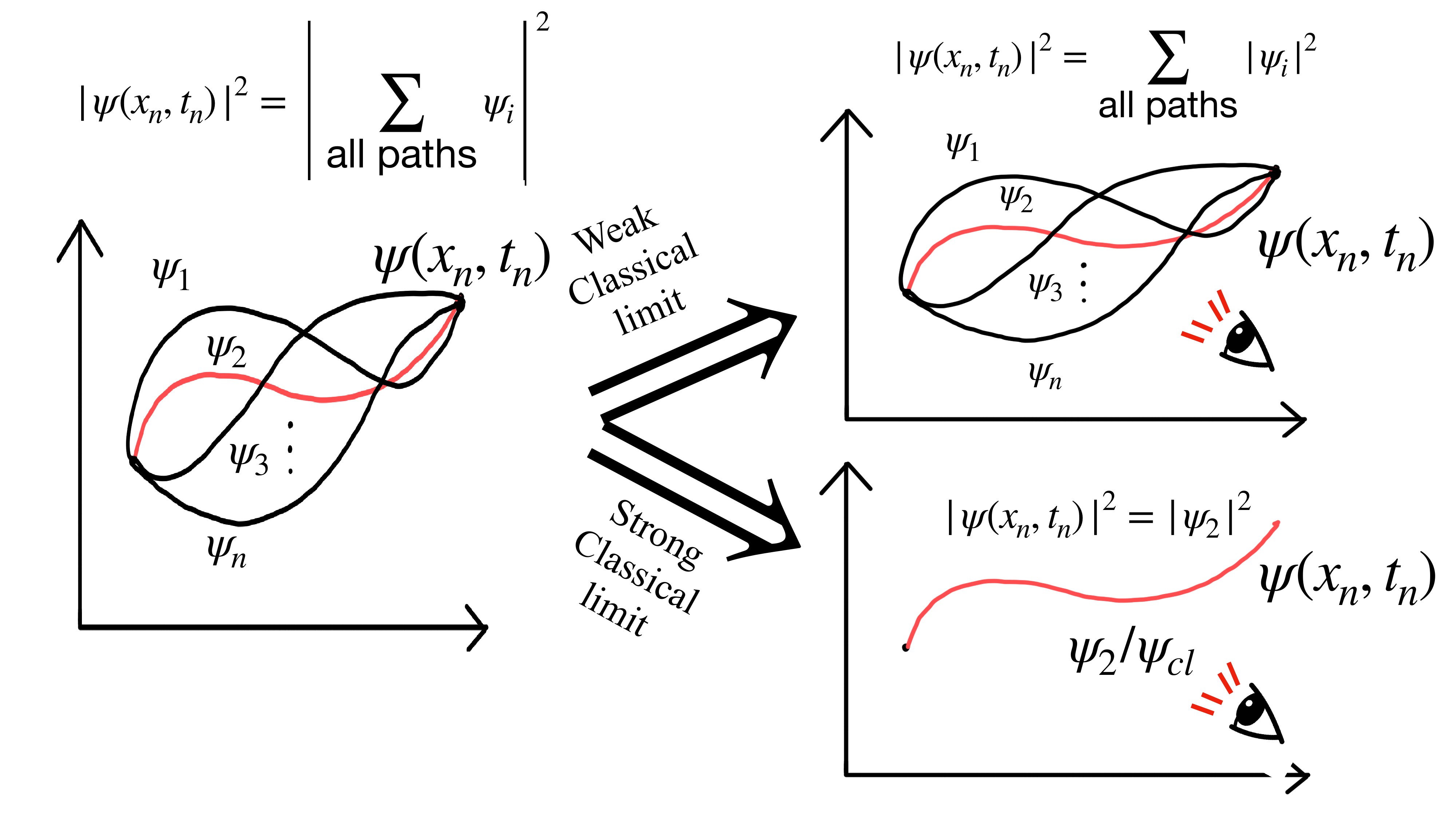}
     \end{center}}
    {\vspace{0.1\textheight}}

\vspace{\dimexpr2\parskip}

\begin{center}
    \begin{minipage}[c]{0.9\textwidth}
        \begin{center}
            \begingroup
                \itshape
                A \asserttoken{dissertationType}{Whatever}
                \par
                \ifdississynopsis
                To be \else\fi
                Submitted by
            \endgroup
            \par
            \textupper{{\bfseries\asserttoken{dissertationAuthorName}{Bishal Kumar Das}}}
        \end{center}
    \end{minipage}
\end{center}

\vspace{\dimexpr2\parskip}

\begin{center}
    \begin{minipage}[c]{0.9\textwidth}
        \begin{center}
            \begingroup
                \itshape
                For the award of the degree
                \par
                Of
            \endgroup
            \par
            \textupper{{\bfseries\asserttoken{dissertationDegree}{Whatever Degree}}}
            \par
            \asserttoken{dissertationMonth}{January}\ \asserttoken{dissertationYear}{2026}
        \end{center}
    \end{minipage}
\end{center}

\cleardoublepage

\ifdississynopsis\else
    \doCoverTitleBorder
    
    \vspace*{\fill}
    \hskip 1em \textcopyright\ \asserttoken{dissertationYear}{2026}\  Indian Institute of Technology Madras
\fi

\restoregeometry
\cleardoublepage

      \chapter*{}
\vspace*{\fill}

\begin{center}
\begin{minipage}{0.75\textwidth}
\itshape
   
{\sanskritiastfont
api svarṇamayī laṅkā na me rocate lakṣmaṇa {\bengalifont ।}\\
jananī janmabhūmiśca svargādapi garīyasī {\bengalifont ॥}
}

\end{minipage}
\end{center}
\hspace*{0.6\textwidth} {\bfseries -- Vālmīki Rāmāyaṇa}
\\\\\\
Translation:
``O Lakshmana, even the golden Lanka does not delight me; mother and motherland are greater than even heaven."

\vspace*{\fill}
\newpage

      \chapter*{}
\vspace*{\fill}

\begin{center}
    \includegraphics[width=0.7\textwidth]{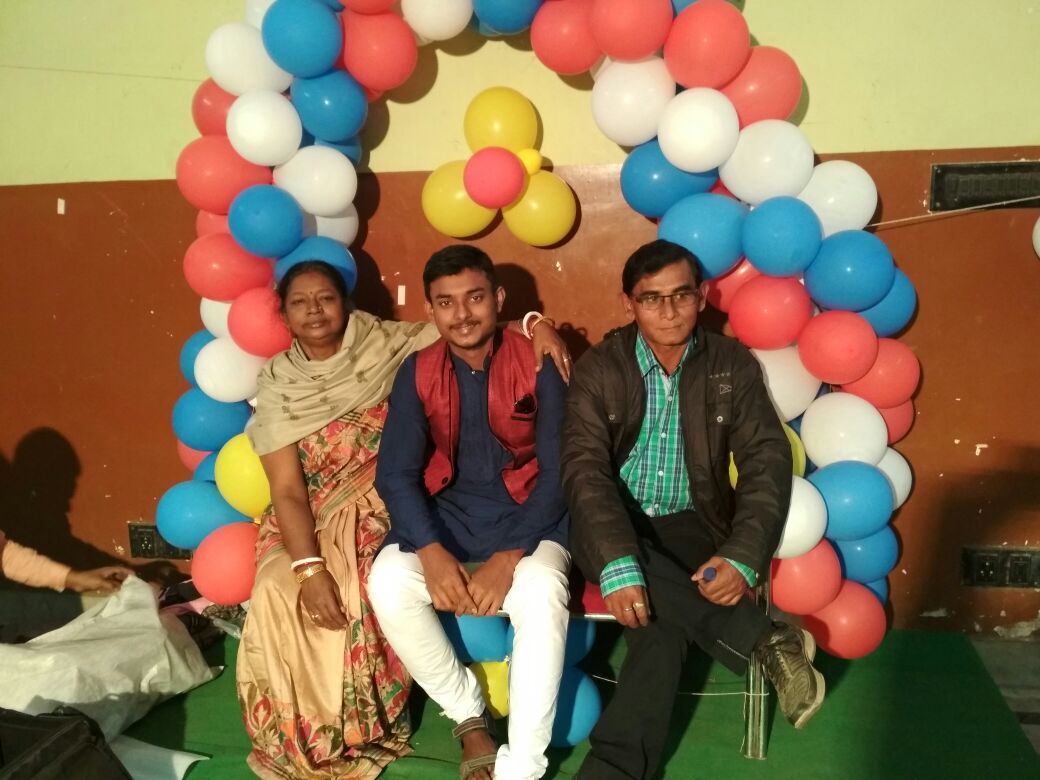}
    \vspace{1cm}

    \begin{minipage}{0.75\textwidth}
    \centering
    \itshape
    {\bengalifont
আমার প্রিয় বাবা-মায়ের প্রতি,\\
শ্রী প্রদীপ দাস ও স্বর্গীয় শ্রীমতী অনিতা দাস,\\[0.5em]
তাঁদের নিঃস্বার্থ ভালোবাসা, ত্যাগ, এবং নিরন্তর সহায়তার জন্য—\\
তাঁরা না থাকলে, এই যাত্রা শুরুই হতো না।\\[1.5em]
}

    \normalfont
    \textit{To my beloved parents,}\\
    \textit{Mr. Pradip Das and Late Mrs. Anita Das}\\[0.5em]
    \textit{for their unconditional love, sacrifices, and unwavering support—}\\
    \textit{without them, this journey would not have even begun.}
    \end{minipage}
\end{center}

\vspace*{\fill}
\newpage

      \chapter*{Thesis Certificate}
This is to undertake that the \asserttoken{dissertationType}{Whatever} titled
{\bfseries\MakeUppercase{\asserttoken{dissertationTitle}{Whatever Title}}},
submitted by me to the Indian Institute of Technology Madras, for the award of
{\bfseries\asserttoken{dissertationDegree}{Whatever Degree}}, is a bona fide
record of the research work done by me under the supervision of
{\bfseries\asserttoken{dissertationGuides}{Whoever Guides}}. The contents of
this \asserttoken{dissertationType}{Whatever}, in full or in parts, have not
been submitted to any other Institute or University for the award of any degree
or diploma.
\par

\vspace{3\parskip}

\begin{tabular}{@{} >{\bfseries}p{0.48\textwidth} >{\bfseries\raggedleft}p{0.48\textwidth} @{}}
\begin{tabular}[t]{@{} p{0.48\textwidth} @{}}
Chennai 600036 \newline
Date:  {\bfseries
        \asserttoken{dissertationCertificateDate}
          {01 July 2025}}
\end{tabular}
    &
\asserttoken{dissertationAuthorName}{Firstname Lastname} \tabularnewline
\end{tabular}
\vspace{-\parskip}
\begingroup
\singlespacing
\begin{flushright}
\textbf{Dr. Vaibhav Madhok}    \\
Research advisor        \\
Associate Professor               \\
Department of Physics  \\
IIT Madras              \\

\par
\vspace{3\parskip}
\end{flushright}
\endgroup
\par

\vspace*{\fill}
\textcopyright\ \asserttoken{dissertationYear}{2022}\ Indian Institute of Technology Madras
\newpage

      \chapter*{Disclosure on use of AI tools}

In accordance with the institute's policy on the responsible use of generative AI in academic work, I disclose that large language model (LLM)-based assistants were used during the preparation of this thesis for limited purposes: grammar and clarity editing of prose drafted by the author, \LaTeX{} formatting, and the structuring of figure captions and tables. In addition, the two schematic illustrations in Figs.~5.1 and 5.2 were generated using AI image tools (Gemini and Claude, respectively), as mentioned in their captions. All technical claims, derivations, experimental methodology, results, and conclusions are the author's own and were independently verified. Any prose generated or revised with AI assistance was reviewed and edited by the author before inclusion. No AI tool was used to generate citations, experimental data, or content presented as the author's original contribution.

During the revision of the thesis, an LLM-based assistant was used occasionally as a supplementary aid in reviewing the text and preparing certain revisions. All such suggestions were considered carefully and checked by me, in consultation with my supervisor, before inclusion.

The research problems, results and conclusions of the thesis are my own.

\par
\vspace{3\parskip}

\begin{tabular}{@{} >{\bfseries}p{0.48\textwidth} >{\bfseries\raggedleft}p{0.48\textwidth} @{}}
\begin{tabular}[t]{@{} p{0.48\textwidth} @{}}
Chennai 600036 \\
Date: \textbf{August 2026}
\end{tabular}
&
Bishal Kumar Das
\tabularnewline
\end{tabular}

\vspace*{\fill}

\textcopyright\ 2026 Indian Institute of Technology Madras

\newpage
      \chapter*{List of Publications}
\thispagestyle{empty}

\begin{enumerate}[{\bfseries I.}, leftmargin=1cm, itemindent=0em]

    \item \textbf{Refereed Journals Based on Thesis (including arXiv submissions)}
    \begin{enumerate}[label*=\arabic*.]
        \item \textcolor{blue}{Das, B.}, Varshney, L., \& Madhok, V. (2025). Simultaneous information and energy transmission through quantum channels. \textit{Physical Review A}, 111, 012609. https://doi.org/10.1103/PhysRevA.111.012609

        \item Arora, H., \textcolor{blue}{Das, B.}\textsuperscript{*}, Suri, B., \& Madhok, V. (2025). Quantum-to-classical transition and the emergence of trajectory level Darwinism with measurements distributed in time: a path integral approach \textit{arXiv:2505.16889 [quant-ph]}. https://doi.org/10.48550/arXiv.2505.16889 \textit{(* Joint first author and equal contribution)}.

        \item \textcolor{blue}{Das, B.}, Manna, S., \& Madhok, V. (2025).  Objectivity, basis ambiguity, and the classical simulability of concordant quantum computation. \textit{arXiv:2510.03225 [quant-ph]}. https://doi.org/10.48550/arXiv.2510.03225.

    \end{enumerate}

    \item \textbf{Refereed Journals (Other)}
    \begin{enumerate}[label*=\arabic*.]
        \item Sreeram, P. G., Sahu, A., Varikuti, N. D., \textcolor{blue}{Das, B. K.}, Manna, S., \& Madhok, V. (2025). Information Acquisition, Scrambling, and Sensitivity to Errors in Quantum Chaos. \textit{Journal of the Indian Institute of Science}. https://doi.org/10.1007/s41745-025-00472-w.
        \item Abinash Sahu, Naga Dileep Varikuti, \textcolor{blue}{Bishal Kumar Das}, \& Vaibhav Madhok. (2023). Quantifying operator spreading and chaos in Krylov subspaces with quantum state reconstruction. \textit{Physical Review B}, 108, 224306. https://doi.org/10.1103/PhysRevB.108.224306.

    \end{enumerate}

\end{enumerate}

 \begin{FrontMatter}
      \printGlossaryAndAbbreviations
      \printNotation
  \end{FrontMatter}

  \begin{MainMatter}
       
      \chapter{Introduction}

\begin{center}
\textit{``What we observe is not nature itself, but nature exposed to our method of questioning.''}\\[1ex]
--- \textit{Werner Heisenberg}
\end{center}

\section{Introduction}
Information is a fundamental concept that sets the theoretical platform for communication and computation. Interest in information theory surfaced with the invention of the telegraph and telephone, prompting scientists like Kelvin and Poincaré to study signal transmission. Early analysis used Fourier techniques to address practical communication issues. Formal study began in 1924 when Harry Nyquist at Bell Labs identified maximum data rates for noiseless channels, and R.V.L. Hartley later laid early mathematical foundations [\cite{britannicaInformationTheory,Ben-Gal2021-hp}]. However, the modern field truly began in 1948 with Claude Shannon’s groundbreaking work [\cite{shannon}], which separated technical transmission problems from the meaning of messages. Shannon’s insights enabled engineers to maximise channel use and understand communication limits, even in noisy conditions, setting the stage for modern communication systems. Shannon introduced the concept of entropy to quantify the amount of information in a message and provided an encoding scheme for the message using random variables. Also, he established fundamental limits on data compression and reliable communication through noisy channels. His work laid the foundation for modern communication technologies and remains relevant in both classical and quantum domains. Shannon's framework describes information transmission in terms of a sender or encoder, a communication channel, and a receiver or decoder. The capacity of a channel, defined as the maximum rate at which information can be transmitted with arbitrarily low error, is a key quantity in communication theory. 

Extending his work, studies have been made to quantify information transmission rate in the presence of physical constraints like energy or noise in the system, which is relevant in implementing the theory into practice, as most of the senders and receivers have a limited amount of resources. Therefore, there is always a trade-off between how much information can be sent and at what cost. Past research on classical communication under energy constraints is helpful. Shannon's work on how much information can be sent through a channel laid the groundwork for understanding how energy limits affect communication. His work shows that there's a maximum rate at which information can be sent without errors, and this rate is limited by how much power is available [\cite{grover2010shannon,varshney2012,clerckx2021wireless}]. Varshney's work also looked at how energy  requirements affect communication channels. He showed that  requiring the received signal to deliver a minimum amount of energy reduces the rate at which information can be sent [\cite{varshney2008transporting}].

While classical information theory assumes that messages are encoded in classical bits (0s and 1s), quantum information theory generalises this framework by considering quantum bits or qubits, which can exist in a superposition state and exhibit entanglement. Quantum information theory extends Shannon's classical theory by incorporating the principles of quantum mechanics. Unlike classical bits, qubits can be in coherent superpositions,  so describing the state of $n$ qubits takes exponentially many parameters. This does not mean that $n$ qubits carry exponentially more usable information: by Holevo's bound, at most $n$ classical bits can be retrieved from $n$ qubits, or $2n$ if sender and receiver share entanglement [\mbox{%
\cite{Holevo_some_estimates}}\hskip0pt%
; \cite{Bennett_Wiesner_1992}]. The advantages of quantum information are specific to tasks, such as speed-ups for certain computations and secure key distribution. However, these advantages come with a cost; quantum systems are also subject to decoherence and noise, requiring specialised techniques for error correction and information recovery. Quantum channels, which model the transmission of quantum states, play a crucial role in understanding how information can be communicated and preserved in quantum networks [\cite{Lyod_PhysRevA.55.1613}]. The implications extend to quantum domains, where quantum Shannon theory generalises these principles to qubits, incorporating superposition and entanglement. Quantum channels exhibit non-classical phenomena, such as superadditive capacities and entanglement-assisted communication, enabling protocols like quantum cryptography and quantum key distribution [\cite{nielsen2000quantuminformationtheory}]. For instance, superposing trajectories of quantum particles can enhance channel robustness through interference effects, a concept absent in classical theory. Despite these advances, core tenets like entropy and capacity retain their centrality, with von Neumann entropy  $S(\rho)= -\text{Tr}(\rho \log\rho)$ extending Shannon’s measure to quantum states [\cite{doi:10.1098/rspa.2018.0903}]. A key focus of quantum information theory is the study of quantum channels, which model information transmission through noisy quantum systems. Quantum communication also faces challenges because of physical limits, especially when it comes to energy. These limits affect how well quantum networks and communication systems work, especially those that use light or superconducting materials [\cite{Noh2020,PhysRevA.73.062310,e25071001}]. Energy limits have a big impact on how much information can be sent through quantum channels. For example, channels that use light or microwaves are affected by noise and energy loss, which reduces how much information can be sent. It's also hard to make weak signals stronger without adding noise that disrupts the quantum properties. Recent advances have established the energy-constrained  classical capacities of phase-insensitive bosonic Gaussian channels, showing that  they are achieved by product coherent-state encodings, without entangled inputs [ \mbox{%
\cite{Giovannetti2014ultimate}}\hskip0pt%
]. Additivity properties simplify capacity calculations for degradable channels  (see [\cite{KEYL2002431}] for a review of the general formalism of quantum channels). 

However, prior research on communication channel capacity has predominantly centered on input energy constraints, where the average energy of transmitted signals is bounded to comply with practical or regulatory limits. These input-constrained scenarios have been extensively characterised, with foundational results spanning classical and quantum domains. In contrast, output energy constraints, requirements that the received signal must meet a minimum energy threshold, remain largely unexplored. To our knowledge, Varshney [\cite{varshney2008transporting}] first explored this direction for classical channels, introducing a framework where the receiver’s energy requirements explicitly shape capacity analysis. This approach holds significant relevance for applications such as simultaneous wireless information and power transfer (SWIPT), where maintaining sufficient energy at the receiver is critical for device operation [\cite{8214104}]. Furthermore, output constraints may unveil novel trade-offs between information-theoretic performance and energy delivery efficiency, offering insights for co-designing hybrid systems that integrate quantum and classical signalling protocols under shared physical resource limitations. In one part of our research, we extend Varshney's framework [\cite{varshney2008transporting}] to the quantum setting by studying how energy constraints impact the capacity of quantum channels. We also identify specific scenarios where the capacities of quantum channels are additive. This property is useful because it allows the total capacity to be calculated by simply adding the capacities of individual channels. When this happens, estimating how much information can be transmitted becomes much more straightforward. These findings help us better understand the limits of quantum communication and provide useful tools for designing more efficient quantum systems under energy constraints. 

Another interesting problem in the field of foundational physics is that the fundamental discrepancy between quantum behaviour at microscopic scales and classical behaviour at macroscopic scales remains one of the most profound puzzles in modern physics. Though elementary particles exhibit superposition, entanglement, and wave-particle duality, the objects we encounter in daily life, from dust particles to planets, follow the deterministic laws of classical mechanics. This quantum-to-classical transition has been the subject of intense research since the early days of quantum theory. It has implications ranging from the interpretation of quantum mechanics to the development of quantum technologies. The history of quantum-classical correspondence is deeply intertwined with the evolution of quantum mechanics itself. In the early 20th century, as physicists grappled with the inadequacies of classical physics to explain atomic phenomena, Niels Bohr introduced the correspondence principle, which asserted that quantum mechanics should reproduce classical predictions in the limit of large quantum numbers or high energies [\cite{Bohr1913-gw}]. This principle initially guided the “old quantum theory” and was crucial for understanding atomic spectra, but it was only a heuristic guideline [\cite{1976456,10.1063/PT.3.1978}]. The development of matrix mechanics by Werner Heisenberg and wave mechanics by Erwin Schrödinger in the 1920s called for a more rigorous mathematical foundation [\cite{Heisenberg1925-cg,Schrodinger1926-xp}]. Paul Dirac’s canonical quantization established a direct mapping between classical Poisson brackets and quantum commutators, formally embedding classical dynamics within the quantum formalism [\cite{doi:10.1098/rspa.1925.0150}]. Meanwhile, Ehrenfest’s theorem demonstrated that quantum expectation values could temporarily obey classical equations of motion, though wavefunction spreading eventually disrupts this correspondence [\cite{Ehrenfest1927}]. By the 1940s, Richard Feynman’s path integral formulation offered a new perspective, recasting quantum dynamics as a sum over all possible classical trajectories, each weighted by a phase proportional to the action. In the limit where Planck’s constant approaches zero ($\hbar \rightarrow 0$), classical paths dominate, but this framework did not initially account for environmental interactions or measurement effects [\cite{RevModPhys.20.367}]. The mid-20th century saw ongoing debates about the interpretation of quantum mechanics and the nature of measurement, with Bohr and Einstein arguing over the completeness and determinism of the theory [\cite{bohr_1935,EPR,JSB,bohreinstein}]. 

A profound shift occurred in the 1970s and 1980s with the development of decoherence theory, pioneered by Heinz-Dieter Zeh and expanded by Wojciech Zurek. Quantum decoherence explains how environmental interactions suppress quantum superpositions by entangling the system with its surroundings, effectively making quantum interference experimentally inaccessible for macroscopic systems [\cite{zurek_1991,zurek2003}]. This process does not destroy superpositions but spreads them out into the environment, so that the reduced state of the system appears classical. Decoherence is responsible for the rapid disappearance of quantum interference in macroscopic objects, even when interacting with weak environments like the cosmic microwave background [\cite{Joos2010-dd}]. Building on decoherence, Wojciech Zurek introduced the concept of Quantum Darwinism, which explains how classical objectivity emerges from quantum dynamics [\cite{Zurek2009,JessPrl2010,ZurekDarwinism2}]. When a quantum system interacts with its environment, information about its pointer states, the states least perturbed by the interaction, is redundantly encoded across many environmental fragments. Observers accessing different fragments can independently extract information about the system, leading to a consensus about its classical state.  The selection of pointer states, termed einselection, is governed by the system-environment interaction Hamiltonian  [\mbox{%
\cite{PhysRevA.73.062310,PhysRevLett.103.110402}}\hskip0pt%
], and the redundant encoding predicted by Quantum Darwinism has been observed experimentally, for example in superconducting circuits [ \mbox{%
\cite{Zhu2025darwinism}}\hskip0pt%
]. Mathematically, the process of decoherence is described by the evolution of the reduced density matrix, where off-diagonal terms (coherence) decay exponentially, leaving behind a classical mixture of pointer states. Quantum Darwinism is quantified by the mutual information between the system and environmental fragments, which saturates as redundancy ensures that the system’s state becomes objective for independent observers. These mechanisms have profound implications for quantum computing, where decoherence limits qubit coherence times and Quantum Darwinism suggests that fault-tolerant protocols should stabilise pointer states against environmental encoding. They also address how classical reality emerges from quantum dynamics through environmental interactions and one gets a classical probability distribution from the underlying density matrix.

An interesting set of problems at the boundary of quantum and classical physics—and a key area where these theories are continually tested—is studying how classically chaotic systems behave in the quantum regime. In classical mechanics, chaos is well-characterised by features such as sensitivity to initial conditions, phase space mixing, and positive Lyapunov exponents, each inherently relying on the notion of deterministic trajectories. However, quantum systems lack well-defined trajectories due to the uncertainty principle and the linear, unitary nature of quantum evolution. This fundamental distinction makes the direct translation of classical chaos to the quantum realm non-trivial and motivates the need for alternative measures of chaotic behaviour that do not rely on trajectories. Tools such as the Out-of-Time-Order Correlator (OTOC) have emerged as key diagnostics, capturing how quantum operators spread under time evolution and offering a quantum analogue of classical instability [\cite{chaos1, pawan, seshadri2018tripartite, lakshminarayan2019out, shenker2, moudgalya2019operator, manybody2, chaos2, cotler2017chaos}]. Similarly, measures like the Loschmidt echo, level spacing statistics from Random Matrix Theory, and entanglement growth serve as powerful indicators of quantum chaotic dynamics. These approaches help uncover how chaos manifests in quantum systems and provide insight into the broader question of how classicality emerges from quantum foundations [\cite{rozenbaum2017lyapunov, prakash2020scrambling, jalabert2018semiclassical, lakshminarayan2019out, ope5, garcia2018chaos, chen2018operator, moudgalya2019operator, haehl2019classification, chen2017out, omanakuttan2019out, alonso2019out, borgonovi2019timescales, yan2020information, rozenbaum2020early, rozenbaum2019universal, lerose2020bridging, sahu2022quantum,PhysRevE.106.024209,PhysRevB.108.224306,PG_2021,PG2021127257, varikuti2022out,PhysRevA.104.032404,PhysRevE.109.014209, PhysRevA.110.062422, manna2026localizableentanglementorderparameter}]. We have also co-authored two articles on this subject, which are not part of the main work of this thesis but are reproduced in the appendices for the interested reader: an article on quantifying operator spreading and chaos in Krylov subspaces with quantum state reconstruction [\cite{PhysRevB.108.224306}] (Appendix~\ref{app:krylov}), and a review article on information acquisition, scrambling, and sensitivity to errors in quantum chaos [\cite{sreeram2025information}] (Appendix~\ref{app:quantum_chaos}).

Although decoherence, Quantum Darwinism, and studies of quantum chaos offer powerful insights into the quantum-to-classical transition, key questions remain unresolved, particularly concerning classicality in many-body systems and the nature of measurement outcomes. Decoherence explains suppression of quantum superpositions due to environmental interactions, leading to the selection of robust pointer states via einselection. However, this process results only in statistical mixtures, not the singular, unambiguous states observed macroscopically, a persistent disconnect between theory and empirical reality. Even in the path integral picture, which describes quantum evolution as a summation over histories, it reveals how classical trajectories dominate in regimes where action is much larger than Planck’s constant. However, the formalism traditionally neglects environmental interactions and measurement processes, which are intrinsic to real-world systems. While isolated systems may exhibit emergent classicality through constructive interference, the presence of environmental coupling reintroduces the ambiguity of quantum possibilities. Prior research into quantum-classical transitions in the presence of measurements, such as the foundational work by  Bhattacharya, Habib and Jacobs [\cite{tanmoy_pra,TanmoyPRL}], demonstrated that weak continuous measurements can induce classical-like evolution in the expectation values of conjugate variables for systems governed by chaotic Hamiltonians. Their methodology, grounded in solving stochastic master equations, identified an optimal regime of measurement strength, a \textit{sweet spot}, that minimises quantum state disturbance while enabling sufficient information gain to approximate classical dynamics.  A path-integral account of the same measurement-conditioned evolution, in which the individual measurement record enters the propagator directly, was not given. Additionally, classicality implicitly requires systems to possess a well-defined semiclassical limit, a criterion unmet in systems lacking classical analogues.  Decoherence and Quantum Darwinism explain why interference disappears and why independent observers agree, but they do not by themselves explain why one particular outcome occurs; that question is not addressed in this thesis. 

To address these gaps, we provide a new formalism for quantum-to-classical transition through the path integral framework augmented by continuous measurement.  The formalism describes the evolution conditioned on a given measurement record. It shows how, for each record, the probability amplitude concentrates near a classical trajectory, and how the information gained trades off against measurement back-action. Conditioning on a record does not by itself explain why that record, rather than another, is obtained, and we make no such claim. This framework targets systems with inherent classical paths .

Though in the previous paragraphs we saw Quantum Darwinism and decoherence acting as markers of the classical-quantum boundary, there has traditionally been no such operational use of this fact. They have largely been viewed as explanatory mechanisms for why classicality appears, rather than functional tools. Therefore, in the final part of this thesis, we explore whether we can use this phenomenon—specifically, its deliberate absence—as a quantum resource in operational tasks.

In this work, we explored how the differences between classical and quantum theory affect computation. We focused on identifying the resources for quantum computation and its potential uses. This helped show why classical computers struggle to simulate quantum processes, and how quantum systems offer new ways of processing information. Classical computing began with Alan Turing's work in the 1930s. It is based on bits, which take values 0 or 1. Turing defined what can be computed with algorithms [\cite{Feynman2023-fz,Yoshida2010-uf}]. Digital computers later turned this theory into reality. But even with fast growth in hardware, classical systems hit limits. Some problems, like factoring or simulating quantum systems, require time and memory that grow too quickly. They become impractical for classical machines. Quantum computers work differently. They use qubits, which can be in superpositions of 0 and 1. Quantum gates can create entanglement and interference. These features allow quantum systems to represent and process information in high-dimensional spaces. An $n$-qubit register lives in a $2^n$-dimensional space. This means quantum machines can do some tasks that classical ones cannot, at least not efficiently. This exponential power is seen in algorithms like Shor’s for factoring and also quadratic speed up in Grover’s for search [\cite{shor1997factoring,grover1996search}]. 

However, with this power comes a cost. Simulating quantum states on classical machines is hard. For example,  the exact state vector of 50 qubits  in double precision takes $2^{50}\times 16$ bytes, about 18~PB, and an explicit density matrix of 50 qubits has $2^{100}\approx 10^{30}$ complex entries. Simulation becomes hard especially when entanglement is present. If the quantum circuit only uses Clifford gates, it can still be simulated easily (as per the Gottesman-Knill theorem) [\cite{gottesman1998heisenberg}]. But adding non-Clifford gates or creating complex entangled states usually makes simulation exponential in cost. Tensor networks help with low-entanglement circuits, but fail when entanglement grows too much [\cite{Jozsa_Linden, PhysRevLett.91.147902}]. The challenge increases significantly for mixed quantum states. These states are described by density matrices of size $2^n \times 2^n$, representing either noise-affected systems or ensembles with partial information. Simulating the evolution of such states, particularly under general quantum channels that include decoherence and noise, is classically intractable in most cases. Efficient classical simulation is possible only for special cases, such as stabilizer circuits with restricted noise models. 

There are exceptions. Some mixed states, like product states or states diagonal in a known local basis (called concordant or discord-free), can be simulated efficiently. But if the basis is unknown, or if the computation generates discord or entanglement, the simulation is not known to be efficient, and the known routes to it run into computationally hard subproblems [\cite{eastin2010simulating,Cable_2015}]. This leads to a deeper question: what gives quantum computers their power? Entanglement is often seen as essential, but it is not always enough. Some highly entangled circuits can still be simulated classically. The Gottesman-Knill theorem is an example. Similarly, discord was once thought to explain quantum advantage in mixed states. But research by Eastin and by Cable and Browne showed this is not always true. Even discord-free computations resist the known simulation strategies, depending on the structure and the knowledge of the basis. This suggests a different view. The candidate resource may be the lack of a known or fixed basis.

In the last two chapters of this thesis, we study this idea. We show that when the basis in which a concordant state is diagonal is not available, the known simulation strategies break down, and we identify what it is that they lack.  The idea is also linked to Quantum Darwinism. Darwinism explains how the environment makes certain bases objective. The interaction Hamiltonian selects pointer states via einselection and the environment redundantly records the selected basis [\cite{Zurek2009,korbicz2013objectivitystatebroadcastingorigins,Korbicz2021roadstoobjectivity,Horodecki2015-rt,Zurek2014,Brandao2015,Ollivier2004-dv}]. In the absence of this information, no preferred basis is singled out. This ambiguity, this absence of objectivity, is what we propose as a resource. Classical theories assume there is always one clear, objective basis. Quantum theory does not. It allows many possible bases, and it is this freedom that we argue underlies  the simulation obstruction .

\section{Energy-Constrained Classical Communication Through Quantum Channels}

Quantum channels serve as the foundation for quantum communication, enabling the transfer of classical and quantum information. Unlike classical channels, quantum channels must account for effects such as superposition, entanglement, and measurement collapse. There has been substantial work done on the topic of capacity of different quantum channels, notably [\cite{Additivity_of_the_classical_capacity_Shor,bennett1999entanglement,Devetak2005,Devetak_private,holevo_gen_signal,holevo2004entanglement,Holevo2002,Holevo_some_estimates,Shor_2003,Caves_bosonic_RevModPhys.66.481, HSW, wildecapacitycost}]. Furthermore, physical limitations impose constraints on available energy, which directly affect the channel's ability to transmit information.

Our research explores the limit of classical communication rate through quantum channels under energy constraints, building upon Varshney's foundational framework [\cite{varshney2008transporting}]. We introduce the capacity-power function, which quantifies the maximum achievable communication rate as a function of the minimum energy required in the output states.  We prove that the capacity-power function is concave in the energy threshold for every channel when it is maximised over both signal states and probabilities, and for classical-quantum channels  with fixed signal states. When the maximisation is restricted to finitely many sets of signal states, the function is piecewise concave. Concavity makes the capacity-power function additive over channel uses for product-state inputs, even when the labels are classically correlated across uses; whether entangled inputs can do better is left open in general, except for entanglement-breaking channels (below).
The analysis extends to private communication: the private capacity-power  function is concave for every degradable channel and, for such channels, additive for every input, including inputs entangled across channel uses. For entanglement-breaking channels  we show that the capacity-power function is additive for all inputs, including inputs entangled across channel uses, and we give two sufficient conditions, on the channel and on the input states, under which additivity follows directly.
A connection also arises between the capacity-power function for noiseless channels and the statistical properties of random quantum states.  Using measure concentration in high-dimensional Hilbert spaces,  we compute the typical entropy of random states  under an energy constraint; it reaches the noiseless capacity to leading order in the logarithm of the dimension and is a lower bound on the capacity-power function.

\section{Emergence of Classicality in Macroscopic Systems via Path Integral Formalism}

Caves and Milburn significantly advanced the role of measurement in quantum dynamics [\cite{Caves1,CavesMilburn}] by developing theoretical frameworks for incorporating continuous quantum measurements within the usual path integral picture. They have given a prescription for the inclusion of additional terms due to measurements in the path integral formulation. In the presence of measurement, the contribution from each path gets scrambled over each time step, eventually  suppressing the contribution of paths far from the classical one.

In the present work, we build upon these foundations by developing an extended path integral formalism that explicitly incorporates continuous measurement effects and gives a solid mathematical foundation for the same. Our approach modifies the traditional path integral in several key ways. First, we introduce a measurement model representing the system's interaction with its environment or measuring apparatus. Second, we  show that, conditioned on the measurement record, the  likelihood is largest near the classical path, with a width set by the measurement strength. Third, we show that the same scattering kernel accounts for the decoherence between distinct trajectories, for the redundant recording of an individual trajectory in the scattered probes, which is Quantum Darwinism at the level of trajectories, and for the recoil that limits how long such a trajectory remains deterministic. 

The practical implications of this research are significant. In quantum computing architectures, our results may provide insights into how measurement processes affect qubit coherence times. For macroscopic quantum experiments, our framework offers new tools to distinguish true quantum behaviour from measurement artefacts. Furthermore, our approach suggests novel methods for controlling the quantum-classical transition through engineered measurement schemes.

Looking ahead, several promising directions emerge from this work. The formalism could be extended to non-Markovian measurement scenarios, where the environment retains memory of past interactions. Another important avenue involves investigating how nonlinear measurements affect the emergence of classical behaviour. Additionally, connecting this approach to recent advances in weak measurement and quantum feedback control could yield new insights into the measurement problem.

The transition from quantum to classical physics represents more than just a technical puzzle - it touches on fundamental questions about the nature of reality and our role as observers. By developing mathematical tools that bridge these regimes, we gain not only a deeper understanding of quantum theory but also practical advantages for emerging quantum technologies. The path integral approach, augmented with measurement effects, provides a powerful framework for this ongoing exploration at the boundary between the quantum and classical worlds.

\section{Basis Non-objectivity as a Resource in Quantum Computation}

The hallmark of the emergence of the classical world from underlying quantum mechanics is not
only the recovery of Newton's laws of motion or the vanishing of quantum coherence, but also
the objectivity of physical properties [\cite{Zurek2009,korbicz2013objectivitystatebroadcastingorigins,Korbicz2021roadstoobjectivity,Horodecki2015-rt,Zurek2014,Brandao2015,Ollivier2004-dv}].
Information about the system, in a specific pointer basis, is spread across the environment
and made available to multiple spatially separated observers. This phenomenon is known as
Quantum Darwinism, and is characterised by the redundant proliferation of information ---
multiple copies of the same classical information being accessible in any significant fraction
of the environment --- enabling independent observers to acquire information about the system.
When this redundant encoding is accompanied by the mutual orthogonality of environmental
records for distinct classical outcomes --- the additional condition that defines spectrum
broadcast structure [\cite{korbicz2013objectivitystatebroadcastingorigins}] --- observers can do so without disturbing the system. Since its
inception, however, Darwinism has been understood as a framework for explanation rather than
exploitation: it answers why only one classical reality emerges and why independent observers
agree on it, but it has not been put to operational use.

That explanatory picture carries within it a sharp operational distinction that has gone
largely unexamined. When Darwinism succeeds, the pointer basis of the system is effectively
\emph{published} to the environment: any sufficiently large fragment carries the eigenvalues
of the state and the coincidence structure among them, and combined with knowledge of the
monitoring interaction this identifies the orthonormal basis in which those eigenvalues are
realised as classical probabilities. The basis is then objective --- publicly known, freely
accessible, uniquely determined. When Darwinism fails, that transparency collapses: the state
admits no unique, publicly accessible diagonalising basis, the identity of the basis is
hidden, and this hiddenness, we propose, is a candidate resource.

To make this precise, we work within concordant quantum computation
[\cite{Cable_2015,eastin2010simulating}]. A concordant state is diagonal in some local product
basis and has zero quantum discord across all subsystems; it carries no quantum correlations
of any kind. Such states look entirely classical, and if one knows the diagonalising basis
they are simulated by tracking a probability distribution over product states. Indeed, as
Cable and Browne observe, the local-unitary freedom of the eigenbasis is the \emph{only}
respect in which a concordant state differs from a classical probability distribution. The
operative phrase is \emph{if one knows the basis}. Eastin showed that concordant computations
in a conventional form, restricted to gates of support at most two qubits, are efficiently
simulable, the bottleneck being the identification of the degeneracy structure of the state;
for larger support a general means of making that identification would solve boolean satisfiability
[\cite{eastin2010simulating}]. Cable and Browne recast the problem in terms of the gate rather
than the state, extending efficient simulation to a larger class, but their Local Basis Finder
is efficient only at fixed gate size, with a cost growing doubly exponentially in the number
of qudits on the support, and it returns mutually incompatible answers for certain gates
[\cite{Cable_2015}]. Neither route is efficient uniformly in the gate support, and no algorithm
is known that is.

We read this obstruction through an analogy with Darwinism: the information the simulator lacks is basis information of the kind a Darwinian record makes freely available. A computational advantage here, if one exists, would be of a new kind. It requires neither entanglement nor discord, only that a certain
classical object --- a product basis --- be  unknown to the simulator, and that quantum mechanics, through
the continuous freedom it grants in transforming pure states within a degenerate subspace, make
that  basis one for which no efficient recovery method is known. In this thesis we study this ambiguity as a computational
resource, namely as an obstruction to basis tracking in the most classical-looking  sector of quantum theory. We do not make any cryptographic claim: as discussed in Chapter~6, Section~\ref{sec:ce_hlb_full}, the gates announced by a protocol of this kind compose to a single unitary from which all the intermediate frames cancel, and the final local frame of a generic concordant state can be recovered from its few-qubit reduced states by local tomography. Whether a protocol secure against a purely classical adversary can be built on this structure is left open.

The connection to foundational theory is direct. Hardy [\cite{hardy2001quantum}] identified the
single axiom separating quantum probability theory from its classical counterpart: the
existence of continuous, reversible transformations between pure states. Classical theories
admit only discrete, permutation-like transformations between mutually orthogonal and uniquely
identifiable pure states, whereas quantum theory permits a continuous group of unitaries within
any degenerate subspace, generating infinitely many equivalent decompositions of a single mixed
state. It is this excess of pure-state freedom that makes the basis-finding problem possible at
all. Two consequences follow, and we separate them carefully. The first is structural and we
prove it: if the theory guaranteed every state a strictly unique decomposition into perfectly
distinguishable pure states, and any two pure states were connected by a reversible transformation, the state space would be a simplex and the continuity content of
Hardy's fifth axiom would be absent. Read in the contrapositive, a theory that satisfies
that axiom cannot give every state a unique such decomposition: continuity forces basis
ambiguity. The converse, that continuity is \emph{necessary} for basis ambiguity, is not part of
this theorem; within Hardy's axioms it follows from his result that dropping continuity leaves
classical probability theory, in which every decomposition is unique. The second is computational, and we advance it as a conjecture: that
this ambiguity is not merely present but computationally operative. The dichotomy is sharp ---
either basis ambiguity does computational work, or the one property distinguishing concordant
computation from probabilistic reversible classical computation has no computational signature
at all --- and we are explicit that determining which is, as Cable and Browne also note, an
open challenge.

To index the candidate resource we introduce the Basis Ambiguity Measure $\beta \in [0,1]$, the
normalised total multiplicity of the degenerate sectors of a concordant state on the support of
a gate, equivalently the dimension of the manifold of concordance-preserving gate factors the
state admits. The criterion it gives is an equivalence, and both directions are constructive. When
$\beta = 0$ every sector is a singleton, the block-diagonal factor of any admissible gate is
forced to be a diagonal phase matrix, and no concordance-preserving gate on that support can
defeat the Local Basis Finder; this regime includes the generic inputs for which Eastin's simulation already succeeds
at arbitrary gate support. When $\beta > 0$ and the support contains at least two subsystems, a defeating gate can always be written down
explicitly, from any two labels sharing a degenerate sector. This concerns one algorithm at one step and does not by itself make the simulation hard: the Local Basis Finder is known to be incomplete, and some such ambiguities are resolved by applying it to longer sequences of gates [\mbox{%
\cite{Cable_2015}}\hskip0pt%
]. The measure therefore plays a role
analogous to Vidal's Schmidt-rank measure in pure-state simulation
[\cite{PhysRevLett.91.147902}], with the same logical status: necessary for the known strategies
to fail, not claimed to be sufficient for hardness .

In summary, this part of the thesis advances a new perspective on the boundary between quantum
and classical information processing. Quantum advantage in this sector, if it exists, does not
require quantum correlations. The candidate resource is the continuous freedom in pure-state
transformations that quantum theory uniquely permits --- a freedom that, in the presence of
Darwinism, is resolved into a unique objective basis, and in its absence remains hidden and
hard to find.

\section{Structure of the Thesis}

The remainder of this thesis is organised into six chapters, each building on the
last to advance the central argument: that the boundary between quantum and
classical information processing is not a fixed line, but a resource whose location
depends on what information is available and how it is encoded.

\textbf{Chapter 2} establishes the mathematical and conceptual background on which
all subsequent chapters draw, covering Shannon theory, quantum channels and
their capacities, Feynman's path integral formalism, and the theory of decoherence,
einselection, and Quantum Darwinism.

\textbf{Chapter 3} introduces and analyses the capacity-power function, which
quantifies the maximum classical communication rate through a quantum channel
subject to a minimum energy constraint on the output states, establishing its
concavity  for every channel (piecewise concavity when the signal states are restricted to
finitely many sets), its additivity for product inputs and for entanglement-breaking
channels, the corresponding results for private communication through degradable channels,
and a random-state lower bound for the noiseless channel.
This chapter is based on~[\cite{PhysRevA.111.012609}], with the corrections and extensions
described in the chapter.

\textbf{Chapter 4} develops a path integral framework for the quantum-to-classical
transition that incorporates continuous weak measurement directly into the propagator,
deriving the concentration of probability amplitude near classical trajectories for
individual measurement realisations rather than ensemble averages.
This chapter is based on~[\cite{arora2025quantumtoclassicaltransitionemergencequantum}].

\textbf{Chapter 5} shows that the obstruction to simulating concordant circuits ---
states carrying zero quantum discord --- is the absence of a uniquely identifiable
local product basis rather than any quantum correlation, proposes basis objectivity as the corresponding resource, and shows that, in an oracle model, a spectrum-broadcast environmental record whose classes coincide with the degenerate sectors, together with the interaction map, removes the obstruction to basis tracking.
This chapter is partially based on~[\cite{das2025absencequantumdarwinismresource}].

\textbf{Chapter 6} indexes this candidate resource through the Basis Ambiguity Measure
$\beta \in [0,1]$, the normalised multiplicity of the degenerate sectors on a gate support, proving an existence criterion, on supports of two or more subsystems a concordance-preserving gate defeating the Local Basis Finder exists if and only if $\beta > 0$,  and showing
that a theory in which basis ambiguity is universally absent, and any two pure states are connected by a reversible transformation, has a simplex state space
and lacks the continuity content of Hardy's fifth axiom.
The content of this chapter is  also a part of~[\cite{das2025absencequantumdarwinismresource}] .

\textbf{Chapter 7} concludes with a synthesis of the main results and a discussion
of the most important open problems arising from each part of the thesis.

The appendices contain supplementary material for Chapters 4 and 5 and a summary of other works by the author.
Two of these works, which are separate from the main results of this thesis, are reproduced in full:
an article on operator spreading in Krylov subspaces [\cite{PhysRevB.108.224306}] in Appendix~\ref{app:krylov}, and
a review article on quantum chaos [\cite{sreeram2025information}] in Appendix~\ref{app:quantum_chaos}.
      \chapter{Background}
\begin{center}
\textit{``Information is the resolution of uncertainty.''}\\[1ex]
--- \textit{ Claude Shannon}
\end{center}

\section{Entropy as a Quantifier of Information }
To understand why Shannon entropy naturally quantifies the information content of a probability distribution, begin with the intuition that less probable events convey more information when observed. Consider a discrete random variable $X$ taking values in a finite set $\mathcal{X} = \{x_1, x_2, \dots, x_n\}$, with associated probabilities $p(x_1), p(x_2), \dots, p(x_n)$. If an outcome $x_i$ is rare, its occurrence is surprising and should be considered highly informative.

Let us define a function $I(x_i)$ to represent the information gained upon observing outcome $x_i$. We require this function to satisfy two key properties: First, $I(x_i)$ should decrease as $p(x_i)$ increases, reflecting that predictable outcomes provide less new information. Second, for independent outcomes $x$ and $y$, the total information from observing both should be additive:
\begin{equation}
I(x, y) = I(x) + I(y) \quad \text{if} \quad p(x, y) = p(x)p(y).
\end{equation}
These criteria uniquely specify that the information content of a single outcome must be proportional to the logarithm of the inverse probability:
\begin{equation}
I(x_i) = -\log p(x_i).
\end{equation}
The base of the logarithm sets the units of information (e.g., base 2 for bits).

Since the outcome of $X$ is not known in advance, we consider the expected value of $I(x_i)$ over the distribution $p(x_i)$. This yields the definition of Shannon entropy:
\begin{equation}
H(X) = \mathbb{E}[I(X)] = -\sum_{i=1}^n p(x_i) \log p(x_i).
\end{equation}
Shannon entropy thus measures the average uncertainty, or the expected information gain, associated with learning the outcome of $X$. It is minimised (zero) when the outcome is certain (i.e., one $p(x_i) = 1$ and the rest are zero), and maximised for the uniform distribution, which represents maximal uncertainty.

In summary, Shannon entropy arises as the unique (up to a constant factor) measure of information that is additive for independent events and captures the intuition that rare events are more informative. Shannon’s entropy became a foundational concept in information theory, underpinning modern digital communication, data compression, and cryptography by providing a rigorous way to analyze and optimise the transmission of information [\cite{wilde_book,preskilllecture}].

\section{Shannon's source coding theorem }
Let $X$ be a discrete random variable taking values in a finite alphabet $\mathcal{X}$, with probability distribution $\{p(x)\}_{x \in \mathcal{X}}$. Suppose a source emits a sequence of $n$ i.i.d. random variables $X_1, X_2, \ldots, X_n$, each distributed as $X$. The question is: what is the minimal number of bits per symbol needed to encode a long message $x^n = (x_1, x_2, \ldots, x_n)$ so that it can be recovered with high probability?

Shannon's source coding theorem  states that, for fixed-length block codes with vanishing error, the optimal compression rate is the Shannon entropy of the source [\cite{wilde_book,preskilllecture}],
\begin{equation}
H(X) = -\sum_{x \in \mathcal{X}} p(x) \log_2 p(x).
\end{equation}
Precisely: for every $R > H(X)$ and $\epsilon > 0$ there is, for all sufficiently large $n$, a code that maps each block $x^n$ to a binary string of length $\lceil nR \rceil$ and decodes with error below $\epsilon$. Conversely, for $R < H(X)$ the error of any sequence of such codes tends to one [\mbox{%
\cite{cover2006elements}}\hskip0pt%
].

To prove this, we define the typical set $T_\delta^{(n)}$. For any $\delta > 0$, by the weak law of large numbers, most sequences $x^n$ satisfy
\begin{equation}
\left| -\frac{1}{n} \log_2 p(x^n) - H(X) \right| < \delta,
\end{equation}
where
\begin{equation}
p(x^n) = \prod_{i=1}^n p(x_i).
\end{equation}

Thus the typical set is defined as
\begin{equation}
T_\delta^{(n)} = \left\{ x^n \in \mathcal{X}^n : 2^{-n(H(X)+\delta)} \leq p(x^n) \leq 2^{-n(H(X)-\delta)} \right\}.
\end{equation}

By the weak law of large numbers, we have
\begin{equation}
\Pr(x^n \in T_\delta^{(n)}) > 1 - \epsilon
\end{equation}
for any $\epsilon > 0$, provided $n$ is sufficiently large.

Since each $x^n \in T_\delta^{(n)}$ has probability  $\geq 2^{-n(H(X)+\delta)}$, and their total probability is at most 1, we have $|T_\delta^{(n)}|\, 2^{-n(H(X)+\delta)} \leq 1$, so the number of such sequences satisfies
\begin{equation}
|T_\delta^{(n)}| \leq 2^{n(H(X)+\delta)}.
\end{equation}

Therefore, we can assign binary strings of length at most $n(H(X)+\delta)$ to the typical sequences. Since the total probability of atypical sequences is less than $\epsilon$, the probability of error (due to unencoded atypical sequences) can be made arbitrarily small.

Hence, for every $\epsilon > 0$, there exists an encoding scheme for blocks of length $n$ such that the expected number of bits per symbol is less than $H(X) + \delta$, and the decoding error probability is less than $\epsilon$. Since $\delta$ and $\epsilon$ are arbitrary, the asymptotic limit of the compressible rate is
\begin{equation}
\lim_{n \to \infty} \frac{\text{Average number of bits}}{n} = H(X).
\end{equation}

This  proves that every rate above $H(X)$ is achievable with vanishing error; the converse stated above shows that no rate below $H(X)$ is. If instead every sequence must be recovered exactly, using variable-length prefix-free codes, the optimal expected length $L$ per symbol satisfies $H(X) \leq L < H(X)+1$ [\mbox{%
\cite{cover2006elements}}\hskip0pt%
].

\section{Shannon's Noisy Channel Coding Theorem}

\subsection{Statement}

Consider a discrete memoryless channel (DMC) with input alphabet $\mathcal{X}$, output alphabet $\mathcal{Y}$, and transition probabilities $p(y|x)$. The \emph{channel capacity} $C$ is defined as
\begin{equation}
C = \max_{p(x)} I(X:Y),
\end{equation}
where $I(X:Y)$ denotes the mutual information between the channel input $X$ and output $Y$ [\cite{wilde_book,preskilllecture}].

The theorem asserts:
\begin{itemize}
    \item  \doublespacing{For any rate $R < C$, there exists a sequence of encoding and decoding schemes such that the probability of decoding error approaches zero as the block length $n \to \infty$.
    \item Conversely, for any $R > C$, the error probability of every sequence of codes is bounded away from zero, so $C$ is the highest rate at which reliable communication is possible over the channel. (In fact the error probability tends to one, the strong converse [\cite{Wolfowitz1957}]; below we prove only the weak converse.)}
\end{itemize}

\subsection{Proof Sketch (Achievability)}

To establish that reliable communication is possible at any rate $R < C$, we employ random coding arguments and the concept of typical sequences.

Let $X_1, X_2, \dots, X_n$ be independent and identically distributed (i.i.d.) random variables according to $p(x)$. The corresponding output sequence $Y_1, Y_2, \dots, Y_n$ is generated by the channel. Define the jointly typical set $A_\epsilon^{(n)}$ as the set of pairs $(x^n, y^n)$ satisfying:
\begin{align}
\left| -\frac{1}{n} \log p(x^n) - H(X) \right| &< \epsilon, \\
\left| -\frac{1}{n} \log p(y^n) - H(Y) \right| &< \epsilon, \\
\left| -\frac{1}{n} \log p(x^n, y^n) - H(X,Y) \right| &< \epsilon.
\end{align}
By the law of large numbers, for sufficiently large $n$, the transmitted and received sequences are jointly typical with high probability.

Now, randomly generate $2^{nR}$ codewords $x^n(m)$ independently according to $p(x)$, for messages $m = 1, \dots, 2^{nR}$. Upon receiving $y^n$, the decoder seeks a unique $m$ such that $(x^n(m), y^n) \in A_\epsilon^{(n)}$.

The error probability is comprised of two terms:
\begin{enumerate}
    \item \doublespacing{The probability that the true codeword and received sequence are not jointly typical, which vanishes as $n \to \infty$ by the Asymptotic Equipartition Property (AEP).
    \item The probability that another codeword is jointly typical with the received sequence. By the packing lemma, this is bounded by
    \begin{equation}
    (2^{nR} - 1) \cdot 2^{-n(I(X:Y) - 3\epsilon)},
    \end{equation}
    which tends to zero if $R < I(X:Y) - 3\epsilon$.}
\end{enumerate}
Thus, for any $R < C$, the total probability of error can be made arbitrarily small.

\subsection{Converse}

For the converse, suppose $R > C$. For any coding scheme, the number of possible messages exceeds the channel's capacity. Applying Fano’s inequality [\cite{nielsen2000quantuminformationtheory,cover2006elements}], let $M$ be the message, $Y^n$ the channel output, and $\hat{M}$ the decoded message. Then,
\begin{equation}
H(M | Y^n) \leq H(P_e) + P_e \log(|\mathcal{M}| - 1),
\end{equation}
where $P_e = \Pr[\hat{M} \neq M]$.

Using the data processing inequality and bounding mutual information, we have
 \begin{equation}
nR = H(M) \leq I(M:Y^n) + n\epsilon_n \leq nC + n\epsilon_n,
\end{equation}where $n\epsilon_n = 1 + P_e nR$ by Fano's inequality. Hence $P_e \geq 1 - C/R - 1/(nR)$, which stays bounded away from zero when $R > C$.

\subsection{Conclusion}

Shannon’s theorem rigorously establishes that $C = \max_{p(x)} I(X:Y)$ is the ultimate limit for reliable communication through a noisy channel: for rates below capacity, arbitrarily low error is achievable, while for rates above capacity, reliable communication is impossible.

\section{Quantum Channels and Classical Information Transmission}

Quantum channels are mathematically represented as \textbf{completely positive trace-preserving (CPTP) maps} [\cite{nielsen2010quantum,preskilllecture}], which govern the evolution of quantum states in open systems. A CPTP map ensures that any input density matrix is transformed into a valid output density matrix, even when the system is entangled with an external environment. This is enforced by two critical properties:

\begin{itemize}
    \item \doublespacing {\textbf{Complete positivity}: The map remains positive when extended to any larger composite system, ensuring physical consistency in entangled scenarios. For example, if the system interacts with an ancilla, the combined state remains positive semi-definite under the extended map $\mathcal{N} \otimes \mathrm{id}_n$ for any $n$.}
    \item \doublespacing{\textbf{Trace preservation}: The output retains the unit trace of quantum states, preserving probabilistic interpretation.}
\end{itemize}
\vspace{0.6cm}
The Kraus operator representation arises naturally from modeling system-environment interactions. Consider a system in state $\rho$ interacting with an environment initially in $|e_0\rangle$. Their joint evolution under a unitary $U$ results in
\begin{equation}
U(\rho \otimes |e_0\rangle\langle e_0|)U^\dagger.
\end{equation}
Tracing out the environment yields:
\begin{equation}
\mathcal{N}(\rho) = \mathrm{Tr}_E\left[U(\rho \otimes |e_0\rangle\langle e_0|)U^\dagger\right].
\end{equation}
Expanding $U|e_0\rangle$ in an environment basis $\{|e_k\rangle\}$ gives
\begin{equation}
\mathcal{N}(\rho) = \sum_k E_k \rho E_k^\dagger,
\end{equation}
where $E_k = \langle e_k|U|e_0\rangle$ are Kraus operators satisfying $\sum_k E_k^\dagger E_k = I$. This guarantees both complete positivity and trace preservation.

A particularly important subclass of quantum channels is the set of \textbf{entanglement-breaking channels (EBCs)} [\cite{wilde_book}]. These are CPTP maps that destroy all entanglement between the system and any ancillary system, regardless of the initial joint state. Formally, for any bipartite state $\rho_{AB}$, where system $A$ undergoes the channel and $B$ is an arbitrary ancilla, the output state becomes separable:
\begin{equation}
(\mathcal{N} \otimes \mathrm{id})(\rho_{AB}) = \sum_k p_k \, \sigma_k^A \otimes \tau_k^B,
\end{equation}
where $\{p_k\}$ is a probability distribution, and $\sigma_k^A$, $\tau_k^B$ are density operators on subsystems $A$ and $B$, respectively. This guarantees that no entanglement remains between $A$ and $B$ after the action of $\mathcal{N}$.

EBCs can be fully characterised by a \textbf{measure-and-prepare} form:
\begin{equation}
\mathcal{N}(\rho) = \sum_k \sigma_k \, \mathrm{Tr}(F_k \rho),
\end{equation}
where $\{F_k\}$ is a positive operator-valued measure (POVM), and $\{\sigma_k\}$ are fixed output states. This representation makes it evident that the channel performs a quantum measurement on the input and then prepares a corresponding state, effectively erasing all coherence and quantum correlations.

Equivalently,  every EBC has a Kraus representation with rank-1 operators $E_k = |\phi_k\rangle\langle \psi_k|$  [\mbox{%
\cite{Horodecki2003EBC}}\hskip0pt%
]. Trace preservation gives $\sum_k |\psi_k\rangle\langle\psi_k| = I$, so the operators $|\psi_k\rangle\langle\psi_k|$ form a rank-one POVM; the vectors $|\psi_k\rangle$ need not be orthonormal. The channel performs this POVM and prepares $|\phi_k\rangle$; a projective measurement in  an orthonormal basis is a special case. Such a structure ensures the output is always separable from any reference system.

Another key characterisation is that the Choi matrix of an entanglement-breaking channel is separable. This provides a necessary and sufficient condition for identifying such channels.

\subsection{Classical Capacity of Quantum Channels}

In classical information theory, the mutual information $I(X:Y)$ quantifies how much information the random variable $Y$ provides about $X$. In quantum communication, a classical message is often encoded into a quantum state, which is then sent through a quantum channel. A fundamental question arises: how much classical information can be extracted from quantum states?

This leads to the notion of \textbf{accessible information}, which quantifies the maximum amount of classical information one can retrieve from a quantum ensemble using any measurement. The \textbf{Holevo bound} provides an upper limit to this accessible information [\cite{preskilllecture}].

\vspace{0.5em}
\noindent
Suppose we have a classical random variable $X$ taking values $x \in \mathcal{X}$ with probability $p(x)$, and associated to each $x$ is a quantum state $\rho_x$ on Hilbert space $\mathcal{H}$. The ensemble is
\[
\mathcal{E} = \{p(x), \rho_x\}.
\]
The sender prepares a quantum state $\rho_x$ according to $p(x)$ and sends it through a quantum channel. The receiver performs a measurement described by a POVM $\{M_y\}$ to guess which $x$ was sent.

Let $Y$ be the classical random variable corresponding to the measurement outcome. The goal is to maximise the mutual information $I(X:Y)$ over all possible POVMs. The maximum value is called the \textbf{accessible information}:
\[
I_{\text{acc}}(\mathcal{E}) = \max_{\{M_y\}} I(X:Y).
\]

\vspace{0.5em}
\noindent
Define the average state of the ensemble:
\[
\overline{\rho} = \sum_x p(x) \rho_x.
\]
The \textbf{Holevo information} (or Holevo $\chi$ quantity) is defined as:
\begin{equation}
\chi(\mathcal{E}) = S(\overline{\rho}) - \sum_x p(x) S(\rho_x),
\end{equation}
where $S(\rho) = -\Tr(\rho \log \rho)$ is the von Neumann entropy; here and below logarithms are to base 2, so that information is measured in bits.

\vspace{0.5em}
\noindent
\textbf{Holevo's Theorem:} For any ensemble $\mathcal{E} = \{p(x), \rho_x\}$ and any POVM $\{M_y\}$, the accessible information satisfies
\begin{equation}
I_{\text{acc}}(\mathcal{E}) \leq \chi(\mathcal{E}).
\end{equation}

\vspace{0.5em}
\noindent
To prove this, consider the joint quantum-classical state describing the ensemble:
\[
\rho_{XA} = \sum_x p(x) \dyad{x}_X \otimes \rho_x^A,
\]
where $\ket{x}_X$ is an orthonormal basis encoding the classical label.

The von Neumann entropy of this state is
\[
S(\rho_{XA}) = H(X) + \sum_x p(x) S(\rho_x),
\]
where $H(X)$ is the Shannon entropy of $X$.

The reduced state on $A$ is
\[
\rho_A = \Tr_X(\rho_{XA}) = \sum_x p(x) \rho_x = \overline{\rho},
\]
so that
\[
S(\rho_A) = S(\overline{\rho}).
\]

Define the quantum mutual information:
 \begin{equation}
\begin{split}
I(X : A) &= S(\rho_X) + S(\rho_A) - S(\rho_{XA})\\
&= H(X) + S(\overline{\rho}) - \left[H(X) + \sum_x p(x) S(\rho_x)\right] = \chi(\mathcal{E}).
\end{split}
\label{eq:holevo_mutual_info}
\end{equation}
Suppose the receiver performs a measurement $\{M_y\}$ on system $A$, yielding a classical outcome $Y$. The measurement induces a joint distribution
\[
p(x, y) = p(x) \Tr(\rho_x M_y).
\]
From this we get the classical mutual information $I(X:Y)$.

By the data processing inequality, which states that quantum measurements cannot increase mutual information, we have
\begin{equation}
I(X : Y) \leq I(X : A) = \chi(\mathcal{E}).
\end{equation}

Since this holds for any POVM, it follows that
\[
I_{\text{acc}}(\mathcal{E}) \leq \chi(\mathcal{E}),
\]
which completes the proof.

\vspace{0.5em}
\noindent
Some remarks:
\begin{itemize}
    \doublespacing
    \item The Holevo bound shows that even though a quantum system may live in a high-dimensional Hilbert space, the amount of classical information that can be reliably extracted is limited by $\chi(\mathcal{E})$.
    \item If the states $\rho_x$  have mutually orthogonal supports, then $\chi(\mathcal{E}) = H(X)$ and the bound is tight.
    \item The Holevo bound plays a central role in quantum channel capacity and classical communication over quantum channels.
\end{itemize}
\vspace{1em}

\noindent
\textbf{Holevo-Schumacher-Westmoreland (HSW) Theorem:} The classical capacity $C^{Q}(\mathcal{N})$ of a quantum channel $\mathcal{N}$ for transmitting classical information is given by the regularised Holevo capacity:
\begin{equation}
C^{Q}(\mathcal{N}) = \lim_{n \to \infty} \frac{1}{n} \chi(\mathcal{N}^{\otimes n}),
\end{equation}
where
\begin{equation}
\chi(\mathcal{N}^{\otimes n}) := \max_{\{p_x, \rho_x^{A^n}\}} \left[ 
S\left( \sum_x p_x \, \mathcal{N}^{\otimes n}(\rho_x^{A^n}) \right)
- \sum_x p_x \, S\left( \mathcal{N}^{\otimes n}(\rho_x^{A^n}) \right) \right].
\end{equation}

In general, $\chi(\mathcal{N}^{\otimes n}) \neq n \chi(\mathcal{N})$ due to the non-additivity of Holevo information [\mbox{%
\cite{hastings2009superadditivity}}\hskip0pt%
], and hence the regularisation is needed.

\vspace{0.5em}
\noindent
Operationally,  codewords built from tensor products of  signal states, decoded by a collective measurement on the whole block, achieve every rate below $\chi(\mathcal{N})$, the maximum of $\chi$ over single-use ensembles [\mbox{%
\cite{holevo_gen_signal,HSW}}\hskip0pt%
]. Measuring each copy separately gives in general less, since $I_{\text{acc}} \leq \chi$. Reaching $C^{Q}(\mathcal{N})$  may also need codewords entangled across channel uses, because $\chi(\mathcal{N}^{\otimes n})$ can exceed $n\chi(\mathcal{N})$. The four quantities are summarised below.

\begin{center}
\fbox{\begin{minipage}{0.92\linewidth}
\begin{itemize}
    \item \textbf{One-copy accessible information} $I_{\text{acc}}(\mathcal{E})$: the largest mutual information obtainable by measuring one copy of the ensemble.
    \item \textbf{Holevo quantity} $\chi(\mathcal{E})$: an upper bound on $I_{\text{acc}}(\mathcal{E})$, achievable as a rate only with block codes and collective measurements.
    \item \textbf{Product-state capacity} $\chi(\mathcal{N})$: the maximum of $\chi$ over single-use ensembles, achieved with product codewords (HSW); in Chapter~3 it is written $C_1^{Q}(\mathcal{N})$.
    \item \textbf{Classical capacity} $C^{Q}(\mathcal{N})$: allows codewords entangled across uses; equals $\chi(\mathcal{N})$ when $\chi$ is additive for $\mathcal{N}$.
\end{itemize}
\end{minipage}}
\end{center}

\section{Private Classical Capacity of a General Quantum Channel}

For a general quantum channel $\mathcal{N}: A' \to B$, the \emph{private classical capacity} quantifies the optimal rate at which classical information can be sent to a receiver in such a way that an eavesdropper, who has access to the environment of the channel, gains negligible information about the message.

We begin by considering an isometric extension of the quantum channel $\mathcal{N}$:
\begin{equation}
U_{\mathcal{N}}: \mathcal{H}_{A'} \rightarrow \mathcal{H}_B \otimes \mathcal{H}_E,
\end{equation}
where the output is shared between the receiver \( B \) and the environment \( E \), which is assumed to be accessible to a potential eavesdropper. The channel output is then obtained by tracing over \( E \):
\begin{equation}
\mathcal{N}(\rho^{A'}) = \operatorname{Tr}_E \left[ U_{\mathcal{N}} \rho^{A'} U_{\mathcal{N}}^\dagger \right].
\end{equation}
The complementary channel $\mathcal{N}^c(\rho^{A'}) = \operatorname{Tr}_B \left[ U_{\mathcal{N}} \rho^{A'} U_{\mathcal{N}}^\dagger \right]$ gives the environment's share of the output.

To securely transmit classical messages, the sender encodes them into quantum states \( \rho_x^{A'} \) and sends them through \( \mathcal{N} \). The corresponding joint state becomes
\begin{equation}
\rho^{XBE} = \sum_x p_X(x) \ket{x}\bra{x}^X \otimes \rho_x^{BE},
\end{equation}
where \( \rho_x^{BE} = U_{\mathcal{N}} \rho_x^{A'} U_{\mathcal{N}}^\dagger \) is the joint output state of the receiver and the eavesdropper corresponding to input \( \rho_x^{A'} \).

The \emph{private information} for one use of the channel is defined as
 \begin{equation}
P_{1}^{Q}(\mathcal{N}) := \max_{\{p_X(x), \rho_x^{A'}\}} \left[ I(X:B) - I(X:E) \right],
\end{equation}where the mutual informations are computed with respect to the state $\rho^{XBE}$. The maximisation runs over all ensembles of signal states $\rho_x^{A'}$, which may be mixed; any classical preprocessing of the message is absorbed into $X$. By Eq.~\eqref{eq:holevo_mutual_info}, $I(X:B)$ and $I(X:E)$ are the Holevo quantities of the output ensembles $\{p_X(x), \mathcal{N}(\rho_x)\}$ and $\{p_X(x), \mathcal{N}^c(\rho_x)\}$; Chapter~3 writes them as $\chi_{AB}$ and $\chi_{AE}$.

In general, the private classical capacity is given by the regularised limit of the private information over many uses of the channel:
\begin{equation}
P^{Q}(\mathcal{N}) = \lim_{n \to \infty} \frac{1}{n} P_{1}^{Q}\left( \mathcal{N}^{\otimes n} \right).
\end{equation}

This regularisation is necessary because the private information may not be additive in general [\mbox{%
\cite{SmithRenesSmolin2008}}\hskip0pt%
]; that is,
 \begin{equation}
P_{1}^{Q}\left( \mathcal{N}^{\otimes n} \right) \neq n \cdot P_{1}^{Q}(\mathcal{N}).
\end{equation}Hence, a single-letter formula does not hold for arbitrary quantum channels.

However, for \emph{degradable} quantum channels, those for which there exists a CPTP degrading map $\mathcal{D}$ such that
\begin{equation}
\mathcal{N}^c(\rho) = \mathcal{D} \circ \mathcal{N}(\rho), \quad \forall \rho,
\end{equation}
where $\mathcal{N}^c$ is the complementary channel to the environment, the private capacity  is given by a single-letter formula and equals the quantum capacity, the maximal coherent information [\mbox{%
\cite{Smith2008private}}\hskip0pt%
]:
\begin{equation}
\begin{aligned}
P^{Q}(\mathcal{N}) = P_1^{Q}(\mathcal{N})
 &= \max_{\{p_X(x),\rho_x^{A'}\}}\big[I(X:B)-I(X:E)\big]
 = \max_{\rho} I_c(\rho),\\
I_c(\rho) &= S\big(\mathcal{N}(\rho)\big) - S\big(\mathcal{N}^c(\rho)\big).
\end{aligned}
\end{equation}For degradable channels the coherent information is non-negative and concave in $\rho$; Chapter~3 uses these two properties to prove that the private capacity-power function is concave and additive.

This result closely mirrors the expression for the Holevo capacity (classical capacity) of a quantum channel, but includes a penalty term due to the eavesdropper's information. It represents the optimal rate at which classical messages can be sent securely through a quantum channel. This formula for private capacity underpins the theoretical limits of quantum cryptographic protocols, such as quantum key distribution (QKD), where one aims to generate secret keys over insecure quantum channels. The quantity  $I(X:B) - I(X:E)$ effectively quantifies the information advantage held by the receiver over the eavesdropper, and a positive value indicates the possibility of distilling secret keys.

\section{Path Integral formulation of quantum mechanics}

\subsection{Path integral formalism}
In the framework of quantum mechanics, systems are being studied by the evolution of their wavefunctions ( Schr\"odinger picture) or the evolution of the observable to be measured (Heisenberg picture). In 1948, Feynman gave an alternate formulation of quantum mechanics apart from the previously known  Schr\"odinger and Heisenberg formulations [\cite{RevModPhys.20.367}]. In this theory, quantum dynamics is not described in terms of a single, well-defined trajectory, but rather as a coherent superposition of all kinematically allowed histories connecting given boundary conditions in spacetime. The central idea is that quantum evolution is fundamentally a process of interference between alternative possibilities, with each possible history contributing a complex probability amplitude to the total transition amplitude.

The role of the classical action is elevated from a variational functional, as in classical mechanics, to a phase-generating quantity that governs the relative interference between different histories. This key fact about the role of the classical action is understood by drawing a direct analogy with the superposition principle of classical waves. Consider a monochromatic plane wave propagating in space and time, whose phase is given by
\begin{equation}
\phi(x,t) = kx - \omega t ,
\end{equation}
so that the wave can be written as $e^{i(kx-\omega t)}$. When multiple paths connect a source to a point of observation, the total field is obtained by summing the contributions from all paths, each weighted by its accumulated phase. In the short-wavelength limit, constructive interference occurs along paths for which the phase is stationary, leading to Fermat’s principle in geometrical optics.

For a particle described by de Broglie waves, the wave vector and frequency are related to the classical momentum and energy via
\begin{equation}
p = \hbar k, \qquad E = \hbar \omega.
\end{equation}
The phase accumulated along an infinitesimal segment of a path can then be written as
\begin{equation}
d\phi = k\,dx - \omega\,dt
= \frac{1}{\hbar}\left(p\,dx - E\,dt\right).
\end{equation}
For a general trajectory $x(t)$, this phase accumulation integrates to
\begin{equation}
\phi = \frac{1}{\hbar} \int \left(p\,\dot x - E\right) dt .
\end{equation}

Using the classical relation between energy, momentum, and the Lagrangian,
\begin{equation}
L = p\,\dot x - H,
\end{equation}
and identifying $H$ with the energy $E$, the phase becomes
\begin{equation}
\phi = \frac{1}{\hbar} \int L\,dt .
\end{equation}
Thus, the classical action
\begin{equation}
S = \int L\,dt
\end{equation}
naturally appears as the quantity governing the phase of the matter wave associated with a given path.
Instead of selecting a unique path by extremising the action, the quantum theory assigns a phase factor to every path, such that paths with similar action contribute coherently, while those with rapidly varying action interfere destructively. Classical behavior then emerges not by postulate, but as a consequence of this interference structure in the appropriate limit.

This formulation provides a spacetime-based description of quantum mechanics, in which time is treated on the same footing as spatial coordinates. Quantum evolution is understood as a global sum over histories rather than a step-by-step evolution in time. Observables and transition probabilities are obtained only after summing over all possible paths, emphasising that individual histories are not physical objects, but components of an underlying amplitude calculus.

From this perspective, the path integral is not merely an alternative computational tool, but a conceptual framework that clarifies the relationship between quantum superposition, interference, and the emergence of classical trajectories. It makes explicit how the classical principle of least action arises as an effective description when quantum phases conspire to suppress nonclassical paths.

Based on the discussion above we can understand  how, despite quantum mechanics governing fundamental laws, we experience a classical world. This phenomenon is linked to:

\begin{itemize}
    \item Decoherence: Loss of quantum superpositions due to environment.
    \item Path integral formulation: Classical trajectories arise naturally when action is large.
\end{itemize}

Feynman’s path integral method describes quantum evolution as a sum over all possible paths:

\begin{equation}
\psi(x,t)
=
\int dx_0
\int_{x(t_0)=x_0}^{x(t)=x}
\mathcal{D}[x(\tau)]\,
e^{iS[x(\tau)]/\hbar}
\psi(x_0,t_0).
\end{equation}

This formulation expresses the quantum propagator as a sum over all possible paths connecting an initial point $x_i$ at time $t_i$ to a final point $x_f$ at time $t_f$:
\begin{equation}
K(x_f,t_f;x_i,t_i)
=
\int_{x(t_i)=x_i}^{x(t_f)=x_f}
\mathcal{D}[x(\tau)]\,
\exp\left(\frac{i}{\hbar}S[x(\tau)]\right).
\end{equation}
where $S[x(\tau)]$ is the classical action for the path $x(t)$:
\begin{equation}
S[x(\tau)]
=
\int_{t_i}^{t_f} d\tau\, L(x,\dot{x})
=
\int_{t_i}^{t_f} d\tau
\left(
\frac{1}{2}m\dot{x}^{2}-V(x)
\right),
\end{equation}
\subsection{Derivation of path integral formula}

Though explained before, in this section we will give a connection between the Feynman's formula and the Schrödinger picture so that the  equivalence of the two formulations becomes explicit:
\begin{equation}
|\psi(t_f)\rangle = U(t_f, t_i) |\psi(t_i)\rangle = e^{-i \hat{H} (t_f - t_i)/\hbar} |\psi(t_i)\rangle,
\end{equation}
where $\hat{H}$ is the Hamiltonian of the system.

To study how the wavefunction evolves in position space, we take the inner product with a position eigenstate $\langle x_f|$:
\begin{equation}
\langle x_f | \psi(t_f) \rangle = \langle x_f | U(t_f, t_i) | \psi(t_i) \rangle.
\end{equation}

By inserting a complete set of position eigenstates at the initial time, we get:
\begin{equation}
\langle x_f | \psi(t_f) \rangle = \int dx_i \, \langle x_f | U(t_f, t_i) | x_i \rangle \langle x_i | \psi(t_i) \rangle.
\end{equation}

Now, consider the transition amplitude between two position eigenstates:
\begin{equation}
K(x_f, t_f; x_i, t_i) = \langle x_f | U(t_f, t_i) | x_i \rangle = \langle x_f | e^{-i \hat{H} (t_f - t_i)/\hbar} | x_i \rangle.
\end{equation}
This is known as the propagator. It gives the amplitude for a particle to propagate from position $x_i$ at time $t_i$ to $x_f$ at time $t_f$.

Let $T = t_f - t_i$, and divide it into $N$ intervals of small length $\epsilon = T/N$. Then:
\begin{equation}
e^{-i \hat{H} T/\hbar} = \left( e^{-i \hat{H} \epsilon/\hbar} \right)^N.
\end{equation}

Now insert $N-1$ complete sets of position eigenstates $\mathbb{I} = \int dx_j \, |x_j\rangle \langle x_j|$ between each exponential:
\begin{equation}
K(x_f, t_f; x_i, t_i) = \int dx_1 \cdots dx_{N-1} \prod_{j=1}^N \langle x_j | e^{-i \hat{H} \epsilon/\hbar} | x_{j-1} \rangle,
\end{equation}
where $x_0 = x_i$, $x_N = x_f$.

Assume a Hamiltonian of the form:
\begin{equation}
\hat{H} = \frac{\hat{p}^2}{2m} + V(\hat{x}).
\end{equation}

We now approximate the matrix elements $\langle x_j | e^{-i \hat{H} \epsilon/\hbar} | x_{j-1} \rangle$ using the Trotter formula:
\begin{equation}
e^{-i \hat{H} \epsilon/\hbar} \approx e^{-i \hat{p}^2 \epsilon / (2m\hbar)} e^{-i V(\hat{x}) \epsilon/\hbar} + \mathcal{O}(\epsilon^2).
\end{equation}

Insert a momentum resolution of identity:
\begin{equation}
\langle x_j | e^{-i \hat{H} \epsilon/\hbar} | x_{j-1} \rangle 
\approx \int \frac{dp}{2\pi \hbar} \langle x_j | e^{-i \hat{p}^2 \epsilon / (2m\hbar)} | p \rangle \langle p | e^{-i V(\hat{x}) \epsilon/\hbar} | x_{j-1} \rangle.
\end{equation}

We use the relations:
 \begin{equation}
\begin{gathered}
\langle x_j | p \rangle = \frac{1}{\sqrt{2\pi \hbar}} e^{i p x_j / \hbar}, \quad 
\langle p | x_{j-1} \rangle = \frac{1}{\sqrt{2\pi \hbar}} e^{-i p x_{j-1} / \hbar}, \\
\langle p | e^{-i V(\hat{x}) \epsilon/\hbar} | x_{j-1} \rangle = e^{-i V(x_{j-1}) \epsilon/\hbar} \langle p | x_{j-1} \rangle.
\end{gathered}
\end{equation}
So the short-time propagator becomes:
\begin{equation}
\langle x_j | e^{-i \hat{H} \epsilon/\hbar} | x_{j-1} \rangle 
\approx \int \frac{dp}{2\pi \hbar} e^{i p (x_j - x_{j-1})/\hbar} e^{-i \epsilon p^2 / (2m\hbar)} e^{-i \epsilon V(x_{j-1})/\hbar}.
\end{equation}

This integral is Gaussian:
\begin{equation}
\int \frac{dp}{2\pi \hbar} \exp\left[ \frac{i}{\hbar} \left( p(x_j - x_{j-1}) - \frac{\epsilon p^2}{2m} \right) \right]
= \left( \frac{m}{2\pi i \hbar \epsilon} \right)^{1/2} \exp\left[ \frac{i m (x_j - x_{j-1})^2}{2 \hbar \epsilon} \right].
\end{equation}

Putting everything together:
\begin{equation}
\langle x_j | e^{-i \hat{H} \epsilon/\hbar} | x_{j-1} \rangle 
\approx \left( \frac{m}{2\pi i \hbar \epsilon} \right)^{1/2} \exp\left[ \frac{i \epsilon}{\hbar} \left( \frac{m}{2} \left( \frac{x_j - x_{j-1}}{\epsilon} \right)^2 - V(x_{j-1}) \right) \right].
\end{equation}

Define the Lagrangian:
\begin{equation}
L\left( \dot{x}_{j-1}, x_{j-1} \right) = \frac{1}{2} m \dot{x}_{j-1}^2 - V(x_{j-1}), \quad \dot{x}_{j-1} := \frac{x_j - x_{j-1}}{\epsilon}.
\end{equation}

Then the full propagator becomes:
\begin{equation}
K(x_f, t_f; x_i, t_i) = \lim_{N \to \infty} \int dx_1 \cdots dx_{N-1} \left( \frac{m}{2\pi i \hbar \epsilon} \right)^{N/2} \exp\left[ \frac{i}{\hbar} \sum_{j=1}^{N} \epsilon \, L\left( \dot{x}_{j-1}, x_{j-1} \right) \right].
\end{equation}

In the continuum limit, the sum becomes an integral and the product of integrals becomes a functional integral:
\begin{equation}
K(x_f, t_f; x_i, t_i) = \int \mathcal{D}[x(t)] \exp\left( \frac{i}{\hbar} S[x(t)] \right),
\end{equation}
where the classical action is
\begin{equation}
S[x(t)] = \int_{t_i}^{t_f} dt \, L(\dot{x}, x),
\end{equation}
and the path integral measure is formally given by
 \begin{equation}
\mathcal{D}[x(t)] := \lim_{N \to \infty} {\left( \frac{m}{2\pi i \hbar \epsilon} \right)^{N/2}}\prod_{j=1}^{N-1} dx_j .
\end{equation}
\subsection{Emergence of classicality through path integral formalism}
In the semiclassical regime (i.e., when the action $S \gg \hbar$), the path integral is dominated by those paths for which the action is stationary. This is formalised using the \textbf{stationary phase approximation}.
\subsection*{Stationary Phase Approximation}

To understand the emergence of classicality from the path integral formulation of quantum mechanics, we begin by introducing the stationary phase approximation. Consider an oscillatory integral of the form
\begin{equation}
I(\hbar) = \int dx\, a(x) e^{\frac{i}{\hbar} S(x)},
\end{equation}
where \( S(x) \) is a smooth real-valued function and \( a(x) \) is a slowly varying amplitude. In the limit \( \hbar \to 0 \), this integral is dominated by points \( x = x_0 \) where the phase is stationary, i.e., \( S'(x_0) = 0 \), provided that \( S''(x_0) \neq 0 \).

Expanding \( S(x) \) around the stationary point \( x_0 \) gives:
\begin{equation}
S(x) = S(x_0) + \frac{1}{2} S''(x_0)(x - x_0)^2 + \frac{1}{3!} S'''(x_0)(x - x_0)^3 + \cdots.
\end{equation}
Substituting this into the exponential and retaining all terms:
\begin{equation}
e^{\frac{i}{\hbar} S(x)} = e^{\frac{i}{\hbar} S(x_0)} 
\exp\left[ \frac{i}{2\hbar} S''(x_0)(x - x_0)^2 
+ \frac{i}{3!\hbar} S'''(x_0)(x - x_0)^3 
+ \cdots \right].
\end{equation}

To justify the stationary phase approximation, we observe that the dominant contribution to the integral comes from the neighborhood of \( x = x_0 \), where the phase varies slowly. For the approximation to be valid, the higher-order terms in the expansion must be negligible compared to the quadratic term. This is ensured when
 \begin{equation}
\left| \frac{S^{(n)}(x_0)(x - x_0)^n}{S''(x_0)(x - x_0)^2}  \right| 
\approx \left| \frac{S^{(n)}(x_0)\, \hbar^{n/2-1}}{|S''(x_0)|^{n/2}} \right| \ll 1
\quad \text{as } \hbar \to 0.
\end{equation}This implies that in the semiclassical limit, higher-order corrections become increasingly negligible, since  \( (x-x_0)^2 \sim \hbar/|S''(x_0)| \) in the region that contributes, so the ratio scales as \( \hbar^{n/2-1} \)  and vanishes. Hence, we can approximate:
\begin{equation}
I(\hbar) \approx a(x_0) e^{\frac{i}{\hbar} S(x_0)} 
\int dx\, e^{\frac{i}{2\hbar} S''(x_0)(x - x_0)^2},
\end{equation}
which is a Gaussian integral and can be evaluated exactly.

Applying this principle to the Feynman path integral
\begin{equation}
K(x_f, t_f; x_i, t_i) = \int \mathcal{D}[x(t)]\, e^{\frac{i}{\hbar} S[x(t)]},
\end{equation}
we note that in the limit \( \hbar \to 0 \), the integral is dominated by the classical  paths \( x_{\text{cl}}(t) \) for which the action is stationary under variations of the path. That is,
\begin{equation}
\delta S[x(t)] = 0,
\end{equation}
which yields the classical Euler–Lagrange equations:
\begin{equation}
\frac{d}{dt} \left( \frac{\partial L}{\partial \dot{x}} \right) - \frac{\partial L}{\partial x} = 0.
\end{equation}
There may be several such paths between the same end points. The semiclassical (Van Vleck--Gutzwiller) propagator is then a sum over them, each weighted by its Van Vleck determinant and a Maslov phase [\mbox{%
\cite{Gutzwiller90}}\hskip0pt%
]. A single path dominates when it is the only stationary path and its second variation is nondegenerate, away from caustics. Thus, only paths that are  close to a classical trajectory contribute significantly to the path integral, while contributions from other paths cancel out due to destructive interference. In this way, classical dynamics emerges from quantum mechanics in the semiclassical limit, as described by the stationary phase approximation.

In the path integral formulation of quantum mechanics, the probability amplitude for a system to go from one state to another is given by adding up contributions from all possible paths. Each path contributes a phase that depends on the classical action $S[x(t)]$. The different phases from different paths can interfere with each other. If nearby paths have very different actions, their phases oscillate quickly and mostly cancel out. But if the action does not change much between paths, their phases are similar and add up.

This is the basic idea behind the \textit{stationary phase approximation}, where most of the contribution to the path integral comes from paths close to the \textit{classical path}, the one that makes the action stationary.  As an order-of-magnitude rule, paths whose action differs from the stationary value by
\begin{equation}
|\delta S| \lesssim \pi \hbar
\end{equation}add coherently, while paths with $|\delta S| \gg \hbar$ largely cancel; the factor $\pi$ is indicative, not a sharp threshold. In the limit where $\hbar \to 0$, these contributing paths lie very close to the classical path, and the system behaves more like a classical object.

\subsection*{Interpretation: Classicality from Quantum Interference}

In the full path integral, non-classical paths contribute oscillatory terms which tend to cancel each other out due to destructive interference. Only those paths near the classical path, for which the phase is stationary, constructively interfere.

This behavior becomes increasingly pronounced in the limit $\hbar \to 0$ or for macroscopic systems where the classical action is much larger than $\hbar$. Hence, the classical trajectory emerges naturally as the dominant contribution to the quantum amplitude:
\begin{equation}
\boxed{
\parbox{0.85\linewidth}{
\centering
Quantum interference suppresses non-classical paths, allowing classical trajectories to dominate in the macroscopic limit.
}
}
\end{equation}

This provides a deep connection between classical mechanics and quantum mechanics via the stationary phase approximation in the path integral formalism.

\section{Phase Randomisation and the Loss of Interference}
\label{phase_ramdom_background}
To bridge the path integral formalism with the emergence of decoherence, it is instructive to examine how information extraction alters the interference of quantum paths. The famous double-slit experiment beautifully illustrates how quantum systems behave differently from classical ones. Suppose a particle can travel through either slit $a$ or slit $b$ and arrive at some point $x$ on a screen. The amplitude to arrive at $x$ from slit $a$ is $\psi_a$, and from slit $b$ it is $e^{i\phi}\psi_b$, where $\phi$ is the phase difference between the two paths. The total probability of detecting the particle at position $x$ is 
\[ P(x) = |\psi_a + e^{i\phi} \psi_b|^2 = |\psi_a|^2 + |\psi_b|^2 + 2 \text{Re}\left(e^{i\phi} \psi_a^* \psi_b\right). \]

The first two terms represent the classical probabilities of going through each slit separately. The third term, the interference term, is purely quantum and depends on the phase $\phi$. If the phase varies randomly in each trial and we average over many runs, the interference term disappears, and we are left with just the classical sum. This shows how quantum behavior fades away when phase coherence is lost.

One reason for this loss of coherence is the act of measurement. If we place a detector to check which slit the particle goes through, the measurement entangles the particle with the detector. For example, if the particle starts in a superposition state  $(\ket{\psi_1} + \ket{\psi_2})/\sqrt{2}$ and the detector is in state $\ket{D_0}$, the interaction may lead to
 \[ \ket{\Psi}_{\text{tot}} = {\frac{1}{\sqrt{2}}}\big(\ket{\psi_1} \otimes \ket{D_1} + \ket{\psi_2} \otimes \ket{D_2}\big), \]where $\ket{D_1}$ and $\ket{D_2}$ are the detector states associated with the two paths.

To understand the particle alone, we trace out the detector. The reduced state of the system becomes
 \begin{equation}
    \rho_s = {\frac{1}{2}}\big(|\psi_1\rangle\langle\psi_1| + |\psi_2\rangle\langle\psi_2| + \langle D_2 | D_1 \rangle |\psi_1\rangle\langle\psi_2| + \langle D_1 | D_2 \rangle |\psi_2\rangle\langle\psi_1|\big).
    \label{eq:which_path_mixture}
\end{equation}
If the detector states are nearly orthogonal (as in a strong measurement), their inner product is close to zero, and the off-diagonal terms—which carry quantum coherence—vanish. What remains is a classical mixture of outcomes. Hence, stronger measurements push the system toward classical behavior. This demonstrates that how much the system becomes classical depends on how much information the measurement extracts.

Another way to understand this loss of quantum behavior is through phase randomisation. Imagine again the entangled state:
\[ \ket{\Psi}_{\text{tot}} = \frac{1}{\sqrt{2}}(\ket{\psi_1} \otimes \ket{D_1} + \ket{\psi_2} \otimes \ket{D_2}). \]

Now, instead of measuring the detector in the basis $\{\ket{D_1}, \ket{D_2}\}$, suppose we measure it in a different basis:
\[ \ket{D_{\pm}} = \frac{1}{\sqrt{2}} \left( \ket{D_1} \pm e^{i\phi} \ket{D_2} \right), \]
where $\phi$ is a variable phase. These detector states do not reveal which path the particle took, but they introduce a relative phase between the two parts of the system's state.

 The overlap of the detector states  can be read as an average over a random relative phase imparted by the detector, $\langle D_1|D_2\rangle = \langle e^{i\phi}\rangle$ [\mbox{%
\cite{Stern}}\hskip0pt%
]: orthogonal detector states correspond to a phase distribution with $\langle e^{i\phi}\rangle = 0$, such as a uniform spread over $[0,2\pi]$, and nearly identical detector states to a narrow spread. Conditioning on one outcome of a measurement in a conjugate basis  such as $\{\ket{D_\pm}\}$, which is orthonormal when $\langle D_1|D_2\rangle = 0$, does not destroy interference: each outcome gives a full fringe pattern, shifted by $\phi$ for $D_+$ and by $\phi+\pi$ for $D_-$ (the quantum eraser [\mbox{%
\cite{Scully1991}}\hskip0pt%
]). Decoherence appears only when the outcomes are ignored or averaged over; the two shifted patterns then add up to the which-path  mixture of Eq.~\eqref{eq:which_path_mixture}. Loss of interference is therefore a property of the unconditional state, and it is set by $|\langle D_1|D_2\rangle|$: the system becomes classical when information about its quantum state  leaks into a record that is not read. 

\subsection{N-Slit Generalisation: Decoherence in the Microscopic Limit}
\label{subsec:Nslit}

The two-slit discussion above extends naturally to an interferometry experiment involving $N$ paths, providing the bridge between the path integral picture and the standard decoherence programme in the microscopic, non-macroscopic limit. Consider the initial wave function:
\begin{align}
|\psi\rangle = \frac{1}{\sqrt{N}}\sum_{k=1}^{N}|\psi_{k}\rangle
\label{N_slit_wavefunction}
\end{align}
where $|\psi_{k}\rangle$ represents the wave function at the beginning of the $k^{\text{th}}$ path. For a grating with $N$ slits, each $|\psi_{k}\rangle$ is a Gaussian centred at the $k^{\text{th}}$ slit with variance set by the slit width, so the states are approximately orthogonal and distinguishable. The probability amplitude for the system to reach position $x_s$ on the screen is:
\begin{align}
\phi = \frac{1}{\sqrt{N}}\sum_{k=1}^{N}\langle x_s|\psi_k(t)\rangle = \frac{1}{\sqrt{N}}\sum_{k=1}^{N}\phi_k
\label{N_slit_amplitude}
\end{align}
and the total detection probability is:
\begin{align}
P = |\phi|^2 = \frac{1}{N}\!\left(\sum_k|\phi_k|^2 + 2\sum_{i< j}\mathrm{Re}(\phi_i^*\phi_j)\right)
\label{N_slit_probability}
\end{align}
Under the semiclassical approximation $\phi_k = \sqrt{\frac{\partial^2 S_{cl}}{\partial x_s\partial x_k}}\,e^{iS_{cl}/\hbar}$, and assuming equal weights, the interference pattern reads:
\begin{align}
P \sim 1 + \frac{2}{N}\sum_{i< j}\cos\!\left(\frac{S_{cl}^{(j)}-S_{cl}^{(i)}}{\hbar}\right)
\label{N_slit_interference}
\end{align}
where the phase differences are fixed by the classical actions along each path. This coherent pattern requires no information about which slit the system passed through.

To obtain which-path information, a measurement entangles the system with a detector:
\begin{align}
|\psi_{SD}\rangle = \frac{1}{\sqrt{N}}\sum_{k=1}^{N}|\psi_k\rangle|D_k\rangle
\label{N_slit_joint}
\end{align}
The states $|D_k\rangle$ are normalised but not necessarily orthogonal. If they are perfectly orthogonal, which-slit information is fully determined and interference vanishes entirely. If they partially overlap, the interference pattern is diminished but survives—quantifying the complementarity between which-path information and fringe visibility. Expanding the detector states in a complementary basis $\{|n\rangle\}$ of $M$ states:
\begin{align}
|D(x_i)\rangle = \frac{1}{\sqrt{M}}\sum_n e^{i\phi_n(x_i)}|n\rangle
\end{align}
the conditional probability amplitude for outcome $|m\rangle$ is:
\begin{align}
\phi^{(m)} = \frac{1}{\sqrt{N}}\sum_k e^{i\phi_m(x_k)}\phi_k(t)
\label{conditional_amplitude_N}
\end{align}
This still yields an interference pattern—measurement in the complementary basis shifts the fringes but does not destroy them. The local phases $\phi_m(x_k)$ of the wave function are related to the momentum distribution; altering them acts to redirect the quantum system, analogous to refraction [\cite{Scully1991}]. This phase information is completely scrambled, however, when which-slit information is extracted. The total probability averaged over all detector outcomes is:
\begin{align}
P &= \sum_j|\langle D_j|\langle x_s|\psi\rangle|^2 \notag\\
  &= \frac{1}{N}\sum_j\!\left|\sum_k\phi_k(t)\,\frac{1}{M}\sum_m e^{i\phi_m(x_k)-i\phi_m(x^{(j)})}\right|^2
\label{total_probability_N}
\end{align}
For perfectly orthogonal detector states (strong measurement), the overlap $\langle D_j|D_k\rangle = \frac{1}{M}\sum_m e^{i\phi_m(x_k)-i\phi_m(x^{(j)})}$ equals $\delta_{jk}$, so the probability reduces to:
\begin{align}
P \sim \frac{1}{N}\sum_j|\phi_j|^2
\label{classical_prob_N}
\end{align}
This is a purely classical sum with no interference terms. The density matrix retains only diagonal elements, and the system behaves as a classical probability distribution. Complete loss of coherence occurs whenever the probability distribution governing the phase difference between interfering paths varies slowly over the interval $[0,2\pi]$ [\cite{Stern,TanWalls}]. This $N$-slit analysis therefore shows that, in the microscopic limit where macroscopic dominance of classical paths cannot be invoked, strong measurement of which-path information is alone sufficient to enforce decoherence and the classical probability rule. The mechanism is phase scrambling: the interaction with a detector randomises the relative phases between all interfering paths, leaving behind a diagonal density matrix that admits a classical probabilistic interpretation [\cite{zurek_1991}].

\section{Decoherence, the Pointer Basis, and Quantum Darwinism}

The transition from the quantum realm of coherent superpositions to the classical world of objective, definite outcomes is fundamentally driven by the interaction between a quantum system and its surrounding environment. This section formalises the mechanics of this transition through decoherence, the selection of the pointer basis, and the redundant proliferation of information known as Quantum Darwinism.

\subsection{Environment-Induced Superselection (Einselection)}

In the framework of open quantum systems, an isolated system $S$ is an idealisation; in reality, $S$ inevitably interacts with a vast environment $E$. The total Hamiltonian of the joint system-environment is given by:
\begin{equation}
H = H_S \otimes I_E + I_S \otimes H_E + H_{int},
\end{equation}
where $H_S$ and $H_E$ are the self-Hamiltonians of the system and environment, respectively, and $H_{int}$ dictates their interaction [\cite{zurek2003, Zurek1981_pointer}]. 

The environment effectively  ``measures'' the system, but this monitoring does not affect all states equally.  In the quantum-measurement limit, where $H_{int}$  dominates the system's own dynamics, the preferred states are eigenstates of system observables that commute with $H_{int}$. They form the \emph{pointer basis} $\{|\pi_i\rangle\}$ [ \mbox{%
\cite{Zurek1981_pointer,Zurek1982}}\hskip0pt%
]  and satisfy the commutativity condition:
\begin{equation}
[H_{int}, |\pi_i\rangle\langle\pi_i| \otimes I_E] \approx 0.
\end{equation}
 This is an idealised sufficient condition. In general, pointer states are  selected by their robustness: they are the states that remain most predictable, producing the least entropy, under the coupling to the environment (the predictability sieve [\mbox{%
\cite{ZurekHabibPaz1993,zurek2003QtoC}}\hskip0pt%
]). They can be approximate and non-orthogonal, like the coherent states of an oscillator monitored in position. A pointer state can evolve without becoming entangled with the environment, whereas superpositions of pointer states become entangled and decohere. 

Consider an initial state where the system is in a coherent superposition of pointer states and the environment is in a reference state $|\mathcal{E}_0\rangle$:
\begin{equation}
|\Psi(0)\rangle_{SE} = \left( \sum_i c_i |\pi_i\rangle \right) \otimes |\mathcal{E}_0\rangle.
\end{equation}
Under the unitary evolution $U(t) = \exp(-i H t / \hbar)$, the system and environment become entangled. Assuming the pointer states are strictly unperturbed by the interaction, the joint state evolves into:
\begin{equation}
|\Psi(t)\rangle_{SE} = \sum_i c_i |\pi_i\rangle \otimes |\mathcal{E}_i(t)\rangle,
\end{equation}
where $|\mathcal{E}_i(t)\rangle$ are the relative states of the environment conditionally correlated with the pointer states of the system. 

The observable properties of the system alone are described by the reduced density matrix, obtained by tracing out the environmental degrees of freedom:
\begin{equation}
\rho_S(t) = \mathrm{Tr}_E \left[ |\Psi(t)\rangle\langle\Psi(t)| \right] = \sum_{i,j} c_i c_j^* |\pi_i\rangle\langle\pi_j| \langle \mathcal{E}_j(t) | \mathcal{E}_i(t) \rangle.
\end{equation}
The off-diagonal terms, representing quantum coherence, are multiplied by the decoherence factor $\Gamma_{ij}(t) = \langle \mathcal{E}_j(t) | \mathcal{E}_i(t) \rangle$. For macroscopic environments, the conditionally evolved environmental states rapidly become orthogonal ( $\Gamma_{ij}(t) \to 0$ for $i \neq j$). Consequently, the system's reduced density matrix rapidly diagonalises in the pointer basis:
\begin{equation}
\rho_S(t) \approx \sum_i |c_i|^2 |\pi_i\rangle\langle\pi_i|.
\end{equation}
This environment-induced superselection (einselection) explains why macroscopic superpositions are suppressed, reducing the quantum state to a classical probability distribution over the pointer states [\cite{zurek2003}].

\subsection{Quantum Darwinism and Information Proliferation}

Decoherence plays a crucial role in selecting stable pointer states that survive
interaction with the environment
[\cite{Zurek1981_pointer,Zurek1982,zurek2003QtoC,zurek2003}]. Superpositions rapidly
decay into mixtures due to environmental entanglement, leaving only the most stable
states---those least perturbed by their surroundings---to persist
[\cite{Zurek2009,Zurek2014}]. Quantum Darwinism builds on this by proposing that the
environment not only decoheres the system but also acts as a communication channel,
redundantly encoding information about these pointer states across many environmental
fragments
[\cite{Zurek2009,Brandao2015,JessPrl2010,JessRiedel_2011,PhysRevLett.103.110402,ZwolakNature2016}].
This redundancy allows multiple observers to independently access consistent data about
a system, giving rise to the appearance of objective, classical facts
[\cite{Ollivier2004-dv,PhysRevA.73.062310,Horodecki2015-rt,JessPrl2010,ZwolakPra2017,JessRiedel_2012}].
The proliferation of information about the pointer states into the environment results in
the appearance of a definite, objective classical reality [\cite{Brandao2015}]. Previous
works
[\cite{korbicz2013objectivitystatebroadcastingorigins,PhysRevA.83.020101,Korbicz2021roadstoobjectivity,Le2019-ww}]
have shown the structure of the states which can be considered classical-like, possessing
both objectivity and redundancy of information.

While einselection explains the loss of coherence, it is insufficient to fully explain the emergence of objective classical reality. Objectivity demands that multiple observers can independently access and agree upon the state of the system without disturbing it [\cite{Ollivier2004-dv, PhysRevA.73.062310}]. 

Quantum Darwinism addresses this by treating the environment not merely as a sink for coherence, but as a communication channel composed of many distinct fragments, $E = \bigotimes_{k=1}^N E_k$ [\cite{Zurek2009}]. During decoherence, information about the surviving pointer states is redundantly imprinted onto these environmental fragments. 

To quantify this, we consider an observer who accesses a fraction of the environment, $F \subset E$, consisting of $m$ fragments (such that $f = m/N$). The amount of information the fragment $F$ holds about the system $S$ is quantified by the quantum mutual information:
\begin{equation}
I(S:F) = S(\rho_S) + S(\rho_F) - S(\rho_{SF}),
\end{equation}
where $S(\rho) = -\mathrm{Tr}(\rho \log_2 \rho)$ is the von Neumann entropy [\cite{Zurek2014, JessPrl2010}]. 

In the regime of Quantum Darwinism, the mutual information exhibits a characteristic redundancy plateau. Specifically, $I(S:F)$ rises sharply and satisfies:
 \begin{equation}
I(S:F) \approx H_S \quad \text{for} \quad f_\delta \leq f \leq 1 - f_\delta, \quad f_\delta \ll 1,
\end{equation}where $H_S = -\sum_i |c_i|^2 \log_2 |c_i|^2$ is the Shannon entropy of the system in the pointer basis. This plateau indicates that nearly all the classical information about the system's pointer state can be perfectly reconstructed by measuring only a tiny fraction of the environment [\cite{Brandao2015, JessRiedel_2011}]. 

\begin{figure}[h!]
\centering
\begin{tikzpicture}
\begin{axis}[
    width=8.2cm,
    height=6cm,
    axis lines=left,
    xlabel={$f = F_f/E$},
    ylabel={$I(S:F_f)$},
    ymin=0, ymax=2.1,
    xmin=0, xmax=1,
    xtick={0, 0.2, 0.5, 0.8, 1},
    ytick={0, 1, 2},
    yticklabels={$0$, $H_S$, $2H_S$},
    xticklabels={$0$, $0.2$, $0.5$, $0.8$, $1$},
    domain=0:1,
    samples=200,
    thick,
    every axis plot/.append style={line width=1.5pt}
]
\addplot[red, smooth, domain=0:1] {
      tanh(20*x) + tanh( 20 *(x-1)) + 1
};
\draw[dashed] (axis cs:0,1) -- (axis cs:1,1);
\end{axis}
\end{tikzpicture}
\caption{Information of the system $S$ stored in the environment $E$. The global
system-environment is in a pure state, and $I(S:F_f)$ represents the mutual information
between the system and the fraction of the environment ($f = F_f/E$). The red curve
shows the characteristic plateau at $I \approx H_S$ arising from redundant encoding of
the pointer state in the environment (Quantum Darwinism).  For a typical random pure state  of the system and environment there is no plateau: $I(S:F_f)$ is close to zero for $f<1/2$ and rises steeply to $2H_S$ above $f=1/2$.}
\label{fig:darwinism_plateau}
\end{figure}
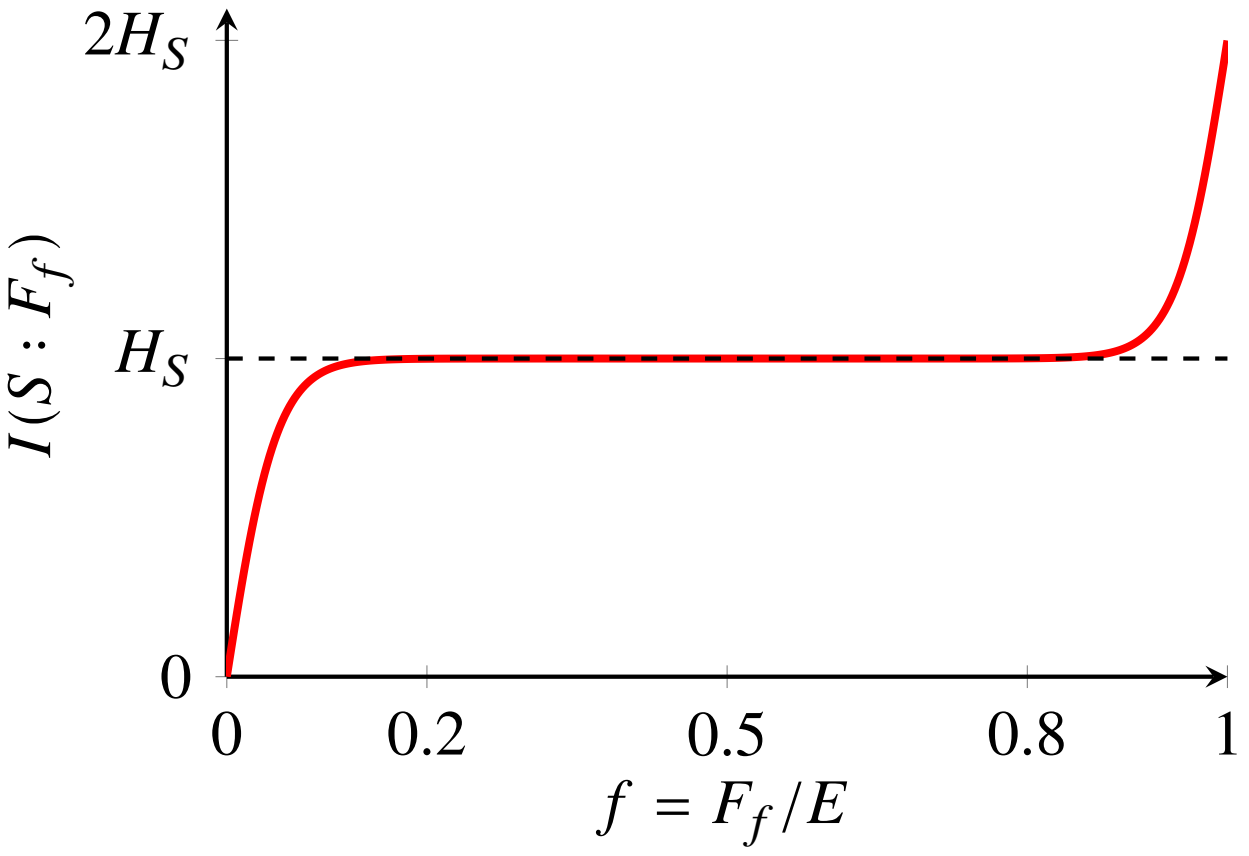

In Fig.~\ref{fig:darwinism_plateau}, the red curve depicts the mutual information
between a system and fraction of environments after decoherence, for a combined system
initially in a pure state. When a small fraction of the environment is considered, the
mutual information $I$ increases rapidly, indicating that even a small portion of the
environment contains significant information about the system's state. As more
environmental fragments are included, the mutual information approaches a plateau at
$I \approx H_s$, where $H_s$ is the Shannon entropy of the system. This suggests that
the system's state is effectively determined by the environment, and additional
environmental fragments provide redundant information. [\cite{Zurek2009}].

The information has survived  ``natural selection'' by the environment and is redundantly proliferated, cementing its objective reality.

\subsection{Spectrum Broadcast Structures (SBS)}

The algebraic and structural counterpart to the information-theoretic plateau of Quantum Darwinism is the Spectrum Broadcast Structure (SBS) [\cite{korbicz2013objectivitystatebroadcastingorigins}]. When a system achieves perfect objectivity, the joint state of the system and the observed environmental fragments $\rho_{SE}$ asymptotically approaches a specific, highly structured form:
\begin{equation}
\rho_{SE} = \sum_i p_i |\pi_i\rangle\langle\pi_i| \otimes \rho_{E_1}^{(i)} \otimes \rho_{E_2}^{(i)} \otimes \cdots \otimes \rho_{E_N}^{(i)}.
\label{eq:sbs_definition}
\end{equation}
Here, $p_i = |c_i|^2$ are the classical probabilities of the pointer states, and $\rho_{E_k}^{(i)}$ is the state of the $k$-th environmental fragment conditioned on the system being in the state $|\pi_i\rangle$.

For the state to be truly objective, observers measuring different fragments $E_k$ must be able to unambiguously distinguish which pointer state $|\pi_i\rangle$ the system occupies. This requires that the conditional environmental states have mutually orthogonal supports:
\begin{equation}
\rho_{E_k}^{(i)} \rho_{E_k}^{(j)} = 0 \quad \text{for all } i \neq j \text{ and all } k.
\end{equation}
When Eq.~\eqref{eq:sbs_definition} holds with orthogonal  conditional states, the  conditional states of each fragment commute, so $\rho_{SE}$  is diagonal in a product basis of $S, E_1, \ldots, E_N$. It therefore has zero quantum discord, in either direction, across every bipartition that keeps each fragment $E_k$ whole [\cite{Horodecki2015-rt, ZurekNature2013}]. If a fragment is split further, its conditional states may carry quantum correlations between the parts, and the statement need not hold. The SBS represents the ultimate mathematical limit of the quantum-to-classical transition: the total state contains only classical correlations, the pointer  label $i$ is objectively broadcast, and multiple observers can acquire complete information without disturbing the system or each other [\cite{Korbicz2021roadstoobjectivity, Le2019-ww}].

\section{Quantum discord and concordant states}
\label{sec:discord}

Quantum discord was first put forward by Ollivier and Zurek~[\cite{PhysRevLett.88.017901}] as a way to
capture nonclassical correlations that go beyond entanglement --- a bipartite state can be
fully separable and still carry a form of ``quantumness'' that classical correlations alone
cannot account for. The idea is to compare two expressions for mutual information that
coincide classically but diverge once one of the two parties is measured quantum
mechanically; the gap between them is discord.

Beyond its role in communication and computation [\cite{PhysRevA.83.032323,doi:10.1142/S0217979213450410,PhysRevLett.100.050502}], the dynamics of discord itself has been
shown to bear the imprint of the underlying classical dynamics: in a kicked-top model,
discord generated between subsystems tracks the transition from regular to chaotic behavior,
providing a genuinely quantum signature of classical chaos~[\cite{Madhok2015-rd}].

For a bipartite state $\rho_{AB}$, the total correlations are captured by the quantum mutual
information
\begin{equation}
I(\rho_{AB}) = S(\rho_A) + S(\rho_B) - S(\rho_{AB}),
\label{eq:mutual-info}
\end{equation}
with $S(\rho) = -\mathrm{Tr}(\rho \log_2 \rho)$ the von Neumann entropy. This is the direct
quantum generalisation of the classical expression $I(A\!:\!B) = H(A) + H(B) - H(A,B)$.

Classically, mutual information can equally be written as $H(B) - H(B|A)$. Promoting this to
the quantum case requires a choice: $H(B|A)$ becomes the \emph{conditional} entropy of $B$
after $A$ has been measured, so one must specify a measurement. Taking a projective
measurement $\{\Pi_j^A\}$ on subsystem $A$ and optimising over all such measurements defines
the classical correlation
\begin{equation}
J(B|A) = S(\rho_B) - \min_{\{\Pi_j^A\}} S\!\left(\rho_{B|\{\Pi_j^A\}}\right),
\label{eq:classical-corr}
\end{equation}
where
\begin{equation}
\rho_{B|\Pi_j^A} = \frac{\mathrm{Tr}_A\big[(\Pi_j^A \otimes I_B)\,\rho_{AB}\big]}{p_j},
\qquad
p_j = \mathrm{Tr}\big[(\Pi_j^A \otimes I_B)\,\rho_{AB}\big].
\label{eq:conditional-state}
\end{equation}
Because the two classical expressions for mutual information are equal, but their quantum
counterparts $I(\rho_{AB})$ and $J(B|A)$ need not be, the mismatch itself becomes a
diagnostic of nonclassicality:
\begin{equation}
D(B|A) = I(\rho_{AB}) - J(B|A).
\label{eq:discord}
\end{equation}
This is the quantum discord. It is manifestly measurement-basis dependent (through the
optimisation in Eq.~\eqref{eq:classical-corr}) and, crucially, asymmetric under $A
\leftrightarrow B$ exchange --- a feature with no classical analogue, since classically the
two expressions for mutual information agree regardless of which party is ``measured
first.''

States for which $D(B|A) = 0$ are said to be discord-free.  They are exactly the
classical--quantum states,
\begin{equation}
\rho_{AB} = \sum_i p_i \, |a_i\rangle\langle a_i| \otimes \rho_i^B,
\label{eq:zero-discord}
\end{equation}where $\{|a_i\rangle\}$  is an orthonormal basis for $A$ and the $\rho_i^B$ are density
operators on $B$  that need not be pure, orthogonal or commuting [\mbox{%
\cite{RevModPhys.84.1655}}\hskip0pt%
]. A state has
zero discord in both directions, $D(B|A) = D(A|B) = 0$, exactly when it is diagonal in a
product basis, $\rho_{AB} = \sum_{i,j} p_{ij}\, |a_i\rangle\langle a_i| \otimes |b_j\rangle\langle b_j|$.
This is precisely the condition under which a local measurement on $A$ in the
$\{|a_i\rangle\}$ basis leaves $\rho_{AB}$ undisturbed --- the classical correlations can be
extracted without perturbing the joint state, which is why discord-zero states align with
what Zurek identified as pointer states: those robust to a preferred, einselected
basis~[\cite{zurek2003}].

The definition extends naturally beyond two parties. A state $\rho$ of $N$ subsystems is
called \emph{concordant} --- zero discord across every partition --- if it can be written as
\begin{equation}
\rho = \sum_{k_1,k_2,\dots,k_N} p(k_1,k_2,\dots,k_N)\,
\pi^{(1)}_{k_1} \otimes \pi^{(2)}_{k_2} \otimes \cdots \otimes \pi^{(N)}_{k_N},
\label{eq:concordant}
\end{equation}
where each $\{\pi^{(i)}_{k_i}\}$ is a complete set of orthogonal rank-one projectors on
subsystem $i$. Note that this is strictly stronger than separability: a state can be a convex
mixture of product states and still fail to be concordant, since separability places no
constraint on the mixing basis being orthogonal on each factor.  A concordant state is diagonal in at least one local product basis, but that basis need not
be unique when the state has degenerate eigenvalues: the maximally mixed state, for instance, is
diagonal in every product basis. Whether the diagonalising basis is known, and how much freedom
degeneracy leaves in it, later becomes the crux of whether such states can be efficiently
simulated classically  (Chapters~5 and~6).
      \chapter{On Simultaneous Information and Energy Transmission through Quantum Channels}

\begin{center}
\textit{``Information is physical. It is tied to the state of a physical system and\\ subject to the laws of physics, including thermodynamics.''}\\[1ex]
--- \textit{Rolf Landauer}
\end{center}

\section{Introduction}

How physical systems process information and exchange energy is crucial to gaining insights into the workings of our universe. For example, the connections between entropy, information, and thermodynamics form the cornerstone of statistical mechanics.
The study of phase transitions that involve an interplay between free energy and entropy, or Maxwell's demon paradox and its resolution via Landauer's principle are important examples.
``Information is physical" as stated by Landauer [\cite{launder1991}] implies that the information processing capability of a device is inseparable from its physical properties. Quantum information processing has  extended these ideas to the quantum domain [\cite{nielsen2010quantum,wilde_book}].
However, there is very little work considering quantum communication under physical constraints like energy.

The importance of simultaneous transmission of energy and information, two fundamental physical quantities, or the transmission of information under any constraint is of central importance in quantum information theory.

For example, quantum metrology deals with maximising Fisher information
in the presence of losses and under constraints of finite laser power  and mean photon number. For example, let pure states be used in the arms of the interferometer and $\varphi$ be the parameter to be estimated.
Then $\varphi$ dependent changes in the state in the interferometer is generated by the Hamiltonian,
\begin{equation}
	\label{eq:Hprobe}
	H_{\rm probe} = \varphi H.
\end{equation}
 The quantum Cram\'{e}r-Rao bound tells us that the measurement uncertainty is bounded from below as
\begin{equation}
	\label{eq:crb1}
	\delta \varphi \geq \frac{1}{2 \sqrt{\langle \Delta^{2} H \rangle}},
\end{equation}
where $\langle \Delta^{2}H \rangle$ is the variance of $H$ [ \mbox{%
\cite{braunstein1994statistical}}\hskip0pt%
].
It turns out that the mean photon number of the state in a wave-based interferometer with additional constraint like the requirement that the states in the two modes in the interferometer be both Gaussian constrains the minimum achievable uncertainty and therefore maximises the Fisher information.

Rather than considering quantum metrology under constraints, here we consider quantum communication under power requirements.
 There are quantities like the mutual information, as fundamental as the Fisher information, which capture the rate of communication between two parties.
In this work, we are interested in maximising channel capacity under constraints, which is intimately related to mutual information.

Classical information theory has shown a fundamental tradeoff between transmitting information and energy simultaneously  {using the same patterned energy signal}, defined over a set of symbols that have different energy values [\cite{varshney2008transporting, grover2010shannon}].  To transmit maximal information, the capacity-achieving input distribution over symbols should be used, whereas to maximise energy transmission, the most energetic symbol should be used all the time.  There is a tension in trying to do both with the same signal.  Although such information-theoretic analysis has inspired numerous practical engineering (communication and energy) systems such as energy-harvesting communications or powerline communications in the energy grid  [\cite{clerckx2021wireless}], it also addresses the fundamental relationship among basic physical quantities such as energy, matter, and information [\cite{varshney2012}].

\begin{figure*}
\centering

\includegraphics[height = 8cm, width = 14cm]{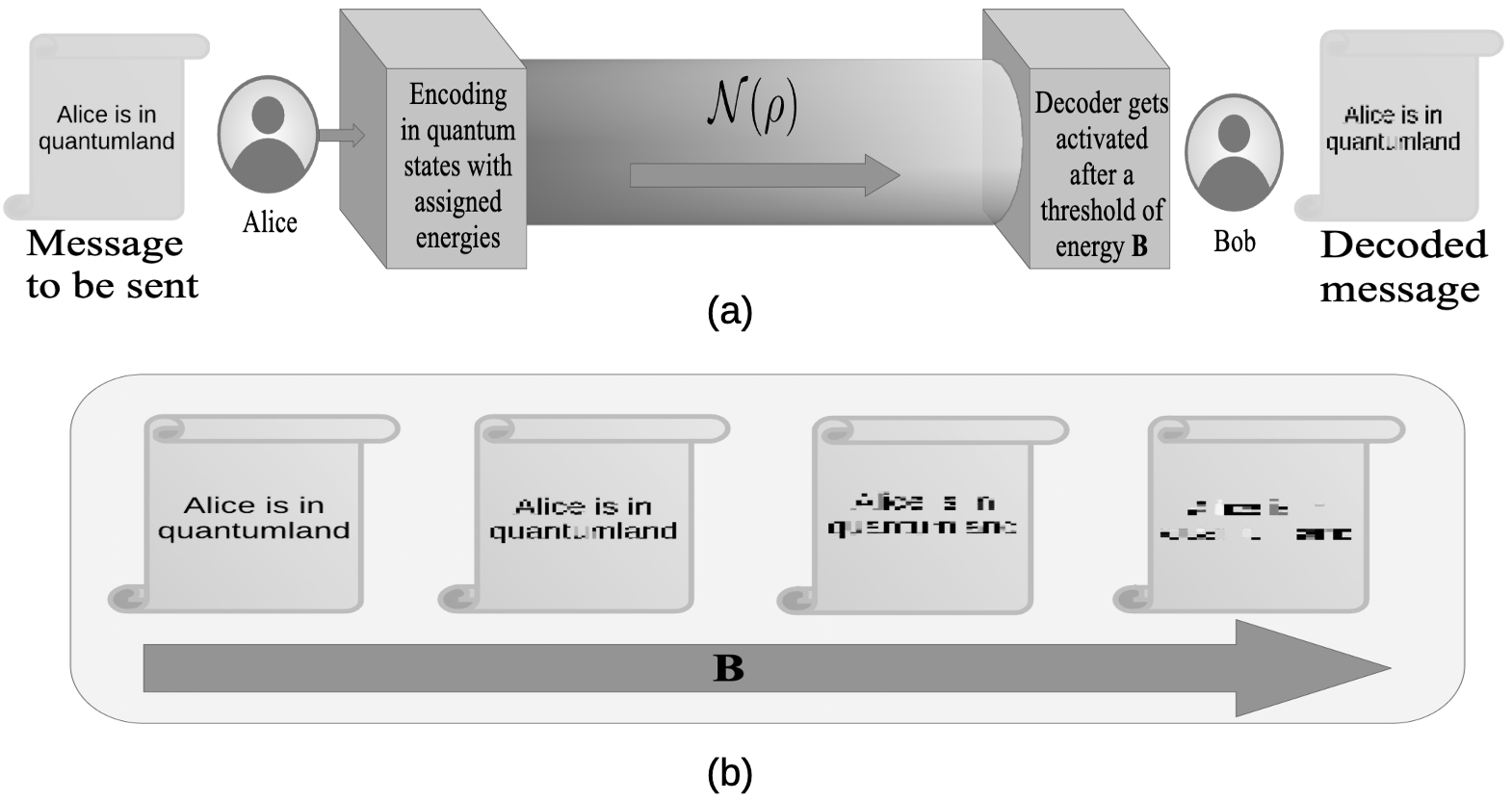}
\caption{Graphical summary: The effect of threshold energy on the  information at the receiver: (a) The information is encoded in quantum states, which are sent through a physical channel. At the output, a detector captures the states and decodes the information. However, the detector is activated only after a certain threshold of energy $B$, carried by the output states. (b) A pictorial representation of the effect of an increase in $B$ on the decoded information. As the threshold of energy $B$ increases, information content at the receiver becomes poorer as shown by the increasingly mangled message at the receiver.}
\label{graphical_represntation}
\end{figure*}

Communication has been a central topic in quantum information science: Sending classical or quantum information through a quantum channel has been studied extensively [\cite{Holevo2002,Holevo_some_estimates,holevo2004entanglement,Caves_bosonic_RevModPhys.66.481,gyongyosi2018survey,Lyod_PhysRevA.55.1613,Shor_2003,Devetak2005,Additivity_of_the_classical_capacity_Shor, schaumacher,HSW, holevo_gen_signal,Evaluating_capacities_of_bosonic_Gaussian_channels,wilde_book,nielsen2010quantum,preskilllecture,hastings2009superadditivity}]. Quantum communication is often performed using photons to transmit information over quantum channels.  But photons also carry energy inversely proportional to their wavelength. Here, we ask whether there is an analogous tension between transmitting information and energy simultaneously over quantum channels, as there is over classical channels.
In particular, we characterise systems
that simultaneously meet two goals:
\begin{enumerate}
	\item Large received energy per unit time (large received power), and
	\item Large information per unit time.
\end{enumerate}

A classical picture of energy-constrained classical communication rate per unit cost was developed by Verdu [\cite{verdu}], where he introduced the notion of \emph{capacity per unit cost function}, which is the capacity of a channel under a cost constraint on the input signal. He gave a simplified formula for the capacity of such a channel per unit cost when there is a free symbol. Extending the same formulations to classical-quantum channels \footnote{We will revisit these definitions later in the chapter.}, some previous works consider sending classical information through quantum channels under a maximum energy constraint on the input.  Notably [\cite{wildecapacitycost,PhysRevA.96.032340}]  gave a simplified formula for capacity per unit cost when there exists a zero-cost state.

Here we consider requiring minimum received power rather than constraining transmit power, and consider the entire tradeoff curve to define quantum analogues of previously studied classical capacity-power functions [\cite{varshney2008transporting}]. We give new results and proofs regarding their properties.
    In particular, we analytically prove that the capacity-power function is concave for single-use unassisted communication (i.e.\ without any pre-shared entanglement) for the classical-quantum channel and, when maximised over both states and probabilities, for every channel; the same holds for private communication through  degradable channels. We further prove additivity for  product-state inputs, and for every input on entanglement-breaking channels, so in these settings we do not need regularised versions to calculate the capacity-power function.
  When the maximisation is restricted to a finite collection of fixed sets of signal states, the resulting quantity is a lower bound on the capacity-power function, given by the maximum of finitely many concave functions. Such a function is in general only piecewise concave, and this explains the kinks seen in our numerical results.  Lastly, we show how the entropy of random quantum states under an energy constraint  gives a typical value, and a lower bound, of noiseless capacity-power functions.

 In studying the information rate when imposing a condition that the channel output must carry at least some energy,
we calculate energy using  Hamiltonians that are  relevant in physical settings. We also give numerical examples to demonstrate our analytical calculations for three types of quantum channels: beam-splitting channel, depolarizing channel, and amplitude damping channel. Further, we obtain analytical expressions for the  typical entropy of random quantum states under an energy constraint, which lower-bounds the capacity-power functions of noiseless channels.

This provides both engineering utility in understanding the limits of quantum communications and broader insight into the basic physical interplay between energy and information.  Figure \ref{graphical_represntation} is a schematic diagram of the protocol we consider. This work deals with the fundamental tradeoff between transmitting energy and transmitting information over a single noisy line.
The idea of energy-constrained private and quantum capacity was introduced in [\cite{energy_constrained_private_and_quantum_capacity}]. Unlike these past works and  traditional transmitter power constraints in information theory, where small transmitted power is desired, here large received power is desired. Except for works on reversible computing [\cite{Varshney2010}], the fact that matter/energy must go along with information does not seem to have been considered in information theory. Similarly, the information carried in power transmission seems not to have been considered in power engineering.

\section{Background}

\begin{figure}
    \centering
    \includegraphics[scale = 0.35]{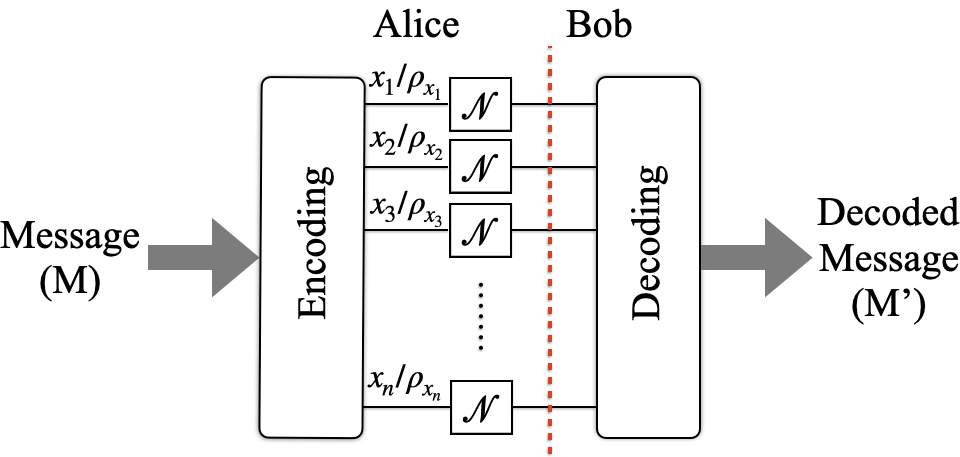}

    \caption{Typical protocol  for communication through a quantum channel with blocklength $n$.}
    \label{fig:pictorial representation of channel}
\end{figure}
To explain the information-energy transmission setting, let us review the classical protocol that maximises channel capacity under the constraint that the expected energy of the output should be greater than a given threshold [\cite{varshney2008transporting}].  First, we introduce some notation.

Let $X$ be a random variable with mass function $p(\cdot)$ and $X^{n}$ be a vector random variable.
 Let $x$ be the realised value taken by the random variable $X$ from the alphabet $\mathcal{X}$, and $x^{n}$ be the vector of values taken by $X^{n}$ from alphabet $\mathcal{X}^n$. The entropy of a random variable is $\mathcal{H}(X) =- \sum_{x\in \mathcal{X}}p(x)\log p(x)$. For a binary random variable with parameter $p$, the binary entropy is $h(p) = -p\log p - (1-p)\log(1-p)$. For a given density matrix, $\rho$, the {von Neumann entropy is  $S(\rho)=-tr (\rho \log \rho)$.} Unless stated otherwise, logarithms are to base 2, so that entropies are in bits; in Section~\ref{sec:random_states} we use natural logarithms. The mutual information, classical as well as quantum, is denoted by $I(X:Y)$ and will be clear from context.

A diagram of communication through a classical channel is shown in Fig.~\ref{fig:pictorial representation of channel} with input alphabet  $\mathcal{X}$ and output alphabet $\mathcal{Y}$. For a block of length $n$, the channel input is $(X_1, X_2, \ldots, X_n) = X^{n}$ and the channel output is $(Y_1, Y_2, \ldots, Y_n) = Y^{n}$. The probability distribution of the input strings is $p_{X^{n}}(x_1, x_2, \ldots, x_n)$  where $(x_1, x_2, \ldots, x_n)$ is an instance of $X^{n}$. Similarly, $p_{Y^{n}}(y_1, y_2, \ldots, y_n)$ is the output probability distribution. Noise in the channel is characterised by the transition probability assignment $Q_{Y|X}(\cdot|\cdot)$.  Each output letter $y\in\mathcal{Y}$ has an associated energy function $b(y)$, and an energy constraint is applied to the output string. The average energy received is $E[b(Y^{n})] = \sum_{y^{n} \in \mathcal{Y}^{n}} p(y^{n}) b(y^{n})$.

The energy constraint $E[b(Y^{n})] \geq n B$ reduces the set of admissible $p_{Y^{n}}$ and hence the set of admissible $p_{X^{n}}$.  An input vector $X^{n}$ that satisfies the constraint $E[b(Y^{n})] \geq nB$ is called $B$-admissible. Maximisation is over all $B$-admissible input probability distributions.  Hence, the $n$th capacity-power function for a block of length $n$ is maximising $I(X^{n}: Y^{n})$ over a reduced set of input and output probability distributions and is defined as,
 \begin{equation}
C_n(B) = \underset{p_{X^{n}}:~ E[b(Y^{n})] \geq n B}{\max} I(X^{n}: Y^{n}) \mbox{.}
\end{equation}Intuitively, adding an energy constraint reduces the channel capacity, given by the optimised mutual information $I(X^{n}: Y^{n})$ of the unconstrained problem.
The capacity-power function for the channel is defined as
$$C(B) = \underset{n\rightarrow \infty}{\lim}\frac{1}{n} C_n(B)\mbox{.}$$

Before proceeding, let us discuss some examples of the classical capacity-power function and methods of calculation [\cite{varshney2008transporting}].  If we have a classical memoryless binary noiseless channel without any energy constraint, then the capacity is $1$ and that capacity is achieved by the input distribution $P(0) = 1/2$ and $P(1) = 1/2$.

\begin{figure}
    \centering
    \includegraphics[scale = 0.20]{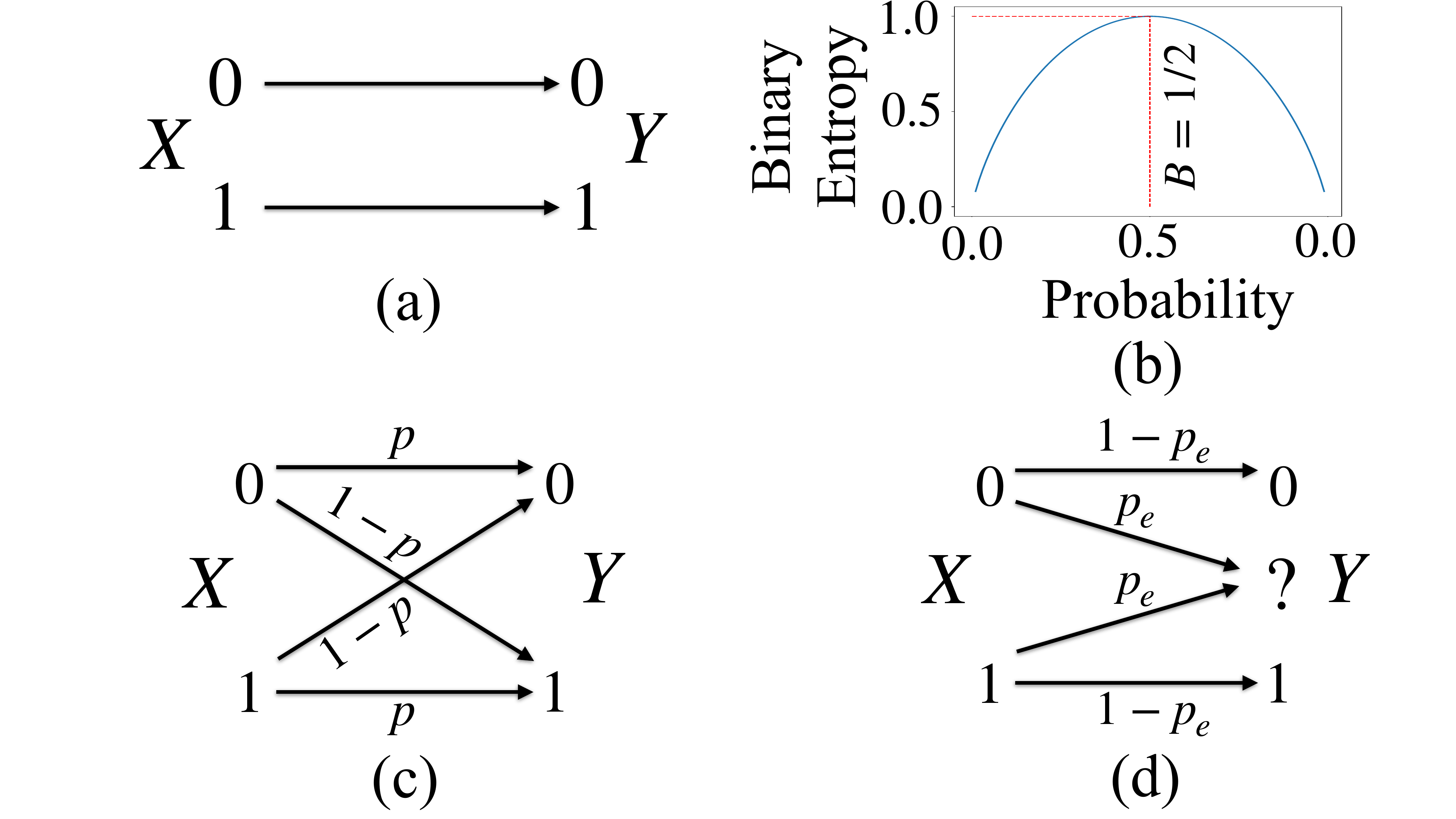}

    \caption{(a) Binary noiseless channel, (b) mutual information profile with respect to input distribution for noiseless channel (binary entropy function), (c) binary symmetric channel, (d) binary erasure channel }
    \label{classical_channels_all}
\end{figure}

However, if we assign energy values to the output and impose an energy constraint, then the capacity will decrease. For example, if the symbols ``0'' and ``1" carry 0 and 1 units of energy respectively, i.e.\ $b (y_1 = 0)=0$ and $b (y_2 = 1) = 1$. Then the capacity-power function is
\begin{equation*}
        C(B)=\begin{cases}
\log(2) & 0\leq B\leq\frac{1}{2}\\
{{h}(B)} & \frac{1}{2}\leq B\leq 1.
\end{cases}
    \end{equation*}
To illustrate this graphically, Fig.~\ref{classical_channels_all}(b) plots mutual information for the binary noiseless channel with respect to $P(1)$.  Clearly $\max_{P(1)} I(X;Y)$ is 1 and is achieved with $P(1)=1/2=P(0)$. The average output energy $E[b(Y)]$ corresponding to $\{P(0)=P(1)=1/2\}$ is $0\cdot\tfrac{1}{2} + 1\cdot\tfrac{1}{2} = \tfrac{1}{2}$.
 When the threshold output energy $B\leq 1/2$, the capacity-power function is just the unconstrained capacity since the capacity-achieving distribution already satisfies the minimum energy constraint. Now, let us consider beyond the region $0\leq B \leq 1/2$.  Clearly, the maximum possible value of $B$ is $1$ (when the bit string containing only ``1'' values is transmitted). So for $1/2<B\leq 1$, we are in the right half of Fig.~\ref{classical_channels_all}(b). Given a  value of $B$, it fixes $P(1) = B$, and any $P(1)\geq B$ will also satisfy the minimum energy constraint, but mutual information is maximised at $P(1) = B$ as the function is monotonically decreasing in this region.

Similarly, it follows the capacity-power function of the classical memoryless binary erasure channel with erasure probability $p_e$ (Fig.~\ref{classical_channels_all}(d)), with the erasure symbol carrying no energy ($b(?)=0$), is:
\begin{equation*}
        C(B)=\begin{cases}
(1-p_{e})\log(2) & 0\leq B\leq\frac{1-p_{e}}{2}\\
(1-p_{e})\,h\!\left(\frac{B}{1-p_{e}}\right) & \frac{1-p_{e}}{2}\leq B\leq 1-p_{e}
\end{cases}
\end{equation*}and for binary symmetric channel with bit flip probability $p$ (Fig.~\ref{classical_channels_all}(c)) is:
\begin{equation*}
        C(B)=\begin{cases}
\log(2) - h(p) & 0\leq B\leq\frac{1}{2}\\
h(B) - h(p) & \frac{1}{2}\leq B\leq1, p\leq 1-B.
\end{cases}
\end{equation*}
To study quantum analogues of these settings, we must consider quantum channels and quantum states. There are two aspects of communicating through quantum channels: sending classical information through quantum channels or sending quantum information through quantum channels. Here, we discuss the capacity-power function for transporting classical information through a quantum channel. In this protocol, we have a classical source $\mathbf{X}$, which produces some classical signal; we assign a quantum state to each letter and transport it through the channel.

The protocol for sending classical information through a quantum channel encodes information in quantum states at the transmitter.  After sending through the quantum channel, the receiver performs measurement on the states to get the best possible information about the classical input distribution; this is the \emph{accessible information}. If the transmitter  prepares $\rho_{x}$, where $x=0,1 \ldots, m$ with probabilities $p_0, p_1, \ldots, p_m$. Therefore, the transmitter has the state $\rho = \sum_{x} p_x \rho_x $. The receiver makes measurements using positive operator-valued measure (POVM) elements $\{E_y\} = \{E_1, E_2, \ldots, E_k\}$. {The accessible information is  bounded above by the Holevo  quantity [\cite{preskilllecture}]:}
 \begin{equation}
    I(X:Y) \leq S(\rho) - \sum_{x} p_x S(\rho_x) = \chi(\xi).
    \label{holevo_chi}
\end{equation}
Here, the Holevo quantity $\chi$  provides an upper bound on the accessible information and depends on the input ensemble that the transmitter chooses ($\xi =\{p_x,\rho_x\}$).  In practice, the information gain is much less than the upper bound due to the difficulty in finding optimum POVMs.
 As per Eq.~\eqref{holevo_chi},  the highest information rate to the receiver is $S(\rho)$; any channel noise would decrease the rate. If an ensemble of input states $\xi =\{ p_x,\rho_x\}$ is mapped by a channel to an output ensemble $\xi^{'} =\{ p_x,\mathcal{N}(\rho_x)\}$ that is measured by the receiver, then the information gain (accessible information) is upper-bounded by the Holevo quantity of the output ensemble $\chi(\xi^{'})$. The single-use classical capacity of a channel is defined by \begin{equation}
    C_{1}^{Q}(\mathcal{N}) = \max_{\xi}\: \chi(\xi^{'}),
    \label{signle use capa}
\end{equation}
where the superscript $Q$ indicates the quantum channel.
Since this is a property of the channel, it can also be written as $\chi_{1}(\mathcal{N})$.  The channel capacity is defined as
\begin{equation}
	C^{Q}(\mathcal{N}) = \underset{n\rightarrow \infty}{\lim} \: \frac{1}{n} {C_{n}^{Q}(\mathcal{N})}.
\end{equation}
For additive $\mathcal{N}$, this regularisation is not needed.   This holds for the maximum rate at which classical information can be transmitted through a noisy quantum channel $\mathcal{N}$ if the input contains product states (i.e., entanglement is not allowed, also known as the product-state classical capacity) and the output is measured by joint measurement setting. In this setting, for the quantum noisy communication channel $\mathcal{N}$, the {channel} capacity can be expressed as
\begin{align}
C^{Q}(\mathcal{N}) &= C_{1}^{Q}(\mathcal{N})  =\max_{\xi}\: \chi(\xi^{'}) \notag  \\
&=\max_{\text {all }\{p_x, \rho_{x}\}}\left[S\left(\mathcal{N}(\rho)\right)-\sum_{x} p_{x} S\left(\mathcal{N}(\rho_{x})\right)\right]
\end{align}
where $\rho = \sum_{x}p_{x}\rho_{x}$ is the averaged state at the input. This is a generalisation of Holevo's theorem Eq.~\eqref{holevo_chi} for noisy quantum channels. When we allow only inputs that are unentangled over the channel use, then by optimising our measurement setting, we can at most get the capacity $S(\mathcal{N}(\rho))$ (for pure states), maximised over the input ensemble.

\section{Capacity-Power Function of a Quantum Channel}

In this section, we go beyond the classical capacity-power function and formulate a quantum analogue of information transmission under energy constraints. As with classical power-capacity, we require a certain threshold energy at the output. For this purpose, we
consider a Hamiltonian operator whose expected value with respect to the output quantum state gives us the desired energy constraint.

Let the single-use capacity-power function $C^{Q}_{1}(B)$ be the maximum rate at which classical information can be transmitted through a single use of a noisy quantum channel $\mathcal{N}$ such that we have a minimum average output energy $E[b(y)] = Tr[H\mathcal{N}(\rho)]\geq B$.  In this setting, for the  noisy quantum channel $\mathcal{N}$, the  capacity-power function is:
\begin{equation}
C^{Q}_{1}(B)= \underset{\substack{\{p_{x},\rho_{x}\}: \\ Tr(H\mathcal{N}(\rho))\geq B}}{\max} \chi= \underset{\substack{\{p_{x},\rho_{x}\}: \\ Tr(H\mathcal{N}(\rho))\geq B}}{\max}\left[S\left(\mathcal{N}(\rho)\right)-\sum_{x} p_{x} S\left(\mathcal{N}(\rho_{x})\right)\right]
\label{single capa energy}
\end{equation}
where the maximisation is over a set of $\{p_{i},\rho_{i}\}$ such that the output state obeys $Tr[H\mathcal{N}(\rho)] \geq B$. The constraint can be met only for $B\leq B_{\max}$, where $B_{\max}$ is the largest eigenvalue of the operator $\mathcal{N}^{\dagger}(H)$. In finite dimension $d$ the maximum is attained: every ensemble can be replaced by one with at most $d^{2}$ pure signal states, the same average state and no smaller $\chi$ [\mbox{%
\cite{schumacher2001optimal}}\hskip0pt%
], and the energy depends only on the average state.

The definition is very natural and intuitive. Let $F$ be the set of all input distributions $\{p_{i},\rho_{i}\}$. The idea is to get the optimal rate under the output power constraint $B$. Restricting to only $B$-admissible input distributions will reduce $F$ to a new set $\mathcal{F}$, where $\mathcal{F}\subseteq F$. To get the optimum rate we must maximise $\left[S\left(\mathcal{N}(\rho)\right)-\sum_{i} p_{i} \mathrm{~S}\left(\mathcal{N}(\rho_{i})\right)\right]$ over $\mathcal{F}$.

For a block of length $n$, we define
 \begin{align}
C^{Q}_{n}(B) =  \underset{\substack{\{p_{X^{n}},\rho_{X^{n}} \}: \\ Tr(H^{(n)} \mathcal{N}^{\otimes n}(\rho^{(n)}))\geq nB}}{\max} S\left[\mathcal{N}^{\otimes n}\left(\sum_{x_{1},x_{2}...x_{n}} p_{x_{1},x_{2},\ldots,x_{n}}\rho_{x_{1}x_{2}, \ldots,x_{n}} \right)\right] \notag \\
    - \sum_{x_{1},x_{2}, \ldots,x_{n}} p_{x_{1},x_{2}, \ldots,x_{n}}S\left[\mathcal{N}^{\otimes n}(\rho_{x_{1}x_{2}, \ldots,x_{n}} )\right]
    \label{nth capa energy}
\end{align}where $\rho^{(n)}=\sum_{x_{1},\ldots,x_{n}} p_{x_{1},\ldots,x_{n}}\rho_{x_{1}x_{2}\ldots x_{n}}$ is the average $n$-use input and
\begin{equation}
H^{(n)}=\sum_{i=1}^{n}\mathds{1}^{\otimes(i-1)}\otimes H\otimes\mathds{1}^{\otimes(n-i)}
\label{eq:Hn}
\end{equation}
is the total energy of the $n$ outputs, so that $Tr(H^{(n)}\mathcal{N}^{\otimes n}(\rho^{(n)}))=\sum_{i=1}^{n}Tr(H\sigma_{i})$, with $\sigma_{i}$ the $i$-th output marginal.

The capacity-power function is then defined as:
\begin{equation}
	C^{Q}(B) = \underset{n\rightarrow \infty}{\lim} \: \frac{1}{n} C^{Q}_{n}(B) \mbox{.}
	\label{capa energy function}
\end{equation}
The Holevo quantity $\chi$ is a concave function in probabilities and a convex function in the signal states [\cite{wilde_book}]. {This makes the computation of power-capacity for any general quantum channel difficult. However, we can design quantum channels by fixing the input quantum states. This seems more convenient operationally as well, where the experimentalist will have access to a fixed set of quantum states
and have the freedom to change the classical probability distribution involved. Such channels are known as classical-quantum channels.}

 \section{Properties of the Capacity-Power Function}
The idea is to encode classical information in quantum states and send it through a noisy quantum channel. Then the receiver will perform measurements and try to recover the original classical information. The single-use capacity-power function  $C_{1}^{Q}(B)$ is clearly non-increasing in $B$ as larger $B$ further restricts the feasible set. All statements of concavity below refer to thresholds in the feasible interval, $B\leq B_{\max}$ for the maximisation over all ensembles and, for a fixed set $\mathcal{S}$ of signal states, up to the largest output energy attainable with that set. Beyond it no ensemble is admissible and the function is not defined; the value zero shown there in the figures is a plotting convention.

Consider the input $\xi =\{ p_x, \rho_x\}$.
	When we fix the signal states $\rho_x$, and have the freedom to change the probabilities $p_x$, such a configuration is called a classical-quantum (CQ) channel.
For a fixed set $\mathcal{S}$ of signal states we write $C_{\mathcal{S}}(B)$ for the capacity-power function of this CQ channel, i.e.\ Eq.~\eqref{single capa energy} maximised over the probabilities only; in the proof of Theorem~\ref{th1} below, we use the notation $C_{1}^{Q}(B)$ for $C_{\mathcal{S}}(B)$ for simplicity. Three levels of maximisation appear in this chapter: (i) one fixed set of signal states, $C_{\mathcal{S}}(B)$ (Theorem~\ref{th1} and the worked examples); (ii) the best of finitely many fixed sets $\mathcal{S}_1,\ldots,\mathcal{S}_M$, i.e.\ several ensembles, each with its own fixed signal states and optimised probabilities, $\max_m C_{\mathcal{S}_m}(B)$ (Theorem~\ref{piece_wise_concavity} and Figs.~\ref{verification of non concavity}--\ref{piecewise_concavity}); (iii) all ensembles, Eq.~\eqref{single capa energy} (Corollaries~\ref{coro_noiseless} and~\ref{coro 1}). Each level contains the previous one, so $C_{\mathcal{S}_m}(B)\leq\max_m C_{\mathcal{S}_m}(B)\leq C_{1}^{Q}(B)$.
\begin{theorem}

    For a CQ channel with a fixed set $\mathcal S$ of signal states, $C_{\mathcal S}(B)$ is a \textbf{concave} function of $B$:
\begin{equation}
        {C_{\mathcal S}(\alpha_{1}B_{1} + \alpha_{2}B_{2}) \geq \alpha_{1}C_{\mathcal S}(B_{1}) + \alpha_{2}C_{\mathcal S}(B_{2}) \mbox{.}}
    \end{equation}\label{th1}
\end{theorem}
\begin{proof}
Let us take two classical information sources ($X^{1},X^{2}$) distributed according to $P^{1},P^{2}$. Suppose $\rho^{1} = \{p_{x}^{1},\rho_{x}^{1}\}$ achieves $C_{1}^{Q}(B_{1})$ and $\rho^{2} = \{p^{2}_{x},\rho^{2}_{x}\}$ achieves $C_{1}^{Q}(B_{2})$. These states are mapped to output states after applying the channel $\mathcal{N}$.
$$\rho^{1} / \rho^{2} \xrightarrow[\text{}]{\mathcal{N}} \sigma^{1} / \sigma^{2}\mbox{,}$$
    where $\sigma^{k} = \sum p^{k}_{x}\mathcal{N}(\rho_{x}^{k})$ for $k =1,2$. Then from  Eq.~\eqref{single capa energy},
    \begin{equation}
        \left[S\left(\sigma^{k}\right)-\sum_{x} p^{k}_{x} S\left(\sigma_{x}^{k}\right)\right] = C_{1}^{Q}(B_{k}) \mbox{.}
        \label{capacity energy individual}
    \end{equation}
    From our initial assumption,  the output states satisfy
    \begin{equation}
    Tr[H\sigma^{k}] \geq B_{k}
    \label{energy bound on individual states}
\end{equation}     for $k = 1,2$.
Now let us take another source $X$ distributed according to the distribution $P = \sum_{k} \alpha_{k}P^{k}$. Therefore, the prepared density matrix will be $\rho = \sum_{x}p_{x}\rho_{x}$ where $p_{x} = \alpha_{1}p^{1}_{x} + \alpha_{2}p^{2}_{x}$.

	As the signal states are fixed for a CQ channel
	 i.e.\ $\rho^{1}_{x} = \rho^{2}_{x} = \rho_{x} \xrightarrow[\text{}]{\mathcal{N}} \sigma_{x}$ for all $x$. Therefore the average output energy will be, from inequality Eq.~\eqref{energy bound on individual states},

    \begin{align*}
        E[b(Y)] = Tr[H\mathcal{N}(\rho)]
        =\sum_{k=1,2} \alpha_{k}Tr[H\sigma^{k}] \\
        \geq \sum_{k=1,2} \alpha_{k}B_{k}\mbox{.}
    \end{align*}
    So the ensemble $\{p_{x},\rho_{x}\}$ is $\sum_{k=1,2} \alpha_{k}B_{k}$-admissible and by definition \begin{equation}
        \left[S\left(\sigma\right)-\sum_{x} p_{x} S\left(\sigma_{x}\right)\right] \leq C_{1}^{Q}\left(\sum_{k=1,2} \alpha_{k}B_{k}\right)\mbox{,}
        \label{ineq}
    \end{equation}
    where $\sigma = \sum_{x} p_x \sigma_x$.
    Now the left side of this inequality is also a concave function of input probabilities ($\{p_{x}\}$), which implies \begin{align*}
        \left[S\left(\sigma\right)-\sum_{x} p_{x} S\left(\sigma_{x}\right)\right] \geq \alpha_{1}\left[S\left(\sigma^{1}\right)-\sum_{x} p^{1}_{x} S\left(\sigma^{1}_{x}\right)\right] \nonumber\\
        + \alpha_{2}\left[S\left(\sigma^{2}\right)-\sum_{x} p^{2}_{x} S\left(\sigma^{2}_{x}\right)\right].
    \end{align*}
    From Eq.~\eqref{capacity energy individual},
    \begin{equation}
        \left[S\left(\sigma\right)-\sum_{x} p_{x} S\left(\sigma_{x}\right)\right] \geq \alpha_{1}C_{1}^{Q}(B_{1}) + \alpha_{2}C_{1}^{Q}(B_{2}).
        \label{ineq2}
    \end{equation}
    We get our desired result by combining inequality Eq.~\eqref{ineq} with inequality Eq.~\eqref{ineq2}.
    \begin{equation*}
        C_{1}^{Q}(\alpha_{1}B_{1} + \alpha_{2}B_{2}) \geq \alpha_{1}C_{1}^{Q}(B_{1}) + \alpha_{2}C_{1}^{Q}(B_{2}).
    \end{equation*}
\end{proof}

As discussed previously, the theorem holds for a CQ channel. In general, the set of states maximising the channel capacity for two different values of threshold energy will be different, so Theorem~\ref{th1} does not apply directly. The way around this is to find one fixed set of signal states from which both optimal ensembles can be reached by changing only the probabilities; Theorem~\ref{th1} then applies to that set. We first do this geometrically for a noiseless channel, and then for every channel.

 \begin{figure}
    \centering
     \begin{subfigure}[t]{0.47\textwidth}
        \centering
         \includegraphics[width=\linewidth]{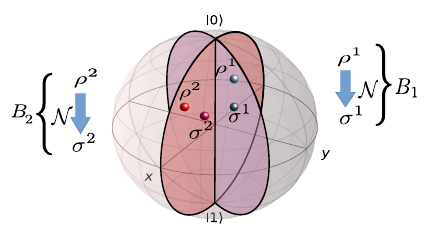}
        \caption{Visual representation of the states inside the Bloch sphere:  $\rho^1$ and  $\rho^2$ represent the input states which achieve capacity-power functions $C_{1}^{Q}(B_1)$ and $C_{1}^{Q}(B_2)$, respectively. Output of the channel is represented by  $\sigma^1$ and  $\sigma^2$, which, in general, lie in two different vertical planes, i.e.\ planes containing the energy axis (here the $z$ axis, for $H=\sigma_z$).}
     \end{subfigure}\hfill
     \begin{subfigure}[t]{0.49\textwidth}
        \centering
         \includegraphics[width=\linewidth]{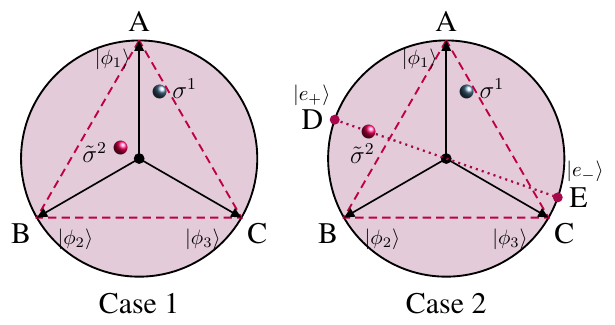}
        \caption{The vertical plane where $\sigma^1$, the output corresponding to energy $B_1$,  lies; A, B, C are the signal states $\ket{\phi_1},\ket{\phi_2},\ket{\phi_3}$.  $\tilde\sigma^2$ is the output for $B_2$  after  a rotation about the  energy axis,  which changes neither its entropy nor its energy. Case 1: $\tilde\sigma^2$ lies  inside triangle $ABC$. Case 2:  $\tilde\sigma^2$ lies  outside triangle $ABC$; the diameter through $\tilde\sigma^2$ ends at its eigenstates $\ket{e_+}$, $\ket{e_-}$ (points D, E), and $\tilde\sigma^2$ is a mixture of them.}
     \end{subfigure}
     \caption{Channel outputs in the Bloch sphere representation for two energy levels.}
    \label{fig:combined_bloch}
\end{figure}

 \begin{corollary}
    $C_{1}^{Q}(B)$ is a \textbf{concave} function of $B$ for a noiseless (or unitary) channel when maximised over pure states and probabilities.
    \label{coro_noiseless}
\end{corollary}

\begin{proof}
For a noiseless channel $\mathcal{N}(\rho)=U\rho U^{\dagger}$ the outputs of pure signal states are pure, so their entropies vanish and the Holevo quantity of an ensemble is $S(\sigma)$, the entropy of its average output $\sigma$. Both the Holevo quantity and the energy $Tr(H\sigma)$ therefore depend only on the average output state, and not on how it is decomposed into signal states. Below we describe the signal states by their outputs, which for a unitary channel determine them.

Let us take two different input ensembles with average states $\rho^1$ and $\rho^2$, transforming to $\sigma^1$ and $\sigma^2$ by a noiseless or a unitary channel, which  achieve $C_{1}^{Q}(B_1)$ and $C_{1}^{Q}(B_2)$. We orient the Bloch sphere so that its vertical axis is the energy axis: for $H=c\,\mathds{1}+\vec{n}\cdot\vec{\sigma}$ the energy $Tr(H\sigma)=c+\vec{n}\cdot\vec{r}$ of a state with Bloch vector $\vec{r}$ depends only on its height along $\vec{n}$ (for $H=\sigma_z$ this is the $z$ axis of Fig.~\ref{fig:combined_bloch}a). In general, $\sigma^1$ and $\sigma^2$ will lie on two different vertical planes, i.e.\ planes containing the energy axis, as shown by two different  colours in Fig.~ \ref{fig:combined_bloch}a. A rotation about the energy axis takes $\sigma^2$  to a state  $\tilde\sigma^2$ on the plane where $\sigma^1$ lies.  This rotation commutes with $H$, so $\tilde\sigma^2$ has the same entropy and the same energy as $\sigma^2$: it again achieves $C_{1}^{Q}(B_2)$, and $Tr(H\tilde\sigma^2)\geq B_2$. Since the Holevo quantity depends only on the average output, we may take the signal states of the first ensemble to be three pure states $\{\ket{\phi_1},\ket{\phi_2},\ket{\phi_3}\}$ on this plane (the points A, B, C in Fig.~\ref{fig:combined_bloch}b) whose triangle contains $\sigma^1$. In fact, we can access any point within the triangle $ABC$ by some convex combination.

Now, we can classify two different scenarios based on the position of  $\tilde\sigma^2$, whether it is inside the triangle $ABC$ or not.  Let us denote the first scenario as Case 1 and the second as Case 2 (see Fig.~ \ref{fig:combined_bloch}b). Case 1 is straightforward as we can reach  $\tilde\sigma^2$ from $\sigma^1$ by only changing the probabilities. For Case 2, we  add two signal states: the eigenstates $\ket{e_+}$ and $\ket{e_-}$ of $\tilde\sigma^2$, which are the end points D and E of the diameter through $\tilde\sigma^2$. The state $\tilde\sigma^2=\lambda_+\ket{e_+}\bra{e_+}+\lambda_-\ket{e_-}\bra{e_-}$ is a mixture of them, and since the Holevo quantity  depends only on the average output, this ensemble again gives $S(\tilde\sigma^2)=C_{1}^{Q}(B_2)$, with the energy unchanged. We do not move $\tilde\sigma^2$ within the plane: such a rotation keeps the Holevo quantity but changes the energy.

Therefore, there exists a distribution that achieves  $C_{1}^{Q}(B_2)$ from the same set of  signal states $\mathcal{S}$ which achieves $C_{1}^{Q}(B_1)$, by only changing the probabilities, where $\mathcal{S}=\{\ket{\phi_1},\ket{\phi_2},\ket{\phi_3}\}$ in Case 1 and $\mathcal{S}=\{\ket{\phi_1},\ket{\phi_2},\ket{\phi_3},\ket{e_+},\ket{e_-}\}$ in Case 2. By Theorem~\ref{th1}, $C_{\mathcal{S}}(B)$ is concave, and $C_{\mathcal{S}}(B_k)=C_{1}^{Q}(B_k)$ for $k=1,2$, while $C_{1}^{Q}(B)\geq C_{\mathcal{S}}(B)$ for every $B$. Hence
\begin{equation*}
    C_{1}^{Q}(\alpha_{1}B_{1} + \alpha_{2}B_{2}) \geq C_{\mathcal{S}}(\alpha_{1}B_{1} + \alpha_{2}B_{2}) \geq \alpha_{1}C_{1}^{Q}(B_{1}) + \alpha_{2}C_{1}^{Q}(B_{2}),
\end{equation*}
and we can now safely say  $C_{1}^{Q}(B)$ is a concave function for any noiseless (or unitary) channel. The same conclusion follows by mixing the average states $\rho^1$ and $\rho^2$ directly, since $S$ is concave and the energy is linear in the state. In dimension $d$ the argument needs no rotation: one adds the $d$ eigenstates of $\sigma^2$ to the signal states.
\end{proof}

 For a noisy channel the Holevo quantity depends on how the average state is decomposed into signal states, so the eigenstates cannot be used in Case 2. Instead we add the signal states of the second optimal ensemble themselves, i.e.\ we take the union of the two sets of signal states, which is again a fixed set of signal states. This gives the following corollary.

\begin{corollary}
    $C_{1}^{Q}(B)$, maximised over both states and probabilities, is a \textbf{concave} function of $B$ for every channel.
    \label{coro 1}
\end{corollary}

\begin{proof}
  Let the ensembles $\xi^{1}=\{p^{1}_{x},\rho^{1}_{x}\}$ and $\xi^{2}=\{p^{2}_{x},\rho^{2}_{x}\}$ achieve $C_{1}^{Q}(B_1)$ and $C_{1}^{Q}(B_2)$; they can be taken with finitely many signal states (see the discussion after Eq.~\eqref{single capa energy}). Let $\mathcal{S}=\{\rho^{1}_{x}\}\cup\{\rho^{2}_{x}\}$ be the union of their signal states, and let $C_{\mathcal{S}}(B)$ be the capacity-power function  of the CQ channel with this fixed set of signal states. By Theorem~\ref{th1}, $C_{\mathcal{S}}(B)$ is concave. Each $\xi^{k}$ uses only states from $\mathcal{S}$, so $C_{\mathcal{S}}(B_k)\geq C_{1}^{Q}(B_k)$, while $C_{1}^{Q}(B)\geq C_{\mathcal{S}}(B)$ for every $B$, since $C_{1}^{Q}(B)$ is maximised over a larger set. Therefore
 \begin{align*}
     C_{1}^{Q}(\alpha_{1}B_{1} + \alpha_{2}B_{2}) &\geq C_{\mathcal{S}}(\alpha_{1}B_{1} + \alpha_{2}B_{2}) \geq \alpha_{1}C_{\mathcal{S}}(B_{1}) + \alpha_{2}C_{\mathcal{S}}(B_{2})\\
     &\geq \alpha_{1}C_{1}^{Q}(B_{1}) + \alpha_{2}C_{1}^{Q}(B_{2}).
 \end{align*}
\end{proof}

Corollary~\ref{coro_noiseless} is the special case of a unitary channel, in which the added states can be chosen to be the eigenstates of $\tilde\sigma^2$. If, instead, the signal states are restricted to a finite collection of sets, the union of two optimal sets need not belong to the collection, and the function need not be concave (see Fig.~\ref{verification of non concavity}); this is the content of Theorem~\ref{piece_wise_concavity} below.

\begin{figure}
    \centering
    \includegraphics[width=11.5cm, height=7.3cm]{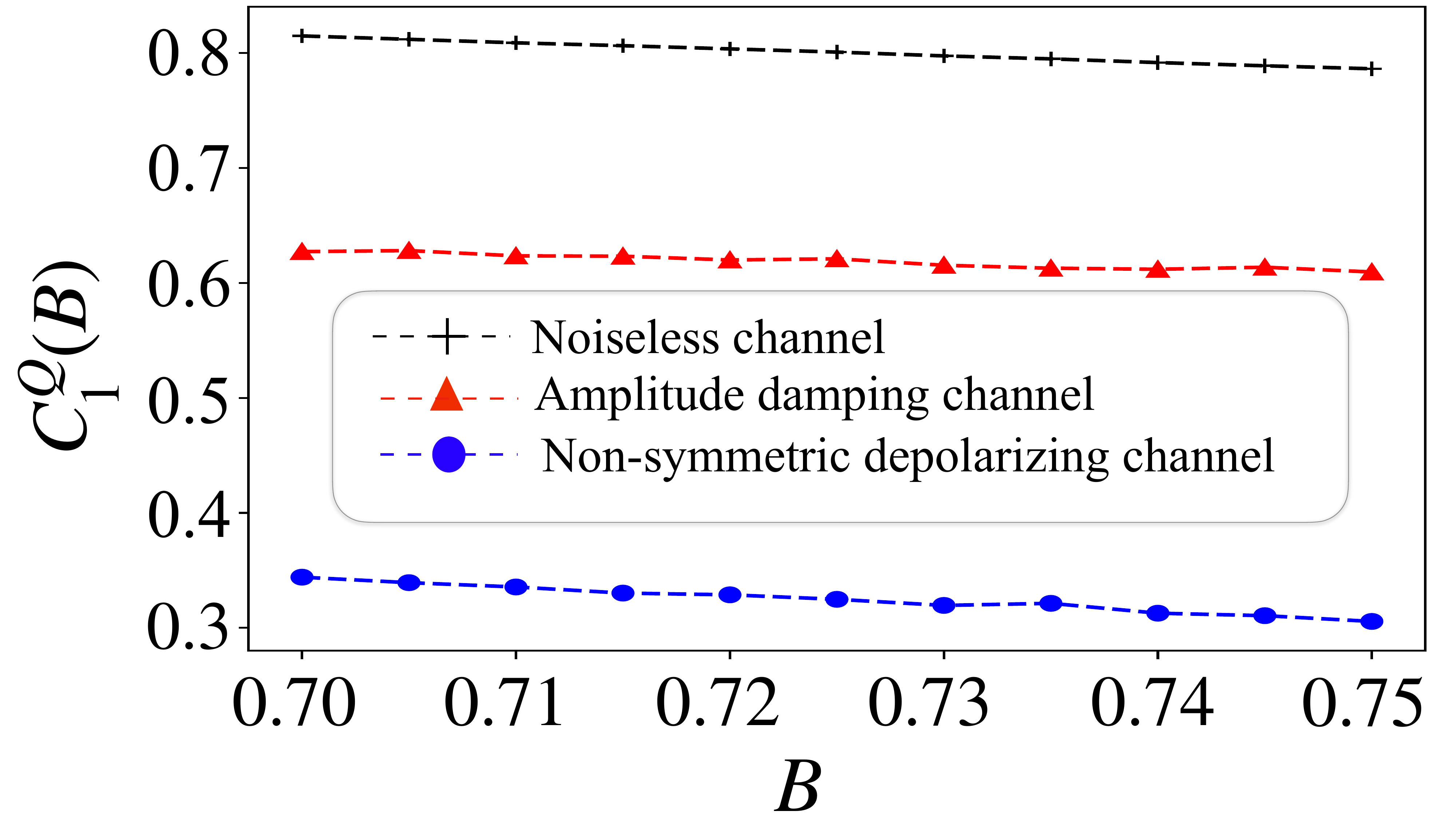}

    \caption{ Capacity-power function for three different channels, maximised over $N$ randomly chosen sets of three signal states: for each set the probabilities are optimised (a CQ channel, concave by Theorem~\ref{th1}), and the maximum over the sets is taken (the setting of Theorem~\ref{piece_wise_concavity}). Each curve is therefore a lower bound on $C_{1}^{Q}(B)$ and need not be concave; maximised over all states and probabilities, the capacity-power function is concave for every channel (Corollary~\ref{coro 1}). Here $H=\sigma_z+\sigma_x$; the three channels are the noiseless, the amplitude damping and the non-symmetric depolarizing channel. The black curve is the noiseless channel.}
    \label{verification of non concavity}
\end{figure}

\begin{theorem}
    Let $\mathcal{S}_1,\ldots,\mathcal{S}_M$ be a finite collection of fixed sets of signal states,  and let $C^{(M)}(B):=\max_{m} C_{\mathcal S_m}(B)$ denote the capacity-power function maximised over the probabilities and over this collection. Then $C^{(M)}(B)$ is the pointwise maximum of finitely many concave functions. It is therefore concave on every interval of $B$ over which the maximum is attained by the same set, but it is not necessarily concave on the whole domain. Moreover, $C^{(M)}(B)\le C_1^Q(B)$, with equality whenever the collection contains the signal states of an optimal ensemble.
    \label{piece_wise_concavity}
\end{theorem}

\begin{proof}
By Theorem~\ref{th1}, each $C_{\mathcal S_m}(B)$ is a concave function of $B$. On any interval over which the maximum is attained by the same index $m$, we have $C^{(M)}(B)=C_{\mathcal S_m}(B)$, which is concave. However, the pointwise maximum of concave functions is not concave in general, so $C^{(M)}(B)$ need not be concave on the full domain. This is illustrated in Fig.~\ref{graphical_proof_of_piecewise_concavity}, where the maximum of three concave curves has convex kinks at the crossing points $a$ and $b$, and in Fig.~ \ref{verification of non concavity} for numerically computed curves. The inequality $C^{(M)}(B)\le C_1^Q(B)$ follows because every ensemble allowed in the maximisation on the left-hand side is also allowed on the right-hand side. Finally, if some $\mathcal S_m$ contains the signal states of an ensemble that achieves $C_1^Q(B)$, then $C_{\mathcal S_m}(B)=C_1^Q(B)$ and the two sides are equal.
\end{proof}
The crossing points appear because the union of two sets in the collection is in general not itself in the collection (we do not claim that the number of crossing points is finite). When the union is allowed, as in the maximisation over all states, the function is concave (Corollary~\ref{coro 1}).
\begin{figure}
  \centering
  \includegraphics[width=12cm, height=6cm]{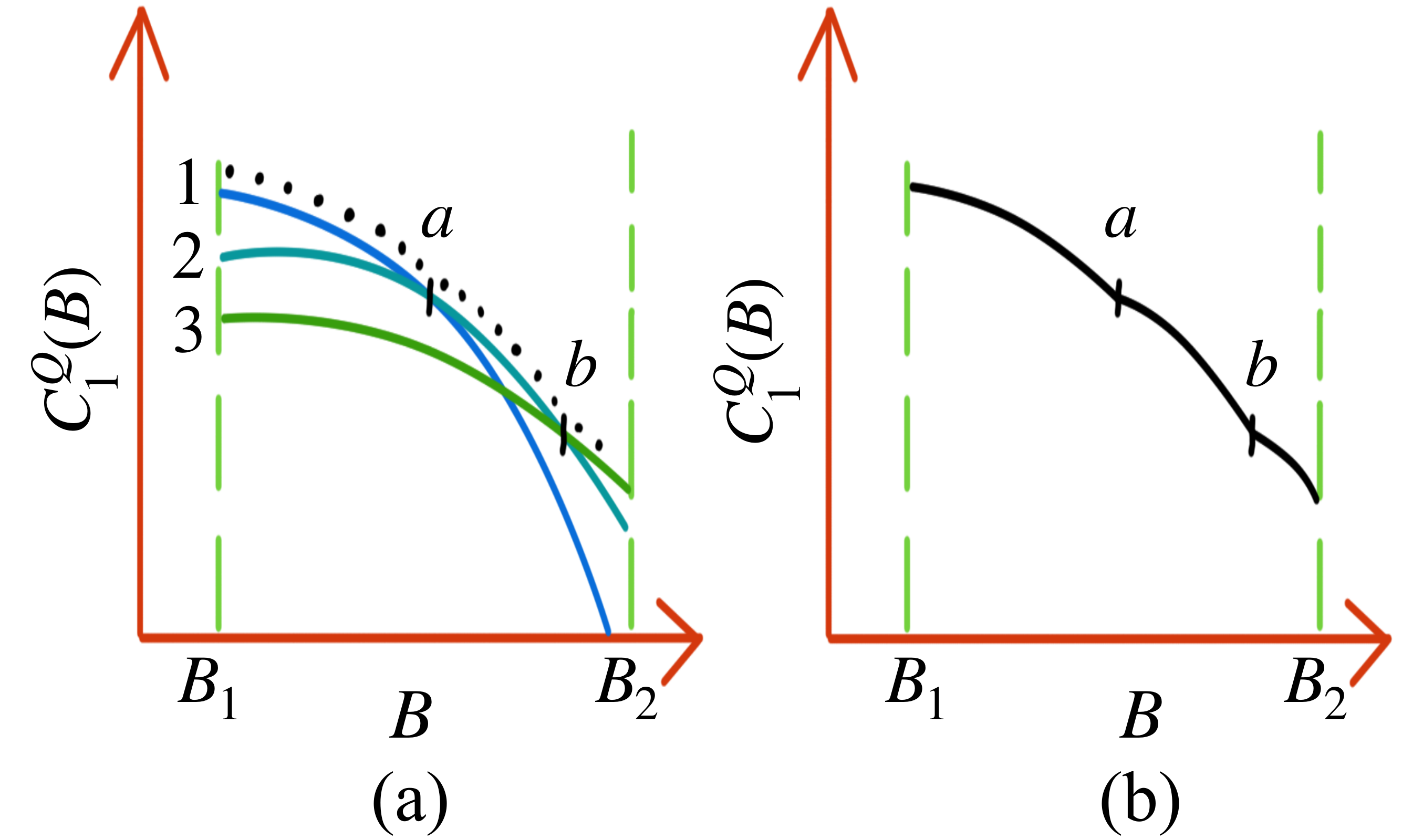}
  \caption{ Illustration of Theorem~\ref{piece_wise_concavity}: (a) Three curves of the capacity-power function corresponding to three different sets of input signal states, $\mathcal{S}_1 = \{\rho_{1x} \}$, $\mathcal{S}_2 = \{\rho_{2x} \}$, $\mathcal{S}_3 = \{\rho_{3x} \}$, denoted by 1, 2, 3, respectively.\protect\\
  (b) The maximum  $C^{(M)}(B)$ over all these sets is  concave between the crossing points $a$ and $b$, but not on the whole domain.}
  \label{graphical_proof_of_piecewise_concavity}
\end{figure}

 As we maximise over a  larger family of states, the  curve can only rise towards the capacity-power function maximised over all states, which is concave by Corollary~\ref{coro 1}. Infinitely many states are not needed to reach it: an optimal ensemble needs at most $d^{2}$ pure states, i.e.\ four for a qubit [\mbox{%
\cite{schumacher2001optimal}}\hskip0pt%
], so once the family contains the states of an optimal ensemble the curve is exactly concave. We do not claim that the crossing points move monotonically as the family grows.  Fig.~\ref{piecewise_concavity} illustrates this  numerically, with the maximum taken over $N$ randomly chosen sets of three signal states; the curves become closer to concave as $N$ increases.

\begin{figure}
    \centering
    \includegraphics[width=14cm, height=8cm]{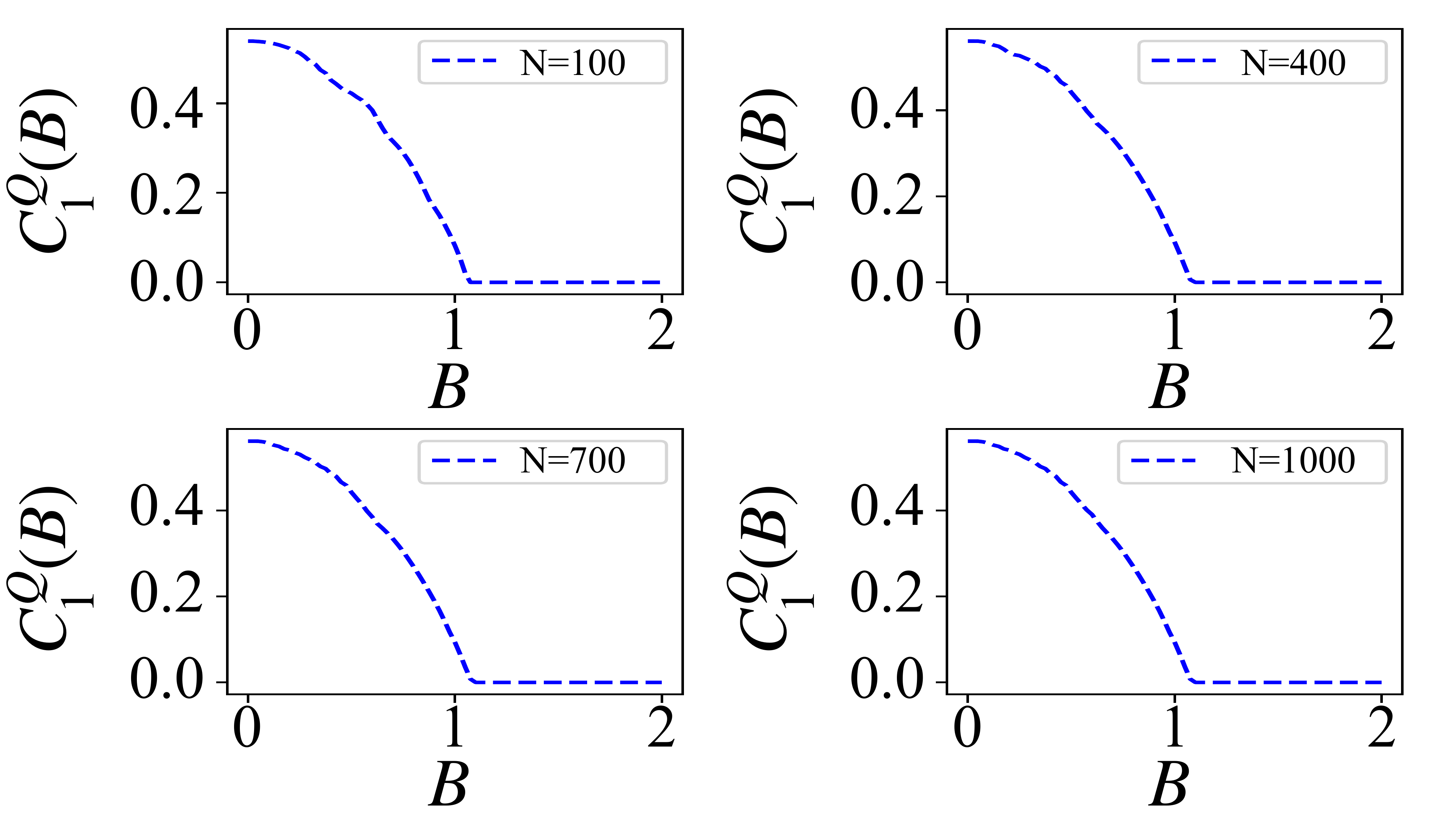}

    \caption{Capacity-power function for non-symmetric depolarizing channel, maximised over $N$  randomly chosen sets of three signal states, with the  probabilities optimised for each set (the setting of  Theorem~\ref{piece_wise_concavity}). As $N$ increases the curves become closer to concave; maximised over all states and probabilities, the capacity-power function is concave (Corollary~\ref{coro 1}). Here $H=\sigma_z+\sigma_x$, whose eigenvalues are $\pm\sqrt{2}$. For $B$ above the largest output energy the channel can deliver (at most $\sqrt{2}$) the constraint cannot be met, and the value is shown as  zero up to the end of the plotted range, $B=2$.}
    \label{piecewise_concavity}
\end{figure}

\begin{theorem}
     If we do not allow \textbf{entanglement or any classical correlation} between the inputs across the channel uses, i.e. the input ensemble is of the form \{$p_{x_{1}},\rho_{x_{1}}\} \otimes \{p_{x_{2}},\rho_{x_{2}}\} \ldots \otimes \{p_{x_{n}},\rho_{x_{n}}$\} for any CQ channel $\mathcal{N}^{\otimes n}$, where the signal states are fixed across the channel use, and for any channel  when maximised over both states and probabilities (where the capacity-power function is concave by Corollary~\ref{coro 1}), the capacity-power function is additive, i.e.\  \begin{equation}
     C_{n}^{Q,\mathrm{prod}}(B) = nC_1^{Q}(B),
     \label{addivity}
 \end{equation}where $C_{n}^{Q,\mathrm{prod}}(B)$ denotes the maximum in Eq.~\eqref{nth capa energy} restricted to such product inputs; it is the product-state value, not the capacity-power function for unrestricted (entangled) inputs.
 \label{th2}
\end{theorem}
\begin{proof}
     Let us say $\xi^{*}=\{p_{x}^{*},\rho_{x}^{*}\}$ achieves $C_{1}^{Q}(B)$ for the channel $\mathcal{N}$.
 \begin{equation}
    C_{1}^{Q}(B) = S\big[\mathcal{N} \big( \sum_{x}p_{x}^{*}\rho_{x}^{*}\big) \big] - \sum_{x}p_{x}^{*}S[\mathcal{N}(\rho_{x}^{*})]
    \label{new}
\end{equation}
and
\begin{equation}
    Tr[H\mathcal{N} \big( \sum_{x}p_{x}^{*}\rho_{x}^{*}\big)] \geq  B.
    \label{new energy}
\end{equation}
 Now let us take the channel $\mathcal{N}^{\otimes 2}$ and the input ensemble of the form $\xi$ = \{$p_{x_{1}},\rho_{x_{1}}\} \otimes \{p_{x_{2}},\rho_{x_{2}}$\}. From definition
 \begin{align}
    C_{2}^{Q,\mathrm{prod}}(B) = \underset{\substack{\{p_{x_{1}}p_{x_{2}},\rho_{x_{1}} \otimes \rho_{x_{2}}\}: \\ Tr(H^{(2)} \mathcal{N}^{\otimes2}(\rho_{1}\otimes\rho_{2}))\geq 2B}}{\max} S\left[\mathcal{N}^{\otimes 2}\left(\sum_{x_{1},x_{2}} p_{x_{1}}p_{x_{2}}(\rho_{x_{1}} \otimes \rho_{x_{2}})\right)\right] \notag \\ - \sum_{x_{1},x_{2}} p_{x_{1}}p_{x_{2}}S\left[\mathcal{N}^{\otimes 2}(\rho_{x_{1}} \otimes \rho_{x_{2}})\right]
    \label{c(B) two dim}
\end{align}The right side of Eq.~\eqref{c(B) two dim} can be simplified.
  \begin{gather}
    \begin{split}\chi_{(\mathcal{N}^{\otimes 2})}(\xi) ={}& S\left[\mathcal{N}^{\otimes 2}\left(\sum_{x_{1},x_{2}} p_{x_{1}}p_{x_{2}}(\rho_{x_{1}} \otimes \rho_{x_{2}})\right)\right]\\ &- \sum_{x_{1},x_{2}} p_{x_{1}}p_{x_{2}}S\big[\mathcal{N}^{\otimes 2}(\rho_{x_{1}} \otimes \rho_{x_{2}})\big]\end{split}\\
    \begin{split}={}& S\left[\left(\sum_{x_{1}} p_{x_{1}}\mathcal{N}(\rho_{x_{1}})\right )\otimes \left(\sum_{x_{2}}p_{x_{2}}\mathcal{N}(\rho_{x_{2}})\right)\right]\\ &- \sum_{x_{1},x_{2}} p_{x_{1}}p_{x_{2}}S\left[\mathcal{N}(\rho_{x_{1}}) \otimes \mathcal{N}(\rho_{x_{2}})\right]\end{split}\\
    \begin{split}={}& S\left[\sum_{x_{1}} p_{x_{1}}\mathcal{N}(\rho_{x_{1}})\right] +  S\left[\sum_{x_{2}}p_{x_{2}}\mathcal{N}(\rho_{x_{2}})\right]\\ &- \sum_{x_{1},x_{2}} p_{x_{1}}p_{x_{2}}\left(S\left[\mathcal{N}(\rho_{x_{1}})\right] + S\left[\mathcal{N}(\rho_{x_{2}})\right]\right )\end{split}
\end{gather}\begin{gather}
    \begin{split}={}& \underbrace{S\left[\sum_{x_{1}} p_{x_{1}}\mathcal{N}(\rho_{x_{1}})\right] - \sum_{x_{1}} p_{x_{1}}S\left[\mathcal{N}(\rho_{x_{1}})\right]}_{a}\\ &+  \underbrace{S\left[\sum_{x_{2}}p_{x_{2}}\mathcal{N}(\rho_{x_{2}})\right] - \sum_{x_{2}}p_{x_{2}}S\left[\mathcal{N}(\rho_{x_{2}})\right]}_{b}\end{split}
    \label{decomposed_eq}
\end{gather}We can see from Eq.~\eqref{decomposed_eq} that $\chi_{\mathcal{N}^{\otimes 2}}(\xi)$ (Holevo quantity for the channel $\mathcal{N}^{\otimes 2}$) for the ensemble $\xi = \{p_{x_{1}}p_{x_{2}},\rho_{x_{1}} \otimes \rho_{x_{2}}\}$ is the sum of the individual $\chi_{\mathcal{N}}(\xi_{1})$ ($a$ in Eq.~\eqref{decomposed_eq}) for the ensemble $\xi_{1} = \{p_{x_{1}},\rho_{x_{1}}\}$ and $\chi_{\mathcal{N}}(\xi_{2})$ ($b$ in Eq.~\eqref{decomposed_eq}) for the ensemble $\xi_{2}= \{p_{x_{2}},\rho_{x_{2}}\}$.

Now we must maximise information transmission over the given ensemble such that the output satisfies the energy bound. We  maximise $a$ and $b$ separately over $\xi_{1}$ and $\xi_{2}$ such that total average energy
 \begin{equation}
    Tr(H^{(2)} \mathcal{N}^{\otimes2}(\rho_{1}\otimes\rho_{2}))=Tr(H\mathcal{N}(\rho_{1})) +  Tr(H\mathcal{N}(\rho_{2}))\geq 2B,
    \label{energy_bound_2}
\end{equation}where $\rho_{i} = \sum_{x_{i}}p_{x_{i}}\rho_{x_{i}}$.  The total average energy  is the sum of  the individual energies because $H^{(2)}$ is additive. One can take the ensemble $\xi^{*}$ for both $a$ and $b$ i.e.\ $\xi = \xi^{*}\otimes \xi^{*}$. It is straightforward to show this ensemble achieves the desired energy bound Eq.~\eqref{energy_bound_2}. This means $\chi_{(\mathcal{N}^{\otimes 2})}(\xi^{*}) = 2C_{1}^{Q}(B)$. But there can be other input ensembles that can achieve the energy bound and give $a + b \geq 2C_{1}^{Q}(B)$. We can choose some ensemble $\xi_{1}$ and the corresponding state $\rho_1$ such that $Tr(H\mathcal{N}(\rho_{1})) \geq B_{1}$ and maximise over such ensembles which will lead us to $C_{1}^{Q}(B_{1})$ because of the monotone nature of $C_{1}^{Q}(B_{1})$, where $B_{1}\leq B$ implies $C_{1}^{Q}(B_{1})\geq C_{1}^{Q}(B)$. To achieve the desired energy bound, the energy from $\xi_{2}$ and the corresponding state $\rho_2$ should give the remaining energy. Therefore we maximise $b$ such that $Tr(H\mathcal{N}(\rho_{2})) \geq 2B - B_{1}$, which leads us to $C_{1}^{Q}(2B - B_{1})$. So we have $\max (a+b) = C_{1}^{Q}(B_{1}) + C_{1}^{Q}(2B - B_{1})$.
\begin{align}
    x &= C_{1}^{Q}(B_{1}) + C_{1}^{Q}(2B - B_{1}) \\
    x/2 &= \frac{1}{2}(C_{1}^{Q}(B_{1}) + C_{1}^{Q}(2B - B_{1})) \\
    x/2 & \leq C_{1}^{Q}\left(\frac{1}{2} B_{1} + \frac{1}{2} (2B - B_{1})\right)
    \label{concavity2}\\
    x &\leq 2C_{1}^{Q}(B)
    \label{ineqn}
\end{align}
for any $B$. We get the inequality in Eq.~\eqref{concavity2} from the concave nature of $C_{1}^{Q}(B)$, from Theorem \ref{th1} for a CQ channel or from Corollary~\ref{coro 1} when the maximisation is over all states. From Eq.~\eqref{c(B) two dim}, Eq.~\eqref{decomposed_eq}, Eq.~\eqref{energy_bound_2}, and inequality Eq.~\eqref{ineqn}, we can conclude  \begin{equation}
    C_{2}^{Q,\mathrm{prod}}(B) = 2C_{1}^{Q}(B).
\end{equation}Similarly, we can show the additivity Eq.~\eqref{addivity} for any other value of $n$. The same argument applies when the labels $x_1, x_2$ are classically correlated: subadditivity of the von Neumann entropy turns the equality in Eq.~\eqref{decomposed_eq} into $\chi_{(\mathcal{N}^{\otimes 2})}(\xi)\leq a+b$, with $a$ and $b$ evaluated on the marginal ensembles, and the rest of the proof is unchanged.
\end{proof}
    In the discussion above, we have considered input states that are separable. In the case of an entangled state, the channel capacity can be superadditive [\cite{hastings2009superadditivity}].
    Though not the central focus of our chapter,  in a later section we discuss entangled input states for \textit{entanglement-breaking} channels: we show that the capacity-power function is additive for every entanglement-breaking channel (Theorem~\ref{theorem_eb}), and give two sufficient conditions (on the channel $\mathcal{N}$ and on the input states) under which  additivity follows directly.

\subsection{Examples}

The numerical examples below, and those for the private capacity-power function later in this chapter, are classical-quantum (CQ) channels: the signal states are fixed and only the probabilities are optimised. Each such curve is therefore concave in $B$ by Theorem~\ref{th1}, and, since it is maximised over a subset of the ensembles allowed in Eq.~\eqref{single capa energy}, it is a lower bound on the capacity-power function maximised over all states, which is concave by Corollary~\ref{coro 1}. When $B$ exceeds the largest output energy attainable with the given signal states, no ensemble meets the constraint; in the figures the value is then shown as zero.

\subsubsection{A Noiseless Quantum Channel}
\label{sec:noiseless_ex}
\noindent Let us take an example from Preskill [\cite{preskilllecture}] and add energy restrictions to it. Let us take   $$|\phi_{1}\rangle = \begin{pmatrix}
    1 \\\
    0
    \end{pmatrix}, |\phi_{2}\rangle = \begin{pmatrix}
    -\frac{1}{2} \\\
    \frac{\sqrt{3}}{2}
    \end{pmatrix}, |\phi_{3}\rangle = \begin{pmatrix}
    -\frac{1}{2} \\\
    -\frac{\sqrt{3}}{2}
    \end{pmatrix}$$ \\
    with probability $\frac{1}{3}$ for each. This is a spin $1/2$ object that points in one of the three directions symmetrically distributed in the x-z plane.
    The density matrix $$\rho = \frac{1}{3}\left(|\phi_1\rangle\langle\phi_1| + |\phi_2\rangle\langle\phi_2| + |\phi_3\rangle\langle\phi_3|\right) = \frac{\mathcal{I}}{2}.$$
    These states are to be sent through a quantum channel. The von Neumann entropy for this ensemble is $S(\rho) = 1$. So the Holevo bound tells us that we can have at most $1$ as accessible information. So if the channel is noiseless, then the capacity of this channel is $1$. Now we assign energies to the outputs: $b(1)=1/3,b(2)=2/3,b(3)=0$ (these are the energies of the three states for $H=\frac{1}{3}\mathcal{I}-\frac{2}{3\sqrt{3}}\sigma_{x}$). Then the capacity-power function will be as in Fig.~\ref{fig:6}(b).

    But in practical use, the gained mutual information may be much less than $1$ as we cannot distinguish  states very well in one shot. Suppose we choose the POVMs corresponding to the outcomes $a=1,2,3$ as $E_{a} = \frac{2}{3}\left(\mathcal{I}-\ket{\phi_{a}}\bra{\phi_{a}}\right)$
    and so the crossover probabilities are  \begin{equation}
        p(a|b) = \bra{\phi_{b}}E_{a}\ket{\phi_{b}} = \begin{cases} 0 & a=b\\ \frac{1}{2} & a \neq b. \end{cases}
        \label{cross_prob}
    \end{equation}
Even if there is no noise in the quantum channel, we encounter crossover probabilities as in Eq.~\eqref{cross_prob} and fall into the setting of a noisy classical channel.
\begin{figure}
    \centering
    \includegraphics[scale=0.5]{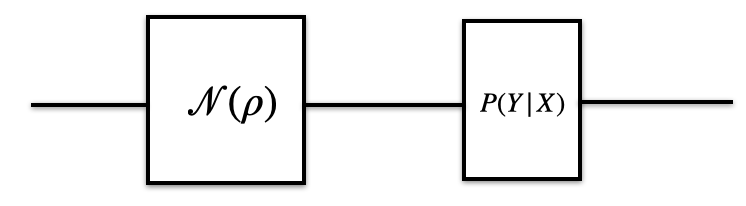}

    \caption{Decomposition of a typical quantum channel.}
    \label{fig:5}
\end{figure}
Any quantum channel with non-orthogonal states as input and with any measurement setting can be decomposed as in Fig.~\ref{fig:5}. Therefore the mutual information between input and output  is $I(X:Y) = H(Y) - H(Y|X) = 0.5849$ (for this measurement setting), which is much less than the optimum value $1$. If we choose to encode the information to multiple inputs and use joint measurement settings at the output, then we can asymptotically reach the optimum rate.

\begin{figure}
    \centering
    \includegraphics[width = 12 cm]{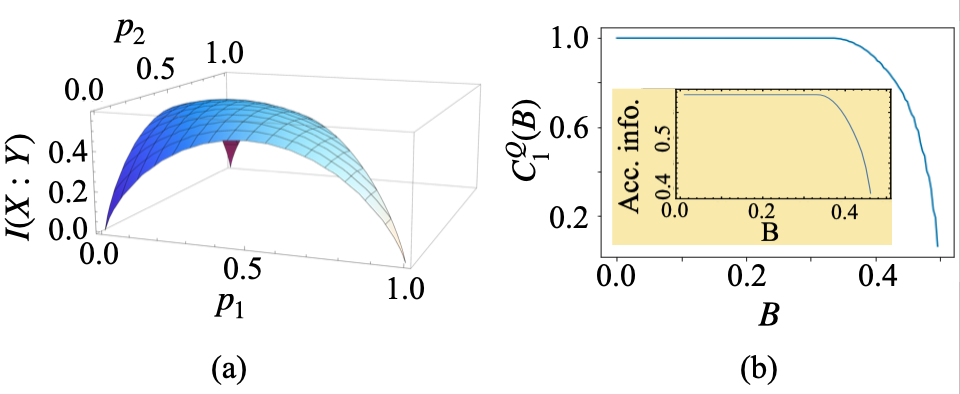}

    \caption{(a) Mutual information profile, where the x-axis is the input probability $p_{1}$ of choosing $\ket{\phi_{1}}$ and the y-axis is the input probability $p_{2}$ of choosing $\ket{\phi_{2}}$. The z-axis denotes the mutual information between the input and the output. (b) Capacity-power function for the noiseless channel of the example in Sec.~\ref{sec:noiseless_ex}, for the three fixed trine states (a CQ channel); in the inset, the accessible information using the measurement setting described in Sec.~\ref{sec:noiseless_ex}.}
    \label{fig:6}
\end{figure}

If we plot mutual information as a function of input probabilities, we get Fig.~\ref{fig:6}(a). We can see that the maximum is roughly $0.5849$ and is achieved by $p_{1} = p_{2} = p_{3} = \frac{1}{3}$ as we saw from calculations before.

Note that this $I(X;Y)$ is not the actual capacity of the channel: $0.5849$ bits is the accessible information of the equiprobable trine ensemble, for which this measurement is optimal, while the capacity $S(\rho)=1$ is achieved asymptotically by coding over many channel uses with collective measurements. The capacity-power function (actually accessible information) for this particular measurement scheme is given by the plot in the inset of Fig.~\ref{fig:6}(b).

Let us discuss the physical origin of the plot. We assigned energies to the outputs: $b(1)=1/3$, $b(2)=2/3$, $b(3)=0$, then we can calculate the energy corresponding to the capacity-achieving distribution $\left(p_{1} = p_{2} = p_{3} = \frac{1}{3} \right)$ which is $\frac{1}{3}$. Clearly, if the desired threshold energy at the output, $B$, is less than $\frac{1}{3}$ then the capacity-power function is the same as the unconstrained capacity, but if $B\geq\frac{1}{3}$ then the allowed input probabilities will slide down along the surface in Fig.~\ref{fig:6}(a) yielding the capacity-power function for this measurement scheme.

\subsubsection{50-50 Beam Splitting Quantum Channel}
Now let us calculate the capacity-power function for a noisy quantum channel. Let $\rho_{in}^{s}$ be the state we want to send over the quantum channel $\mathcal{N}$. $\rho_{out}$ = $U\left(\rho_{in}^{s}\otimes \rho_{in}^{e}\right)U^{\dagger}$ and $\rho_{out}^{s} = Tr_{e}(\rho_{out})$.  Here, $$\rho_{out}^{s} = \mathcal{N}(\rho_{in}^{s})$$ is a completely positive trace-preserving (CPTP) map from input to output.

In the example, we take our input state $\rho_{in}^{s}$ to be in any of the pure coherent states $\{\ket{\alpha},\ket{\beta},\ket{\gamma}\}$ depending on the source probabilities. We have taken $U$ as a quantum beam splitter (BS), which acts with a probability $p_{b}$.
\begin{equation}
    U = \exp{\left[i\theta\left(a_{0}^{\dagger}a_{1} + a_{0}a_{1}^{\dagger}\right)\right]}
    \label{eq no.15}
\end{equation}
where $a_{0}$ and $a_{1}$ are the annihilation operators of the two input ports. We have taken one of the inputs (state of the environment) of the BS as a vacuum state ($\ket{0}$) and $\theta= \pi/4$ (50-50 BS). So $$\rho_{in}^{e} = \ket{0}_{e}\bra{0},$$ at each use of the channel. We know that [\cite{gerry_knight_2004}]:
 \begin{equation}
    \ket{\alpha}\ket{0}\xrightarrow[]{\text{BS}}\ket{\frac{\alpha}{\sqrt{2}}}\ket{\frac{i\alpha}{\sqrt{2}}}.
\end{equation}The phase $i$ on the environment port does not affect the state of the system port. If the BS acts with probability $p_{b}$, then the possible outputs ($\rho_{out}^{s}$) of the channel are given in Fig.~\ref{fig:9}.

\begin{figure}
    \centering
    \includegraphics[scale = 0.4]{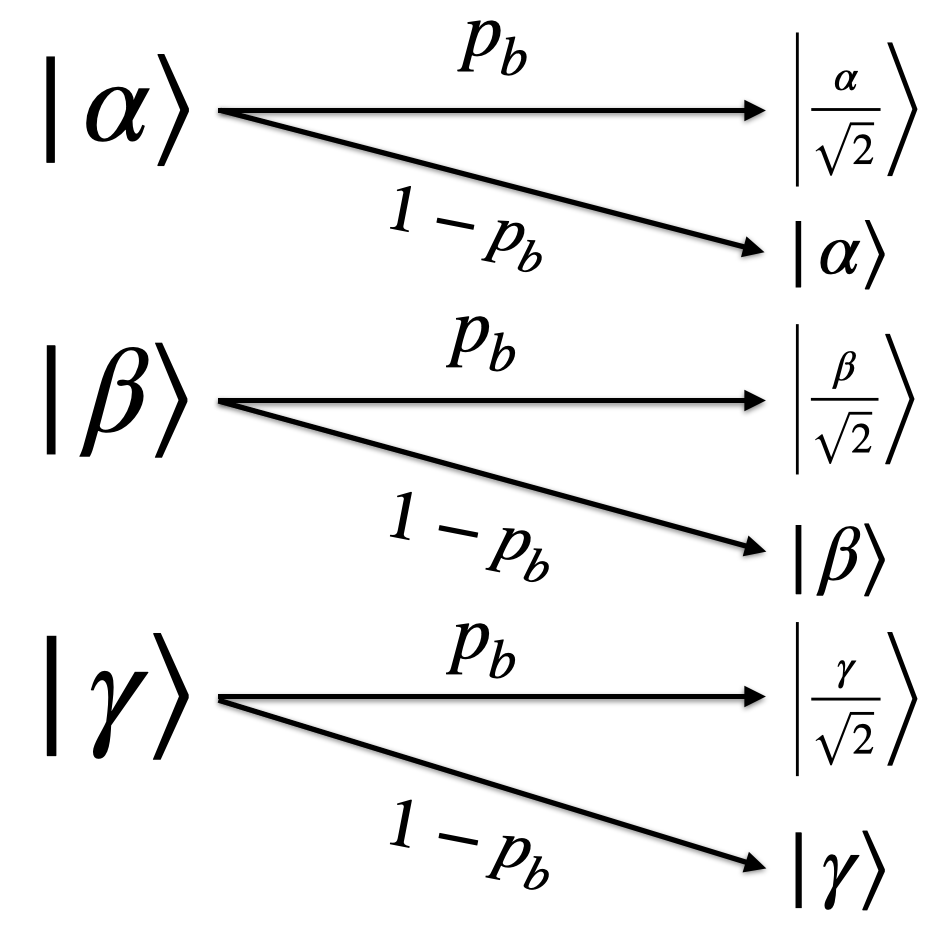}

    \caption{Possible outputs of the beam splitting channel}
    \label{fig:9}
\end{figure}
Our input state is $$\rho_{in}^{s} = \sum_{i=\alpha,\beta,\gamma}p_{i}\ket{i}\bra{i}.$$ It  follows directly that
$$\rho_{out}^{s} = \sum_{i=\alpha,\beta,\gamma}p_{i}p_{b}\ket{\frac{i}{\sqrt{2}}}\bra{\frac{i}{\sqrt{2}}} + \sum_{i = \alpha,\beta,\gamma}p_{i}(1-p_{b})\ket{i}\bra{i}.$$
 In our numerical results, the capacity decreases as the noise probability $p_{b}$  increases, since noise reduces the distinguishability of the states.
We take $H = a^{\dagger}a$ which is common in practice; then each of the output states has an intensity of $|i|^{2}$ where $i = \alpha,\beta,\gamma,\alpha/\sqrt{2},\beta/\sqrt{2},\gamma/\sqrt{2}$.
For any given $p_{b}$ we get the capacity-power function and the average energy at the output will be $$Tr(H \mathcal{N}(\rho_{in}))= \sum_{i=\alpha,\beta,\gamma}p_{i}p_{b}|i|^{2}/2 + \sum_{i = \alpha,\beta,\gamma}p_{i}(1-p_{b})|i|^{2}.$$

The capacity-power function for this channel with three states in an ensemble for different values of noise parameter $p_{b}$ is shown in Fig.~\ref{capa_en_all_plots}(1.(a)--1.(c)). There are protocols (one such one is given in [\cite{sidhu2021unambiguous}]) to distinguish between coherent states using particular encoding and decoding schemes but all of them are bounded above by our results.
\begin{figure*}
\centering
\includegraphics[height=8cm,width=14cm]{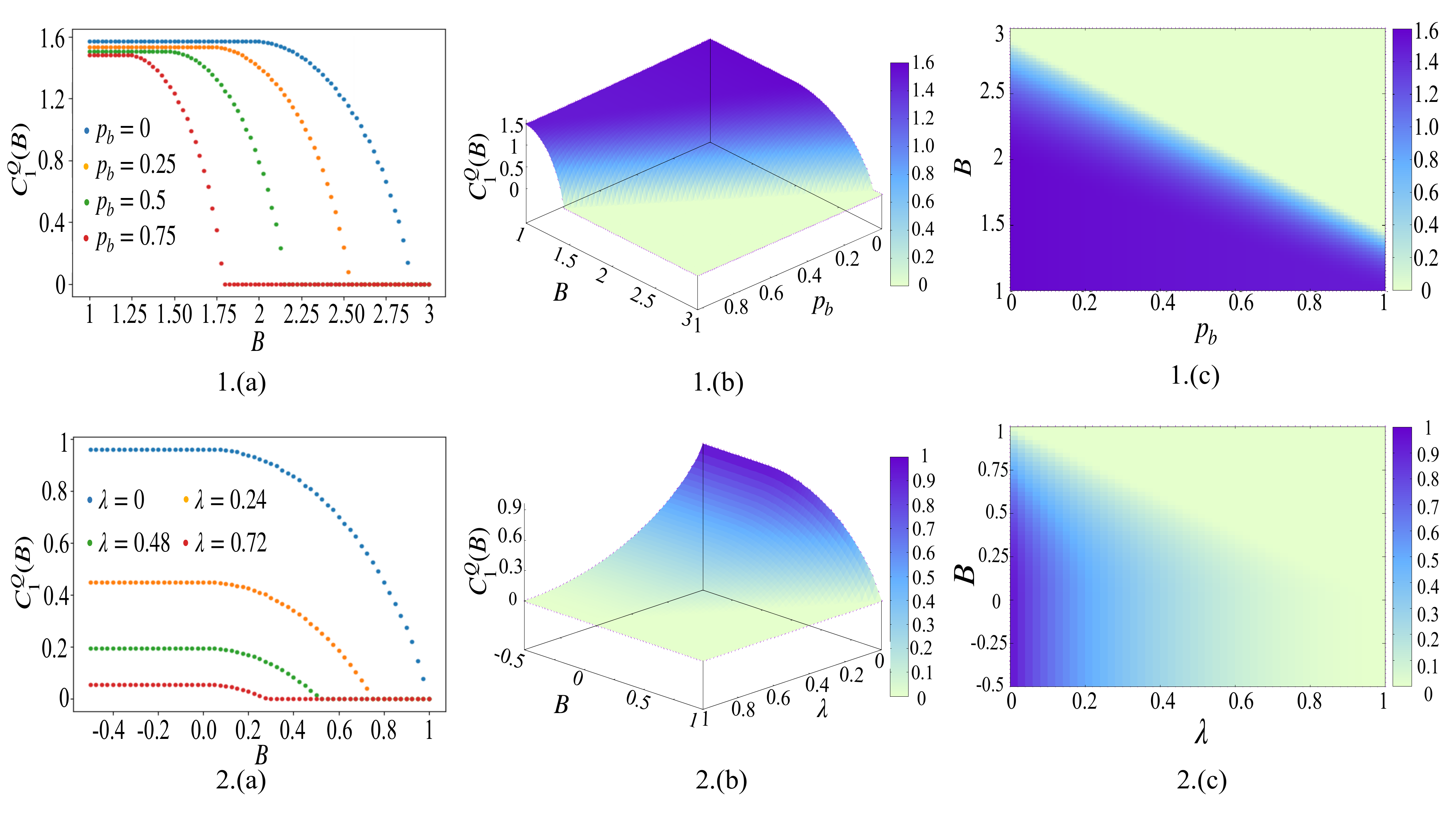}

\caption{1.(a) Capacity-power function maximised over input probabilities for $\alpha = 1,\beta = \sqrt{2}e^{2\pi i/3},\gamma = \sqrt{3}e^{4\pi i/3}$ for different values of  noise parameter $p_{b}$ using Eq.~\eqref{single capa energy}. 1.(b) Variation of capacity-power function for all values of the noise parameter $p_{b}$. 1.(c) Two-dimension projection of capacity-power function in $p_{b}-B$ plane. 2.(a) Variation of capacity-power function $C_{1}^{Q}(B)$ for the depolarizing channel maximised over the probabilities for different values of noise parameter $\lambda $. We took our signal states to be fixed at $\ket{\psi_{1}} = \ket{0}$, $\ket{\psi_{2}} = \cos(\pi/3)\ket{0} + \sin(\pi/3)\ket{1}$ and $\ket{\psi_{3}} = \cos(2\pi/3)\ket{0} + \sin(2\pi/3)\ket{1}$. 2.(b) Variation of the capacity-power function for the depolarizing channel over all noise parameters $\lambda$. 2.(c) Two-dimensional projection of capacity-power function for the depolarizing channel. All curves are for CQ channels (fixed signal states, probabilities optimised), so they are concave in $B$ (Theorem~\ref{th1}) and lower bounds on $C_{1}^{Q}(B)$ maximised over all states. For $B$ above the largest attainable output energy, $3(1-p_{b}/2)$ in 1 and $1-\lambda$ in 2, the constraint cannot be met and the value is shown as zero.
}

\label{capa_en_all_plots}
\end{figure*}

\subsubsection{Depolarizing Channel}

We calculate the capacity-power function for the quantum depolarizing channel with noise parameter $\lambda$.  The action of this channel on a state is given by
$$\mathcal{N}_{\lambda}(\rho)=(1-\lambda) \rho+\frac{\lambda}{d} \mathds{1} \label{depol_channel}$$
where $d$ is the dimension of the Hilbert space.  We require $0 \leq \lambda \leq 1+\frac{1}{d^2-1}$ to make this channel completely positive; for $\lambda\leq 1$, $\lambda$ is the probability that the state is replaced by $\mathds{1}/d$.  To calculate the capacity-power function, we encode the message to one of three pure states $\{\ket{\psi_{i}}\}$, where $\ket{\psi_{i}} = \cos(\theta_{i}/2)\ket{0} + e^{i\phi_{i}}\sin(\theta_{i}/2)\ket{1}$, on the Bloch sphere where each state is chosen with probability $\{p_{i}\}$.  So \begin{align}
\rho_{in} =& \sum_{i}p_{i}\ket{\psi_{i}}\bra{\psi_{i}}\\
\rho_{out} =& \mathcal{N}_{\lambda}(\rho_{in}) = \sum_{i}p_{i} \mathcal{N}_{\lambda}(\ket{\psi_{i}}\bra{\psi_{i}}).
\end{align}
We take the Hamiltonian to be $\sigma_{z}$, which is relevant in the presence of an external magnetic field acting on the system in the $z$ direction, so that $-1\leq B\leq 1$. Adding a constant to $H$ only shifts $B$: with the non-negative Hamiltonian $(\mathds{1}+\sigma_{z})/2$ the same curves are obtained with threshold $(1+B)/2\in[0,1]$. So from Eq.~\eqref{single capa energy},
\begin{align}
C_{1}^{Q}(B) = \underset{\substack{\{p_{i},\ket{\psi_{i}}\}: \\ Tr(\sigma_{z}\rho_{out})\geq B}}{\max}\left[\mathrm{~S}\left(\mathcal{N}_{\lambda}(\rho_{in})\right)-\sum_{i} p_{i} \mathrm{~S}\left(\mathcal{N}_{\lambda}(\ket{\psi_{i}}\bra{\psi_{i}})\right)\right].
\end{align}
The capacity-power function for the depolarizing channel is shown in Fig.~\ref{capa_en_all_plots}(2.(a)--2.(c)).

We have seen that the capacity-power function is a concave function of the lower bound associated with the constraint, and this property also makes the function additive for a particular setting of the communication protocol. Now, suppose we have $\mathcal{R}$ number of constraints, i.e.\ the output state has to satisfy $\mathcal{R}$ inequalities. Let us take the constraints as $Tr(H_{1}\mathcal{N}(\rho_{in}))\geq B_1,
 Tr(H_{2}\mathcal{N}(\rho_{in}))\geq B_2,
 Tr(H_{3}\mathcal{N}(\rho_{in}))\geq B_3, \ldots, Tr(H_{\mathcal{R}}\mathcal{N}(\rho_{in}))\geq B_{\mathcal{R}}$.
If there exists a set of states that satisfy all the constraints, then, by the same arguments as in Theorem~\ref{th1} and Corollary~\ref{coro 1}, the capacity-power function will be a jointly concave function of all the lower bounds of the constraints, and it will also be additive for product-state inputs.
\label{multiple_cons}

\section{Capacity-Power Function and Random Quantum States}
\label{sec:random_states}

We are interested in the capacity-power function
associated with random quantum states.
Consider the following scenario: The sender encodes information in a random pure state given by $\ket{\psi} = \sum_{i} \sqrt{p_{i}}e^{i\phi_{i}} \ket{i}$.
The receiver then makes projective measurements to obtain outcomes $\ket{i}$ with probability $p_i$. The density matrix after the action of the receiver is
$\rho_{in} = \sum_{i = 1}^{N}p_{i}\ket{i}\bra{i}$. Thus, from an information-theoretic point of view, we can map a randomly chosen mixed state from an ensemble $\zeta$ to a random pure state $\ket{\psi}$.
Alternatively, one can consider a fiducial state acted upon by a  random unitary or a chaotic map.   If we take the Hilbert space dimension $N$ to be large, we can incorporate more orthogonal signal states in the input ensemble.

For an ensemble with pure input states that are orthogonal rank 1 projectors $\zeta = \{p_{i},\pi_{i}\}$, the noiseless channel capacity is given by the von Neumann entropy of the input ensemble, which is also the Shannon entropy of the probabilities. Throughout this section the $\pi_i=|i\rangle\langle i|$ are taken to be the eigenprojectors of the Hamiltonian, $H|i\rangle=b_i|i\rangle$, so that the energies $b_i=Tr[H\pi_i]$ used below are the energy eigenvalues. From random matrix theory we know if we take any uniformly distributed random pure state  $\ket{\psi} = \sum_{i} \sqrt{p_{i}}e^{i\phi_{i}} \ket{i}$, then the joint distribution of the $\{p_{i}\}$ will be uniform over the $N-1$ dimensional probability space [\cite{wooters}]. To get this uniform distribution  exactly, we draw independent variables $X_i$ with density $e^{-x}$ and set $p_i = X_i/\sum_j X_j$, so that $\sum_i p_i = 1$ holds exactly; each $p_i$ then has density $(N-1)(1-p)^{N-2}$, which for large $N$ becomes \begin{equation}
	\rho(p_{i}) = N e^{-Np_{i}}.
	\label{weight}
\end{equation}
For large $N$ the normalisation can therefore be relaxed, as $\langle\sum p_{i}\rangle = 1$ and $var(\sum p_{i}) \propto N^{-1}$  for independent $p_i$ drawn from Eq.~\eqref{weight}. Treating the $p_i$ as independent, with the normalisation imposed only on average, is an asymptotic approximation valid as $N\to\infty$, and the same applies to Eqs.~\eqref{entropy_energy}--\eqref{capa_en_wooters} below. So a typical random state from such an ensemble will have an entropy [\cite{wooters,K_Zyczkowski_1990}]:
\begin{equation}
	\mathcal{H}=-N^{2} \int_0^{\infty}p\ln p \:  e^{-Np} d p=\ln N-0.422784.
	\label{typical_entropy}
\end{equation}
The constant $0.422784$ is $1 - \gamma$, where $\gamma$ is the Euler-Mascheroni constant. The exact mean entropy is $\langle\mathcal{H}\rangle=\sum_{k=2}^{N}\frac{1}{k}=\ln N-(1-\gamma)+\frac{1}{2N}+O(N^{-2})$, whose large-$N$ form is Eq.~\eqref{typical_entropy}; at finite $N$ the asymptotic expression therefore underestimates the exact mean by $1/(2N)+O(N^{-2})$. We give another way to arrive at the above expression which essentially was first given in [\cite{madhok2008}].
The variance of $\mathcal{H}$ goes to zero for large $N$ (see Fig.~\ref{variance}), akin to typicality arguments in information theory that rely on the concentration of measure. The entropy $\mathcal{H}$ for a typical random state only differs from the maximum possible entropy $\ln N$ by a constant. Hence,  for a large Hilbert space  the entropy of a randomly picked state agrees with the capacity to leading order in $\ln N$ without a maximisation process, since almost every randomly picked state has the same typical entropy.  This is the typical value of the information rate over random ensembles, not its maximum.
The capacity of a noiseless channel  itself is $\ln N$, attained by the uniform distribution; Eq.~\eqref{typical_entropy}  gives the typical entropy of random states with no energy constraint, which lies $1-\gamma$ nats below the capacity.

\begin{figure}
	\centering
	\includegraphics[scale = 0.15]{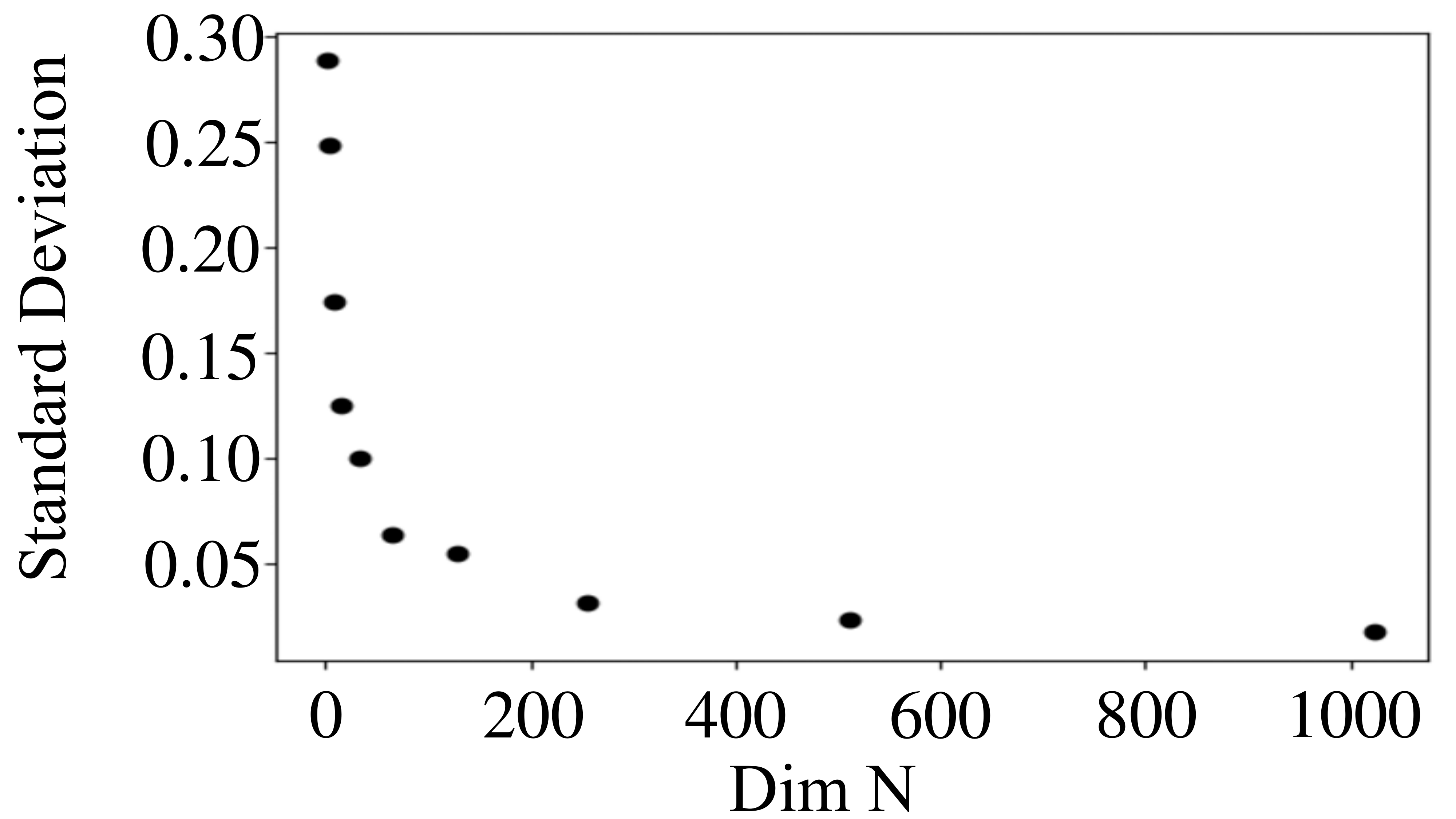}

	\caption{Standard deviation of noiseless channel capacity $\mathcal{H}$ as a function of the dimension of Hilbert space.}
	\label{variance}
\end{figure}

 In order to  include a given threshold of output energy,
 we require $Tr[H\rho] \geq B$. In other words,
 $\sum_{i}p_{i}b_{i}\geq B$ where $b_{i} = Tr[H\pi_i] $. In this case, we need to randomly pick states which are uniform, not all over the sphere but from the part consistent with the above constraint. As the distribution of the probabilities is uniform over the $N-1$ dimensional probability sphere for uniformly distributed random pure state,  conditioning on $\sum_i p_i b_i = B$ gives the uniform distribution on this sliced space of states.  Independent variables drawn from \begin{equation}
	\rho\left(p_n\right)=\left(\nu+\mu b_n\right) \exp \left[-\left(\nu+\mu b_n\right) p_n\right]
\end{equation}  and conditioned on $\sum_n p_n = 1$ and $\sum_n p_n b_n = B$ are exactly uniform on the slice for any $\nu$ and $\mu$, because their joint density is constant there. If we also impose the conditions \begin{align}
	\sum_n \frac{1}{\nu+\mu b_n}&=1 \label{56} \\
	\sum_n \frac{b_n}{\nu+\mu b_n}&=B \label{57}
\end{align}
 both constraints hold on average, and for large $N$ the conditioning can be dropped; this gives the desired uniformity over the sliced space of probabilities [\cite{wooters}] that satisfy  $\sum_{i}p_{i}b_{i}= B$. As in the unconstrained case, the $p_n$ are treated as independent and the two constraints hold only on average, so the resulting expressions are asymptotic approximations for large $N$. This approximation is accurate while every mean population $1/(\nu+\mu b_n)$ is small; near the top of the energy spectrum one population becomes of order one and the approximation fails [\mbox{%
\cite{fresch2009typicality}}\hskip0pt%
]. The typical entropy associated with these conditions is
\begin{align}
	\mathcal{H} &=-\sum_n\left(\nu+\mu b_n\right) \int_0^{\infty}\left(p_n \ln p_n\right) e^{-\left(\nu+\mu b_n\right) p_n} d p_n \\
	&=\tilde{\mathcal{H}}-0.422784 \label{entropy_energy}
\end{align} where $\tilde{\mathcal{H}}$ is the entropy of the probability distribution defined by $P_{n} = 1/(\nu + \mu b_{n})$.

Let us denote  $B_{t}$ as the value of the energy associated with a typical state.

\begin{equation}
	B_{t}  = \langle B \rangle = \langle\sum_{n} p_{n}b_{n}\rangle = \sum \langle p_{n} \rangle b_{n} = \sum_{n} \frac{b_{n}}{N}
\end{equation} and the variance about $B_{t}$ is
 \begin{equation}
	\langle B^{2} \rangle - \langle B \rangle ^{2} =  \frac{N\sum_{n} b_{n}^{2}-\left(\sum_{n} b_{n}\right)^{2}}{N^{2}(N+1)}\rightarrow 0 \:\:\text{as} \:\:N\rightarrow \infty
\end{equation}Here we use the fact that $\langle p_{n} \rangle = 1/N$ and  $\langle p_{n}p_{m} \rangle -  \langle p_{n}\rangle \langle p_{m} \rangle = (N\delta_{mn}-1)/(N^{2}(N+1))$ for the uniform distribution on the probability simplex; the negative covariances for $m\neq n$ come from the normalisation. The variance tends to zero whenever the spectrum $\{b_n\}$ stays bounded as $N$ grows.

When the threshold output energy $B\leq B_t$, the capacity-power function is just the unconstrained capacity since the capacity-achieving distribution already satisfies the minimum energy constraint (the uniform distribution has energy exactly $B_t$). Moreover, for sufficiently large dimensions,  a typical random state reaches this capacity to leading order, as can be seen in Eq.~\eqref{typical_entropy}.

Beyond $B_{t}$, $C_{1}^{Q}(B)$ is a monotonically  decreasing function of $B$.
 For $B > B_{t}$, the  typical entropy of random states on the energy slice is given by Eq.~\eqref{entropy_energy}, where $\nu$ and $\mu$ can be determined from Eq.~\eqref{56} and Eq.~\eqref{57}.

 Therefore, we can write  an analytical expression for the  typical entropy $\mathcal{H}_{\rm typ}(B)$ of random states under the energy constraint, for a system of large dimensions, by only using the statistical properties without the computational maximisation step:
\begin{align}
	\mathcal{H}_{\rm typ}(B) =
	\begin{cases}
		\ln{N} - 0.422784 & 0 \leq B\leq B_{t}  \\
		- \sum_{n}\frac{1}{\nu + \mu b_{n}}\ln\left(\frac{1}{\nu + \mu b_{n}}\right) - 0.422784 & \forall B> B_{t}
	\end{cases}  \label{capa_en_wooters}
\end{align}where $\nu$ and $\mu$ are from Eq.~\eqref{56}, Eq.~\eqref{57}. Since a typical value cannot exceed the maximum, $\mathcal{H}_{\rm typ}(B)$ is a lower bound on the capacity-power function $C_{1}^{Q}(B)$ of the noiseless channel; for $B\leq B_t$ the capacity-power function itself is $\ln N$. The constant $0.422784$ will not affect the expression significantly for large dimensions.

 The capacity-power function of this protocol, in which the signal states $\pi_n$ are fixed and only the probabilities vary, is a concave function of $B$  by Theorem~\ref{th1}.

It is instructive to compare this typical value with the actual maximum, which can be written in closed form. For $B>B_t$, the optimal probability distribution over the fixed orthogonal signal states is the one that maximises the Shannon entropy subject to the mean energy $B$. This is the Gibbs distribution $p_n^{\star}=e^{\gamma b_n}/\sum_m e^{\gamma b_m}$, where $\gamma>0$ is determined by the condition $\sum_n p_n^{\star}b_n=B$.  Note that  $\gamma$ is positive here, since the constraint is a lower bound on the energy rather than an upper bound. Therefore, $C_1^Q(B)=H(p^{\star})=\ln\sum_n e^{\gamma b_n}-\gamma B$ for $B_t\le B<\max_n b_n$. Since the $\pi_n$ are the energy eigenstates, this is the capacity-power function maximised over all ensembles and not only over this set of signal states: for a noiseless channel $C_1^Q(B)$ is the maximum of $S(\rho)$ subject to $Tr(H\rho)\geq B$, and this maximum is attained by a state diagonal in the energy eigenbasis. For orthogonal signal states that are not energy eigenstates the same expression gives only $C_{\mathcal{S}}(B)$. The typical value in Eq.~ \eqref{capa_en_wooters} lies below this curve, since a typical value cannot exceed the maximum. For $B\le B_t$ the two differ by the constant $1-\gamma_{\rm E}$, where $\gamma_{\rm E}$ is the  Euler--Mascheroni constant. For $B>B_t$ the difference depends on $B$ but remains of order one: away from the top of the spectrum, where the approximation fails anyway, every population of $p^{\star}$ and of $P_n=1/(\nu+\mu b_n)$ lies within a bounded factor of $1/N$, so that both entropies equal $\ln N$ up to a term of order one. For large $N$ this difference is negligible compared with $\ln N$, and in this sense the typical value reaches the capacity-power function without a maximisation, although it is not equal to it.
\section{Private Capacity-Power of a Quantum Channel}

The private capacity of a quantum channel is the maximum rate at which classical information can be sent \emph{reliably} and \emph{privately}; operational definitions and coding theorems are given in prior work  [\cite{energy_constrained_private_and_quantum_capacity,Devetak2005,Devetak_private}]. The protocol is shown in Fig.~\ref{fig: Private channel}.
Along with channel capacity, private capacity has been extensively studied [\cite{wilde_book}]. It is natural to extend how this quantity behaves under
energy constraints and properties of private capacity-power functions.
As the reliability of information transmission is a highly desirable property,
one may ask the question: How does reliable transfer of information behave when the goal is to also transmit energy to the receiver as well?

\subsection{Private Capacity-Power Function of a Quantum Channel}
\begin{figure}
    \centering
    \includegraphics[scale = .35]{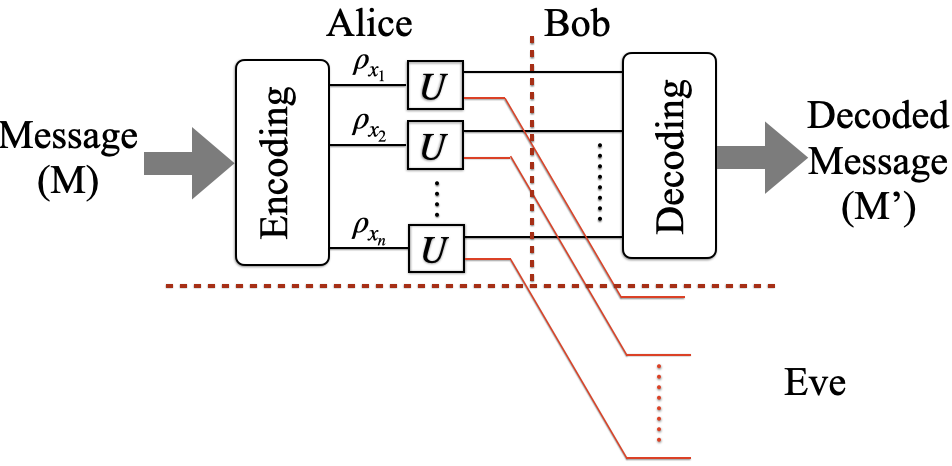}
    \caption{A typical protocol for communicating privately}
    \label{fig: Private channel}
\end{figure}

The single-use private capacity of channel $\mathcal{N}$ is defined as \begin{equation}
P_{1}^Q(\mathcal{N}) = \max _{\{p_{x}, \rho_{x}\}}\left(\chi_{A B}^{(1)}-\chi_{A E}^{(1)}\right)
\end{equation} where $\chi^{(1)}_{AB}$ is the same as $\chi(\xi^{'})$ of Eq.~\eqref{signle use capa} and $\chi^{(1)}_{AE}$ is the Holevo quantity of the output of the  complementary channel $\mathcal{N}^{c}$.
The  regularised private capacity is defined as
\begin{equation}
    P^{Q}(\mathcal{N}) = \underset{n\rightarrow \infty}{\lim} \frac{1}{n}P_{n}^{Q}(\mathcal{N}^{\otimes n}).
    \label{regulasied private capacity}
\end{equation}
Equivalently,
\begin{equation}
P^{Q}(\mathcal{N})= \underset{n\rightarrow \infty}{\lim}\: \frac{1}{n}\max _{\{p_{x}, \rho_{x}\}}\left(\chi_{A B}^{(n)}-\chi_{A E}^{(n)}\right).
\label{private capa in terms of holevo chi's}
\end{equation}
We define the private capacity-power function $P(B)$ for a quantum channel as
 \begin{equation}
P^{Q}(B)=\underset{n\rightarrow \infty}{\lim} \frac{1}{n} \left [\underset{\substack{\{p_{X^{n}},\rho_{X^{n}} \}: \\ Tr(H^{(n)} \mathcal{N}^{\otimes n}(\rho^{(n)}))\geq nB}}{\max}\left(\chi_{A B}^{(n)}-\chi_{A E}^{(n)}\right)\right]
\label{private capa energy function in terms of holevo chi's}
\end{equation}with $H^{(n)}$ and $\rho^{(n)}$ as in Eq.~\eqref{nth capa energy}.
The operational significance of this definition follows directly from previous coding theorems on private capacity.

\subsection{Properties of Private Capacity-Power Function}

For an ensemble $\{p_{i},\rho_{i}\}$, let us denote $\chi_{A B}^{(n)}-\chi_{A E}^{(n)}$ as  $\mathcal{X}^{(n)}_{P}(\{p_{i},\rho_{i}\})$.

\begin{theorem}
    For fixed signal states $\{\rho_{i}\}$ (pure or mixed), $\mathcal{X}^{(1)}_{P}(\{p_{i},\rho_{i}\})$ is a \textbf{concave} function of input probabilities for degradable channels.
\begin{equation}
	\mathcal{X}^{(1)}_{P}(\{\alpha_{1}p_{i}^{1} + \alpha_{2}p_{i}^{2},\rho_{i}\})  \geq \alpha_{1} 	\mathcal{X}^{(1)}_{P}(\{p_{i}^{1},\rho_{i}\}) + \alpha_{2} 	\mathcal{X}^{(1)}_{P}(\{p_{i}^{2},\rho_{i}\})
	\label{concavity of private chi}
\end{equation}
\label{th3}
\end{theorem}
\begin{proof}
    From the definition of the Holevo quantity in Eq.~\eqref{holevo_chi} we can write
\begin{align*}
	\mathcal{X}^{(1)}_{P}(\{\alpha_{1}p_{i}^{1} + \alpha_{2}p_{i}^{2},\rho_{i}\}) = \chi_{A B}^{(1)}-\chi_{A E}^{(1)}
\end{align*}
\begin{align}
	 &=\underbrace{S\left[\mathcal{N}\left(\sum_{i}\left(\alpha_{1}p_{i}^{1} + \alpha_{2}p_{i}^{2}\right)\rho_{i}\right)\right]}_{a} - \sum_{i}\left(\alpha_{1}p_{i}^{1} + \alpha_{2}p_{i}^{2}\right)S\left[\mathcal{N}\left(\rho_{i}\right)\right]  \notag  \\
&- \underbrace{S\left[\mathcal{N}^{c}\left(\sum_{i}\left(\alpha_{1}p_{i}^{1} + \alpha_{2}p_{i}^{2}\right)\rho_{i}\right)\right]}_{b} \mathbin{+} \sum_{i}\left(\alpha_{1}p_{i}^{1} + \alpha_{2}p_{i}^{2}\right)S\left[\mathcal{N}^{c}\left(\rho_{i}\right)\right]
\label{eq38}
\end{align}
Now it is clear that concavity will come from parts $a$ and $b$ of Eq.~\eqref{eq38} since the other two terms are linear.  So we must show
\begin{align}
 a-b &\geq \alpha_{1}\left(S\left[\mathcal{N}\left(\sum_{i}p_{i}^{1}\rho_{i}\right)\right] - S\left[\mathcal{N}^{c}\left(\sum_{i}p_{i}^{1}\rho_{i}\right)\right]\right)  \notag  \\
 &+ \alpha_{2}\left(S\left[\mathcal{N}\left(\sum_{i}p_{i}^{2}\rho_{i}\right)\right] - S\left[\mathcal{N}^{c}\left(\sum_{i}p_{i}^{2}\rho_{i}\right)\right]\right).
 \label{ineq 39}
\end{align}
From the properties of degradable channels [\cite{wilde_book}], we know a channel $\mathcal{N}$ is degradable if its  complementary channel $\mathcal{N}^{c}$ can be written as
$$\mathcal{N}^{c} \equiv \mathcal{D} \circ \mathcal{N}$$ where $\mathcal{N}^{c}$ is the channel from the system to the environment,  i.e.\ $\mathcal{N}^{c}(\rho) = Tr_{\{B\}} \:(U_{A\rightarrow BE}\rho_{A} U_{A\rightarrow BE}^{\dagger})$.

Let us write $\sigma^{1}=\mathcal{N}\left(\sum_{i}p_{i}^{1}\rho_{i}\right)$ and $\sigma^{2}=\mathcal{N}\left(\sum_{i}p_{i}^{2}\rho_{i}\right)$. So inequality \eqref{ineq 39} can be rewritten as
\begin{align}
 a-b &\geq \alpha_{1}\left(S\left[\sigma^{1}\right] - S\left[\mathcal{D}\left(\sigma^{1}\right)\right]\right) + \alpha_{2}\left(S\left[\sigma^{2}\right] - S\left[\mathcal{D}\left(\sigma^{2}\right)\right]\right)
 \label{eq40}
\end{align} where $a$ = $S\left[\alpha_{1}\sigma^{1} + \alpha_{2}\sigma^{2}\right]$ and $b$ = $S\left[\alpha_{1}\mathcal{D}\left(\sigma^{1}\right) + \alpha_{2}\mathcal{D}\left(\sigma^{2}\right)\right]$. The von Neumann entropy satisfies concavity,  i.e.\ for $\sum_{i}\lambda_{i} = 1$,
\begin{equation}S\left(\sum_{i}\lambda_{i}\rho_{i}\right)\geq\sum_{i}\lambda_{i}S\left(\rho_{i}\right).
\label{concavity of S}
\end{equation}

We can therefore write
\begin{align}
a &= S\left[\sum_{k = 1,2}\alpha_{k}\sigma^{k}\right] \geq \sum_{k = 1,2}\alpha_{k}S\left[\sigma^{k}\right] \\
b &= S\left[\sum_{k = 1,2}\alpha_{k}\mathcal{D}(\sigma^{k})\right] \geq \sum_{k = 1,2}\alpha_{k}S\left[\mathcal{D}(\sigma^{k})\right].
\label{eq42}
\end{align}
Now consider the quantity
 \begin{align}
x &= \left(S\left[\sum_{k = 1,2}\alpha_{k}\sigma^{k}\right] - \sum_{k = 1,2}\alpha_{k}S\left[\sigma^{k}\right]\right)\nonumber\\
&\quad - \left(S\left[\sum_{k = 1,2}\alpha_{k}\mathcal{D}(\sigma^{k})\right] - \sum_{k = 1,2}\alpha_{k}S\left[\mathcal{D}(\sigma^{k})\right]\right)  \\
&= \chi(\Lambda) - \chi(\mathcal{D}(\Lambda))
\end{align}where ensemble $\Lambda = \{\alpha_{k},\sigma^{k}\}$.

From the data processing inequality we can say $x\geq0$ as $\chi(\Lambda) \geq \chi(\mathcal{D}(\Lambda))$,
so
\begin{align}
a-b = S\left[\sum_{k = 1,2}\alpha_{k}\sigma^{k}\right]  - S\left[\sum_{k = 1,2}\alpha_{k}\mathcal{D}\left(\sigma^{k}\right)\right]  \notag\\
\geq \sum_{k = 1,2}\alpha_{k}S\left[\sigma^{k}\right]  - \sum_{k = 1,2}\alpha_{k}S\left[\mathcal{D}\left(\sigma^{k}\right)\right]. \label{eq45}
\end{align}
Note that $a-b$ is the coherent information $I_{c}(\rho)=S(\mathcal{N}(\rho))-S(\mathcal{N}^{c}(\rho))$ of the average input, so inequality \eqref{eq45} states that $I_{c}$ is concave for degradable channels.

Inequality \eqref{eq45} is the same as inequality \eqref{eq40}.  We had proven  inequality \eqref{eq40} and from Eq.~\eqref{eq38} it is clear that  inequality \eqref{concavity of private chi} holds.
\end{proof}
\begin{corollary}
    $P_{1}^{Q}(B)$ is a concave function of B for degradable CQ channels.
\begin{equation}
    P_{1}^{Q}(\alpha_{1}B_{1} + \alpha_{2}B_{2}) \geq \alpha_{1}P_{1}^{Q}(B_{1}) + \alpha_{2} P_{1}^{Q}(B_{2})
    \label{concavity of P(B)}.
\end{equation}
\label{cor1}
\end{corollary}
\begin{proof}
    We can show the private capacity-power function is concave in $B$ by proceeding similarly as we did for the unassisted case in Theorem \ref{th1},  using Theorem \ref{th3}.
\end{proof}

\begin{theorem}
     For a degradable channel, $P_{1}^{Q}(B)$ maximised over the probabilities and over a finite collection of sets of signal states is the pointwise maximum of finitely many concave functions of $B$; it is concave between the crossing points but not, in general, on the whole domain.
\end{theorem}
\begin{proof}
    Same argument as Theorem \ref{piece_wise_concavity}, with Corollary \ref{cor1} in place of Theorem \ref{th1}.
\end{proof}

\begin{corollary}
    For a degradable channel, $P_{1}^{Q}(B)$ maximised over both states and probabilities is a \textbf{concave} function of $B$.
    \label{cor_priv_all}
\end{corollary}
\begin{proof}
    As for $C_{1}^{Q}(B)$, an optimal ensemble with finitely many signal states exists, by Carath\'eodory's theorem, since the constraint and $\mathcal{X}_{P}^{(1)}$ depend on the ensemble only through its average state and one further average over the signal states (the reduction to pure states used for $C_{1}^{Q}$ relies on the convexity of $\chi$ and is not needed here). Let $\xi^{1}$ and $\xi^{2}$ achieve $P_{1}^{Q}(B_1)$ and $P_{1}^{Q}(B_2)$, let $\mathcal{S}$ be the union of their signal states, and let $P_{\mathcal{S}}(B)$ be the private capacity-power function for this fixed set of signal states. By Corollary \ref{cor1}, $P_{\mathcal{S}}(B)$ is concave. Since $\xi^{k}$ uses only states from $\mathcal{S}$, $P_{\mathcal{S}}(B_k)\geq P_{1}^{Q}(B_k)$, while $P_{1}^{Q}(B)\geq P_{\mathcal{S}}(B)$ for every $B$. Hence, exactly as in Corollary \ref{coro 1},
    \begin{align*}
        P_{1}^{Q}(\alpha_{1}B_{1} + \alpha_{2}B_{2}) &\geq P_{\mathcal{S}}(\alpha_{1}B_{1} + \alpha_{2}B_{2}) \geq \alpha_{1}P_{\mathcal{S}}(B_{1}) + \alpha_{2}P_{\mathcal{S}}(B_{2})\\
        &\geq \alpha_{1}P_{1}^{Q}(B_{1}) + \alpha_{2}P_{1}^{Q}(B_{2}).
    \end{align*}
\end{proof}

\begin{theorem}
    $P_{n}^{Q}(B)$ is additive over channel uses if we only use product states without any correlation at the input for any degradable CQ channel and also for the channels for which  $P_{1}^{Q}(B)$ is concave, in particular for every degradable channel when maximised over both states and probabilities (Corollary \ref{cor_priv_all})
\begin{equation}
	P_{n}^{Q}(B) = nP_{1}^{Q}(B).
\end{equation}
\label{th4}
\end{theorem}
\begin{proof}
 For an uncorrelated product ensemble $\xi_{1}\otimes\xi_{2}$ the classical-quantum states of the two outputs, and of the two environments, factorise, so, exactly as in Eq.~\eqref{decomposed_eq}, $\mathcal{X}^{(2)}_{P}(\xi_{1}\otimes\xi_{2})=\mathcal{X}^{(1)}_{P}(\xi_{1})+\mathcal{X}^{(1)}_{P}(\xi_{2})$. With $E_{k}=Tr(H\mathcal{N}(\rho_{k}))$ and $E_{1}+E_{2}\geq 2B$, concavity (Corollary \ref{cor1} or Corollary \ref{cor_priv_all}) and monotonicity give $\mathcal{X}^{(1)}_{P}(\xi_{1})+\mathcal{X}^{(1)}_{P}(\xi_{2})\leq P_{1}^{Q}(E_{1})+P_{1}^{Q}(E_{2})\leq 2P_{1}^{Q}\big(\frac{E_{1}+E_{2}}{2}\big)\leq 2P_{1}^{Q}(B)$, while $\xi^{*}\otimes\xi^{*}$, with $\xi^{*}$ optimal for $P_{1}^{Q}(B)$, gives equality. The same steps apply for any $n$, as in Theorem \ref{th2}.
\end{proof}

We see that for a degradable CQ channel and product inputs, Eq.~\eqref{private capa energy function in terms of holevo chi's} reduces to the single-letter formula:
\begin{equation}
    P^{Q}(B) =\max _{\{p_{i}\}: Tr(H\mathcal{N}(\rho))\geq B}\left(\chi_{A B}^{(1)}-\chi_{A E}^{(1)}\right).
    \label{private capa energy single letter formula}
\end{equation}
For a degradable channel the single-letter formula holds for every input, including inputs entangled across the channel uses, when the maximisation is over both states and probabilities. From Eq.~\eqref{eq38}, $\mathcal{X}^{(1)}_{P}(\{p_{x},\rho_{x}\})=I_{c}(\rho)-\sum_{x}p_{x}I_{c}(\rho_{x})$. For a degradable channel $I_{c}(\rho_{x})\geq 0$, by the data processing inequality applied to the eigen-decomposition of $\rho_{x}$ as in the proof of Theorem \ref{th3}, and $I_{c}=0$ on pure states; hence $P_{1}^{Q}(B)=\max\{I_{c}(\rho):Tr(H\mathcal{N}(\rho))\geq B\}$, attained by the eigen-decomposition of an optimal $\rho$. The channel $\mathcal{N}^{\otimes n}$ is again degradable, and the coherent information of degradable channels is subadditive, $I_{c}(\rho^{(n)};\mathcal{N}^{\otimes n})\leq\sum_{i}I_{c}(\rho_{i};\mathcal{N})$ for the marginals $\rho_{i}$ of $\rho^{(n)}$ [\mbox{%
\cite{wilde_book}}\hskip0pt%
]. Hence, for any $n$-use ensemble with $E_{i}=Tr(H\mathcal{N}(\rho_{i}))$ and $\sum_{i}E_{i}\geq nB$,
\begin{align*}
\mathcal{X}^{(n)}_{P}&\leq I_{c}(\rho^{(n)};\mathcal{N}^{\otimes n})\leq\sum_{i}I_{c}(\rho_{i};\mathcal{N})\leq\sum_{i}P_{1}^{Q}(E_{i})\\
&\leq nP_{1}^{Q}\Big(\frac{1}{n}\sum_{i}E_{i}\Big)\leq nP_{1}^{Q}(B),
\end{align*}
using Corollary \ref{cor_priv_all} and monotonicity. So $P_{n}^{Q}(B)=nP_{1}^{Q}(B)$ for every input (compare [\mbox{%
\cite{energy_constrained_private_and_quantum_capacity}}\hskip0pt%
] for an input-energy constraint).

\subsection{Examples}
\subsubsection{Private Capacity-Power Function for Amplitude Damping Channel}
\begin{figure}[h]
    \centering
    \includegraphics[scale = 0.13]{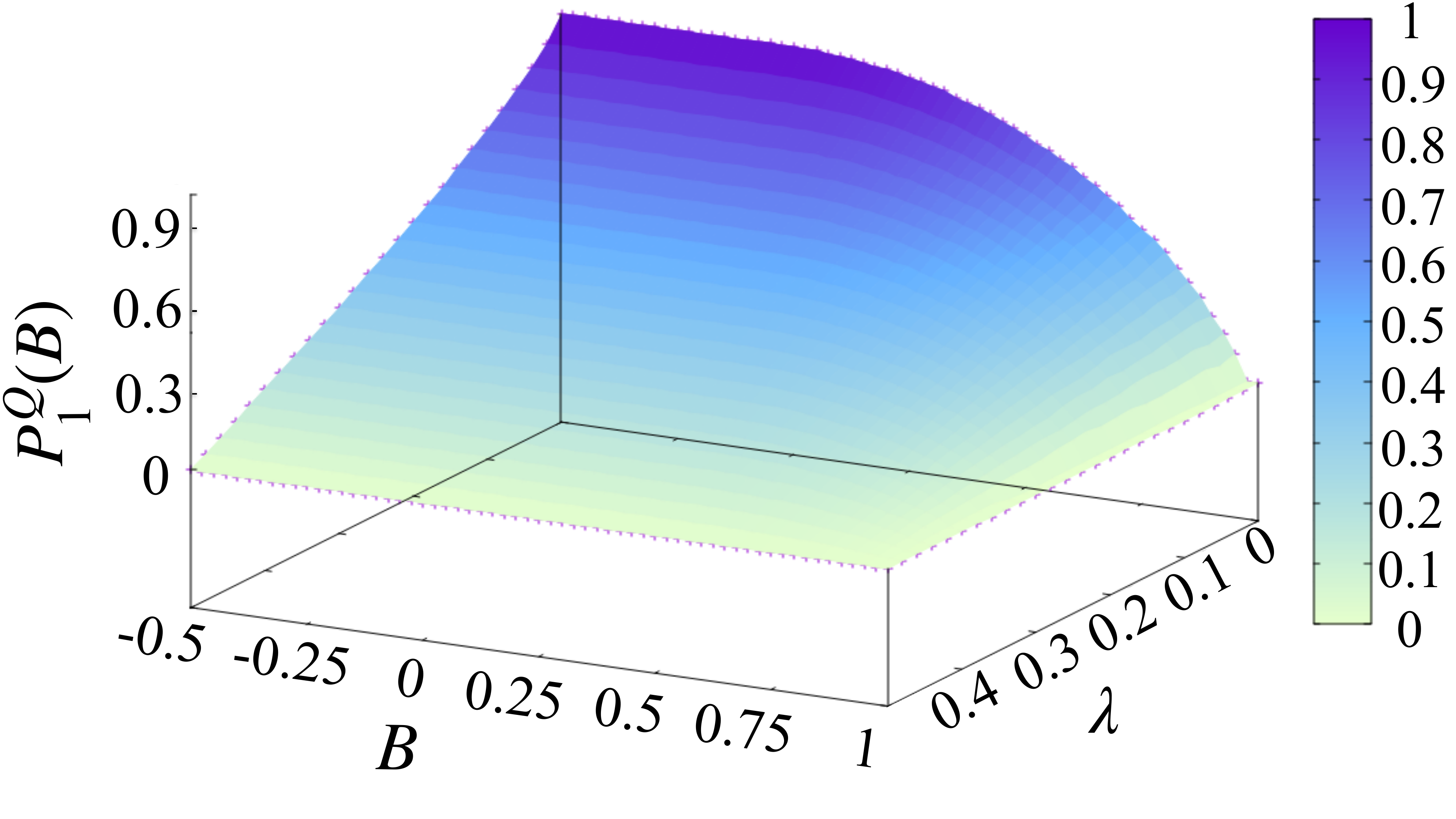}

    \caption{Variation of private channel capacity-power function $P_{1}^{Q}(B)$ for amplitude damping channel for different values of noise parameter $\lambda$, for the fixed signal states of Fig.~\ref{capa_en_all_plots} (2.(a)) (a CQ channel).}
    \label{fig:P(B)_for amp_damp}
\end{figure}
\begin{figure}
    \centering
    \includegraphics[scale = 0.13]{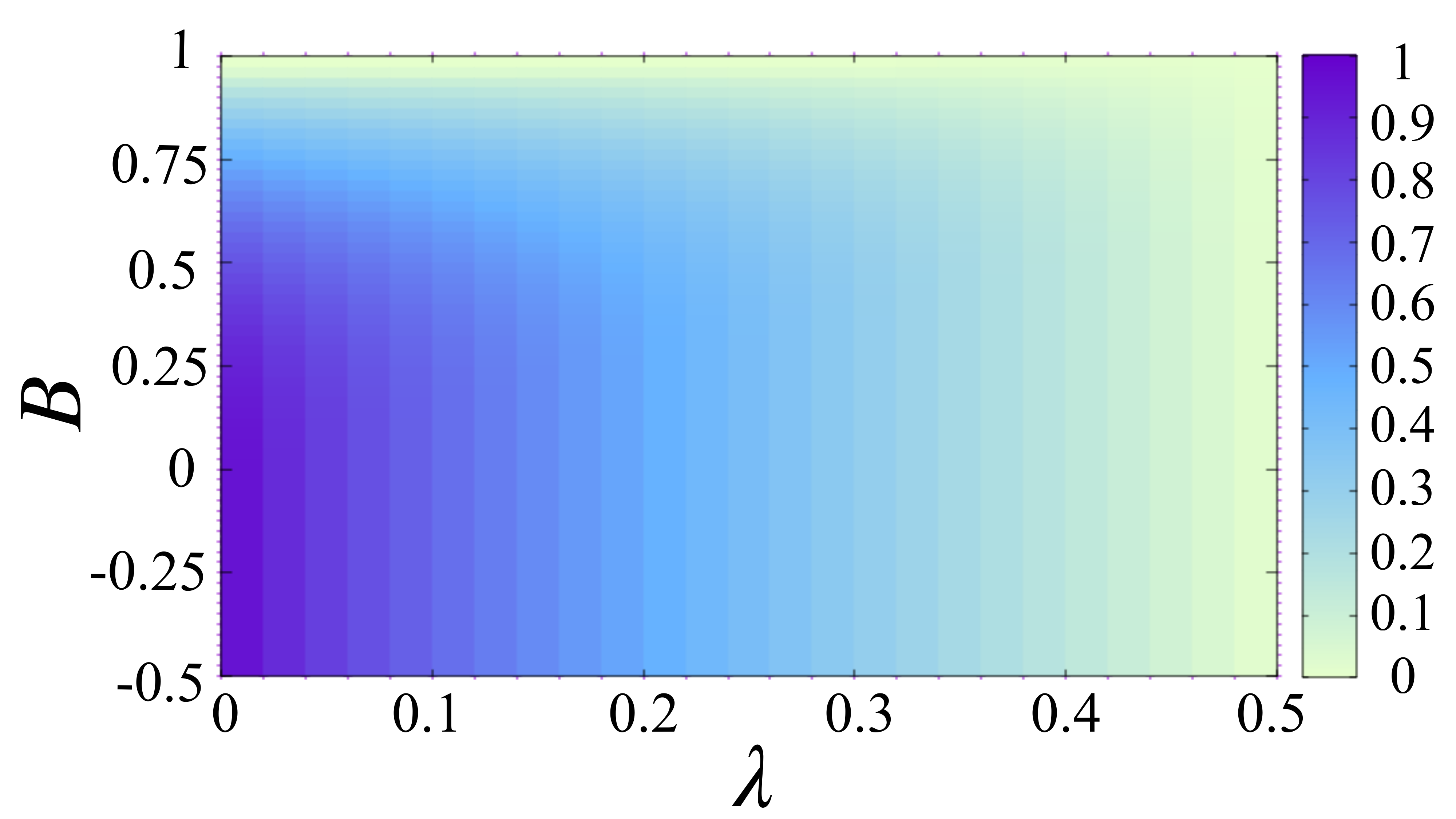}

    \caption{Projection of private channel capacity-power function $P_{1}^{Q}(B)$ for amplitude damping channel on $B$-$\lambda$ plane, for the same CQ channel as in Fig.~\ref{fig:P(B)_for amp_damp}.}
    \label{fig:P(B)_for amp_damp_map}
\end{figure}
An amplitude damping channel is denoted by its Kraus operators $K_{0} = \begin{pmatrix}
    1 & 0\\
    0 & \sqrt{1-\lambda}
\end{pmatrix}$
and $K_{1} = \begin{pmatrix}
    0 & \sqrt{\lambda} \\
    0 & 0
\end{pmatrix}. $
Amplitude damping channel is a degradable channel for $\lambda \leq 0.5$.  As in Sec.~\ref{sec:noiseless_ex} and the following examples, we use a CQ channel: the signal states are the three fixed pure states $\ket{\psi_{1}},\ket{\psi_{2}},\ket{\psi_{3}}$ of Fig.~\ref{capa_en_all_plots} (2.(a)), and we maximise over the probabilities. The density matrix of the environment is $$\rho_{out}^{e} = \begin{pmatrix}
    1-\lambda p & \sqrt{\lambda}\eta^{*} \\
    \sqrt{\lambda}\eta & \lambda p
\end{pmatrix}$$ when the input density operator is $$\rho_{in} = \begin{pmatrix}
    1-p & \eta^{*} \\
    \eta &  p
\end{pmatrix}.$$
We take the Hamiltonian to be $\sigma_{3}$ as we had done for calculating the unassisted capacity-power function for depolarizing channels. To calculate the private capacity-power function we take $\{\ket{\psi_{i}}\}$, where $\ket{\psi_{i}} = \cos(\theta_{i}/2)\ket{0} + e^{i\phi_{i}}\sin(\theta_{i}/2)\ket{1}$, on the Bloch sphere where each state is chosen with probability $\{p_{i}\}$, similar to what we did for the unassisted depolarizing channel. We  use the same three fixed pure qubit states as  for the unassisted case, with corresponding probabilities, and maximise over all such probabilities.
We plot results in Figs.~\ref{fig:P(B)_for amp_damp} and \ref{fig:P(B)_for amp_damp_map}. Clearly, the private capacity-power function is concave in $B$, as Corollary~\ref{cor1} guarantees, since the signal states are fixed and the channel is degradable for $\lambda\leq 0.5$.

\subsubsection{Private Capacity-Power Function for Depolarizing Channel}

\begin{figure}[h]
    \centering
    \includegraphics[scale = 0.13]{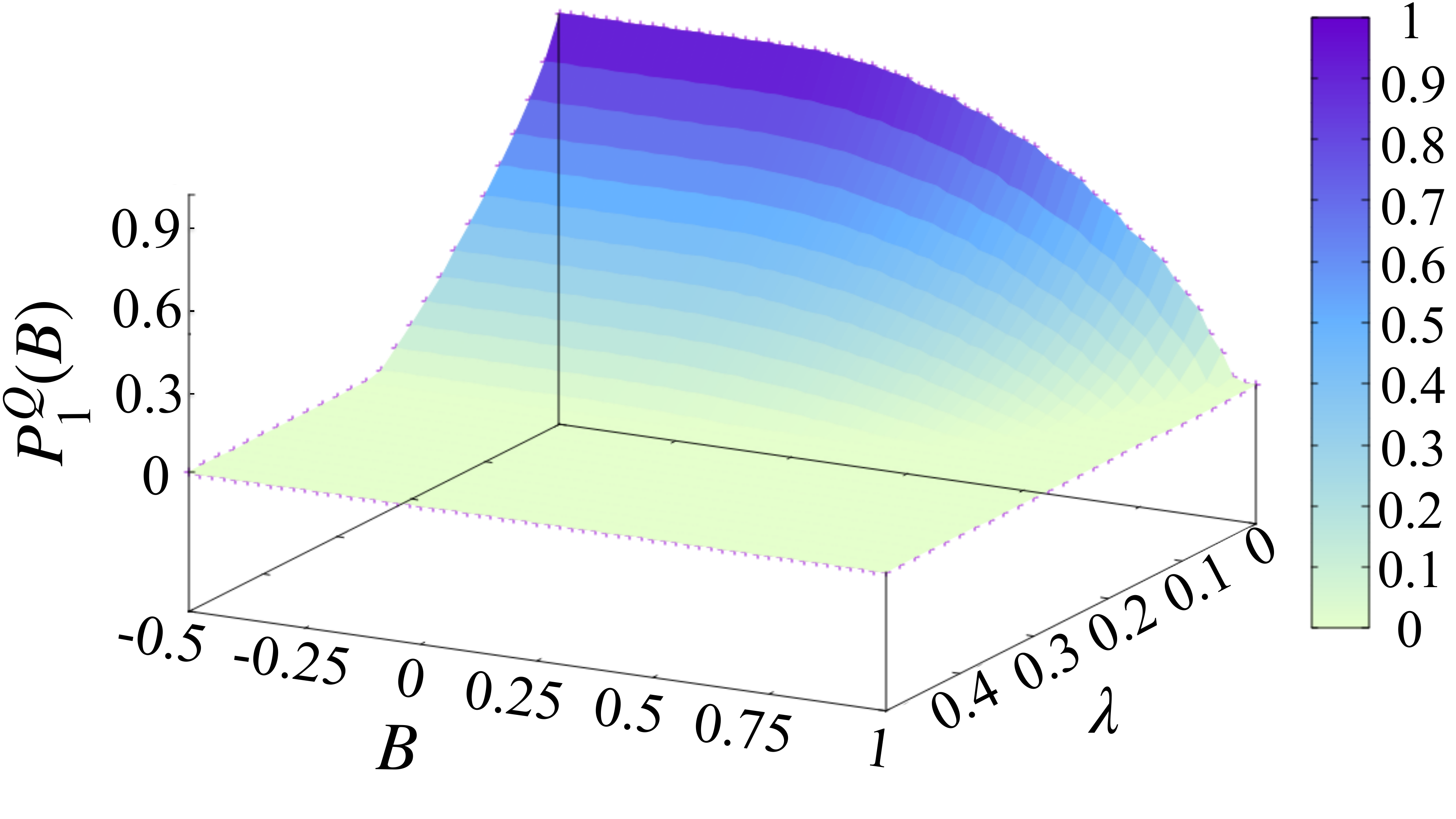}

    \caption{Variation of private channel capacity-power function $P_{1}^{Q}(B)$ for depolarizing channel with the channel noise parameter $\lambda$, for the fixed signal states of Fig.~\ref{capa_en_all_plots} (2.(a)) (a CQ channel). The channel is not degradable, so this is the one-shot private information, a lower bound. For $B>1-\lambda$ the constraint cannot be met and the value is shown as zero.}
    \label{fig:P(B)_for _depol_3d}
\end{figure}

\begin{figure}
    \centering
    \includegraphics[scale = 0.13]{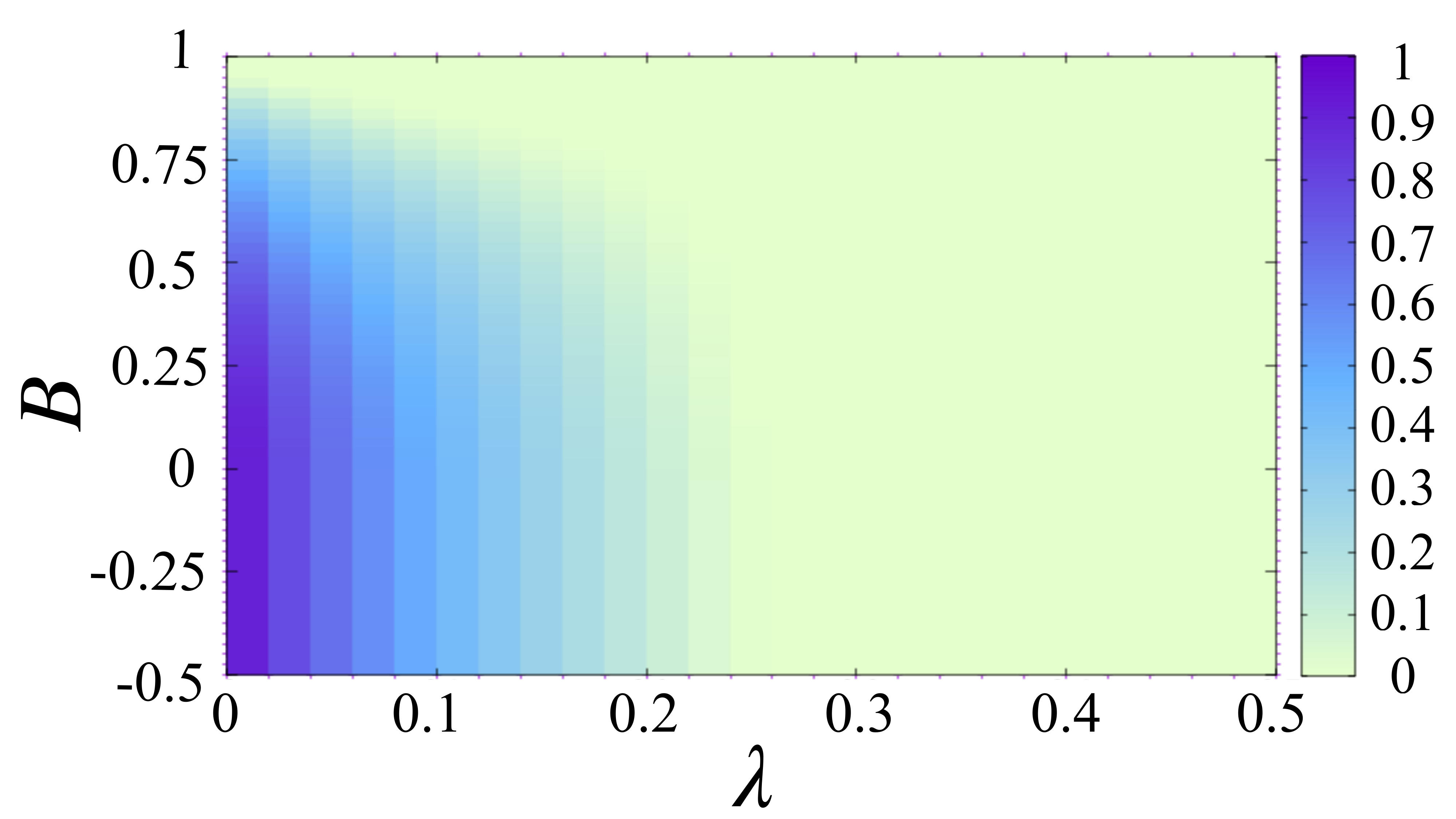}

    \caption{Projection of private channel capacity-power function $P_{1}^{Q}(B)$ for depolarizing channel on $B$-$\lambda$ plane, for the same CQ channel as in Fig.~\ref{fig:P(B)_for _depol_3d}.}
    \label{fig:P(B)_for_depol_map}
\end{figure}
A depolarizing channel with noise parameter $\lambda$ takes an input state $\rho_{in}$ to the maximally mixed state with probability $\lambda$ and keeps it unaltered with probability $1-\lambda$.
The isometric extension of this channel is given by
 \begin{align}
U_{A\rightarrow BE} &= \sqrt{1-3\lambda/4} \: \mathds{1} \otimes \ket{0} \notag \\
&+ \sqrt{\lambda / 4}\left(\sigma_{1}\otimes\ket{1} + \sigma_{2}\otimes \ket{2}+\sigma_{3}\otimes \ket{3}\right).
\end{align}To calculate the private capacity-power function of this channel, we  use the same three fixed pure qubit states as  for the unassisted case (a CQ channel), with corresponding probabilities, and maximise over all such probabilities. The results are plotted in Figs.~\ref{fig:P(B)_for _depol_3d} and \ref{fig:P(B)_for_depol_map}. The depolarizing channel is not degradable, so the concavity and additivity results above do not apply to it; these figures show its one-shot private information, which is a lower bound on the private capacity-power function.

The concavity and the additivity properties for the private capacity-power function of degradable channels will still hold if we have multiple compatible constraints similar to what we discussed for unassisted cases in Sec.~\ref{multiple_cons}.

\section{ A discussion on additivity for entanglement-breaking channels with entangled input states}

         We first show that the capacity-power function is  additive for every entanglement-breaking channel, using its concavity (Corollary \ref{coro 1}), and then give two sufficient conditions, on the channel or on the allowed input states, under which additivity follows directly.

        A channel $\mathcal{N}_{EB}^{A\rightarrow B}$ is called entanglement-breaking if it takes any state $\rho_{RA}$ of a joint system $RA$ to a separable state $\rho_{RB}$ of $RB$, i.e.  $\left(\mathds{1}_{R}\otimes \mathcal{N}_{EB}^{A\rightarrow B}\right)\rho_{RA} = \sum_{x}p_x\tau^{R}_{x}\otimes \sigma^{B}_{x}$ [\cite{wilde_book}].

    \begin{theorem}
        For any entanglement-breaking channel, the capacity-power function $C_{n}^{Q}(B)$ of Eq.~\eqref{nth capa energy}, maximised over all inputs including inputs entangled across the channel uses, is additive: $C_{n}^{Q}(B) = nC_{1}^{Q}(B)$.
        \label{theorem_eb}
    \end{theorem}
    \begin{proof}
The following inequality always holds
        \begin{equation}
            C_{n}^{Q}(B)\geq nC_{1}^{Q}(B),
        \label{trivial}
        \end{equation} since we can always use the state which achieves $C_1^{Q}(B)$ in both inputs. In order to establish additivity,
        the converse, i.e., $C_{n}^{Q}\leq nC_{1}^{Q}(B)$, should also hold.
        To prove the converse inequality (for the case $n=2$) we first consider that we use the channel twice. Two inputs to the channel are labeled $\mathcal{A}_1$ and $\mathcal{A}_2$, and the outputs are $\mathcal{B}_1$ and $\mathcal{B}_2$. $X$ denotes the random variable for the classical register. The classical information is encoded in some joint states of $\mathcal{A}_1\mathcal{A}_2$. We take an input state $\rho_{X\mathcal{A}_1\mathcal{A}_2}$ which achieves $C_2^{Q}(B)$, where
        \begin{equation}
            \rho_{X\mathcal{A}_1\mathcal{A}_2} = \sum_{x}p_{x} \ket{x}\bra{x}\otimes \rho_{x}^{\mathcal{A}_1\mathcal{A}_2}.
            \label{en_in}
        \end{equation}
        The channel acts as follows:
    \begin{equation}
        \rho_{X\mathcal{A}_1\mathcal{A}_2}\xrightarrow[\text{}]{\mathcal{N}_{EB}^{\otimes 2}}\sigma_{X\mathcal{B}_1\mathcal{B}_2} = \sum_{x}p_{x} \ket{x}\bra{x}\otimes \sum_y p_{y \mid x} \tau^{\mathcal{B}_1}_{x, y} \otimes \theta^{\mathcal{B}_2}_{x, y}.
    \end{equation}
    Here we take the decomposition given by the measure-and-prepare form of the entanglement-breaking channel [\mbox{%
\cite{wilde_book}}\hskip0pt%
],
    \begin{equation*}
    \mathcal{N}_{EB}(\rho)=\sum_{y}Tr(F_{y}\rho)\,\varphi_{y},
    \end{equation*}
    with a POVM $\{F_{y}\}$ and fixed states $\varphi_{y}$, applied first to $\mathcal{A}_1$: $y$ is the measurement outcome on $\mathcal{A}_1$, $p_{y\mid x}=Tr[(F_{y}\otimes\mathds{1})\rho_{x}^{\mathcal{A}_1\mathcal{A}_2}]$, $\tau^{\mathcal{B}_1}_{x,y}=\varphi_{y}$, and $\theta^{\mathcal{B}_2}_{x,y}=\mathcal{N}_{EB}(\rho^{\mathcal{A}_2}_{x,y})$, where $\rho^{\mathcal{A}_2}_{x,y}$ is the state of $\mathcal{A}_2$ conditioned on the outcome $y$. Every $\theta^{\mathcal{B}_2}_{x,y}$ is then an output of the channel, which is needed for inequality Eq.~\eqref{capa_4} below.
    Tracing out $X$, the output state of $\mathcal{B}_1\mathcal{B}_2$ becomes
    \begin{equation}
        \sigma_{\mathcal{B}_1\mathcal{B}_2} = \sum_{x,y} p_{x,y} \tau^{\mathcal{B}_1}_{x, y} \otimes \theta^{\mathcal{B}_2}_{x, y},
    \end{equation}
    where $p_{x,y} = p_{x}p_{y \mid x}$ and the total energy of this state, $Tr(H^{(2)}\sigma_{\mathcal{B}_1\mathcal{B}_2})$, by definition (the output achieves $C_2^{Q}(B)$) satisfies
    \begin{align}
        \sum_{x,y} p_{x,y}\left( Tr \left(H\tau^{\mathcal{B}_1}_{x, y}\right) + Tr \left(H\theta^{\mathcal{B}_2}_{x, y}\right)\right)&=Tr\left(H\sigma_{\mathcal{B}_1}\right) + Tr\left(H\sigma_{\mathcal{B}_2}\right)\nonumber \\
        &\geq 2B \label{en_cons}
    \end{align}
    where $\sigma_{\mathcal{B}_1}= \sum_{x,y} p_{x,y} \tau^{\mathcal{B}_1}_{x, y}$ and  $\sigma_{\mathcal{B}_2}= \sum_{x,y} p_{x,y} \theta^{\mathcal{B}_2}_{x, y}$.
    Let $\omega_{XY\mathcal{B}_1\mathcal{B}_2}$ be an extension to $\sigma_{X\mathcal{B}_1\mathcal{B}_2}$ where
    \begin{equation}
        \omega_{X Y \mathcal{B}_1\mathcal{B}_2} = \sum_{x, y} p_{x,y}|x\rangle\langle x| \otimes | y\rangle\langle y| \otimes\tau^{\mathcal{B}_1}_{x, y} \otimes \theta^{\mathcal{B}_2}_{x, y}.
    \end{equation}

     From the initial set up, the mutual information between $\mathcal{B}_1\mathcal{B}_2$ and $X$ gives $C_2^{Q}(B)$.
    \begin{align}
        C_{2}^{Q}(B) &= I(X:\mathcal{B}_1\mathcal{B}_2)_{\sigma_{X\mathcal{B}_1\mathcal{B}_2}} \label{capa_1}\\
        &=I(X:\mathcal{B}_1)_{\sigma_{X\mathcal{B}_1}} + I(X:\mathcal{B}_2 \mid \mathcal{B}_1)_{\sigma_{X\mathcal{B}_1\mathcal{B}_2}}\label{capa_2}
    \end{align}
    where Eq.~\eqref{capa_1} and Eq.~\eqref{capa_2} follow from the chain rule for mutual information.
    Now, focus on the second term $I(X:\mathcal{B}_2 \mid \mathcal{B}_1)_{\sigma_{X\mathcal{B}_1\mathcal{B}_2}}$.
    \begin{align}
        I(X:\mathcal{B}_2 \mid \mathcal{B}_1)_{\sigma_{X\mathcal{B}_1\mathcal{B}_2}} &=I(X : \mathcal{B}_2 \mid \mathcal{B}_1)_\omega \label{con_1}\\
        & \leq I\left(X \mathcal{B}_1 : \mathcal{B}_2\right)_\omega \label{con_2}\\
        & \leq I\left(X Y \mathcal{B}_1 : \mathcal{B}_2\right)_\omega \label{con_3}\\
        & =I\left(X Y : \mathcal{B}_2\right)_\omega+I\left(\mathcal{B}_1 : \mathcal{B}_2 \mid X Y\right)_\omega \label{con_4}\\
        & =I\left(X Y : \mathcal{B}_2\right)_\omega \label{con_5}
    \end{align}
    where $\omega$ denotes the joint state $\omega_{X Y \mathcal{B}_1\mathcal{B}_2}.$

 Equation Eq.~\eqref{con_1} follows as the reduced state of $\omega_{X Y \mathcal{B}_1\mathcal{B}_2}$ for $X\mathcal{B}_1\mathcal{B}_2$ is equal to $\sigma_{X\mathcal{B}_1\mathcal{B}_2}$. Inequality Eq.~\eqref{con_2} follows from the chain rule $I(A:C|B)=I(AB:C)-I(B:C)\leq I(AB:C)$. Next inequality Eq.~\eqref{con_3} follows from data processing inequality, $I(AB:C)\geq I(B:C)$ and Eq.~\eqref{con_4} again follows from chain rule for mutual information. The fact that the state for $\mathcal{B}_1\mathcal{B}_2$ from $\omega_{X Y \mathcal{B}_1\mathcal{B}_2}$ becomes a product state when the $X$ and $Y$ variables are given (entanglement-breaking property) gives us Eq.~\eqref{con_5}. Therefore from Eq.~\eqref{capa_2} and Eq.~\eqref{con_5} we obtain
    \begin{align}
        C_{2}^{Q}(B) &\leq I(X:\mathcal{B}_1)_{\sigma_{X\mathcal{B}_1}} + I\left(X Y : \mathcal{B}_2\right)_{\omega_{XY\mathcal{B}_2}}\\
        &\leq C_{1}^{Q}(B_1) + C_{1}^{Q}(B_2)\label{capa_4}
    \end{align}
    where we take $Tr\left(H\sigma_{\mathcal{B}_1}\right)=B_1$ and $Tr\left(H\sigma_{\mathcal{B}_2}\right)=B_2$. Inequality Eq.~\eqref{capa_4} follows from the fact that $\omega_{XY\mathcal{B}_2}$ is a particular state of the same form as $\sigma_{X\mathcal{B}_2}$ where the random variable for the classical register is changed to $XY$ from $X$, namely the output of the single-use ensemble $\{p_{x,y},\rho^{\mathcal{A}_2}_{x,y}\}$ with average output $\sigma_{\mathcal{B}_2}$.

    Since $B_1+B_2\geq 2B$ by Eq.~\eqref{en_cons}, the concavity of the capacity-power function (Corollary \ref{coro 1}) and its monotonicity give $C_{1}^{Q}(B_1) + C_{1}^{Q}(B_2)\leq 2C_{1}^{Q}\big(\frac{B_1+B_2}{2}\big)\leq 2C_{1}^{Q}(B)$. Together with Eq.~\eqref{trivial}, the capacity-power function is therefore additive for every entanglement-breaking channel; the argument extends to $n$ uses by induction.
    \end{proof}

    One can also arrive at additivity for entanglement-breaking channels, without using Corollary \ref{coro 1}, if the two output marginals are equal:
    \begin{align}
        \sigma_{\mathcal{B}_1} = \sigma_{\mathcal{B}_2}.
        \label{add_con}
    \end{align}This holds, for example, if the output has a decomposition with $\tau^{\mathcal{B}_1}_{x, y}= \theta^{\mathcal{B}_2}_{x, y}$ for all $\{x,y\}$. Under this condition and from Eq.~\eqref{en_cons}, we obtain $Tr\left(H\sigma_{\mathcal{B}_1}\right)=Tr\left(H\sigma_{\mathcal{B}_2}\right) \geq B$. In order to get the maximum capacity, we must have $Tr\left(H\sigma_{\mathcal{B}_1}\right)=Tr\left(H\sigma_{\mathcal{B}_2}\right) = B$ because of the monotonicity (monotonically decreasing) of capacity-power function. Therefore the inequality Eq.~\eqref{capa_4} becomes
    \begin{align}
        C_{2}^{Q}(B) &\leq C_{1}^{Q}(B_1) + C_{1}^{Q}(B_2)\\
        &= 2 C_{1}^{Q}(B_1)\label{mon_de}\\
        &\leq 2C_{1}^{Q}(B)
        \label{nontriv}
    \end{align}
where inequality Eq.~\eqref{mon_de} follows as the states are equal at two outputs and Eq.~\eqref{nontriv} follows from the monotonicity of capacity-power function. Then Eq.~\eqref{trivial} and Eq.~\eqref{nontriv} give us the additivity.

    We can achieve Eq.~\eqref{add_con} through at least two ways (Fig. \ref{additivity_entangled}). Both of them are illustrated below.
\begin{figure}
        \centering
        \includegraphics[width=0.8\linewidth]{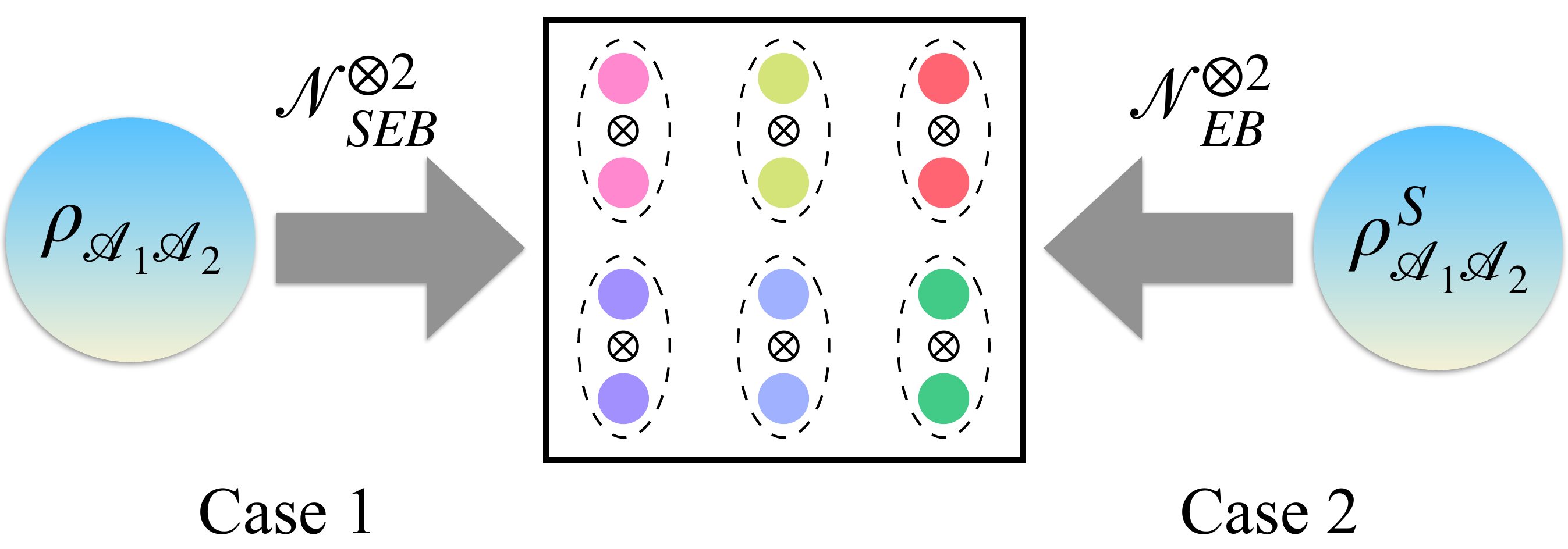}
         \caption{Capacity-power function will be additive for entanglement-breaking channels if the output ensemble (state) contains the same states across all the outputs. Here, this type of ensemble for two channel uses ($n=2$ where $n$ is number of channel use) is shown inside the box where each circle denotes a density matrix. There are  at least two different scenarios to achieve additivity. Case 1: putting a restriction on the channels such that the separable state contains the same states for each subsystem after the application of the channel. We denote these types of entanglement-breaking channels as $\mathcal{N}_{SEB}^{\otimes 2}$. Case 2: putting a restriction on the input state such that the state is invariant under relabeling of the inputs. In this case, any entanglement-breaking channel will provide additivity. We denote these types of states as $\rho_{\mathcal{A}_1\mathcal{A}_2}^S$.}
        \label{additivity_entangled}
    \end{figure}

Case 1: Capacity-power function is additive for a specific class of entanglement-breaking channels where $n$ uses of the channel produces separable states such that in each term of the convex combination of the tensor product state, the states of each subsystem are identical. That is
the channel acts as follows:$$\rho_{\mathcal{A}_1\mathcal{A}_2...\mathcal{A}_n}\xrightarrow[\text{}]{\mathcal{N}_{EB}^{\otimes n}} \sum_x p_{x} \tau^{\mathcal{B}_1} _x \otimes \tau^{\mathcal{B}_2}_x...\otimes\tau^{\mathcal{B}_n}_x.$$
\label{coro_eb}
We denote these types of entanglement-breaking channels as $\mathcal{N}_{SEB}^{\otimes 2}$.
For $n=2$, the assumption on the channel  gives $\sigma_{\mathcal{B}_1}=\sigma_{\mathcal{B}_2}$, and the additivity of the capacity-power follows from the above discussion. This can be extended for $n>2$.

As an example, consider the phase flip channel $\mathcal{N}_{pf}$, which acts on a state $\rho$ as $\mathcal{N}_{pf}(\rho) = (1-p) \rho+p Z \rho Z$ with flipping probability $p = 0.5$. This map takes a state from a given plane parallel to the $x-y$ plane in the Bloch sphere and collapses it at the center of that plane (on the $z$ axis) [\cite{nielsen2010quantum}] (see Fig. \ref{dephasing} where we denote the set $\{\rho_x\}$, $x$ is $\theta$, $\phi$ or $\psi$, as the output states corresponding to the set of input states $\{\ket{x_1},\ket{x_2}\}$).  For instance, encode information in three entangled pure states of the form $\frac{1}{\sqrt{2}}\left(\ket{\psi_1 \psi_2} + \ket{\phi_1 \phi_2}\right)$ , $\frac{1}{\sqrt{2}}\left(\ket{\psi_1 \psi_2} + \ket{\theta_1 \theta_2}\right)$, $\frac{1}{\sqrt{2}}\left(\ket{\theta_1 \theta_2} + \ket{\phi_1 \phi_2}\right)$ where the states are shown in Fig. \ref{dephasing}.
 These states are symmetric with respect to the channel $\mathcal{N}_{pf}^{\otimes 2}$ (which is also entanglement-breaking for phase flip probability 0.5), as it does not differentiate between different inputs of each signal state. For these types of channels and this type of encoding, we can also reach the output ensemble, which leads us to additivity.

Case 2: We take input signal states to be invariant under the interchange of input labels, i.e. $\rho_{x}^{\mathcal{A}_1 \mathcal{A}_2} = \rho_{x}^{\mathcal{A}_2 \mathcal{A}_1}$ in Eq.~\eqref{en_in}. We denote these types of input states as $\rho_{\mathcal{A}_1\mathcal{A}_2}^S$. In that case, regardless of the properties of the channel, the output state is invariant under the exchange of $\mathcal{B}_1$ and $\mathcal{B}_2$, so $\sigma_{\mathcal{B}_1}=\sigma_{\mathcal{B}_2}$. (The individual terms of a decomposition need not satisfy $\tau^{\mathcal{B}_1}_{x, y}= \theta^{\mathcal{B}_2}_{x, y}$.)

     Cases 1 and 2 are therefore sufficient conditions; by Theorem \ref{theorem_eb}, additivity holds for every entanglement-breaking channel. For channels that are not entanglement-breaking, additivity with entangled inputs remains open.
  \begin{figure}
      \centering
      \includegraphics[width=1\linewidth]{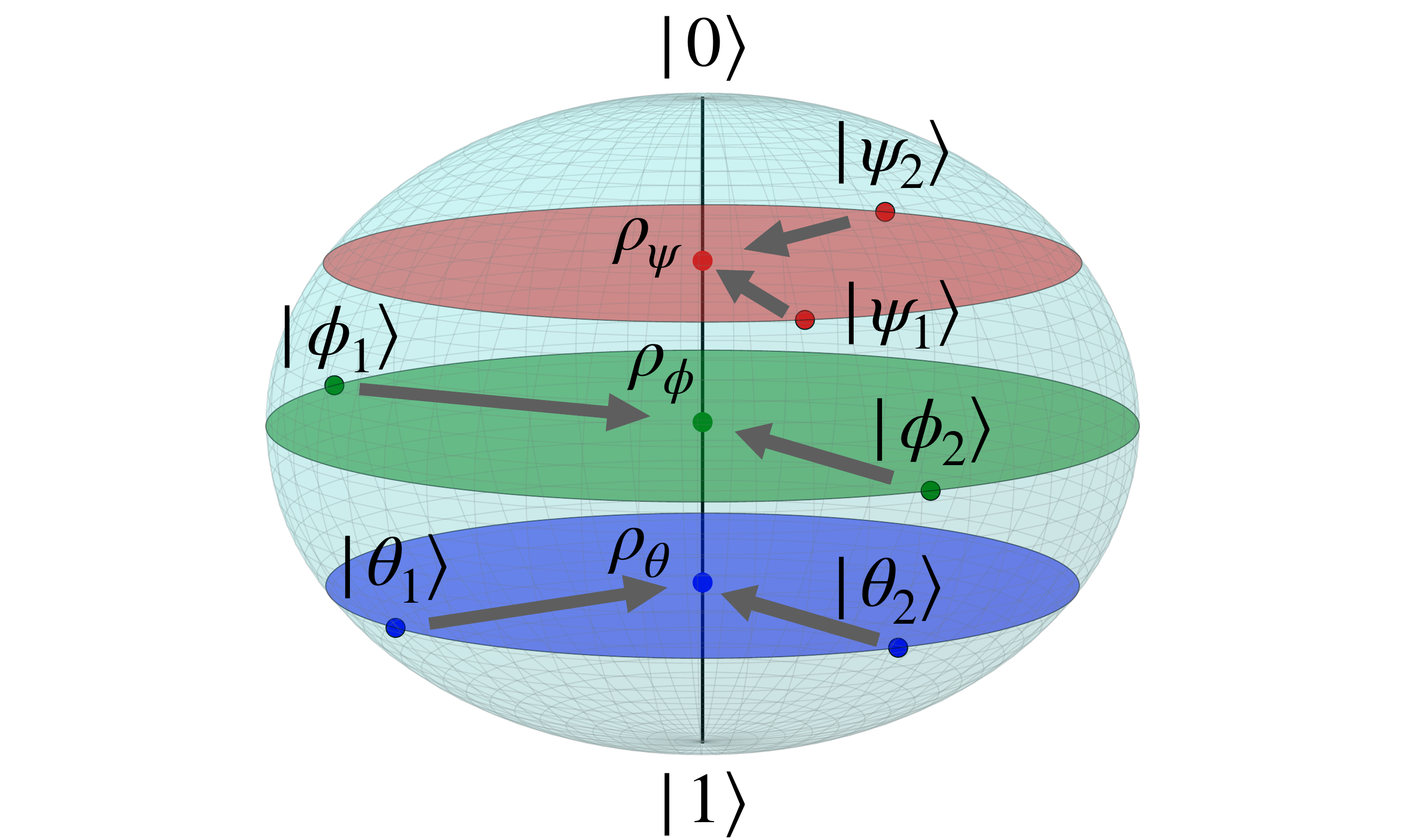}
      \caption{Action of phase flip channel with flipping probability 0.5: it takes any state from a particular plane parallel to the x-y plane and projects it to the center of that plane. Here $\{\rho_x\}$ ($x$ is $\theta$, $\phi$ or $\psi$) denotes the set of output states corresponding to the set of inputs $\{\ket{x_1},\ket{x_2}\}$.}
      \label{dephasing}
  \end{figure}

\section{Discussion and Comments}
Quantum information is the information encoded in quantum states. Quantum information, quantified suitably, captures the communication capacity one can achieve with quantum states between a sender and a receiver. In this work, we have considered the scenario where we desire simultaneous transmission of energy and information.

We establish  that the capacity-power function with a minimum output energy threshold is concave for classical-quantum channels and, when maximised over both states and probabilities, for every channel; for private communication the same holds for degradable channels. We prove additivity for product-state inputs, and for every input on entanglement-breaking channels; for degradable channels the private  capacity-power function is additive for every input. For  entangled inputs on general channels the regularisation question is not addressed here.
When the maximisation is restricted to a finite collection of fixed sets of signal states, the resulting lower bound is only piecewise concave, which explains the kinks in the numerical curves.
Additionally, we perform numerical analysis of the unassisted  and private capacity, providing quantitative results that enrich our understanding of these channels' information-carrying capabilities. These theoretical and numerical findings offer key insights into quantum channels under power delivery constraints. We give an analytical expression  for the typical entropy of random quantum states under an energy constraint. We use properties of random quantum states and the notion of typicality to  show that this typical value agrees with the noiseless capacity to leading order in $\ln N$ and is a lower bound on the noiseless capacity-power function, which is itself given in closed form by a Gibbs distribution over the energy eigenstates; the two differ by a term of order one, which is negligible compared with $\ln N$ for large $N$.

 This foundation can be built upon to study the impact of energy constraints in other aspects of quantum communication, such as entanglement generation and quantum error correction. Understanding how energy requirements affect these crucial tasks can contribute to the development of resource-aware quantum information protocols.
Further, this gives a natural extension to unidirectional bipartite communication over quantum channels under additional physical constraints.
Advancing this program will explore optimised communication in multipartite scenarios, especially with multiple physical constraints and degrees of freedom. For example, the constraint can involve not only a bound on energy but also on the expectation value of multiple Hermitian operators as well as multiple players.
Investigating such tradeoffs among energy, classical capacity, and private capacity can provide valuable insights into fundamental limits and optimisation strategies in quantum information processing.

 It is also of interest to extend Blahut-Arimoto techniques [\cite{Blahut,arimoto,effifcient_approx_channel_capa_classical,effifcient_approx_channel_capa_quantum,bla_ari_type,quant_blahut_ari,eff_bound_unknown_channel}] for quantum capacity-power functions to efficiently optimise over states. The introduction of random matrix theory into this channel capacity framework can give us insights  and help us to build more understanding of channel capacity without going to rigorous optimisation techniques. 
      
\chapter{Quantum-to-classical transition and the emergence of trajectory level Darwinism with
measurements distributed in time: a path integral approach}

\begin{center}
\textit{``Nature isn't classical, dammit, and if you want to make a simulation of nature, you'd better make it quantum mechanical.''} \\
--- Richard P. Feynman
\end{center}

\section{Introduction}

Quantum mechanics constitutes the most fundamental theoretical framework for describing physical reality and has remained experimentally inviolate across all accessible regimes. Nevertheless, the macroscopic world, ranging from planetary motion to fluid dynamics, is remarkably well described by classical mechanics, despite being composed entirely of quantum constituents. This coexistence of two profoundly different descriptions of nature raises a foundational question that lies at the heart of modern physics: how does classical behaviour emerge from an underlying quantum substrate?

One of the sharpest expressions of this problem arises in the study of chaos. Classical chaotic systems are characterised by exponential sensitivity to initial conditions, resulting in trajectories that are deterministic yet practically unpredictable. Such behaviour is encoded in positive Lyapunov exponents and manifests as rapid divergence of nearby trajectories in phase space. Quantum mechanics, by contrast, is governed by linear and unitary evolution, which preserves inner products in Hilbert space and therefore forbids exponential divergence of initially close states~[\cite{haake1991quantum,asher_peres_chaos,peres1997quantum}]. Indeed, the Liouville and Koopman formulation of classical mechanics shows that this is not merely a quantum peculiarity: it, too, preserves the overlap between two evolving probability distributions~[\cite{koopman_pnas.17.5.315,von_neuman_1932,stepping_stone_hamiltonian}]. This discrepancy is not merely technical but conceptual: while classical chaos concerns individual trajectories in phase space, both quantum dynamics and its Koopman--von Neumann classical counterpart fundamentally describe the evolution of probability amplitudes or distributions. Yet macroscopic observations reveal individual chaotic paths rather than evolving probability distributions, posing a serious challenge to reconciling quantum dynamics with classical phenomenology~[\cite{TanmoyPRL}].

The correspondence principle, which asserts that classical mechanics should emerge in the formal limit $\hbar \rightarrow 0$, is often invoked as a resolution. However, this limit is mathematically singular and physically ambiguous. It fails to provide a clear criterion for when a system should be regarded as macroscopic, and it does not explain why quantum superpositions of macroscopically distinct states---allowed by the formalism---are never observed. Unlike relativity, which redefines space and time without denying the existence of an objective reality, quantum mechanics fundamentally challenges the notion that physical observables possess definite values prior to measurement~[\cite{EPR,JSB}]. When this line of reasoning is extended to include measurement devices themselves as quantum systems, the concept of an objective classical world becomes deeply problematic~[\cite{EPR,bohr_1935,bohreinstein}]. This tension has historically motivated the introduction of a quantum--classical cut, wherein measurement acts as the interface separating quantum evolution from classical outcomes~[\cite{zurek_1991}].

It is crucial to emphasise that the quantum-to-classical transition is not synonymous with the measurement problem. Quantum mechanics is inherently statistical and predicts experimental outcomes in terms of ensembles, expectation values, and density matrices. Classical mechanics, however, describes the evolution of individual systems, yielding definite trajectories and outcomes in single experimental realisations. What we observe in practice is not an ensemble average but a particular realisation of a physical process. Consequently, explanations of classicality that rely solely on statistical averaging or ensemble interpretations remain ontologically incomplete---a limitation that applies even to single quantum systems and one-shot instances of experiments, since we routinely observe, monitor, and control individual macroscopic trajectories rather than statistical ensembles.

A natural formalism that bridges quantum mechanical coherence to actual trajectories is the Feynman path integral. In this framework, the probability of an event that can occur via several alternative histories is the absolute square of a sum of complex probability amplitudes, one contribution from each possible path. The amplitude associated with a single path is a complex number of unit magnitude whose phase is set by the classical action, measured in units of $\hbar$, accumulated along that path. The observed probability for the system to follow a trajectory through a given region of space-time therefore emerges from the interference of all possible paths through that region. In the regime where the action $S \gg \hbar$, this interference is dominated by paths in the immediate vicinity of the classical trajectory---the path of extremal action, along which the first-order variation of the action vanishes and neighbouring contributions add coherently rather than cancel. The path integral thus offers an elegant, purely dynamical explanation for why classical trajectories dominate in macroscopic systems.

This elegance, however, comes at a cost: the bare path integral formulation is silent on the role of the environment and of measurement, both of which are essential ingredients in every other proposed route to classicality, including decoherence, coarse-graining, and measurement-induced averaging~[\cite{doi:10.1142/9781786341419_0012,PhysRevLett.99.180403,TanmoyPRL,tanmoy_pra,ghose2017continuousquantumclassicaltransitionsmeasurement}]. These latter approaches have been highly successful in explaining the suppression of quantum interference and the emergence of classical probability distributions, but they typically describe classicality as a property of ensembles rather than as a feature of individual system dynamics. This raises a pressing question: what are the dominant Feynman paths once environmental interactions or the continuous measurement of the system by external probes are incorporated into the formalism, and under what measurement strength can one hope to actually observe individual classical trajectories?

In this chapter, we adopt a fundamentally different standpoint. Instead of focusing on averaged observables, we investigate the emergence of classical behaviour at the level of individual quantum trajectories. Our approach is grounded in the theory of weak measurement, introduced by Aharonov, Albert, and Vaidman~[\cite{PhysRevLett.60.1351}]. Weak measurement allows partial information to be extracted from a quantum system while inducing minimal back-action, thereby avoiding the abrupt wavefunction collapse associated with strong measurements. When implemented continuously in time, weak measurement provides a natural and physically realistic framework for monitoring quantum systems as they evolve, and offers a route to reconciling the path-integral picture of classicality with the role of measurement.

Previous works by  Bhattacharya, Habib and Jacobs demonstrated that, within a stochastic Schr\"odinger equation formalism incorporating weak continuous measurement, the wavefunction conditioned on the measurement record follows classical motion when the effects of measurement-induced localisation, dynamical wave-packet spread, and back-action noise balance one another, and that the resulting \emph{averaged} phase-space variables obey classical equations of motion~[\cite{tanmoy_pra,TanmoyPRL}].  In this description, the classical equations of motion are satisfied by the expectation values $\langle x\rangle$ and $\langle p\rangle$ of the wave packet conditioned on a single measurement record, which is read out by a single observer. The measurement record itself, its statistics along the trajectory, and the way in which it is copied into the environment do not enter the description. The central question addressed in this chapter is whether  a classical trajectory can emerge, and become objective, at the level of a single measurement record. Nature does not perform ensemble averages; what is physically observed is a single realisation of a measurement record.

Before proceeding, we clarify what is new in our approach compared to Refs.~[\mbox{%
\cite{tanmoy_pra,TanmoyPRL}}\hskip0pt%
]. In those works, the localising term of the stochastic master equation is postulated, and the resulting conditioned dynamics is studied from the point of view of a single observer. In our approach, the record functional is derived from an explicit scattering kernel, and the same kernel gives us the decoherence between distinct trajectories, the redundancy with which a single trajectory is recorded in the scattered probes, and the recoil that eventually randomises the trajectory. Equation~\eqref{central_result} assigns a probability to every possible record, and it shows that an individual record, averaged over a time window $T$, stays within about $\alpha/\sqrt{T}$ of the classical path, with larger deviations exponentially suppressed. The results of this chapter therefore refer to a single record and not to an average over records. Going beyond Refs.~[\mbox{%
\cite{tanmoy_pra,TanmoyPRL}}\hskip0pt%
], we then ask whether this single trajectory is \emph{objective}, in the sense that it is redundantly copied into independent fragments of the environment so that different observers, without communicating with each other, agree on it, and for how long this remains true. The redundancy law $R_\delta\propto t/\tau_D$ and the back-action limit $R_{\max}$ derived in Sec.~\ref{subsec:backaction} answer these questions, and they have no analogue in a description with a single observer.
To address this question, we study the emergence of classicality from underlying quantum dynamics in the presence of weak continuous measurement using the path integral formulation of quantum mechanics~[\cite{RevModPhys.20.367}], developing a path integral formulation of measurements distributed in time. Mathematically, the evolution under continuous coarse-grained measurement is described by a stochastic master equation in which probability amplitudes away from the measured outcome are suppressed by ``filtering'' the wavefunction, $\psi_m\propto\Upsilon(\tilde x-x)\psi(x)$. This coarse-graining gives rise to a stochastic measurement record,
\begin{equation}
r_{\rm meas}\sim r_{cl}+\alpha\zeta,
\label{eq:rmeas}
\end{equation}
where $\alpha$ sets the measurement imprecision---the record noise grows with $\alpha$, so small $\alpha$ corresponds to strong, fine-grained monitoring---and $\zeta$ is standard white noise. Within the path integral formalism, the finite resolution of the measurement permits interference between nearby trajectories, singling out stationary-phase paths as those whose neighbouring contributions continue to add coherently. We show that, in the limit $\hbar\to0$, paths must be perturbed so that the phase remains stationary along them; as an alternative to the wavefunction-collapse picture, this phase scrambling---enforced by quantum complementarity---combined with the limit of continuous measurement,  concentrates the measurement record  around a single classical trajectory.

Through this framework, we aim to provide a complementary understanding of the quantum-to-classical transition---one that reconciles quantum dynamics, measurement, and the appearance of classical trajectories at the level of single experimental realisations. The most significant contribution of this chapter is towards an understanding of Quantum Darwinism. 

Quantum Darwinism explains classical objectivity through the redundant spread of pointer
information into the environment, but is framed on ensembles, whereas we observe individual
trajectories. Formulating continuous measurement as a path integral with scattering probes, we
show one kernel does three things at once: it selects the classical path as the fixed point of the
phase scrambling it imposes, broadcasts that path so many observers agree on it, and disturbs it,
since every record costs a recoil. Redundancy then grows linearly in elapsed decoherence times
with all microphysics cancelling, and the recoil fixes where an objective trajectory turns
Brownian.

\section{Background}

\subsection{Continuous Measurement: Path Selection via Filtering}
\label{last_sec}
Let $\psi_0(x_0, t_0)$ denote the wavefunction of the system at an initial time $t_0$, representing the probability amplitude for finding the system at position $x$ at that time. Consider a sequence of $N$ position measurements performed at increasing times $t_1, t_2, \ldots, t_N$, where $t_0 < t_1 < t_2 < \cdots < t_N$. Each measurement probes the position of the system at its respective time.

To incorporate the finite resolution of the measuring device, we need to include a function $\Upsilon(x_p - x)$, known as the \textit{resolution amplitude}. It gives the amplitude for the device to register the value $x_p$ when the actual position of the system is $x$ at the moment of measurement. The modulus squared $|\Upsilon(x_p - x)|^2$ acts as a conditional probability distribution, and its width characterises the precision of the apparatus: only position differences larger than this width can be reliably resolved.

This filter-function approach to incorporating a measuring device into the path integral was developed independently by Mensky~[\cite{Mensky1979,Mensky1993}], in what is known as the restricted-path-integral formulation of continuous quantum measurement, and by Caves~[\cite{Caves1}]. In Mensky's construction, the measuring device weights each Feynman path by its compatibility with the recorded outcome -- exactly the role that $\Upsilon$ plays below.

We define the joint amplitude $\Psi(x_p^{(1)}, \ldots, x_p^{(N)}; x, t_N)$, representing the probability amplitude for the system to be found at position $x$ at time $t_N$, given that the measurement outcomes at earlier times are $x_p^{(1)}, \ldots, x_p^{(N)}$. This amplitude can be expressed via a Feynman path integral over all possible trajectories [\cite{Caves1}]:

 \begin{equation}
\begin{split}
\Psi(x_p^{(1)}, \ldots, x_p^{(N)}; x, t_N) ={}& \int_{t_0}^{(x, t_N)} \mathcal{D}x(t) \left[ \prod_{j=1}^{N} \Upsilon(x_p^{(j)} - x(t_j)) \right]\\
&\times \exp\left(\frac{i}{\hbar} S[x(t)]\right) \psi_0(x(t_0), t_0).
\end{split}
\label{caves_filter}
\end{equation} 

Here:
\begin{itemize}
    \item $\mathcal{D}x(t)$ denotes integration over all paths from $t_0$ to $t_N$ ending at position $x$,
    \item $S[x(t)]$ is the classical action evaluated along each path $x(t)$,
    \item $\Upsilon(\bar{x}_j - x(t_j))$ incorporates the effect of the $j$-th measurement result \footnote{We will use either $x_j$ or $x(t_j)$ to denote the position of the particle at time $t_j$, depending on whether we are considering the discrete or continuous-time formulation, respectively.},
    \item $\psi_0(x(t_0), t_0)$ is the initial wavefunction of the system.
\end{itemize}

This formulation encapsulates how repeated, finite-resolution measurements influence quantum evolution. This picture offers a clear and useful way to understand how to incorporate measurement in the framework of the path integral. It provides a powerful tool for understanding the emergence of classical-like trajectories under continuous observation. 

\subsection{Measurement-Induced Action Modification in Path Integral Formalism}

The measurement process fundamentally alters the system's dynamics by introducing phase modifications to Feynman paths. This is captured by the action modification term:
\begin{align}
\prod_{q=1}^{N} \left\{ \exp\left(\frac{i}{\hbar} \int_{t_{q-1}}^{t_{q}} \mathcal{L} \, d\tau \right) \exp\left(i k (\bar{x}_{q} - x(t_{q}))\right) \right\}
\label{mod_action}
\end{align}
where $\mathcal{L}$ is the system's Lagrangian. The first exponential gives the usual dynamical phase accumulated during the interval $[t_{q-1},t_q]$, while the second incorporates the effect of the measurement at time $t_q$.

The second exponential is a single momentum component of the resolution amplitude
$\Upsilon$ of Section~\ref{last_sec}, which is the superposition of
such factors weighted by the probe's momentum distribution; it is the superposition, not
any individual phase, that carries a finite width and acts as a filter. Working with one
component is sufficient here to exhibit the effect of measurement on the action, and the
integral is performed explicitly in the scattering model of
Section~\ref{subsec:microscopic}. The parameter $k$ characterises the measurement
strength.

Each measurement at time $t_q$ introduces a phase shift $e^{ik(\bar{x}_q - x(t_q))}$ that modifies the classical action along Feynman paths. This corresponds to an  impulsive effective potential $V_{\text{meas}} = -k\hbar (\bar{x}_q - x(t_q))\,{\delta(t-t_q)}$, acting at the instant $t_q$.
The sequence $\{\bar{x}_{q}\}_{q=1}^{N}$ constitutes an \textit{observable trajectory}, where measurement outcomes serve as noisy proxies for the true path $x(t)$. 

This approach offers several advantages over the traditional framework of quantum mechanics:

First, it provides a unified picture of dynamics by replacing the conventional paradigm of discontinuous unitary evolution followed by wavefunction collapse with a continuous modification of the path integral. This creates a smoother and more physically transparent evolution of quantum systems under observation.

Second, it naturally incorporates measurement back-action: the measurement strength parameter $k$ directly controls the magnitude of disturbance in momentum, with the relation $\Delta p \sim k\hbar$.

 Treating continuous measurement as a path integral in which plane-wave probes
scatter from the system, we derive the record functional from first principles and find that a
single scattering kernel does three things at once: it \emph{selects} the classical path, it
\emph{broadcasts} that path redundantly into the environment, and it \emph{disturbs} the path.
Decoherence, redundancy, and measurement back-action are thus three readings of one object rather
than separate mechanisms combined by hand---and it is precisely this that makes objectivity of an
individual trajectory a well-posed, calculable question.

Lastly, the trade-off between noise and resolution becomes explicit. The uncertainty relation $\Delta x \Delta p \geq \hbar/2$ manifests in this model as $\Delta x \sim k^{-1}$ for fixed momentum disturbance, making the measurement precision a tunable parameter with clear operational significance.

This framework provides a way to interpret the modified action term in Eq.~\eqref{mod_action} as system-detector coupling. For $N \to \infty$ and $\Delta t_q \to 0$, it converges to the stochastic path integral formulation of continuous quantum measurement, which serves as the theoretical bedrock for the remainder of this chapter.

\section{Path integral formulation in the presence of measurements}
\subsection{Emergence of Classicality in the Presence of Phase Scrambling of Feynman Paths}

In chapter 2, section \ref{phase_ramdom_background}, we see the emergence of the classical pattern when we average the interference term over the uniform distribution of the phase difference $\phi$ between two paths. But if we choose $\phi$ from a Gaussian distribution with finite variance, then we have a contribution from the interference term also. In Fig.~\ref{avg_interference}, we plot the variation. Here we perform averaging over a Gaussian distribution with mean $\theta=0$ and variance  $\sigma^2$, $P(\phi) \propto \exp{\left(-\frac{(\phi - \theta)^{2}}{2\sigma^{2}}\right)}$.
\begin{align}
    \langle\cos{\phi}\rangle = \frac{e^{-\frac{\sigma ^2}{2}} \left(\text{erf}\left(\frac{\pi +i \sigma ^2}{\sqrt{2} \sigma }\right)+\text{erf}\left(\frac{\pi -i \sigma ^2}{\sqrt{2} \sigma }\right)\right) \cos (\theta )}{2 \text{erf}\left(\frac{\pi }{\sqrt{2} \sigma }\right)},
\end{align}
where $\operatorname{erf}(z) = \frac{2}{\sqrt{\pi}} \int_0^z e^{-t^2} \, dt$.
\begin{figure}[h]
    \centering
    \includegraphics[scale=1]{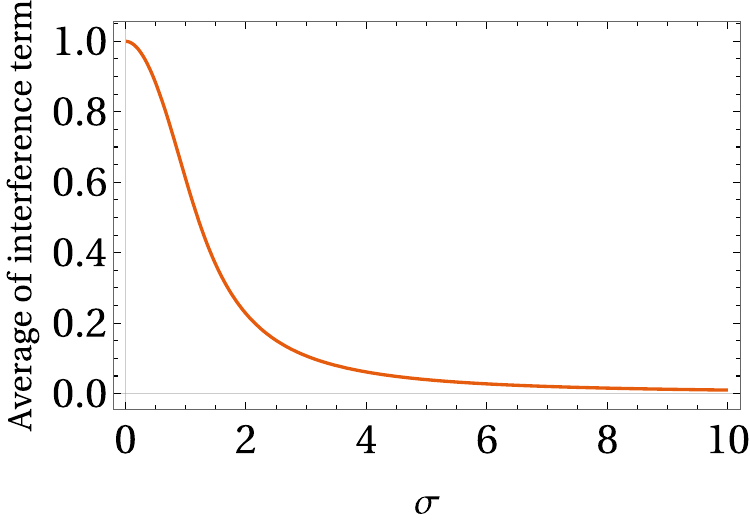}
    \caption{Averaged interference term $\langle\cos\phi\rangle$ as a function of the
phase-noise strength $\sigma$, for a relative phase $\phi$ drawn from the Gaussian
distribution $P(\phi)\propto\exp\left(-(\phi-\theta)^{2}/2\sigma^{2}\right)$ with
$\theta = 0$, normalised on $\phi\in[-\pi,\pi]$. As $\sigma\to0$ the relative phase
between the two paths is undisturbed and the interference term retains its full
value; increasing $\sigma$ randomises the phase and suppresses the average towards
zero. The limiting case of a uniformly distributed $\phi$ --- complete phase
scrambling, corresponding to exact which-path information --- gives
$\langle\cos\phi\rangle = 0$ and recovers the classical, interference-free result.
The width $\sigma$ therefore plays the role of the measurement strength.}
    \label{avg_interference}
\end{figure}

When we have exact ``which slit" information, we fully scramble the phase factor, which implies uniform distribution of $\phi$. So the variance will represent the strength of the measurement. 

Our goal is to see quantum to classical transition in the macroscopic systems in the presence of continuous measurement of some variable of the system. Our intuition is that the measurement of each path of the system will add random phase to the action corresponding to that path. In this section, we qualitatively show how and under what conditions we can still recover classicality for sufficiently macroscopic systems. 

In the path integral picture, we are taking contributions from all possible paths. The discretised version of the kernel looks like
\begin{align}
    K(x_{f},t_{f};x_{0},t_{0}) = A\sum_{\text{all paths}}e^{\frac{iS_{i}}{\hbar}}
\end{align}
The interference term will be proportional to $\sum_{i\neq j}\cos\left(\frac{S_i - S_j}{\hbar}\right)$.
 Our argument goes as follows: measuring each path or observing the system throughout the dynamics, will add an additional phase (random) to each path. That means the modified kernel will look like
\begin{align}
    K^{'}(x_{f},t_{f};x_{0},t_{0}) = A\sum_{\text{all paths}}e^{\frac{iS_{i}}{\hbar}+i\phi_i}
    \label{modi_kernel}
\end{align}
where $\{\phi_i\}$s are chosen to be random Gaussian variables with mean 0 and variance $\sigma^2$.  

\textit{Case 1:} The system is macroscopic ($S \gg \hbar $); in general, $S_i - S_j \gg \hbar$, which will make each term of Eq.~\eqref{modi_kernel} highly oscillatory, irrespective of $\phi_i$, resulting in the total summation to be contributed by only the classical paths as the first order change in action is zero. The strength of measurement doesn't matter here, in all cases the average is going to zero. Near the classical path, the kernel looks like 
\begin{align}
    K^{'}(x_{f},t_{f};x_{0},t_{0}) \propto e^{\frac{iS_{cl}}{\hbar}}\sum_{\text{near classical path}}e^{i\phi_i}
    \label{classical_kernel}
\end{align}
From Eq.~\eqref{classical_kernel}, we see that, in the macroscopic limit, we still recover classical behaviour if the fluctuations are of second order in the change in action or smaller. Otherwise the system will be fully disturbed as the exponent will become highly oscillatory even within the vicinity of the classical path, causing the summation term to vanish.

\begin{figure}[h]
     \centering
     \begin{subfigure}[b]{0.48\textwidth}
         \centering
         \includegraphics[width=\textwidth]{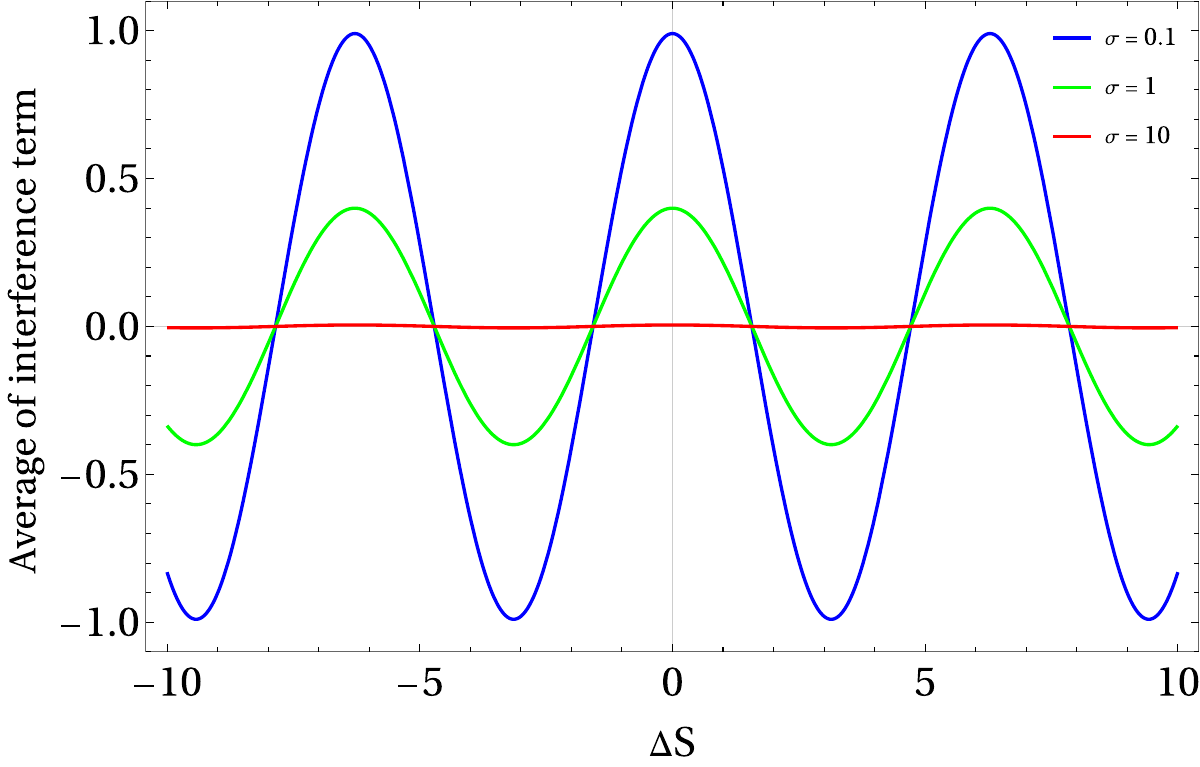}

         \caption{}
         \label{avg_multiple_strengths}
     \end{subfigure}
     \hfill
     \begin{subfigure}[b]{0.48\textwidth}
         \centering
         \includegraphics[width=\textwidth]{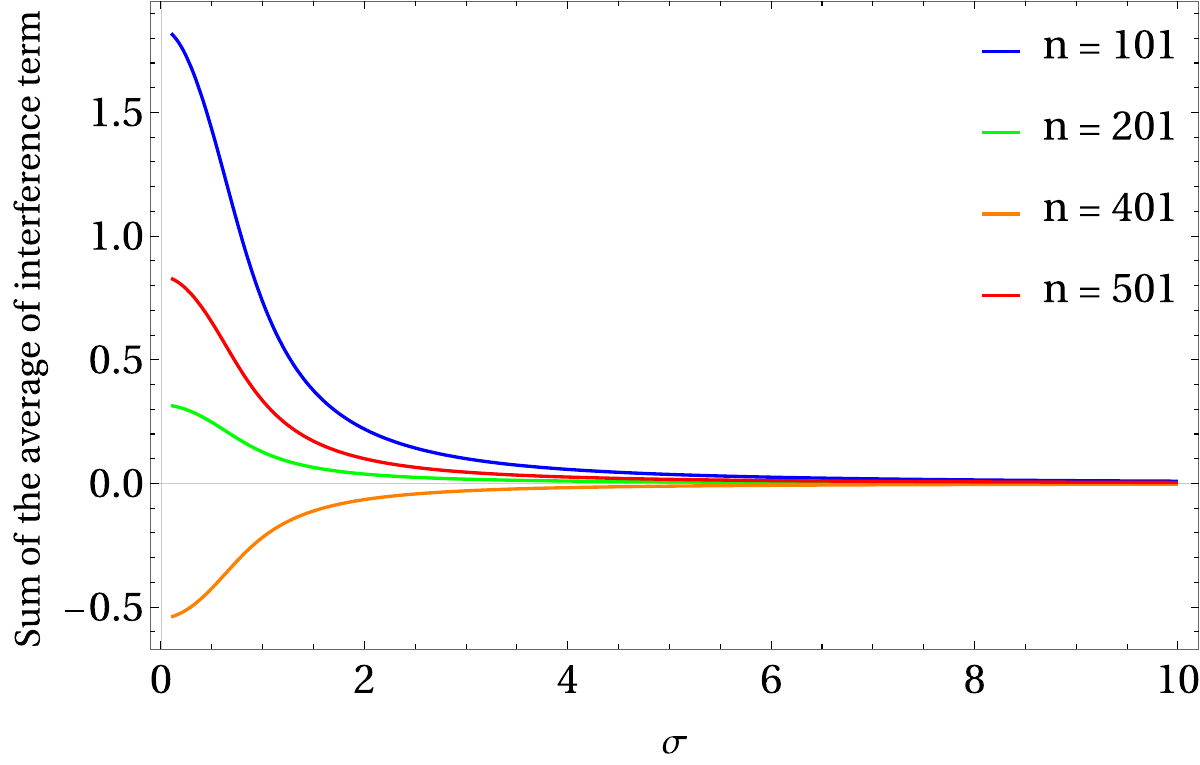}

        \caption{}
         \label{sum_avg_interf_multiple_paths}
     \end{subfigure}

        \caption{Suppression of interference by measurement-induced phase noise. Each path
carries an independent additional random phase $\phi_i$, due to measurement, drawn from a Gaussian of zero mean and
variance $\sigma^{2}$, so that this measurement induced phase difference $\Delta_{ij} = \phi_i - \phi_j$,
corresponding to $i$-th and $j$-th paths respectively, has zero mean and a variance equal to $2\sigma^{2}$.
(a) The averaged interference term for $i$-th and $j$-th path, 
$\left\langle\cos\left((S_i-S_j)/\hbar + \Delta_{ij}\right)\right\rangle$, is shown for
three values of the noise strength $\sigma$: increasing $\sigma$ damps the
oscillation amplitude, while the period is set by the action difference in the units of $\hbar$,
$ \Delta S = (S_i-S_j)/\hbar$,  alone. (b) The corresponding sum of interference terms over all
pairs of paths, plotted against $\sigma$ for different values of the number of paths.
The net interference contribution vanishes beyond
$\sigma_{cl}\sim\mathcal{O}(\pi)$ --- equivalently, an action variance
$\sigma^{S}_{cl}\sim\mathcal{O}(\hbar\pi)$ --- independently of the number of paths
summed. Past this threshold every pair of paths contributes incoherently, the
probability reduces to the classical sum of moduli, and decoherence sets in.}
        \label{fig:sum_and_avg_interference}
\end{figure}

\textit{Case 2}: In the ``quantum" regime ($S \sim \hbar $), all the oscillating terms persist, giving rise to contributions from multiple paths. Depending on the measurement strength, we can then induce a transition from quantum to classical behaviour.
From the kernel alone, however, it is not clear how this transition occurs, since we can no longer neglect any of the paths, as we did in the macroscopic limit. Let's look at the probability instead of the complex amplitude:
 \begin{align}
    |\psi(x_t , x_0)|^2 \propto |\sum_{\text{all paths}}e^{\frac{iS_{i}}{\hbar}+i\phi_i}|^2 \\
    = \lim_{n\rightarrow \infty} \sum_{i = 1}^{n} \left(1 + \sum_{j \neq i} \cos{\left(\frac{S_i - S_j}{\hbar} + \Delta_{ij}\right)}\right)
\end{align}where $\Delta_{ij} = \phi_i - \phi_j$ is the measurement induced phase difference between the $i$-th and $j$-th path. It is assumed to have a mean at 0 and variance to be $2\sigma^2$ (as $Var(\phi_{i}) = \sigma^2$ for all $i$)

In Fig. \ref{avg_multiple_strengths}, we plot the behaviour of the averaged interference term for $i$-th and $j$-th path, $\left<\cos{\left(\frac{S_i - S_j}{\hbar} + \Delta_{ij}\right)}\right>$, for three different values of the noise strength. Its effect diminishes when we increase the variance of the noise term. In Fig. \ref{sum_avg_interf_multiple_paths} we plotted the sum of such interference terms for different values of the number of paths. We can see that the interference effect goes to zero for noise strength $\sigma_{cl} \sim \mathcal{O}(\pi)$, i.e., variance about the action $\sigma_{cl}^{S} \sim \mathcal{O}(\hbar \pi)$. After this point,  paths interfere destructively causing the interference terms to cancel out leading to the emergence of decoherence.

We conclude this section by saying: \textit{For macroscopic objects, we can still get the classical trajectory to be the dominant one when the noise strength is at most of the second order change in action around the classical path, but for microscopic objects with system action comparable to $\hbar$, we cannot get a single classical trajectory; we can at most reach the decoherence limit where the probability contributions instead of the probability amplitudes from various paths add up.}

\section{Our Measurement Model: Elastic scattering with photons}
\label{sec:measurement_model}
To see the emergence of macroscopic classicality from underlying quantum dynamics, we  consider probing the system with a photon of a given momentum, measuring the outgoing photon in the position basis and recording the outcome at the meter at each time step (see Fig. \ref{graphical_abs_q2c}(c)). Consider scattering between a system with momentum $\hbar \mathbf{k}$ and a probe of momentum $\hbar \mathbf{K}_{i}$. This leads to the photon scattering off to a state with final momentum $\hbar \mathbf{K}_{f}$ and the particle losing a total momentum of $\Delta \mathbf{K} = \mathbf{K}_{f} - \mathbf{K}_{i}$. The final entangled joint state of the system and probe can be expressed as a linear combination over all final momentum $\mathbf{K}_{f}$ states, as expressed by the following:
\begin{align}
|\mathbf{k}\rangle|\mathbf{K}_{i}\rangle \rightarrow \int d\mathbf{K}_{f}\tilde{S}(\mathbf{K}_{f},\mathbf{K}_{i})|\mathbf{k}-(\mathbf{K}_{f}-\mathbf{K}_{i})\rangle |\mathbf{K}_{f}\rangle 
\label{scattereing}
\end{align}
where $\tilde{S}(\mathbf{K}_{f},\mathbf{K}_{i})$ is the \textbf{scattering amplitude}. It is given by the matrix elements of the Scattering Matrix, denoted by $\hat{\tilde{S}} = e^{-i\hat{H}_{I}t_{I}/\hbar}$ where $\hat{H}_{I}$ denotes some interaction between the probe and the system and $t_{I}$ denotes the interaction time between the two. By using the scattering amplitude formalism, we wish to abstract ourselves away from the details of the interaction Hamiltonian $\hat{H}_{I}$. If the system is initially localised at position $|\mathbf{x}\rangle$, the outgoing state is expressed as (using Eq.~\eqref{scattereing} and position space representation of momentum wave function):
\begin{align}
|\psi_{in}\rangle &=  |\mathbf{x}\rangle|\mathbf{K}_{i}\rangle \longrightarrow|\psi_{out}\rangle \propto \int d\mathbf{K}_{f}\tilde{S}(\mathbf{K}_{f},\mathbf{K}_{i})e^{-i(\mathbf{K}_{f}-\mathbf{K}_{i}) \cdot \mathbf{x}}|\mathbf{x}\rangle |\mathbf{K}_{f}\rangle  
\label{measurementin_pos_basis}\\
&= \int d\mathbf{K}_{f}\tilde{S}(\mathbf{K}_{f},\mathbf{K}_{i})e^{-i(\mathbf{K}_{f}-\mathbf{K}_{i}) \cdot \mathbf{x}}|\mathbf{x}\rangle \int d\mathbf{x}_p \ket{\mathbf{x}_p}\underbrace{\bra{\mathbf{x}_p}\mathbf{K}_{f}\rangle}_{\frac{e^{i\mathbf{K}_{f} \cdot \mathbf{x}_p}}{\sqrt{2\pi\hbar}}}  
\end{align}
So, the joint wave function of the system to be at position $\mathbf{x}$ and the meter to record an outcome $\mathbf{x}_p$ will be
\begin{align}
\psi_{tot}(\mathbf{x},\mathbf{x}_p) \propto \int d\mathbf{K}_{f}\tilde{S}(\mathbf{K}_{f},\mathbf{K}_{i})e^{-i(\mathbf{K}_{f}-\mathbf{K}_{i}) \cdot \mathbf{x}}e^{i\mathbf{K}_{f} \cdot \mathbf{x}_p}
\label{joint_wf_measurement}
\end{align}
The scattering from the probe imparts a \textbf{phase-shift} to the system, as represented by the factor $e^{-i\Delta \mathbf{K} \cdot \mathbf{x}}$. Additionally, this factor can also be understood as a momentum impulse to the system. From Eq.~\eqref{scattereing}, we see that the momentum of the system changes from some $\mathbf{k}$ to $\mathbf{k} - (\mathbf{K}_{f} -\mathbf{K}_{i})$. In the position basis wavefunction, this momentum shift is represented by multiplication with a phase factor, as in Eq.~\eqref{measurementin_pos_basis}. 

\paragraph*{Scope of the model.} In the rest of this chapter we work within the model described above, namely impulsive elastic scattering of independent probes of wavelength $\lambda$, which is taken to be much larger than the width of the system's wave packet, at time intervals $\Delta t$, with the continuum limit taken at fixed $\alpha=\lambda\sqrt{\Delta t}$. We take the illumination to be balanced, with successive probes incident from opposite directions, so that the mean momentum transfer vanishes. For probes all incident from one direction the mean recoil would be a force $\hbar K/\Delta t=2\pi\hbar/(\alpha\sqrt{\Delta t})$, with $K=2\pi/\lambda$, which diverges in the continuum limit at fixed $\alpha$. The single-probe overlap and the momentum diffusion derived below depend only on the distribution of the scattered direction and are unaffected by this choice. We do not derive a stochastic master equation from this model. In the continuum limit, the unconditional dynamics generated by this model reduces to the standard localisation master equation of collisional decoherence~[\mbox{%
\cite{Joos1985,FlemingPRA}}\hskip0pt%
], and the dynamics conditioned on the record reduces to the corresponding diffusive unravelling. Both of these are standard results, and we cite them instead of deriving them again. The recoil is treated to leading order in the momentum transfer, and the relation $D_p\tau_D\Delta x^2=\hbar^2$ obtained in Sec.~\ref{subsec:backaction} is the consistency condition between the localisation and the heating produced by the same scattering kernel.
\section{Evolution of the wavepacket under the measurement model}

\begin{figure}
    \centering
    \includegraphics[scale=0.3]{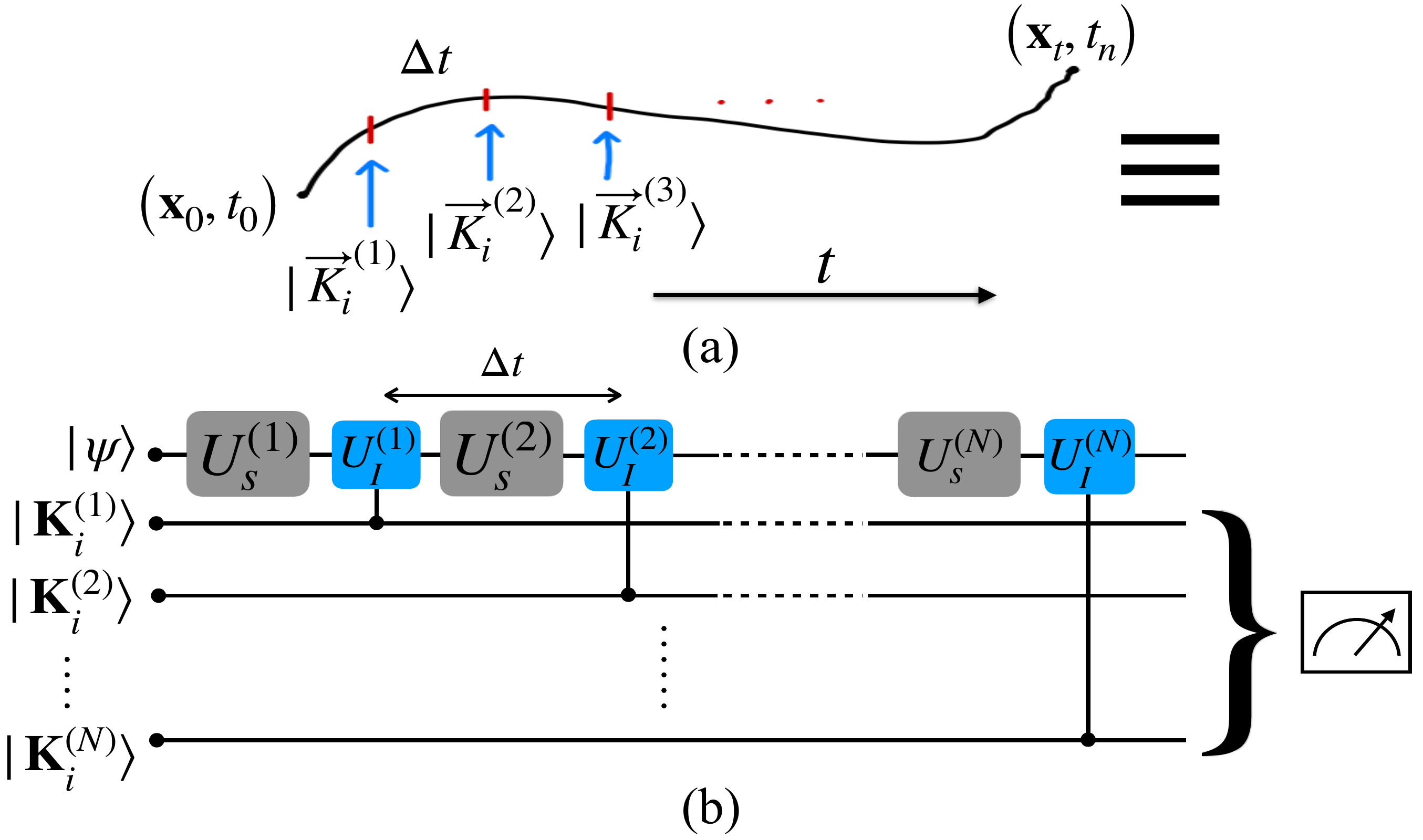}
    \caption{Protocol for measurements distributed in time as a circuit model. (a) At each time step the system is probed by a photon with a given initial momentum. Between two successive measurements the system evolves freely. Measuring the scattered photon provides information about the system. (b) Equivalent circuit representation.}
    \label{circuit_model}
\end{figure}

Feynman's path-integral formulation, discussed in Chapter 2, tells us that over a single time step ϵ, the system wave function evolves according to
\begin{align}
\psi_{s}(\mathbf{x}_{1},\epsilon) \propto \int d\mathbf{x}_{0}e^{iS[\mathbf{x}_{1},\mathbf{x}_{0}]/\hbar}\psi_{s}(\mathbf{x}_{0})
\end{align}
where $S[\mathbf{x}_{1},\mathbf{x}_{0}]$  is the action associated with propagation from $\mathbf{x}_{0}$ to $\mathbf{x}_{1}$ during the interval $\epsilon$. 

We now incorporate the measurement model introduced in the previous section. After the system interacts with the probe through scattering, the joint wave function of the system and probe becomes
\begin{align}
\psi_{tot}(\mathbf{x}_1,\epsilon;\mathbf{x}_p^{(1)}) \propto \int d\mathbf{K}_f^{(1)}\,\tilde{S}(\mathbf{K}_f^{(1)},\mathbf{K}_i)e^{-i(\mathbf{K}_f - \mathbf{K}_i)\cdot \mathbf{x_1}}e^{i\mathbf{K}_f \cdot \mathbf{x}_p^{(1)}}\int d\mathbf{x}_0\,e^{iS[\mathbf{x}_1,\mathbf{x}_0]/\hbar}\psi_s(\mathbf{x}_0)
\end{align}

We need to repeat this same procedure $N$ times to get the joint wave function at time $t$. For simplicity, we have given the evolution model and equivalent circuit model of the evolution in Fig. \ref{circuit_model}. Therefore, the final joint wave function will be
\begin{align}
\boxed{\left(\frac{1}{\sqrt{2\pi\hbar}}\right)^{N}\int_{(\mathbf{x}_{i},0)}^{(\mathbf{x}_{f},t)} \mathcal{D}\mathbf{x}(\tau)\left\{\prod_{j=1}^{N}\int d\mathbf{K}_{f}^{(j)}\tilde{S}(\mathbf{K}_{f}^{(j)},\mathbf{K}_{i}^{(j)})e^{i(\mathbf{K}_{f}^{(j)}-\mathbf{K}_{i}^{(j)}) \cdot (\mathbf{x}_{p}^{(j)}-\mathbf{x}_{j})}\right\}e^{\frac{iS[\mathbf{x}(\tau)]}{\hbar}}}
\label{joint_wave_function}
\end{align}
This is the joint wave function of the system to be at position $\mathbf{x}$ at time $t = N\epsilon$ and the probe to measure a series of outcomes \{$\mathbf{x}_p^{(j)}\}_{j=1}^{N}$. This outcome is our recorded path. 

\section{Emergence of Classicality}

\subsection{Microscopic Picture}
\label{subsec:microscopic}

In this section, we show how we can unravel the classical path from the underlying quantum description in the presence of our measurement model. We can interchange the order of the path integral and integration over the $\mathbf{K}_{f}^{(j)}$ in the expression of the joint wave function (Eq.~\eqref{joint_wave_function}). This gives us:
\begin{align}
    \left(\frac{1}{\sqrt{2\pi\hbar}}\right)^{N}\int \mathcal{D}\mathbf{x}(\tau) e^{\frac{i S[\mathbf{x}(\tau)]}{\hbar}} \prod_j \int d\mathbf{K}_{f}^{(j)} \tilde{S}(\mathbf{K}_{f}^{(j)},\mathbf{K}_{i}^{(j)}) e^{i (\mathbf{K}_{f}^{(j)}-\mathbf{K}_{i}^{(j)}) \cdot (\mathbf{x}_{p}^{(j)}-\mathbf{x}_j)}
\end{align}
While studying the behaviour, we assume that the system is sufficiently macroscopic such that the following approximations hold. 
\begin{align}
    \left(\frac{1}{\sqrt{2\pi\hbar}}\right)^{N}\prod_j \int d \mathbf{K}_f^{(j)} &\tilde{S}(\mathbf{K}_f^{(j)}, \mathbf{K}_i) e^{i \Delta \mathbf{K}^{(j)} \cdot \mathbf{x}_p^{(j)}}\int \mathcal{D} x(\tau) e^{\frac{i S[x(\tau)]}{\hbar}} \prod_j e^{-i \Delta \mathbf{K}^{(j)} \cdot \mathbf{x}_j} \label{joint_wo_approx}\\
    &\propto \prod_j \int d \mathbf{K}_f^{(j)} \tilde{S}(\mathbf{K}_f^{(j)}, \mathbf{K}_i) e^{i \Delta \mathbf{K}^{(j)} \cdot \mathbf{x}_p^{(j)}}e^{-i \Delta \mathbf{K}^{(j)} \cdot \mathbf{x}_j^{cl}}
    \label{classical_limit}
\end{align}
where we used the stationary phase approximation for multivariate functions. If we have an integral of the form \begin{align}
    I = \int d\mathbf{x}     f(\mathbf{x})e^{i\lambda g(\mathbf{x})}
\end{align} where $\mathbf{x}\in \mathcal{R}^{n}$, then using stationary phase approximation, 
\begin{align}
    I \approx f(\mathbf{x}_{0}) \frac{1}{\sqrt{\left|{\rm det}\left(\frac{\partial^{2} g}{\partial x_i \partial x_{j}}\big|_{\mathbf{x = x_0}}\right)\right|}}e^{i\lambda g(\mathbf{x}_{0}) + i\pi \sigma/4}\left(\frac{2\pi}{\lambda}\right)^{n/2},
    \label{stationary_app_multivariate}
\end{align}
where $\sigma$ denotes the \emph{signature} of the Hessian matrix $\partial^{2} g/\partial x_i \partial x_j$ evaluated at the stationary point $\mathbf{x}_0$ --- i.e., the number of positive eigenvalues minus the number of negative eigenvalues. 
In our case, the integral over paths (second half of Eq.~\eqref{joint_wo_approx}) can be written as 
 \begin{align}
    \int \mathcal{D} x(\tau) e^{\frac{i S[x(\tau)]}{\hbar}} \prod_j e^{-i \Delta \mathbf{K}^{(j)} \cdot \mathbf{x}_j} &= \lim_{N\rightarrow \infty} \left(\frac{m}{2\pi i \hbar\epsilon}\right)^{N/2}\nonumber\\ &\quad\times \int d\mathbf{x}_1 d\mathbf{x}_2 \cdots d\mathbf{x}_{n-1} e^{\frac{i S[\mathbf{x}_0,\mathbf{x}_1,\mathbf{x}_2,\dots,\mathbf{x}_n]}{\hbar}}\prod_j e^{-i \Delta \mathbf{K}^{(j)} \cdot \mathbf{x}_j}
\end{align}%

The measurement-dependent phase factors can be combined with the dynamical
phase in the path integral. We therefore write
\begin{align}
    &\int \mathcal{D}\mathbf{x}(\tau)\,
    e^{\frac{i}{\hbar}S[\mathbf{x}(\tau)]}
    \prod_j e^{-i\Delta\mathbf{K}^{(j)}\cdot\mathbf{x}_j}
    \nonumber\\
    &\qquad =
    \int \mathcal{D}\mathbf{x}(\tau)\,
    \exp\left[
        \frac{i}{\hbar}
        \left(
            S[\mathbf{x}(\tau)]
            -\hbar\sum_j
            \Delta\mathbf{K}^{(j)}\cdot\mathbf{x}_j
        \right)
    \right].
    \label{effective_action_path_integral}
\end{align}

This motivates the definition of an effective action,
\begin{align}
    S_{\mathrm{eff}}[\mathbf{x}(\tau)]
    =
    S[\mathbf{x}(\tau)]
    -
    \hbar\sum_j
    \Delta\mathbf{K}^{(j)}\cdot\mathbf{x}_j.
    \label{effective_action}
\end{align}

In the semiclassical limit, the dominant contribution to the path integral
comes from stationary paths of the effective action, satisfying
\begin{align}
    \delta S_{\mathrm{eff}} = 0.
    \label{stationary_effective_action}
\end{align}

For a discretised path,
\begin{align}
    S_{\mathrm{eff}}
    =
    S(\mathbf{x}_0,\mathbf{x}_1,\ldots,\mathbf{x}_N)
    -
    \hbar\sum_j
    \Delta\mathbf{K}^{(j)}\cdot\mathbf{x}_j,
\end{align}
and stationarity with respect to an intermediate coordinate
$\mathbf{x}_j$ gives
\begin{align}
    \frac{\partial S_{\mathrm{eff}}}{\partial \mathbf{x}_j}
    =
    \frac{\partial S}{\partial \mathbf{x}_j}
    -
    \hbar\Delta\mathbf{K}^{(j)}
    =
    0.
\end{align}
Thus, at a measurement point,
\begin{align}
    \frac{\partial S}{\partial \mathbf{x}_j}
    =
    \hbar\Delta\mathbf{K}^{(j)}.
    \label{modified_stationary_condition}
\end{align}

If $\mathbf{K}$ denotes the wave vector of the probe, then
$\hbar\Delta\mathbf{K}^{(j)}$ is the momentum transferred to the probe.
Defining
\begin{align}
    \Delta\mathbf{p}^{(j)}
    =
    \hbar\Delta\mathbf{K}^{(j)},
\end{align}
the effective action becomes
\begin{align}
    S_{\mathrm{eff}}[\mathbf{x}]
    =
    S[\mathbf{x}]
    -
    \sum_j
    \Delta\mathbf{p}^{(j)}\cdot\mathbf{x}(t_j).
\end{align}

Using
\begin{align}
    S[\mathbf{x}]
    =
    \int dt\,L(\mathbf{x},\dot{\mathbf{x}}),
\end{align}
we obtain
\begin{align}
    S_{\mathrm{eff}}[\mathbf{x}]
    =
    \int dt\,L(\mathbf{x},\dot{\mathbf{x}})
    -
    \sum_j
    \Delta\mathbf{p}^{(j)}\cdot\mathbf{x}(t_j).
\end{align}

Varying the effective action gives
\begin{align}
    \delta S_{\mathrm{eff}}
    =
    \int dt\,
    \left[
        \frac{\partial L}{\partial\mathbf{x}}
        -
        \frac{d}{dt}
        \left(
            \frac{\partial L}{\partial\dot{\mathbf{x}}}
        \right)
    \right]\cdot\delta\mathbf{x}
    -
    \sum_j
    \Delta\mathbf{p}^{(j)}
    \cdot\delta\mathbf{x}(t_j).
\end{align}

Equivalently, the equation of motion may be written as
\begin{align}
    \frac{d}{dt}
    \left(
        \frac{\partial L}{\partial\dot{\mathbf{x}}}
    \right)
    -
    \frac{\partial L}{\partial\mathbf{x}}
    =
    -\sum_j
    \Delta\mathbf{p}^{(j)}
    \delta(t-t_j).
    \label{measurement_modified_eom}
\end{align}

For a particle with
\begin{align}
    L
    =
    \frac{m}{2}\dot{\mathbf{x}}^2
    -
    V(\mathbf{x}),
\end{align}
this reduces to
\begin{align}
    m\ddot{\mathbf{x}}
    =
    -\nabla V(\mathbf{x})
    -
    \sum_j
    \Delta\mathbf{p}^{(j)}
    \delta(t-t_j).
\end{align}

Integrating across the $j$th scattering event gives
\begin{align}
    \mathbf{p}(t_j^{+})
    -
    \mathbf{p}(t_j^{-})
    =
    -\Delta\mathbf{p}^{(j)}.
    \label{momentum_kick}
\end{align}
Thus, each scattering event produces an impulsive momentum kick on the
system. The minus sign reflects momentum conservation when
$\Delta\mathbf{p}^{(j)}$ denotes the momentum gained by the probe.

In the weak-back-action regime, the momentum transfer associated with each
measurement is small compared with the characteristic momentum scale of the
macroscopic system. In this case, the stationary path of
$S_{\mathrm{eff}}$ differs only perturbatively from the stationary path of
the unmeasured action $S$. We may therefore write
\begin{align}
    \mathbf{x}_{\mathrm{eff}}^{\mathrm{cl}}
    \simeq
    \mathbf{x}_{\mathrm{cl}}.
\end{align}

Consequently,
\begin{align}
    &\int \mathcal{D}\mathbf{x}(\tau)\,
    e^{\frac{i}{\hbar}S[\mathbf{x}(\tau)]}
    \prod_j
    e^{-i\Delta\mathbf{K}^{(j)}\cdot\mathbf{x}_j}
    \nonumber\\
    &\qquad\approx
    \mathcal{A}_{\mathrm{sc}}\,
    e^{\frac{i}{\hbar}S[\mathbf{x}_{\mathrm{cl}}]}
    \prod_j
    e^{-i\Delta\mathbf{K}^{(j)}
    \cdot\mathbf{x}_j^{\mathrm{cl}}},
    \label{weak_backaction_stationary_phase}
\end{align}
where $\mathcal{A}_{\mathrm{sc}}$ denotes the semiclassical fluctuation
prefactor. Hence, up to an overall semiclassical factor, the joint wave
function becomes
\begin{align}
    \psi_{\mathrm{tot}}
    \propto
    \prod_j
    \int d\mathbf{K}_f^{(j)}\,
    \tilde{S}
    \left(
        \mathbf{K}_f^{(j)},
        \mathbf{K}_i^{(j)}
    \right)
    e^{i\Delta\mathbf{K}^{(j)}
    \cdot\mathbf{x}_p^{(j)}}
    e^{-i\Delta\mathbf{K}^{(j)}
    \cdot\mathbf{x}_j^{\mathrm{cl}}}.
    \label{classical_limit_corrected}
\end{align}

It is worth being precise about our approximations. In treating the probe phase factors $\prod_j e^{-i\Delta\mathbf{K}^{(j)}\cdot\mathbf{x}_j}$ as a slowly-varying prefactor $f(\mathbf{x})$ to be evaluated at the bare classical path $\mathbf{x}_j^{cl}$ -- the path determined by the action alone, with $\delta S = 0$ -- rather than allowing it to compete with $S/\hbar$ inside the rapidly oscillating phase, we are implicitly assuming that the probes do not shift the location of the stationary point. Strictly speaking they do: each probe contributes a term linear in the deviation $\eta(\tau) = \mathbf{x}(\tau) - \mathbf{x}_{cl}(\tau)$, and this linear term displaces the saddle point of the path integral away from $\mathbf{x}_{cl}(\tau)$ towards a \textit{recoil-driven} trajectory obeying
 \begin{equation}
    m\ddot{\mathbf{x}} + \nabla V = {-}\hbar\,\Delta\mathbf{K}(\tau),
    \label{recoil_eom}
\end{equation}i.e., the classical equation of motion sourced by the impulsive momentum kicks delivered by the probes -- the microscopic origin of the measurement back-action force referred to throughout this chapter. Evaluating the probe phase at the unperturbed $\mathbf{x}_{cl}$, as we do above, is legitimate provided the recoil displacement accumulated over the course of the measurement remains small compared with the coarse-graining length set by the wave-packet width $\sigma_{\max}$. We return to a quantitative account of this bound, and to what happens to the recorded trajectory once it is violated, in Sec.~\ref{subsec:backaction} below.

The linear term in $\eta(\tau) = \mathbf{x}(\tau) - \mathbf{x}_{cl}(\tau)$, after expanding the paths around $\mathbf{x}_{cl}$, shifts the saddle point from $\mathbf{x}_{cl}$ to a recoil-driven trajectory satisfying  $m\ddot{\mathbf{x}} + \nabla V = {-}\hbar \Delta \mathbf{K}(t)$, with the impulsive momentum transfers  $-\hbar \Delta \mathbf{K}(t)$ supplied by the probes ($\hbar\Delta\mathbf{K}$ is the momentum gained by the probe). In the derivation that follows, we work in the regime in which the accumulated recoil displacement stays below the coarse-graining length (or wave-packet width), so that the unperturbed classical trajectory remains the relevant saddle. So Eq.~\eqref{joint_wo_approx} can be written as
\begin{align}
    \left(\frac{1}{\sqrt{2\pi\hbar}}\right)^{N/2}\prod_j \int d \mathbf{K}_f^{(j)} \tilde{S}(\mathbf{K}_f^{(j)}, \mathbf{K}_i) e^{i \Delta \mathbf{K}^{(j)} \cdot \mathbf{x}_p^{(j)}}\int \mathcal{D} x(\tau) e^{\frac{i S[x(\tau)]}{\hbar}} \prod_j e^{-i \Delta \mathbf{K}^{(j)} \cdot \mathbf{x}_j}
    \nonumber
\end{align}
 \begin{align}
    \approx \lim_{N\rightarrow \infty}  &\left(\frac{m}{2\pi i \hbar\epsilon}\right)^{N/2}  \frac{e^{i S(\mathbf{x}_{cl})/\hbar + i\pi \sigma/4}}{\sqrt{\left|{\rm det}\left(\frac{\partial^{2} S}{\partial x_i \partial x_{j}}\big|_{\mathbf{x = x_{cl}}}\right)\right|}}\left(\frac{2\pi\hbar}{2\pi\hbar}\right)^{N/2}\nonumber\\
    &\quad\times\prod_j \int d \mathbf{K}_f^{(j)} \tilde{S}(\mathbf{K}_f^{(j)}, \mathbf{K}_i) e^{i \Delta \mathbf{K}^{(j)} \cdot \mathbf{x}_p^{(j)}} e^{-i \Delta \mathbf{K}^{(j)} \cdot \mathbf{x}_{j}^{cl}}\\
    &= K_{0}(\mathbf{x}_{f},t_{f};\mathbf{x}_{i},t_{0})\prod_j \int d \mathbf{K}_f^{(j)} \tilde{S}(\mathbf{K}_f^{(j)}, \mathbf{K}_i) e^{i \Delta \mathbf{K}^{(j)} \cdot \mathbf{x}_p^{(j)}} e^{-i \Delta \mathbf{K}^{(j)} \cdot \mathbf{x}_{j}^{cl}} \\
    &= K_{0}(\mathbf{x}_{f},t_{f};\mathbf{x}_{i},t_{0})\prod_j Z_{j}^{cl} \label{fin_res_1},
\end{align}where $K_{0}(\mathbf{x}_{f},t_{f};\mathbf{x}_{i},t_{0})$ is precisely the unperturbed (Van Vleck--Morette) semiclassical propagator for the system alone [\cite{Heller2018}]--- the usual amplitude for classical evolution from $\mathbf{x}_i$ at $t_0$ to $\mathbf{x}_f$ at $t_f$ in the absence of any measurement, with the probe-induced factors $Z_j^{cl}$ dressing it multiplicatively and  
\begin{equation}
    Z_{j}^{cl}=\int d \mathbf{K}_f^{(j)} \tilde{S}(\mathbf{K}_f^{(j)}, \mathbf{K}_i) e^{i \Delta \mathbf{K}^{(j)} \cdot (\mathbf{x}_p^{(j)} -\mathbf{x}_{j}^{cl})} \label{approx_phase}.
\end{equation}
Physically, $Z_j^{cl}$ is the amplitude for the $j$-th probe to report the outcome
$\mathbf{x}_p^{(j)}$ when the system is in the macroscopic limit; the classical path
$\mathbf{x}_j^{cl}$ appears inside it naturally, as the stationary point selected by the
path integral itself rather than as an assumption about how the system moves.

Our stationary phase approximation (SPA) is valid under certain conditions. Here we give these conditions and derive them explicitly, starting from
\[
\int \mathcal{D} x(\tau)\; e^{\frac{i}{\hbar}S[x(\tau)]}\;\prod_j e^{-i\Delta\mathbf K^{(j)}\cdot \mathbf x_j}.
\]

\noindent\textbf{1. Expand around the stationary path.}  
Let $x_{sp}$ be the stationary path and set $\delta x=x-x_{sp}$. Expanding the action to third order gives
\[
S[x] \simeq S[x_{sp}] + \frac{1}{2} S'' (\delta x)^2 + \frac{1}{6} S''' (\delta x)^3 + \cdots,
\]
where $S'' = \delta^2 S/\delta x^2|_{x_{sp}}$ and $S''' = \delta^3 S/\delta x^3|_{x_{sp}}$.

\noindent\textbf{2. Quantum fluctuation width.}  
Keeping only the quadratic term, the typical fluctuation width is
\[
\sigma_Q \sim \sqrt{\frac{\hbar}{|S''|}}.
\]

\noindent\textbf{3. Lower bound: probe nearly constant over fluctuations.}  
For the probe factor to be approximated by its value at $x_{sp}$,
\[
|\Delta K| \, \sigma_Q \ll 1
\quad\Longleftrightarrow\quad
\boxed{\lambda \gg 2\pi \sqrt{\frac{\hbar}{|S''|}}}.
\]

\noindent\textbf{4. Cubic terms negligible.}  
Cubic corrections must be small over the width of the region that contributes to the integral. By step~3 the probe does not resolve the quantum fluctuations, so this width is $\sigma_Q$ itself and not the probe wavelength:
\[
\left| \frac{S'''}{S''} \right| \sigma_{Q} \ll 1
\quad\Longleftrightarrow\quad
\boxed{\hbar\,|S'''|^{2} \ll |S''|^{3}}.
\]
This is a condition on the action alone; it places no upper bound on $\lambda$.

\noindent\textbf{5. SPA conditions.}  
The approximation therefore requires one condition on the probe and one on the system:
\[
\boxed{
\lambda \;\gg\; 2\pi \sqrt{\frac{\hbar}{|S''|}}\,, \qquad \hbar\,|S'''|^{2} \;\ll\; |S''|^{3}.
}
\]

\noindent\textbf{6. Interpretation.}  
- The lower bound ensures the probe phase is approximately constant across quantum fluctuations, so $f(x)$ can be evaluated at $x_{sp}$.  
- The second condition ensures cubic and higher-order terms are negligible, so the quadratic (Gaussian) SPA is valid; it is the case $n=3$ of Eq.~\eqref{bound_on_width} below.  
If either condition fails, the probe must be included in the stationary condition or cubic corrections must be retained.
Since no upper bound on $\lambda$ arises, both conditions are compatible with the continuum limit of Sec.~\ref{subsec:continuouslimit}, where $\lambda=\alpha/\sqrt{\Delta t}\to\infty$ at fixed $\alpha$.

\noindent\textbf{Physical interpretation: wave-packet width and validity.}
The SPA conditions derived above have a transparent physical meaning in terms of the wave-packet width of the quantum system around the classical trajectory. Quantum evolution can be visualised as the motion of the wave function's centroid along the classical path, while the wave function itself has a time-dependent spatial width. In the path integral picture, these quantum fluctuations are captured by the integral over deviations $\eta(\tau) = x(\tau) - x_{cl}(\tau)$ from the classical path. Since $\delta^{2}S[\eta]$ defines a quadratic form, the width of the wave-packet around the classical trajectory equals the zero-point fluctuation amplitude of a system in the corresponding quadratic potential:
\begin{equation}
    \sigma(\tau) \sim \left(\frac{\hbar}{2\sqrt{m\,|\nabla^{2}V(\mathbf{x}_{cl}(\tau))|}}\right)^{\!\frac{1}{2}}
    \label{width_wave_packet}
\end{equation}
This formula shows that the wave-packet stretches and shrinks depending on the local curvature of the potential seen along the classical path: a steep potential confines the wave-packet, while a flat potential lets it spread. For the stationary phase approximation to remain valid, higher-order corrections $\delta^{n}S[\eta]$ for $n\geq 3$ must be negligible. Since $\delta^{n}S \propto \nabla^{n}V(\mathbf{x}_{cl})$, the requirement is that the potential be sufficiently smooth over the wave-packet width:
\begin{align}
    \frac{|\nabla^{n} V(\mathbf{x}_{cl}(\tau))|\,\sigma^{n}(\tau)}{|\nabla^{2} V(\mathbf{x}_{cl}(\tau))|\,\sigma^{2}(\tau)}
    =
    \frac{|\nabla^{n}V(\mathbf{x}_{cl}(\tau))|}{|\nabla^{2}V(\mathbf{x}_{cl}(\tau))|}
    \cdot
    \left(\frac{\hbar}{\sqrt{m\,|\nabla^{2}V(\mathbf{x}_{cl}(\tau))|}}\right)^{\!\frac{n}{2}-1}
    \ll 1
    \label{bound_on_width}
\end{align}
for $n\geq 3$. For quadratic potentials $\nabla^{3}V = 0$ and this condition is satisfied at all times regardless of $\hbar$. In the general case, the system remains well-localised around the classical trajectory provided the potential does not vary appreciably over the wave-packet width. Connecting this to the measurement model: the probe wavelength must satisfy $\lambda \gg \sigma_{\max}$ so that the probes are insensitive to quantum fluctuations of the wave-packet around the classical path, allowing localised trajectory information to be extracted without large back-action. This requirement is precisely the lower bound on $\lambda$ in the SPA conditions, now given a concrete physical meaning — the probe wavelength must exceed the maximum wave-packet width so that the measurement averages over quantum fluctuations rather than resolving them individually.

Two remarks on Eq.~~\eqref{width_wave_packet} are worth making here, since it recurs throughout the rest of the chapter. First, $\sigma(\tau)$ is the zero-point width of the \emph{local} quadratic well $\delta^2 S[\eta]$ set by the curvature $\nabla^2 V(\mathbf{x}_{cl}(\tau))$; it is therefore a property of the local confinement rather than a fixed number, and it coincides with the trap zero-point extent $x_{zpf}$ for a harmonic potential. Second, for a free or inertial coordinate ($\nabla^2 V\to0$) Eq.~~\eqref{width_wave_packet} diverges: a free wave packet has no confinement scale and instead \emph{disperses}, its width growing with time rather than settling to a stationary value. In that case the relevant scale is not a fixed width but the spreading time $t_{sp}\sim m\Delta x^2/\hbar$ over which a cell-sized packet disperses, and $\sigma_{\max}$ in the condition $\lambda\gg\sigma_{\max}$ is to be read as the packet width attained over the observation window. 

We now focus our attention on deducing the analytical form of $Z_{j}^{cl}$ explicitly. 
\begin{figure}[htbp]
    \centering
    \includegraphics[scale = 0.4]{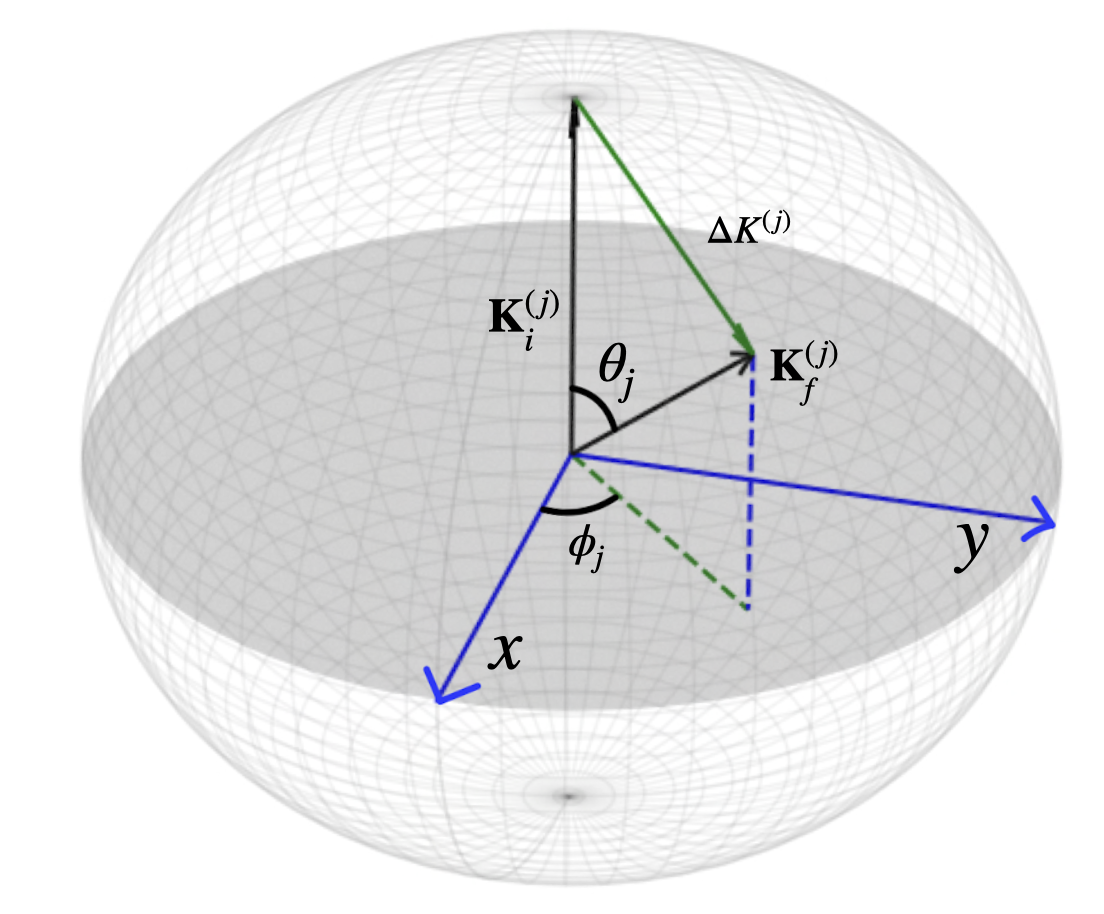}
    \caption{Geometry of a single probe scattering event (at $j$-th time step). The incoming photon has wavevector
$\mathbf{K}_i^{(j)}$, taken along the polar axis $\hat{z}$ without loss of generality.
Since the scattering is elastic, the outgoing photon has the same wavevector magnitude
and its direction lies on a sphere of radius $|\mathbf{K}_i|=2\pi/\lambda$, so
$\mathbf{K}_f^{(j)}$ is fixed by the polar angle $\theta_j$ and the azimuthal angle
$\phi_j$ alone. The momentum transferred to the system is $\propto \Delta\mathbf{K}^{(j)} = \mathbf{K}_f^{(j)}-\mathbf{K}_i^{(j)}$, shown as
the chord joining the tips of the two wavevectors.}
    \label{fig: alignment}
\end{figure}
Without any loss of generality, we fix the direction of $\mathbf{K}_{i}$ to be along the polar axis. The final momentum $\mathbf{K}_{f}$ is distributed on a sphere of radius $|\mathbf{K}_{i}|$. Since the radius is fixed, we only need two angles to uniquely specify the direction of $\mathbf{K}_{f}$. Denoting the polar angle as $\theta$ and azimuth angle as $\phi$, we express $\mathbf{K}_{f}$ at $j$-th time step as:
\begin{align}
    \mathbf{K}_{f}^{(j)} = |\mathbf{K}_{f}^{(j)}|\left(\sin(\theta_{j})\cos(\phi_{j})\hat{x} + \sin(\theta_{j})\sin(\phi_{j})\hat{y} + \cos(\theta_{j})\hat{z}\right)
\end{align}
The phase factor in Eq.~\eqref{approx_phase} becomes:
 \begin{align*}
    (\mathbf{K}_{f}^{(j)}-\mathbf{K}_{i}^{(j)}) \cdot (\mathbf{x}_{p}^{(j)}-\mathbf{x}_j^{cl}) = &|\mathbf{K}_{f}^{(j)}|(x_{p}^{(j)}-x_{j}^{cl})\sin(\theta_{j})\cos(\phi_{j}) \\ & + |\mathbf{K}_{f}^{(j)}|(y_{p}^{(j)}-y_{j}^{cl})\sin(\theta_{j})\sin(\phi_{j}) \\
    & +  (|\mathbf{K}_{f}^{(j)}|\cos(\theta_{j})-|\mathbf{K}_{i}|)(z^{(j)}_{p} -z_j^{cl})
\end{align*}Additionally, the scattering amplitude can be expressed as:
\begin{align}
    \tilde{S}(\mathbf{K}_{f}^{(j)},\mathbf{K}_{i}) = \frac{\delta(|\mathbf{K}_{f}^{(j)}|-|\mathbf{K}_{i}|)}{|\mathbf{K}_{i}|^{2}}f(\theta_{j},\phi_{j})
\end{align}
where the function $f(\theta_{j},\phi_{j})$ is a distribution of the scattering angles $\theta$ and $\phi$ at $j$-th time step. Integrating over all final momenta $\mathbf{K}_{f}^{(j)}$ then takes the following form:
 \begin{align*}
    &\int d\mathbf{K}_{f}^{(j)}\tilde{S}(\mathbf{K}_{f}^{(j)},\mathbf{K}_{i})e^{i (\mathbf{K}_{f}^{(j)}-\mathbf{K}_{i}^{(j)}) \cdot (\mathbf{x}_{p}^{(j)}-\mathbf{x}_j^{cl})}\\ &\equiv \int dK_{f}^{(j)}d\theta_{j}d\phi_{j}K_{f}^{(j)2}\sin(\theta_{j})\frac{\delta(|\mathbf{K}_{f}^{(j)}|-|\mathbf{K}_{i}|)}{|\mathbf{K}_{i}|^{2}}f(\theta_{j},\phi_{j})\\ &\;\;\;\;\;\;\times\exp\left(i (\mathbf{K}_{f}^{(j)}-\mathbf{K}_{i}^{(j)}) \cdot (\mathbf{x}_{p}^{(j)}-\mathbf{x}_j^{cl})\right) \\
    &= \int d\theta_{j}d\phi_{j}\sin\theta_{j}f(\theta_{j},\phi_{j})\exp\left(iK_{i}(x_{p}^{(j)}-x_{j}^{cl})\sin(\theta_{j})\cos(\phi_{j})\right. \\  &\;\;\;\;\;\; \left. + iK_{i}(y_{p}^{(j)}-y_{j}^{cl})\sin(\theta_{j})\sin(\phi_{j}) + iK_{i}(\cos(\theta_{j})-1)(z^{(j)}_{p} -z_j^{cl})\right)
\end{align*}The expression in terms of the wavelength of the probe $\lambda$ is:
 \begin{align}
Z_{j}^{cl} = \int d\theta_{j} d\phi_{j} \sin{\theta_j} \, f(\theta_{j},\phi_{j}) 
\exp\Bigg[ 2\pi\Bigg(& i\frac{x_{p}^{(j)} - x_{j}^{cl}}{\lambda} \sin\theta_{j} \cos\phi_{j} \nonumber \\
&+ i\frac{y_{p}^{(j)} - y_{j}^{cl}}{\lambda} \sin\theta_{j} \sin\phi_{j} \nonumber \\
&+ i\frac{z_{p}^{(j)} - z_{j}^{cl}}{\lambda} (\cos\theta_{j} - 1) \Bigg)\Bigg]
\label{microscopic_view}
\end{align}
Figure~\ref{listline_gaussian} shows $|Z_j^{cl}|$ --- the magnitude of the amplitude for
the $j$-th probe to report the outcome $\mathbf{x}_p^{(j)}$ when the system is in the
macroscopic limit --- for a Gaussian angular distribution of $f(\theta_{j},\phi_{j})$ of varying width. In every case
the maximum sits at $\mathbf{x}_p^{(j)}=\mathbf{x}_j^{cl}$: at zero offset the phase in
Eq.~\eqref{microscopic_view} vanishes for every scattering direction at once, so all
directions add constructively no matter how $f(\theta_j)$ distributes the weight among
them. Narrowing the distribution from a broader ($\sigma=\pi$) to sharply peaked
($\sigma=\pi/8$) only washes out the oscillatory behaviour and broadens the central peak;
it never moves it. Whether the scattering is uniform or strongly localised, the probe is
therefore always most likely to report the system on its classical path.

\begin{figure}
    \centering
    \includegraphics[width=0.999\linewidth]{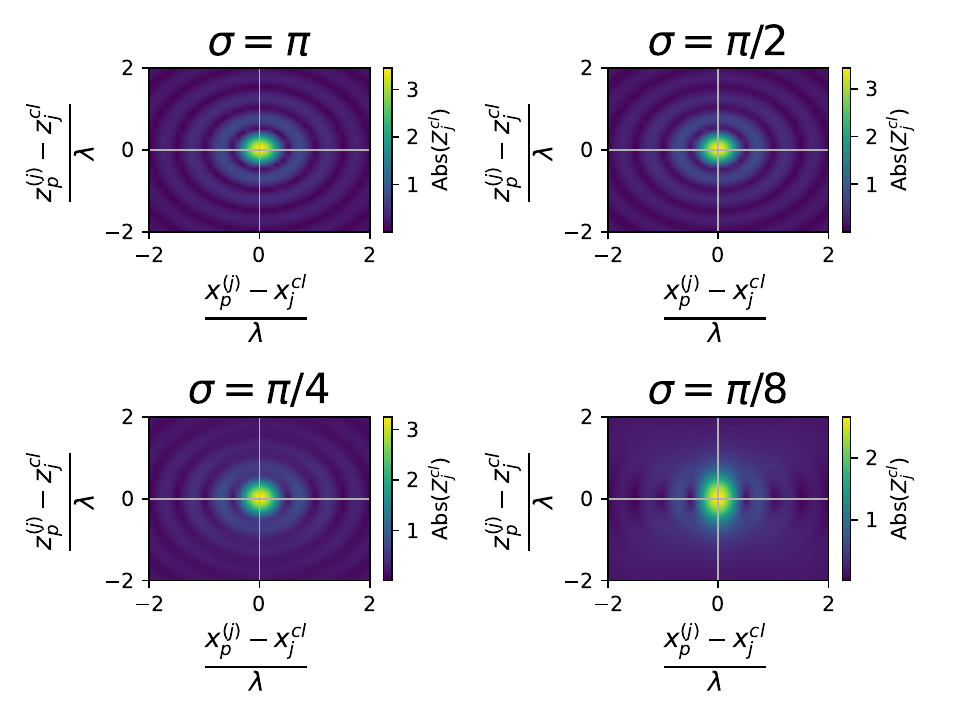}
    \caption{Variation of $Z_j^{cl}$, the absolute value of the amplitude for
the $j$-th probe to report the outcome $\mathbf{x}_p^{(j)}$ when the system is in the
macroscopic limit, with respect to the ratio of the difference between classical and measured path
to the probe wavelength $\lambda$. We consider a Gaussian scattering amplitude
$f(\theta_j,\phi_j)\propto\exp\{\frac{-(\theta-\pi/4)^2}{4\sigma^2}\}$ of varying angular
width $\sigma$, ranging from a broader scattering ($\sigma=\pi$) to scattering
sharply peaked about $\theta=\pi/4$ ($\sigma=\pi/8$). Since no azimuthal direction is
preferred by the scattering (as the incoming photon was from $z$ direction), $f$ is taken to be a function of $\theta_j$ alone. Narrowing the distribution from a broader ($\sigma=\pi$) to sharply peaked
($\sigma=\pi/8$) only washes out the oscillatory behaviour and broadens the central peak.}
	\label{listline_gaussian}
\end{figure}
We get the exact analytical expression for $Z_j^{cl}$ for uniform scattering i.e. $f(\theta_j,\phi_j) =C,$ where $C$ is a constant  as  [\cite{stein1971fourier}]
\begin{equation}
Z_j^{cl}=4\pi e^{-i\frac{2\pi}{\lambda}\delta z(\tau_j)}\frac{\sin\left(\frac{2\pi}{\lambda}|\mathbf{x}_p^{(j)}-\mathbf{x}_j^{cl}|\right)}{\frac{2\pi}{\lambda}|\mathbf{x}_p^{(j)}-\mathbf{x}_j^{cl}|},
\label{each_z}
\end{equation}
where $\delta z(\tau_j) = z_{p}^{(j)} - z_{j}^{cl}$.
\subsection{Continuous Limit}
\label{subsec:continuouslimit}

In the previous section, we showed how the distribution of the measured coordinate is distributed around the classical point at each time step.  Our next goal is to take the continuous limit and find out the distribution after complete time evolution. We begin with the change of notation:
\begin{equation*}
    y_j = \frac{2\pi}{\lambda}|\mathbf{x}_p^{(j)}-\mathbf{x}_j^{cl}|
\end{equation*}

To obtain the continuous limit, we adopt a coarse-grained measurement description in which each measurement acts continuously throughout a finite time interval $\Delta t$. The system then evolves through successive measurement intervals, and the continuous-measurement limit is obtained by taking $\Delta t \rightarrow 0$. The measurement strength must depend on the time intervals $\Delta t$. Moreover, it should scale with $\sqrt{\Delta t}$, so that the total information extracted during a finite time evolution remains finite. This is usual in the framework of weak continuous measurements  [\cite{PhysRevLett.95.030402, Jacobs_2006}].  In our model, it's clear from Eq.~\eqref{each_z} that the measurement strength is proportional to $1/\lambda$ as the width increases with increasing $\lambda$. Therefore we take $\lambda = \frac{\alpha}{\sqrt{\Delta t}}$ for some constant $\alpha$.
Using the expansion:
\begin{align}
\frac{\sin y_j}{y_j} &= 1 - \frac{y_j^2}{6} + \frac{y_j^4}{120} - \cdots,
\end{align}
we get
 \begin{align}
\log\left( \frac{\sin y_j}{y_j} \right) &= -\frac{y_j^2}{6} - \frac{y_j^4}{{180}} + \cdots.
\end{align}
For a fixed deviation of the record from the classical path, $y_j=2\pi|\mathbf{x}_p^{(j)}-\mathbf{x}_j^{cl}|/\lambda\propto\sqrt{\Delta t}$, so that higher-order terms like \( y_j^4 \sim (\Delta t)^2 \) vanish in the continuum limit. This holds for deviations small compared with $\lambda$. The outcome of a single probe is spread over a distance of order $\lambda$, so for a typical single outcome $y_j$ is of order one and the expansion does not hold probe by probe. The functional obtained below is accordingly a Gaussian approximation to the likelihood of the classical path given the record: it is exact in form for deviations small compared with $\lambda$, and otherwise has a width that is correct up to a factor of order one (see the remark following Eq.~\eqref{channel_eq}). So to leading order:
\begin{equation}
\log\left( \frac{\sin y_j}{y_j} \right) \approx -\frac{y_j^2}{6}.
\end{equation}

Now consider the product:
\[
\prod_j \frac{\sin y_j}{y_j}.
\]
Taking the logarithm:
\begin{align}
\log \prod_j \frac{\sin y_j}{y_j} &= \sum_j \log\left( \frac{\sin y_j}{y_j} \right) \\
&\approx -\sum_j \frac{y_j^2}{6}.
\end{align}

Substituting \( y_j = \frac{2\pi}{\lambda}|\mathbf{x}_p^{(j)}-\mathbf{x}_j^{cl}| \), we have:
\[
\sum_j \frac{y_j^2}{6} = \sum_j \frac{1}{6} \left( \frac{2\pi}{\lambda} \right)^2 \left| \mathbf{x}_p(\tau_j) - \mathbf{x}_{\text{cl}}(\tau_j) \right|^2.
\]

Recall \( \lambda = \dfrac{\alpha}{\sqrt{\Delta t}} \Rightarrow \left( \frac{2\pi}{\lambda} \right)^2 = \frac{4\pi^2 \Delta t}{\alpha^2} \). So:
\[
\sum_j \frac{y_j^2}{6} = \sum_j \frac{4\pi^2 \Delta t}{6\alpha^2} \left| \mathbf{x}_p(\tau_j) - \mathbf{x}_{\text{cl}}(\tau_j) \right|^2.
\]

Taking the continuum limit \( \sum_j \Delta t \to \int d\tau \), we get:
\begin{equation}
\sum_j \frac{y_j^2}{6} \to \frac{2\pi^2}{3\alpha^2} \int d\tau \left| \mathbf{x}_p(\tau) - \mathbf{x}_{\text{cl}}(\tau) \right|^2.
\end{equation}

Thus,
\[
\log \prod_j \frac{\sin y_j}{y_j} \to -\frac{2\pi^2}{3\alpha^2} \int d\tau \left| \mathbf{x}_p(\tau) - \mathbf{x}_{\text{cl}}(\tau) \right|^2,
\]
and exponentiating both sides, we obtain:
\begin{equation}
\prod_j \frac{\sin y_j}{y_j} \to \exp\left( -\frac{2\pi^2}{3\alpha^2} \int d\tau \left| \mathbf{x}_p(\tau) - \mathbf{x}_{\text{cl}}(\tau) \right|^2 \right).
\end{equation}
Therefore from Eq.~\eqref{fin_res_1}, we get our central result: the joint probability amplitude of the system to be at $\mathbf{x}_f$ and the probe to observe an outcome $\mathbf{x}_p(t)$ is given by
\begin{align}
     \Psi\left(\mathbf{x}_f, \mathbf{x}_p(t) ;  t_f\right) =  K_{0}(\mathbf{x}_{f},t_{f};\mathbf{x}_{i},t_{0})\exp\left( -\frac{2\pi^2}{3\alpha^2} \int d\tau \left| \mathbf{x}_p(\tau) - \mathbf{x}_{\text{cl}}(\tau) \right|^2 \right)
     \label{central_result}
\end{align}

A remark on how to read Eq.~~\eqref{central_result} will be useful for what follows. The Gaussian here is the amplitude-level functional; the statistics of the record are governed by $P[\mathbf{x}_p|\mathbf{x}_{cl}]\propto|\Psi|^{2}$, which carries twice the exponent, $4\pi^{2}/3\alpha^{2}$, and fixes the per-probe noise of Eq.~~\eqref{sigma2dt}. The prefactor $K_{0}(\mathbf{x}_{f},t_{f};\mathbf{x}_{i},t_{0})$, meanwhile, remains just the ordinary semiclassical amplitude of the system's propagator, unaffected by the measurement.

 We note that two different exponential suppressions appear in Eq.~\eqref{central_result}, and it is useful to distinguish their roles. The probe factor suppresses those records which deviate from the path of the system, and it does so for any value of $S/\hbar$. The stationary phase factor contained in $K_0$ concentrates the amplitude of the system around $\mathbf{x}_{\rm cl}$ when $S\gg\hbar$. The second suppression does not make the first one unnecessary. The stationary phase approximation selects a classical path for the amplitude within a given branch, but it does not remove superpositions of macroscopically distinct classical paths, it does not produce any record, and it does not generate redundancy. These three features are provided by the probes: the decoherence between branches arises from the overlap which defines $\tau_D$ below, each record is one particular realisation, concentrated near the classical path, and this record is copied into a large number of probes. In other words, a classical trajectory requires both a classical action and a record of it, and this chapter deals with the second requirement.
In the macroscopic world, where objects are large or heavy, quantum effects become negligible and classical behaviour emerges. In this regime, the term \( K_0(\mathbf{x}_f, t_f; \mathbf{x}_i, t_0) \) acts as a classical propagator, describing how the system evolves along classical trajectories in the absence of measurement-induced disturbance.

The exponential factor accounts for the effect of continuous observation. Even while the system is being monitored over time, the most probable measurement outcomes \( \mathbf{x}_p(\tau) \) remain closely aligned with the classical path \( \mathbf{x}_{\text{cl}}(\tau) \). This is because the probability of deviations from the classical path is exponentially suppressed. The degree of this suppression depends on the resolution of the measuring device, controlled by the parameter \( \alpha \), which is related to the wavelength of the probe. Probes with higher resolution (shorter wavelength) are more sensitive to such deviations, effectively constraining the system to remain near the classical trajectory.

\subsubsection*{Connection to Collisional Decoherence and Quantum Darwinism}
The central result Eq.~\eqref{central_result} can be directly connected to the well-established theory of collisional decoherence, providing a concrete physical interpretation of the resolution parameter $\alpha$ and quantifying how information about the classical trajectory proliferates into the environment.
In our framework, the total number of independent environmental probe interactions accumulated over time $t$ is:
\begin{equation}
    M = \frac{t}{\Delta t},
    \label{M_def}
\end{equation}
where $\Delta t$ is the effective interval between successive system--environment scattering events. The continuous-measurement limit is defined by the scaling $\lambda = \alpha/\sqrt{\Delta t}$, which keeps the cumulative decoherence exponent finite as $M \to \infty$. To establish contact with physical decoherence theory, we note that the decohering object is not the suppression factor of Eq.~\eqref{central_result} itself, but the overlap $\int d\mathbf{x}_p\,\Psi^*[\mathbf{x}_p|\mathbf{x}]\,\Psi[\mathbf{x}_p|\mathbf{x}']$ of the environmental records conditioned on two system positions $\mathbf{x}$ and $\mathbf{x}'$: it is this overlap that multiplies the off-diagonal element $\rho_S(\mathbf{x},\mathbf{x}')$ once the unobserved record is traced out.  In evaluating this overlap, we must use the exact single-probe kernel $Z^{cl}=\mathrm{sinc}\,K|\mathbf{x}_p-\mathbf{x}|$ of Eq.~\eqref{each_z} rather than its Gaussian approximation $e^{-y^2/6}$. The Gaussian approximation correctly reproduces the curvature of the kernel near its peak, which is sufficient for the record functional in Eq.~\eqref{central_result}, but the overlap integral also depends on the tails of the kernel, and the Gaussian approximation underestimates its exponent by a factor of two. In three dimensions $\mathrm{sinc}^2$ is not normalisable, so we evaluate the overlap in the momentum representation, where it is finite. By Eq.~\eqref{measurementin_pos_basis}, the state of the scattered probe conditioned on the system position $\mathbf{x}$ is $|E(\mathbf{x})\rangle\propto\int d\mathbf{K}_f\,\tilde S(\mathbf{K}_f,\mathbf{K}_i)\,e^{-i(\mathbf{K}_f-\mathbf{K}_i)\cdot\mathbf{x}}|\mathbf{K}_f\rangle$, and for isotropic elastic scattering the overlap of two such states is an average over the directions of $\mathbf{K}_f$. Up to the phase $e^{i\mathbf{K}_i\cdot(\mathbf{x}-\mathbf{x}')}$, which describes the mean momentum transfer and does not affect the magnitude of the coherence, it is again a sinc function of the separation $\delta r=|\mathbf{x}-\mathbf{x}'|$,
\begin{equation}
{\bigl|\langle E(\mathbf{x}')|E(\mathbf{x})\rangle\bigr|=\Bigl|\frac{1}{4\pi}\int d\Omega_f\,e^{-i(\mathbf{K}_f-\mathbf{K}_i)\cdot(\mathbf{x}-\mathbf{x}')}\Bigr|=\mathrm{sinc}\,K\delta r\simeq 1-\frac{K^2\delta r^2}{6},}
\end{equation}
which is the well-known decoherence factor for a single isotropically scattered probe~[\mbox{%
\cite{Joos1985,FlemingPRA}}\hskip0pt%
]. Taking the product over the $t/\Delta t$ probes and comparing with the standard decoherence factor $\Gamma(t) = \exp(-t/\tau_D)$, we obtain, using $K=2\pi/\lambda$ and $\lambda^2\Delta t=\alpha^2$,
\begin{equation}
   {\frac{1}{\tau_D} = \frac{K^2\delta r^2}{6\,\Delta t}=\frac{2\pi^2}{3}\frac{\delta r^2}{\alpha^2}.}
    \label{decoherence_rate}
\end{equation}Substituting $\alpha^2 = \lambda^2 \Delta t$ into Eq.~\eqref{decoherence_rate} yields:
 \begin{equation}
   {\tau_D = \frac{3\lambda^2\Delta t}{2\pi^2\,\delta r^2},}
    \label{decoherence_time}
\end{equation}showing that the decoherence timescale scales linearly with the effective interaction interval $\Delta t$, modulated by the probe wavelength and the superposition separation. In terms of the per-probe record variance $\sigma^2 = 3\lambda^2/8\pi^2$ of Eq.~\eqref{sigma2dt} below, the per-event overlap reads  $e^{-\delta r^{2}/4\sigma^{2}}$ and Eq.~\eqref{decoherence_time} becomes  $\tau_D = 4\sigma^{2}\Delta t/\delta r^{2}$; this is the form used throughout Sec.~\ref{sec:darwinism_q2c}. Equivalently, the record count of Eq.~\eqref{M_def} may be expressed in terms of the decoherence time as:
\begin{equation}
    M \sim \frac{t}{\tau_D}\left(\frac{\lambda}{\delta r}\right)^2.
    \label{record_count}
\end{equation}

To appreciate the physical scale, consider a $1\,\mu\mathrm{m}$ dust grain illuminated by sunlight. The environmental scattering rate is approximately $10^{14}\,\mathrm{s}^{-1}$ [\cite{JessPrl2010}], bounding the minimal interaction interval at $\Delta t \sim 10^{-14}\,\mathrm{s}$. For an observation time $t = 1\,\mu\mathrm{s}$ and spatial resolution $\delta r$ comparable to the probe wavelength $\lambda$, Eq.~\eqref{record_count} yields $M \sim 10^8$ independent environmental records, consistent with the redundancy estimates of Riedel and Zurek [\cite{JessPrl2010}]. We note that the derivation above assumes that $\lambda$ is large compared to the size of the superposition, whereas here $\delta r\sim\lambda$, so this estimate should be understood as a consistency check of the time scales involved rather than as an application of Eq.~\eqref{decoherence_time} within its regime of validity. With $\delta r\sim\lambda$ the geometric factor in Eq.~\eqref{record_count} is of order unity, so the count reduces to the ratio $t/\tau_D$; and the $\tau_D\sim10^{-14}\,$s used here is itself fixed by the photon scattering rate quoted in Ref.~[\cite{JessPrl2010}]. The agreement therefore confirms that the path-integral record is being counted on the same clock as the photon-scattering estimate, and should not be read as an independent derivation of the spatial redundancy.

This massive redundancy is nonetheless the operational hallmark of Quantum Darwinism [\cite{JessPrl2010,ZurekDarwinism2}]: information about the classical trajectory is not merely deposited into the environment but is redundantly copied across an enormous number of environmental fragments, each of which individually suffices to identify the classical path. Multiple independent observers can therefore intercept disjoint subsets of the scattered probes and arrive at the same classical trajectory --- objectivity emerges from redundancy. The concrete description of the emergence of objectivity and redundancy through our formalism is given in Section \ref{sec:darwinism_q2c}. The phase-scrambling mechanism derived above thus provides a microscopic, trajectory-level origin for this redundant encoding, complementing the density-matrix-level description of decoherence.

This framework helps explain why we see classical behaviour in our everyday experiences. Although all matter is fundamentally quantum in nature, large-scale objects appear to follow predictable, classical paths. This classicality remains even when these systems are continuously interacting with their environment—interactions that effectively act as ongoing measurements. Thus, in the macroscopic limit, weak continuous measurements combined with quantum dynamics lead naturally to classical trajectories, aligning with our observation of a stable and objective world. This result is demonstrated in Fig. \ref{graphical_abs_q2c}.
\begin{figure}[h!]
    \centering
    \includegraphics[width=1\linewidth, height=10cm]{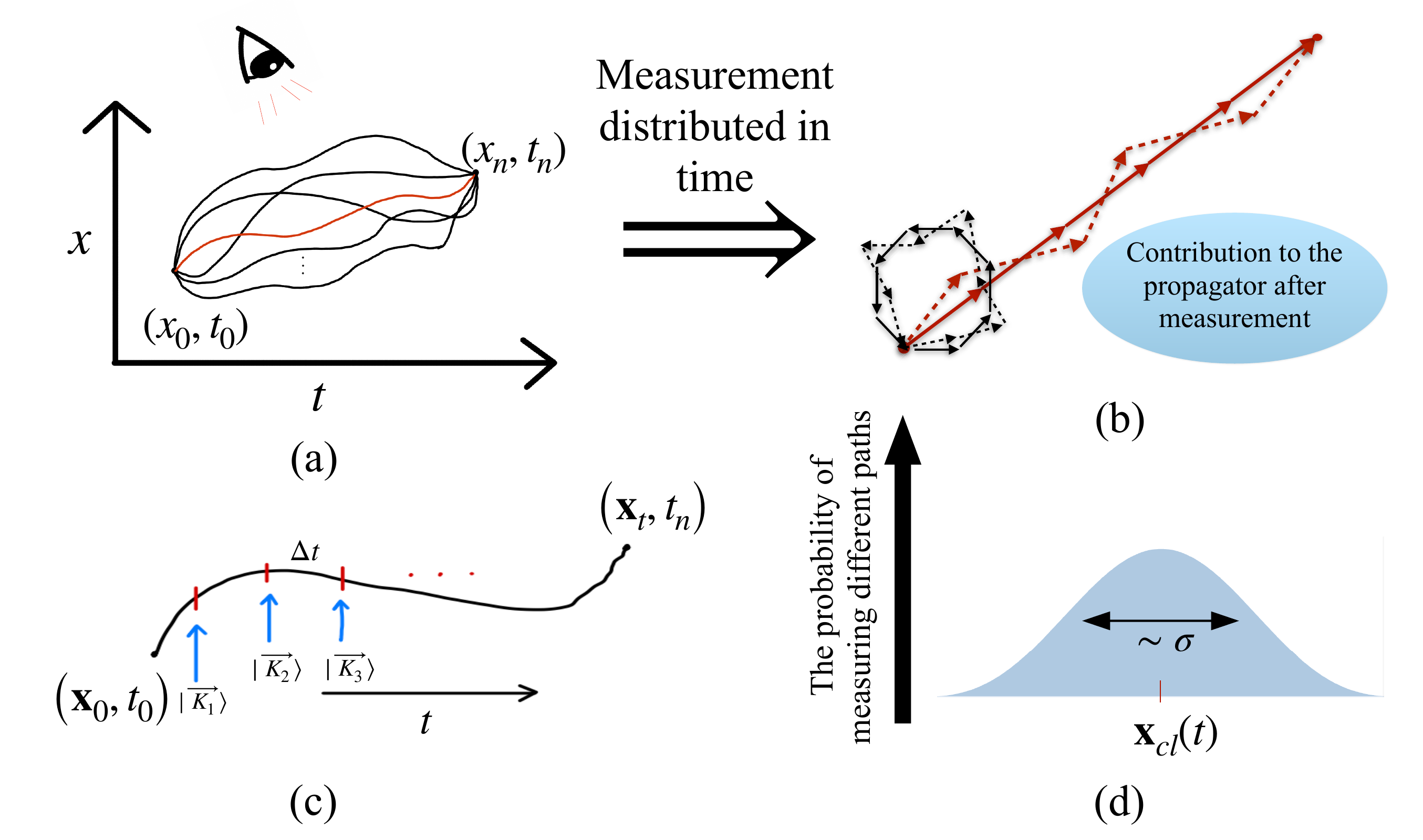}
    \caption{Graphical summary of how measurements affect the classicality: (a) and (b) show how measurements change the contribution from each path, where the classical path is denoted by red colour. We see that the overall contribution is still from the classical path (for macroscopic systems), even though the contributions might change. (c) Our measurement model: at each time step, the system is probed by an incoming photon of a given momentum, and observing the scattered photon will provide us with information about the position of the system. (d)  Conditioned on the record, the likelihood is largest near the classical path  and  is Gaussian,  with a variance  set by $\alpha$ that decreases as the  measurement becomes stronger.}
    \label{graphical_abs_q2c}
\end{figure}

\section{Quantum Darwinism and the Redundant Encoding of Classical Trajectories}
\label{sec:darwinism_q2c}

The phase-scrambling mechanism derived above shows how repeated weak scattering events imprint information about the classical trajectory $\mathbf{x}_{cl}(t)$ onto the environmental probes. Within Quantum Darwinism, objectivity is quantified operationally through the \textit{redundancy} of classical information: the same information about the system must be recoverable, independently, from many disjoint fragments of the environment. This redundancy is measured by the quantum mutual information between the system and a fragment of the environment. Given the joint system-environment density matrix $\rho_{SE}$, the mutual information between the system $S$ and an environmental fragment $F$ is
\begin{equation}
    I(S:F) = H(\rho_S) + H(\rho_F) - H(\rho_{SF}),
    \label{MI_def}
\end{equation}
where $H(\rho) = -\mathrm{Tr}(\rho\log\rho)$ is the von Neumann entropy. The environment here consists of the $M = t/\Delta t$ probes introduced in Eq.~~\eqref{M_def}, which we partition into disjoint fragments $F_f$, each containing a fraction $f$ of the total. Starting from the semiclassical result Eq.~~\eqref{central_result}, we make this operational picture explicit: we derive (i) the classical mutual information carried by the Gaussian record, (ii) the emergence of the pointer basis, (iii) the redundancy plateau recovered once the record is coarse-grained to a bounded set of classical alternatives -- together with a closed-form relation between redundancy and the decoherence rate -- and (iv) a back-action bound on how long an individual trajectory can remain objective.

\subsection{Classical Mutual Information from the Gaussian Functional}
\label{subsec:mutualinfo}

Ignoring the overall phase in Eq.~~\eqref{central_result}, the probability functional for a measurement record $\mathbf{x}_p(\tau)$ conditioned on a classical trajectory $\mathbf{x}_{cl}(\tau)$ is
\begin{equation}
    P[\mathbf{x}_p|\mathbf{x}_{cl}] \propto \exp\left(-\frac{4\pi^2}{3\alpha^2}\int_0^t d\tau\, \left|\mathbf{x}_p(\tau) - \mathbf{x}_{cl}(\tau)\right|^2\right),
    \label{Pfunctional}
\end{equation}
i.e., a Gaussian measurement channel. The continuous functional in Eq.~~\eqref{Pfunctional} defines a noise \textit{intensity} (here $[\,\cdot\,]$ denotes physical dimensions, with $L$ length and $T$ time)
\begin{equation}
    \sigma^2_{\text{cont}} = \frac{3\alpha^2}{8\pi^2}, \qquad [\sigma^2_{\text{cont}}] = L^2 T,
    \label{sigma2cont}
\end{equation}
which, through the continuum scaling $\lambda = \alpha/\sqrt{\Delta t}$ used throughout Sec.~\ref{subsec:continuouslimit}, fixes the per-probe spatial variance
\begin{equation}
    \sigma^2 \equiv \sigma^2_{\Delta t} = \frac{\sigma^2_{\text{cont}}}{\Delta t} = \frac{3\lambda^2}{8\pi^2}, \qquad [\sigma^2_{\Delta t}] = L^2.
    \label{sigma2dt}
\end{equation}
(This per-probe noise variance $\sigma^2$ should not be confused with the wave-packet width $\sigma(\tau)$ of Eq.~~\eqref{width_wave_packet}; we retain the same symbol, as is conventional in the quantum-Darwinism literature, but the two play very different roles -- one is a property of the system's wave packet, the other a property of the measurement record.)

Discretising time into $M = t/\Delta t$ independent scattering events, each probe yields an estimate
\begin{equation}
    x_p^{(j)} = x_{cl}^{(j)} + \xi_j, \qquad \xi_j \sim \mathcal{N}(0,\sigma^2),
    \label{channel_eq}
\end{equation}
of the classical position at that instant; here and below $\sigma^2$ denotes the per-probe variance of Eq.~~\eqref{sigma2dt}. This is precisely a classical Gaussian channel. More precisely, it is the Gaussian channel that matches the single-probe distribution at its peak. That distribution, $|Z_j^{cl}|^2\propto\mathrm{sinc}^2$ from Eq.~\eqref{each_z}, falls off only as the inverse square of the distance and has no finite variance (in three dimensions it is not normalisable, and is to be read as a relative weight), so $\sigma^2$ measures the width of its central peak, and the Gaussian form holds for the record accumulated over many probes rather than probe by probe; where the sample mean of the record is used below, the estimator meant is the maximum-likelihood one. The information available per probe is fixed by the single-probe overlap $\mathrm{sinc}\,K\delta r$ obtained above Eq.~\eqref{decoherence_rate}, which corresponds to a quantum Fisher information $4K^2/3=2/\sigma^2$. The Gaussian model, with $1/\sigma^2$, is therefore conservative by a factor of two, the same factor noted there for the overlap. Only prefactors of order one in the classical estimates, such as that of $m_*$, are affected; the relation of Sec.~\ref{subsec:locred}, which uses the overlap itself, is not. We emphasise that the estimates in this subsection are classical estimation bounds on the measurement record. No quantum mechanical input other than the record statistics of Eq.~\eqref{central_result} is used, and the prior variance $\Sigma_S$ is an assumption about the ensemble of trajectories rather than a derived quantity. If the underlying classical-trajectory distribution has variance $\Sigma_S$ -- a prior over the initial conditions of the trajectory, quantifying the spread of candidate positions the observer must distinguish among rather than any property of the probe; concretely, it may be taken as the spatial width of the initial wave packet. It is an independent input to the channel, set by the state and not by the measurement noise $\sigma^2$ or the coarse-graining scale $\Delta x$ introduced below -- the mutual information carried by a single probe is
\begin{equation}
    I_1 = \frac{1}{2}\log\left(1 + \frac{\Sigma_S}{\sigma^2}\right).
    \label{I1_shannon}
\end{equation}
Throughout the information-theoretic formulas, $\log$ denotes $\log_2$, so information is measured in bits. The signal here is a \textit{one-dimensional label} common to all probes -- e.g., a rigid offset of the candidate trajectory, drawn with prior variance $\Sigma_S$ -- for which the Gaussian-channel results below are exact; for a multi-parameter history $\theta = (x_0, v_0, \dots)$ they generalise to
$\tfrac12\log\det[\mathbb{I} + \Sigma_\theta H^T R^{-1} H]$, with $H_{jk} = \partial
x_{cl}(t_j)/\partial\theta_k$ the design matrix of the trajectory, $R = \sigma^2
\mathbb{I}$ the covariance of the record noise, and $\Sigma_\theta$ the prior covariance
of the parameters.
Crucially, all $M$ probes interrogate the same classical position, so they share a common signal and are not $M$ independent \textit{sources of information} about the system; their measurement noises $\xi_j$, however, are independent. The sufficient statistic for the record is therefore the sample mean, whose noise variance is reduced to $\sigma^2/M$, while the single underlying position keeps the recovered information logarithmic rather than linear in $M$. The total mutual information is therefore
\begin{equation}
    I(S:E_M) = \frac{1}{2}\log\left(1 + \frac{M\Sigma_S}{\sigma^2}\right),
    \label{IM_shannon}
\end{equation}
which grows only \textit{logarithmically} in $M$; it does not saturate -- no finite information ceiling exists for a continuously valued signal. This is to be contrasted with the Fisher information, which \textit{is} additive: the per-probe Fisher information sums to $\mathcal{F}_M = M/\sigma^2$, so the estimation precision and the signal-to-noise ratio $M\Sigma_S/\sigma^2$ grow linearly in $M$, while the mutual information is only their logarithm. Estimation precision, which is Fisher-linear and unbounded, and redundant objectivity, which is set by a bounded record, are therefore distinct notions -- a distinction we sharpen in Sec.~\ref{subsec:plateau}. For a continuously valued signal the differential entropy
\begin{equation}
    H(S) = \frac{1}{2}\log(2\pi e\, \Sigma_S)
    \label{HS_entropy}
\end{equation}
is \textit{not} an information ceiling: conditional differential entropy is unbounded below, and indeed $I(S:E_M)$ of Eq.~~\eqref{IM_shannon} exceeds $H(S)$ at large $M$. A ``fraction of the total information'' is therefore undefined until a resolution scale is introduced; the coarse-graining below supplies exactly that scale.
A fragment $F_f$ containing a fraction $f$ of the probes carries
\begin{equation}
    I(S:F_f) = \frac{1}{2}\log\left(1 + \frac{fM\Sigma_S}{\sigma^2}\right),
    \label{MI_frag}
\end{equation}
which is concave in $f$, but, being only logarithmic, does not display the sharp ``classical plateau'' characteristic of bounded or discrete records. The redundancy $R_\delta$ is defined as the number of disjoint fragments that each supply a fraction $(1-\delta)$ of the total information, $R_\delta = 1/f_\delta$, where $f_\delta$ solves $I(S:F_{f_\delta}) = (1-\delta)\,I(S:E_M)$. In the high-information regime $M\Sigma_S/\sigma^2 \gg 1$, where $\log(1+x)\simeq\log x$, this condition reads $\log(f_\delta M\Sigma_S/\sigma^2) = (1-\delta)\log(M\Sigma_S/\sigma^2)$, giving $f_\delta = (M\Sigma_S/\sigma^2)^{-\delta}$ and hence the redundancy scale
\begin{equation}
    R_\delta \sim \left(\frac{M\Sigma_S}{\sigma^2}\right)^{\delta},
    \label{Rscale}
\end{equation}
a power law in $M$ with exponent set by the information deficit $\delta$, rather than the linear growth one might naively expect from summing $M$ independent contributions. It is worth stressing that while the \textit{number} of imprinted records can be enormous -- we found $M \sim 10^8$ for a dust grain in sunlight in Eq.~~\eqref{record_count} -- the redundancy of a single continuous Gaussian observable grows only as this weak power, quite unlike the much larger redundancies obtained from discrete, bounded records, to which we turn next.

\subsection{Emergence of the Pointer Basis}
\label{subsec:pointerbasis}

The joint semiclassical state of the system and the $M$ probes has the approximate branching structure
\begin{equation}
    |\Psi(t)\rangle \simeq \sum_\alpha c_\alpha\, |\psi_\alpha(t)\rangle \bigotimes_{j=1}^{M} |E_j(\mathbf{x}_{cl}^{(\alpha)})\rangle,
    \label{branch_structure}
\end{equation}
where $|\psi_\alpha(t)\rangle$ is a narrow semiclassical wave packet whose centroid follows the trajectory $\mathbf{x}_{cl}^{(\alpha)}(\tau)$; the label $\alpha$ indexes a pointer \textit{history} rather than an instantaneous position eigenstate. The overlap between the environmental states associated with two distinct classical trajectories follows  from the single-probe overlap obtained below Eq.~ \eqref{central_result}, which is $\mathrm{sinc}\,K|x-x'|\simeq e^{-|x-x'|^2/4\sigma^2}$ for each probe, by taking the product over the $M$ probes:
\begin{equation}
   {\langle E(x)|E(x')\rangle = \exp\left(-\frac{M}{4\sigma^2}|x-x'|^2\right),}
    \label{env_overlap}
\end{equation}As $M\to\infty$ this overlap vanishes for any $x\neq x'$, and the off-diagonal elements of the system's reduced density matrix are correspondingly suppressed,
 \begin{equation}
   {\rho_S(x,x') \sim \rho_S(x,x')\exp\left(-\frac{M}{4\sigma^2}|x-x'|^2\right).}
    \label{rho_decoh}
\end{equation}Classical trajectories therefore form the dynamically selected pointer basis of our formalism: they are precisely the trajectories that survive the phase-scrambling of Sec.~\ref{subsec:microscopic} and, simultaneously, the trajectories about which the environment carries maximal, mutually consistent information.

\subsection{Coarse-Grained Records and the Redundancy Plateau}
\label{subsec:plateau}

The logarithmic growth of Eq.~~\eqref{IM_shannon} reflects the fact that a continuous coordinate can always be estimated to ever finer precision; it is a statement about \textit{parameter estimation} rather than about objective classical information. Objectivity, in the sense of Quantum Darwinism, concerns a different, \textit{bounded} question: not the value of the trajectory to arbitrary precision, but \textit{which} of a discrete set of classically distinct, dynamically selected alternatives -- the coarse-grained pointer states of Sec.~\ref{subsec:pointerbasis} -- the system occupies. We therefore coarse-grain the record to the resolution at which positions become classically distinguishable.

Consider the simplest such alternative: two \textit{complete candidate histories} $\mathbf{x}_{\pm}(\tau) = \mathbf{x}_{cl}(\tau) \pm \Delta x/2$, labeled by $s=\pm$ -- the branching structure of Eq.~~\eqref{branch_structure} in its simplest form -- separated by $\Delta x$ throughout the observation window, with $H_{\mathcal{P}} \le \log 2$ the entropy of this history label. 

More generally, write $\gamma_{\alpha\beta} \equiv \langle E_\alpha | E_\beta\rangle$
for the overlap of the $M$-probe records conditioned on two candidate histories
$\alpha,\beta$, where $|E_\alpha\rangle=\bigotimes_j |E_j(\mathbf{x}_\alpha(t_j))\rangle$
is the product record state of Eq.~\eqref{branch_structure}. The probability functional
Eq.~\eqref{Pfunctional} makes each single-probe record a Gaussian of variance
$\sigma^{2}$ centred on the trajectory; the  overlap of two single-probe records displaced by $\mathbf{d}$ is $\mathrm{sinc}\,K|\mathbf{d}|\simeq e^{-|\mathbf{d}|^2/4\sigma^2}$, as in Eq.~\eqref{env_overlap}, their overlaps multiply over probes, and
 \begin{equation}
  -\ln|\gamma_{\alpha\beta}|
  = \frac{1}{{4}\sigma^{2}}\sum_j
    \bigl|\mathbf{x}_\alpha(t_j)-\mathbf{x}_\beta(t_j)\bigr|^{2}
  \;\longrightarrow\;
  \frac{1}{{4}\sigma^{2}_{\mathrm{cont}}}\int\! dt\,
    \bigl|\mathbf{x}_\alpha(t)-\mathbf{x}_\beta(t)\bigr|^{2},
  \label{eq:gamma-ab}
\end{equation}with $\sigma^{2}_{\mathrm{cont}}=\sigma^{2}\Delta t$ from Eq.~\eqref{sigma2cont}.
Restricted to the $m$ probes of a fragment, the constant-offset pair $\mathbf{x}_\pm$
gives  $\gamma_m \equiv |\gamma_{+-}| = \exp(-m\Delta x^{2}/{4}\sigma^{2})$, the quantity
used in Sec.~\ref{subsec:locred}.

The redundancy statements of this section therefore concern a \textit{low-dimensional history label} -- the objectivity question -- while the $O(M)$-dimensional fine-grained path remains a matter of estimation (Sec.~\ref{subsec:mutualinfo}). Fragments are taken \textit{time-interleaved}: the $k$-th of $R$ fragments collects every $R$-th scattering event, so that each fragment samples the entire observation interval and can reconstruct the full history, not one instant of it. Each probe now reports
\begin{equation}
    x_p^{(j)} = s\,\frac{\Delta x}{2} + \xi_j, \qquad \xi_j\sim\mathcal{N}(0,\sigma^2),
    \label{cg_channel}
\end{equation}
with $\sigma^2 = \sigma^2_{\Delta t} = 3\lambda^2/8\pi^2$ as before. A fragment of $m = fM$ probes identifies $s$ through the sample mean, whose noise variance is $\sigma^2/m$; the optimal (Bayes) probability of misassigning the pointer is
\begin{equation}
    P_e(m) = Q\left(\sqrt{m}\,\frac{\Delta x}{2\sigma}\right) \le \frac{1}{2}e^{-m\Delta x^2/8\sigma^2},
    \label{cg_error}
\end{equation}
with $Q$ the Gaussian tail function and the bound the Bhattacharyya estimate. The information carried by the fragment is therefore bounded by the pointer entropy,
\begin{equation}
    I(S:F_f) = H_{\mathcal{P}} - H_2\big(P_e(fM)\big) \xrightarrow{fM\gg m_*} H_{\mathcal{P}},
    \label{cg_MI}
\end{equation}
where $H_2$ is the binary entropy and
\begin{equation}
    m_* \sim \frac{8\sigma^2}{\Delta x^2} = \frac{3\lambda^2}{\pi^2\Delta x^2}
    \label{cg_depth}
\end{equation}
is the \textit{information depth}: the number of probes needed to resolve the two cells. In sharp contrast with the unbounded estimate Eq.~~\eqref{IM_shannon}, the information now \textit{saturates} -- once a fragment holds more than a few times $\sim m_*$ probes, it already carries essentially the whole classical record $H_{\mathcal{P}}$, and further probes are redundant. More precisely, $m_*$ sets the scale on which $P_e$ decays exponentially rather than the saturation point itself: at $m=m_*$  the bound in Eq.~\eqref{cg_error} gives $P_e \le \tfrac12 e^{-1}$ and hence $I(S:F_f)\gtrsim0.31\,H_{\mathcal{P}}$, and it guarantees about $99\%$ of $H_{\mathcal{P}}$  only by $m\simeq6m_*$. This is exactly the classical plateau of the partial-information plot that is the operational signature of Quantum Darwinism (See Fig. \ref{fig:partialinfo}).

\begin{figure}[t]
\centering
\includegraphics[width=0.90\linewidth]{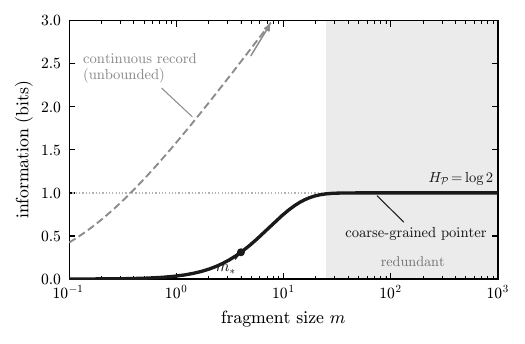}
\caption{Partial information versus fragment size $m$. The continuous Gaussian record carries
a mutual information $\tfrac12\log_2(1+m\,\Sigma_S/\sigma^2)$ that grows without bound, reflecting
ever-improving estimation precision, whereas a coarse-grained binary pointer record saturates at
the pointer entropy $H_{\mathcal P}=\log_2 2$ once the fragment exceeds a few times the information depth
$m_*$, reflecting redundant, objective information. The depth $m_*$
(marked) sets the scale on which the misassignment probability decays exponentially rather than the
saturation point itself: at $m=m_*$ the fragment holds $0.31\,H_{\mathcal P}$, and the record is
complete to within $1\%$ by $m\simeq6m_*$ (shaded) the pointer curve is the Bhattacharyya bound of Eq.~~\eqref{cg_error}.
Parameters $\Sigma_S/\sigma^2=8$ and
$\Delta x^2/\sigma^2=2$.}
\label{fig:partialinfo}
\end{figure}

Crucially, $m_*$ depends only on the per-probe resolution $\Delta x/\sigma$ and is therefore \textit{independent of $M$}. The fragment size $m_\delta$ that supplies a fraction $(1-\delta)$ of $H_{\mathcal{P}}$ is consequently an $M$-independent constant of order $m_*$, so the redundancy scales \textit{linearly} with the number of records,
\begin{equation}
    R_\delta = \frac{M}{m_\delta} \propto M = \frac{t}{\Delta t},
    \label{cg_redundancy}
\end{equation}
in sharp contrast with the weak power law of Eq.~~\eqref{Rscale}. It is the boundedness of the record -- not the sheer number of probes -- that converts diminishing-returns estimation into massively redundant, objective information. Inserting the $M\sim 10^8$ scattering events estimated in Eq.~~\eqref{record_count}, Eq.~~\eqref{cg_redundancy} gives $R_\delta \sim 10^8$, consistent with the photon redundancies found by Riedel and Zurek~[\cite{JessPrl2010}] -- a shared-timescale check, as noted below Eq.~~\eqref{record_count}, rather than an independent route to their number.

\subsection{A Localisation--Redundancy Relation}
\label{subsec:locred}

The plateau of Eq.~~\eqref{cg_MI} was obtained from the classical discrimination of the records alone. Sharpening it with the quantum mutual information exposes a direct relation between redundancy and the decoherence rate $1/\tau_D$ of Eq.~~\eqref{decoherence_rate}. The key observation is that a single object -- the environmental overlap of Eq.~~\eqref{env_overlap} -- controls \textit{both} the loss of coherence \textit{and} the information carried by a fragment. Writing  $\gamma_m \equiv \langle E_+^F|E_-^F\rangle = e^{-m\Delta x^2/{4}\sigma^2}$ for the overlap of the two conditional environmental states restricted to a fragment of $m$ probes, the decoherence of the pointer after all $M$ probes is governed by $\gamma_M$, while the quantum mutual information between the pointer and the fragment is the Holevo quantity of the two (pure) conditional records,
\begin{equation}
    I(S:F_m) = H_2\left(\frac{1+\gamma_m}{2}\right),
    \label{locred_chi}
\end{equation}
which rises monotonically from $0$ to $H_{\mathcal{P}} = \log 2$ as $\gamma_m$ runs from $1$ to $0$, reproducing the plateau of Eq.~~\eqref{cg_MI}.

Decoherence provides the natural clock: the coherence of the pointer is suppressed as $\gamma_M = e^{-t/\tau_D}$, so that
\begin{equation}
    \frac{t}{\tau_D} = -\ln\gamma_M = M(-\ln\gamma_1),
    \label{locred_clock}
\end{equation}
with $\tau_D$ the decoherence time of Eq.~~\eqref{decoherence_time}. The redundancy follows the standard definition $R_\delta = M/m_\delta$, where the threshold fragment $m_\delta$ supplies a fraction $(1-\delta)$ of the record, $I(S:F_{m_\delta}) = (1-\delta)H_{\mathcal{P}}$. By Eq.~~\eqref{locred_chi} this fixes a threshold overlap $\gamma_\delta$ through $H_2\big((1+\gamma_\delta)/2\big) = (1-\delta)\log 2$, so that $m_\delta = (-\ln\gamma_\delta)/(-\ln\gamma_1)$. Substituting into $R_\delta = M/m_\delta$ and using Eq.~~\eqref{locred_clock}, the per-probe factor $-\ln\gamma_1$ -- which carries all of the microphysics ($\Delta x$, $\sigma$, the scattering rate) -- cancels, leaving
\begin{equation}
    R_\delta(t) = \frac{1}{-\ln\gamma_\delta}\,\frac{t}{\tau_D} \equiv A(\delta)\,\frac{t}{\tau_D}.
    \label{locred_main}
\end{equation}
The redundancy is thus proportional to the number of elapsed decoherence times, with a prefactor $A(\delta) = 1/(-\ln\gamma_\delta)$ that depends only on the chosen objectivity threshold, not on any parameter of the system-probe coupling. This cancellation is expected, since both $R_\delta$ and $\tau_D$ are defined in terms of the same single-probe overlap at the separation $\Delta x$, so that their ratio is a pure number. Equation~\eqref{locred_main} should therefore be read as stating that redundancy is naturally measured in units of the decoherence time; all the dependence on the microscopic parameters of the scattering is contained in $\tau_D$. At the standard value $\delta=0.1$ one finds $\gamma_\delta\simeq 1/e$, so $A\simeq 1$ and
\begin{equation}
    R_{0.1} \simeq \frac{t}{\tau_D};
    \label{locred_std}
\end{equation}
one independent record proliferates per $e$-fold of coherence loss (for comparison, $A(0.01)\simeq 0.47$ and $A(0.5)\simeq 4.0$). This reproduces the linear-in-$M$ redundancy of Eq.~~\eqref{cg_redundancy}, now with its proportionality constant fixed in closed form. As a consistency check, the micron-sized dust grain of the previous section decoheres on a timescale $\tau_D\sim 10^{-14}\,$s, so over an observation time $t=1\,\mu$s, Eq.~~\eqref{locred_std} gives $R_{0.1}\sim 10^8$, again matching the photon-scattering redundancy of Riedel and Zurek~[\cite{JessPrl2010}].

The linear rise of redundancy with the number of elapsed decoherence times captured in Eq.~~\eqref{locred_main} is not unique to the Gaussian scattering model considered here: it has been established directly for spin environments coupled to a central system~[\cite{JessRiedel_2012}], and shown to persist for imperfect, noisy communication channels between system and environment~[\cite{PhysRevLett.103.110402,ZwolakQuanZurek2010}], rather than being an artefact of the idealised, lossless scattering assumed above. Moreover, the connection between redundancy and the optimal distinguishability of the pointer-conditioned environmental records is made precise, beyond the Holevo-quantity argument used above, by the quantum Chernoff information~[\cite{ZwolakRiedelZurek2014}]. Equation~\eqref{locred_main} should therefore be understood as the Gaussian specialisation, in the present photon-scattering setting, of this more general structure, with the prefactor $A(\delta)$ fixed entirely by the chosen objectivity threshold.

\subsection{A Back-Action Limit on the Objectivity of Trajectories}
\label{subsec:backaction}

Equation~\eqref{locred_main} counts the proliferation of records but not their cost: every probe that carries away which-path information also delivers a recoil, and both effects follow from the same scattering kernel derived in Sec.~\ref{subsec:microscopic}. This is precisely the accumulated recoil we deferred when we first discussed the recoil-driven trajectory of Eq.~~\eqref{recoil_eom}. A probe scattering from $\mathbf{K}_i$ to $\mathbf{K}_f$ imparts a momentum kick $\delta\mathbf{p} = \hbar(\mathbf{K}_i-\mathbf{K}_f)$ to the system; for elastic, isotropic scattering ($|\mathbf{K}_f|=|\mathbf{K}_i|\equiv K = 2\pi/\lambda$, with $\mathbf{K}_f$ uniformly distributed over the sphere, as in Sec.~\ref{subsec:microscopic}) the mean kick is a deterministic radiation-pressure term, which cancels between successive probes for the balanced illumination of Sec.~\ref{sec:measurement_model}, while the fluctuating part has per-component variance $\langle\delta p^2\rangle = \hbar^2K^2/3$. At a scattering rate $1/\Delta t$, this defines a momentum-diffusion coefficient
\begin{equation}
    D_p = \frac{\langle\delta p^2\rangle}{2\Delta t} = \frac{\hbar^2K^2}{6\Delta t}.
    \label{Dp_diffusion}
\end{equation}
The same scattering sets the decoherence rate of Eq.~~\eqref{decoherence_rate}, which in terms of $K$ reads  $\tau_D^{-1} = K^2\Delta x^2/(6\Delta t)$, so that diffusion and decoherence, being sourced by the same events, are locked together:
 \begin{equation}
   {D_p\,\tau_D\,\Delta x^2 = \hbar^2.}
    \label{FDT_relation}
\end{equation}All the rate- and geometry-dependent factors cancel from this product, leaving a relation fixed by $\hbar$ alone -- a fluctuation-dissipation-like identity that ultimately bounds the redundancy a single trajectory can carry. In the language of collisional decoherence, Eq.~\eqref{FDT_relation} is the standard relation between the localisation rate $\Lambda=1/(\tau_D\Delta x^2)$ and the associated momentum diffusion coefficient $D_p=\hbar^2\Lambda$~[\mbox{%
\cite{Joos1985,FlemingPRA}}\hskip0pt%
], which confirms that the scattering kernel has been used consistently in the two calculations. The relation itself is therefore not new: in the Joos--Zeh and Gallis--Fleming treatments of collisional decoherence, and in quantum Brownian motion, decoherence and momentum diffusion are governed by a single localisation parameter~[\mbox{%
\cite{Joos1985,FlemingPRA,schlosshauer2007decoherence}}\hskip0pt%
]. What is new in the present analysis is the use to which it is put below: combined with the redundancy law, Eq.~\eqref{locred_main}, it bounds the window of times in which an objective, deterministic trajectory can exist, Eq.~\eqref{objectivity_window}, and the redundancy that such a trajectory can carry, Eq.~\eqref{Rmax_inertial}.

Localisation keeps the conditional wave packet narrow at each instant, but the recoil forces its centroid to execute a random walk. For an inertial degree of freedom, of mass $m$, the accumulated wander of the centroid due to back-action (denoted by the subscript ``BA'') is
 \begin{equation}
    \langle\Delta x_{BA}^2(t)\rangle = \frac{2D_p}{3m^2}t^3 = {\frac{2\hbar^2}{3m^2\tau_D\Delta x^2}t^3},
    \label{BA_wander}
\end{equation}where Eq.~~\eqref{FDT_relation} was used, and the derivation of the $t^3$ law is given in Appendix~\ref{app:backaction}. The recorded path coincides with the \textit{deterministic} classical trajectory -- the one we have been computing throughout this chapter -- only while this wander stays within the measurement resolution, $\langle\Delta x_{BA}^2\rangle \lesssim \Delta x^2$, i.e., for
 \begin{equation}
    t \lesssim t_{BA} = {\left[\frac{3m^2\Delta x^4\tau_D}{2\hbar^2}\right]^{1/3}},
    \label{tBA_def}
\end{equation}while objectivity requires at least one redundant record, $t\gtrsim\tau_D$. An objective, deterministic classical trajectory therefore exists only within the window
\begin{equation}
    \tau_D \;\lesssim\; t \;\lesssim\; t_{BA},
    \label{objectivity_window}
\end{equation}
which is non-empty only if $\tau_D \lesssim t_{sp}\equiv m\Delta x^2/\hbar$, the quantum spreading time of a cell-sized packet, in the sense of Sec.~\ref{subsec:microscopic} -- precisely the localisation criterion invoked there, recovered here as the condition for objective trajectories to exist at all.

It is worth being explicit that this closing of the window is a statement about \emph{objectivity}, not about semiclassicality in the usual sense of $S_{cl}\gg\hbar$: for a free (inertial) coordinate the two conditions are logically independent. Writing $S_{cl}\sim\tfrac12 mv^2t$ along a path of length $L=vt$, one finds $S_{cl}/\hbar\sim(\Delta x/\lambda_{dB})(L/\Delta x)$ evaluated at $t\sim t_{sp}$, which can remain enormous even as $\tau_D\to t_{sp}$: a macroscopic free particle can sit right at the edge of the objectivity window of Eq.~~\eqref{objectivity_window} while its action is still overwhelmingly classical. For the free-particle case, then, the closing of the window marks the loss of \emph{objectivity} of the trajectory record, not the onset of the deep quantum regime.%

The largest redundancy such a trajectory can carry then follows from Eqs.~\eqref{locred_main} and~\eqref{objectivity_window}:
 \begin{equation}
    R_{\max} \simeq A(\delta){\left(\frac{3}{2}\right)^{1/3}}\left(\frac{t_{sp}}{\tau_D}\right)^{2/3},
    \label{Rmax_inertial}
\end{equation}%
fixed entirely by the scattering kernel. For a micron-sized dust grain ($t_{sp}\sim 10^7\,$s, $\tau_D\sim 10^{-14}\,$s) this gives $R_{\max}\sim 10^{14}$ -- far beyond any redundancy accumulated in a realistic observation -- so back-action is negligible and the trajectory is overwhelmingly objective. For a levitated silica nanosphere of the kind used in optomechanics experiments (diameter $\approx143\,$nm, $m\approx3.4\times10^{-18}\,$kg, $\Delta x\sim10\,$nm, $\tau_D\sim10^{-7}\,$s)~[\cite{GonzalezBallestero2021}], by contrast, the ceiling is much smaller, $R_{\max}\sim10^{5}$; the corresponding deterministic-to-Brownian crossover falls at $t_{BA}\approx10\,$ms, some five decades after $\tau_D$, so that the crossover itself is comfortably within experimental reach even though the redundancy ceiling is nowhere near saturated in a typical measurement run (Fig.~\ref{fig:redundancy}).

\begin{figure}[h]
\centering
\includegraphics[width=0.96\linewidth]{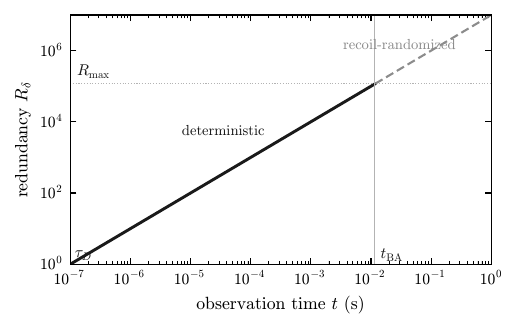}
\caption{{Redundancy of an individual classical trajectory versus observation time, for a
levitated silica nanosphere ($m\approx3.4\times10^{-18}\,$kg, $\Delta x\sim10\,$nm,
$\tau_D\sim10^{-7}\,$s; plotted with $A(\delta)=1$). Objectivity requires at least one redundant record, $t\gtrsim\tau_D$,
while the recorded path stays deterministic only while the recoil-driven wander remains below the
resolution, $t\lesssim t_{\rm BA}\approx10\,$ms. Within this window the redundancy grows linearly,
$R_\delta=A(\delta)\,t/\tau_D$, and reaches at most $R_{\max}\approx10^{5}$; the ceiling is simply
the linear law evaluated at $t_{\rm BA}$. Beyond $t_{\rm BA}$ the environment still records the
path redundantly and observers still agree, but the trajectory is recoil-randomised and Brownian
rather than Newtonian. The ceiling falls to a single record only as $\tau_D\to t_{\rm sp}$, that
is, where the objectivity window of Eq.~\eqref{objectivity_window} closes; as explained in the text, this is a limit on objectivity and not on the semiclassical condition $S_{cl}\gg\hbar$.}}
\label{fig:redundancy}
\end{figure}

We note that this back-action limit has a direct correspondence with the analysis of Ref.~[\cite{TanmoyPRL}], where the localising term in the stochastic master equation suppresses coherence across a separation $\Delta x$ at a rate $8\eta k\,\Delta x^2$, which plays the role of our decoherence rate $1/\tau_D$ up to the measurement efficiency $\eta$ and factors of order unity. Their requirement that the (time-averaged) record track the trajectory to resolution $\Delta x$ over an averaging time $\Delta t$, namely $8\eta k>1/(\Delta t\,\Delta x^2)$, translates in our notation to $\tau_D\lesssim\Delta t$; choosing the natural averaging window $\Delta t\sim t_{sp}$ -- averaging just long enough to resolve one cell before it disperses -- turns this into exactly the condition $\tau_D\lesssim t_{sp}$ that bounds our objectivity window in Eq.~~\eqref{objectivity_window}. Their complementary low-noise (upper) bound on the measurement strength is precisely what we sharpen here into the quantitative redundancy ceiling of Eq.~~\eqref{Rmax_inertial}.

Beyond $t_{BA}$, the environment still records a path redundantly, and independent observers still agree with one another, but the agreed-upon path is now recoil-randomised and Brownian rather than deterministic. Equation~\eqref{objectivity_window} therefore predicts a crossover, at $t_{BA}$, from an objective \textit{Newtonian} trajectory to an objective \textit{stochastic} one -- a crossover set by photon recoil and, in principle, accessible in levitated optomechanical experiments~[\cite{Jain2016,GonzalezBallestero2021}], where $D_p$ is the measured recoil-heating coefficient and the passage from ballistic to diffusive motion is routinely resolved. The estimate above assumes an inertial coordinate (hence the $t^3$ recoil law) together with the heuristic threshold $\langle\Delta x_{BA}^2\rangle\sim\Delta x^2$; these fix the scaling and the existence of the window, though not its precise numerical prefactor.

\paragraph{What an experiment would measure.} Two features distinguish the crossover at $t_{BA}$ from the ballistic-to-diffusive crossover that is already routinely observed. First, that crossover is driven by collisions with the residual gas, at a rate set by the pressure, whereas the one discussed here is driven by the recoil of the probes that produce the record. It is isolated by working at pressures at which gas collisions are negligible compared with photon recoil, as in Ref.~[\mbox{%
\cite{Jain2016}}\hskip0pt%
], and it depends on the measurement in a definite way: since $D_p$ is proportional to the scattering rate, Eq.~\eqref{Dp_diffusion}, the condition $\langle\Delta x_{BA}^2\rangle\sim\Delta x^2$ applied to Eq.~\eqref{BA_wander} gives $t_{BA}\propto(m^2\Delta x^2/D_p)^{1/3}$, so that $t_{BA}$ scales as the inverse cube root of the probe intensity. Second, the redundancy cannot be read off a single detector. It requires that the scattered light be collected in several separate detectors, for instance in disjoint solid-angle segments, which play the role of the environment fragments, and that the trajectory be reconstructed from the record of each detector independently; $R_\delta$ is then the number of disjoint fragments from which the trajectory can be reconstructed to within $\Delta x$. The prediction of Eq.~\eqref{objectivity_window} is that for $\tau_D\lesssim t\lesssim t_{BA}$ these independent reconstructions agree with one another and with the Newtonian trajectory fixed by the initial conditions, and that beyond $t_{BA}$ they continue to agree with one another but no longer with the Newtonian trajectory. Finally, the estimate assumes that the particle moves freely during the observation, for example after it has been released from the trap. For a trapped particle the recoil heats the oscillator instead, the $t^3$ law of Eq.~\eqref{BA_wander} no longer applies, and the window would have to be recomputed (Appendix~\ref{app:backaction}).

\subsection{A Worked Example: The Free Particle}
\label{subsec:freeparticle}

To make the construction concrete, take a free particle ($V=0$), whose classical path is
$\mathbf{r}_{cl}(\tau)=\mathbf{r}_i+\mathbf{v}\,\tau$ with action $S_{cl}=\tfrac12 m v^2 t$.
Equation~\eqref{central_result} then gives the record likelihood
\begin{equation}
{P[\mathbf{r}_p|\mathbf{r}_{cl}]\propto\exp\!\left(-\frac{4\pi^2}{3\alpha^2}\!\int_0^t\!d\tau\,
|\mathbf{r}_p(\tau)-\mathbf{r}_i-\mathbf{v}\tau|^2\right),}
\label{eq:free-like}
\end{equation}
{a Gaussian centered on the straight-line trajectory with per-probe variance
$\sigma^2_{\Delta t}=3\lambda^2/8\pi^2$. The continuous record estimates $(\mathbf{r}_i,\mathbf{v})$
with a precision that sharpens as $1/M$ through Eq.~~\eqref{IM_shannon}, whereas a coarse-grained
which-cell record saturates at the pointer entropy after a few times $m_*\sim 3\lambda^2/\pi^2\Delta x^2$
probes (Eq.~~\eqref{cg_depth}) --- the distinction between estimation precision and redundant
objectivity in its simplest setting. Because $V=0$ the recoil is purely inertial, so the
back-action window of Sec.~\ref{subsec:backaction} applies in its $t^3$ form: the recorded path stays
deterministic for  $\tau_D\lesssim t\lesssim t_{\rm BA}={[3m^2\Delta x^4\tau_D/2\hbar^2]^{1/3}}$ and
carries at most  $R_{\max}\simeq A(\delta){(3/2)^{1/3}}(t_{\rm sp}/\tau_D)^{2/3}$ redundant records,
reproducing the dust-grain ($R_{\max}\sim10^{14}$) and {nanosphere ($R_{\max}\sim10^{5}$)}
estimates of Sec.~\ref{subsec:backaction}.}

The Gaussian suppression of Eq.~~\eqref{central_result} thus provides a microscopic, trajectory-level mechanism for Quantum Darwinism: repeated weak scattering generates redundant classical records, dynamically selects a pointer basis of classical trajectories, and drives a crossover from coherent path superposition to objective classical reality. Operationally, this means that multiple observers, each intercepting a disjoint fragment of the environment, can independently recover the same classical trajectory -- the defining signature of Quantum Darwinism. Quantum Darwinism has previously been formulated at the level of the reduced density matrix, for instance in the redundant recording of an oscillator's pointer states in quantum Brownian motion~[\cite{BlumeKohoutZurek2008}]. The present formulation instead works at the level of individual paths, with the objective and redundantly encoded entity being a single classical trajectory $\mathbf{x}_{cl}(\tau)$, selected as the fixed point of probe-averaged phase scrambling.

A path-integral description of \textit{individual} continuously monitored trajectories is also central to the stochastic path-integral (action) formalism of Chantasri, Dressel, and Jordan~[\cite{ChantasriDresselJordan2013,ChantasriJordan2015}], and its continuous-variable extension to a monitored oscillator~[\cite{KarmakarLewalleJordan2022}], in which the joint distribution of a measurement record and the conditioned trajectory is written as a phase-space path integral and extremised to yield the most-likely path. Our construction shares this record-conditioned, single-trajectory viewpoint, but is aimed at a different question. That body of work addresses the statistics, optimal estimation, and feedback control of \textit{one} observer's record; here, by contrast, the same continuous-monitoring kernel is used to ask whether the recorded trajectory is \textit{objective} -- redundantly available to \textit{many} independent observers -- so that redundancy, the pointer basis, and the mutual-information plateau, rather than the single most-likely path, are the objects of central interest. A second distinction is dynamical: the most-likely-path programme treats the conditioned trajectory as an estimator to be optimised, whereas we track the measurement back-action itself, which, through the recoil-driven momentum diffusion of Sec.~\ref{subsec:backaction}, sets a ceiling on how long a trajectory remains deterministic before it is randomised into Brownian motion, and hence on how redundantly it can be objectively recorded.

The many-observer side of this question has recently been sharpened in the pointer-state setting: redundant environmental records enforce a \textit{consensus} among observers who read independent fragments, so that any two observers with sufficient information agree on the same pointer state~[\cite{TouilYanZurek2025}]. Our construction asks the analogous question one level down, for an individual recorded trajectory rather than a pointer observable, and adds a dynamical limit absent from the ensemble picture: the recoil-set ceiling of Eq.~~\eqref{Rmax_inertial}, bounding how long a consensus about a trajectory can persist before back-action randomises it.

\section{Conclusions and Future Directions}
Historically, the quantum-to-classical transition has been approached through the correspondence principle [\cite{Shankar:102017,BOHR1928}], environment-induced decoherence [\cite{zurek_1991,zurek2003}], and the continuous measurement of quantum systems [\cite{tanmoy_pra,CavesMilburn}], as reviewed in the Introduction. The decoherence program is naturally phrased at the level of the ensemble-averaged density matrix rather than the single experiment; the path-integral formulation developed here is complementary to that picture: it yields the same probability functional over measurement records but organises it around individual system trajectories, so the distinction is one of emphasis rather than ontology.

Our approach rests on three ingredients: a sufficiently macroscopic system, weak continuous measurements, and a scattering process that carries information to the environment. Relaxing the first---taking a system far from the macroscopic limit, such as the $N$-slit interferometer---returns the standard decoherence picture: a strong which-path measurement scrambles the inter-path phases and leaves a density matrix diagonal in the pointer basis, equivalent to the fluctuating-phase formulation of Stern, Aharonov and Imry [\cite{Stern,TanWalls}]. The same scattering broadcasts the einselected information throughout the environment, where it is accessible to many observers, as in Quantum Darwinism [\cite{JessPrl2010,ZurekDarwinism2}].

It will be interesting to extend these ideas to study the quantum-to-classical transition and the onset of Quantum Darwinism for many-body systems. For the case of a bipartite system of spin and harmonic oscillator [\cite{sghose}], the entanglement between the two causes strong measurement back-action on the harmonic oscillator, and we cannot recover classical trajectories in this system, regardless of the continuous measurements. In our framework, the entanglement between constituent parts can be interpreted as a continuous mutual monitoring of subsystems via a coupling interaction. Therefore, each subsystem acts as a probe for others coupled to it. In such an extended, mutually monitored system the smooth weak-to-strong measurement crossover found here for a single trajectory could sharpen into a genuine measurement-induced phase transition, with the entanglement structure of the collective state---rather than a single-particle suppression factor of Eq.~~\eqref{central_result}---acting as the order parameter that separates a coherent quantum regime from one of redundant, objective classical records. The degree to which each of these subsystems is macroscopic in comparison to the entanglement strength will determine whether or not the collective motion can be described as classical. It could be the case that a few degrees of freedom exhibit classical behaviour yielding classical trajectories while others behave in the ensemble sense. This will also help us define the ``true'' classical limit of a many-body quantum system [\cite{PhysRevE.85.036208}]. As we have shown, the problem of taking the classical limit is much richer than merely taking $\hbar\to0$ and involves an interplay of system coupling, degree of entanglement and the relative actions of the subsystems. What kind of information then proliferates in the environment in a Darwinian sense will be of significant interest to researchers working in quantum simulations, quantum foundations and many-body physics. Finally, it is worth mentioning the connections of our work to the emergence of many-body classical chaos from the underlying quantum mechanics and the fundamental questions regarding the generation of complexity and the emergence of classical Kolmogorov--Sinai entropy in many-body quantum systems.

Understanding how information is redundantly encoded in the environment, and in what form, becomes a deep question with relevance for quantum foundations, quantum simulations, and the theory of complex systems. We made part of this question concrete in Sec.~\ref{sec:darwinism_q2c} above:  for an unbounded continuous record the information grows only logarithmically with the number of probes , Eq.~ \eqref{IM_shannon}, and the redundancy only as a weak power of it, Eq.~\eqref{Rscale}, whereas the redundancy grows linearly, at a rate set by the decoherence time, once the record is coarse-grained to a bounded classical alternative, Eq.~~\eqref{locred_main} -- and the very back-action that establishes this redundancy was shown to place a firm ceiling, Eq.~~\eqref{Rmax_inertial}, on how long any single trajectory can remain objective before its own recoil randomises it. These developments highlight the broader connection between quantum information, measurement-induced dynamics, and classical statistical complexity. But they also invite a question that the preceding analysis, for all its precision, does not address: what happens when this redundancy is withheld?

Throughout this chapter, Quantum Darwinism has appeared in its natural role --- as the mechanism by which a preferred basis becomes objective. Each scattering event between the system and the photon probe imprints a record of the system's position onto the probe's scattered state. As these records accumulate across many probe photons, as many fragments of the environment each carry consistent information about the same classical observable, the pointer basis of the system is effectively made public. An observer with access to any sufficiently large fragment of the environment can identify not just the eigenvalues of the system's state but the very basis in which those eigenvalues are realised. This is the operational content of Darwinism: the basis ceases to be a private property of the system and becomes a shared, objective, classical fact. This chapter has shown how that process unfolds dynamically --- how weak continuous measurement suppresses non-classical paths, concentrates probability amplitude near the classical trajectory, and generates the environmental records from which objectivity grows. But in doing so, it has also shown us, implicitly, what is at stake when the process is interrupted. The emergence of a classical world requires not just decoherence --- the suppression of off-diagonal coherences --- but Darwinism: the active broadcasting of basis information into the environment. Decoherence without Darwinism produces a mixed state whose pointer basis is, in principle, determined, but not publicly available. The state appears classical; the basis remains hidden. Whether this distinction, between the state being classical and the basis being known, has operational consequences is the subject of the remainder of this thesis.

The natural next question, then, is not merely descriptive but operational: can we harness the \emph{absence} of Darwinism as a resource? If the failure of environmental redundancy means that a system's pointer basis remains hidden --- unknown not just to external observers but not recoverable from the circuit description by any efficient method presently known --- then that hiddenness might itself be put to work. A state that appears classical, in the sense of carrying no correlations, but whose diagonalising basis is secret, might enable tasks that are impossible for a genuinely classical system. It might be the  source of a computational advantage that survives even after all discord and all entanglement have vanished from the state. This is  the question taken up in the remaining chapters. 

In Chapter 5, we show that computation involving purely concordant states—states with zero quantum discord that are diagonal in some local product basis and carry no quantum correlations—nevertheless resists the known classical simulation strategies when the diagonalising basis is unknown. The mechanism we have studied in this chapter, environmental scattering that generates redundant records and makes a basis objective, enters there as an analogy: it supplies basis information of the kind those strategies lack. When such information is available, in the oracle model of Chapter~5, basis tracking is efficient. When it is not, the known simulation strategies can stall, and what looks like a classical mixed state retains a quantum character whose computational significance is the open question of Conjecture~\ref{conj:main}.

Chapter~6 then gives this degeneracy an index. We introduce the Basis Ambiguity
Measure $\beta$, the normalised total multiplicity of the degenerate sectors of a
concordant state on a gate support, which indexes the degeneracy that leaves the basis free. We prove an existence criterion, constructive in both directions: on supports of two or more subsystems, a concordance-preserving gate defeating  the Local Basis Finder exists if and
only if $\beta > 0$.  We also show that a
theory in which basis ambiguity is universally absent, and any two pure states are connected by a reversible transformation, has a simplex state space and
lacks the continuity content of Hardy's fifth axiom. The boundary between classical and
quantum computational power, in the regime of zero-discord states, is conjectured to be drawn not by
entanglement or discord but by whether this degeneracy can be identified efficiently (Conjecture~3 of Chapter~5).
      \chapter{Basis Objectivity, Quantum Darwinism, and the Classical Simulability of Concordant Quantum Dynamics}
\label{chap}

\section{Introduction}
One of the central goals of quantum information science is to identify the physical principles that distinguish genuinely quantum information processing from its classical counterpart. Considerable progress has been made through the identification of resources such as entanglement, quantum discord, contextuality, and magic states. Despite these advances, the precise location of the quantum--classical boundary remains an active area of research, particularly in situations where conventional quantum correlations are absent.

A striking example is provided by concordant quantum computation. Concordant states possess zero quantum discord across every subsystem and are therefore diagonal in a tensor product of local bases. Since these states contain neither entanglement nor discord, one might naturally expect them to admit efficient classical simulation. Indeed, Eastin [\cite{eastin2010simulating}] demonstrated that a broad class of concordant computations---those in a conventional form, with a product input state diagonal in the computational basis, gates of support at most two qubits, and terminal single-subsystem measurements---can be simulated efficiently on a classical computer. However, the simulation requires more than knowledge of the probability distribution associated with the state. The simulator must also identify and track the local basis in which the state remains diagonal throughout the computation.

This requirement reveals an unexpected feature of concordant dynamics. Although the state possesses only classical correlations, efficient simulation is obstructed whenever the relevant local basis cannot be uniquely identified. The obstacle arises from degeneracies in the density operator: when the branches of the state are not distinguished by their weights---or, when the gate acts only on part of the register, by the operators conditioned on the remainder---multiple local product bases may diagonalise the same state, and the simulation algorithm faces a basis-selection problem that has no counterpart in classical probability theory. The resulting obstruction is not associated with entanglement or discord but with the non-uniqueness of basis descriptions permitted by the geometry of quantum state space.

Remarkably, a closely related problem appears in the foundations of quantum mechanics. The emergence of classical reality requires not only the suppression of quantum coherence but also the emergence of an objective description of physical systems. Decoherence theory explains how interactions with the environment suppress interference between preferred pointer states. However, decoherence alone does not explain why multiple independent observers can consistently agree on the state of a system. Decoherence and environment-induced superselection (einselection) address basis ambiguity by selecting a preferred set of pointer states. Quantum Darwinism extends this framework by showing how information about these pointer states becomes redundantly encoded in the environment, enabling multiple observers to access the same classical information independently [\cite{Zurek2009}]. Through this proliferation of information, many observers can independently infer the same properties of a system without disturbing it. The result is an operational notion of objectivity.

The central observation of this chapter is that the basis-selection problem encountered in concordant simulation bears a direct resemblance to the preferred-basis problem addressed by Quantum Darwinism. In the former case, the question is: which basis should the simulator track? In the latter case: which basis becomes objectively real? Both problems originate from the fact that a density matrix alone need not determine a unique basis. In both situations, the essential challenge is selecting a physically meaningful basis from a larger set of mathematically admissible alternatives.

Motivated by this parallel, this chapter develops the notion of basis objectivity as a computational resource. We argue that efficient simulation requires not merely the existence of a diagonal representation but the existence of a uniquely identifiable one. Quantum Darwinism provides a physical mechanism for selecting such a basis through redundant environmental encoding. The information supplied by the Darwinian mechanism is closely related to the information required by concordant simulation algorithms: in the oracle model of Section~\ref{sec:oraclemodel} it is sufficient for them (Proposition~\ref{prop:darwinres}), while whether it is necessary is the open direction of Conjecture~\ref{conj:main}. Since several inequivalent formalisations of ``Darwinian objectivity'' exist in the literature, we are careful throughout to state which one we assume; our results rest on the \emph{spectrum broadcast structure} (SBS) of Korbicz, Horodecki, and Horodecki [\cite{korbicz2013objectivitystatebroadcastingorigins}], which is strictly stronger than the information-theoretic redundancy condition of Quantum Darwinism proper (see Section~\ref{sec:definitions}). Section~\ref{sec:contribution} states explicitly how the contribution of this chapter is related to the prior work of Eastin and of Cable and Browne.

The chapter is organised as follows. Section~\ref{sec:concordant_computation} reviews concordant computation, the role of degeneracy, and Eastin's simulation algorithm, including the precise mechanism by which the degeneracy check becomes intractable for gates on three or more qubits, and closes by locating our contribution relative to prior work. Section~\ref{sec:hardy} connects the origin of basis ambiguity to Hardy's axiomatic reconstruction of quantum mechanics. Section~\ref{sec:darwinism} reviews Quantum Darwinism and spectrum broadcast structure, fixes the conventions used in the remainder of the chapter, and proposes the interpretation of the Darwinian record as a basis-selection oracle for concordant simulation. Section~\ref{sec:basis_objectivity} develops the notion of basis objectivity as a computational resource and states the main conjecture, together with a discussion of the evidence for its converse direction. Section~\ref{sec:conclusion} concludes with a discussion of implications.

\section{Concordant Computation and the Basis Identification Problem}
\label{sec:concordant_computation}

\subsection{Concordant States and Discord}
Quantum discord, introduced by Ollivier and Zurek [\cite{PhysRevLett.88.017901}] and further studied in various contexts [\cite{Madhok2015-rd,doi:10.1142/S0217979213450410,PhysRevLett.100.050502,PhysRevA.83.032323}], quantifies nonclassical correlations beyond entanglement. For a bipartite state $\rho_{AB}$, the discord $D(B|A)$ measures the discrepancy between two classically equivalent expressions for mutual information.  The discord $D(B|A)$ vanishes if and only if the state is classical with respect to $A$, i.e., when it can be written as
 \begin{equation}
{\rho_{AB} = \sum_i p_i\, |a_i\rangle\langle a_i| \otimes \rho_B^{(i)},}
\label{eq:zero_discord}
\end{equation}for some orthonormal basis $\{|a_i\rangle\}$ of $A$ and some states $\rho_B^{(i)}$ of $B$; this is the classical--quantum form introduced in Chapter~2. The discord vanishes in both directions, $D(B|A)=D(A|B)=0$, if and only if the state takes the classical--classical form $\rho_{AB}=\sum_{ij}p_{ij}|a_i\rangle\langle a_i|\otimes|b_j\rangle\langle b_j|$ for some orthonormal bases $\{|a_i\rangle\}$ and  $\{|b_j\rangle\}$. The concordant states considered below satisfy this two-sided condition across every bipartition.

A \emph{concordant} state is one with zero discord across every bipartition of its subsystems [\cite{eastin2010simulating}]. For $N$ subsystems, this takes the form
\begin{equation}
\rho = \sum_{k_1,\ldots,k_N} p(k_1,\ldots,k_N) \Pi^{(1)}_{k_1} \otimes \cdots \otimes \Pi^{(N)}_{k_N},
\label{eq:concordant_state_proj}
\end{equation}
where $\{\Pi^{(j)}_{k_j}\}$ are orthogonal rank-one projectors for each subsystem $j$. (We use $\Pi$ uniformly for rank-one projectors throughout this chapter.) Equivalently,
\begin{equation}
\rho = \sum_{\vec{x}} p(\vec{x}) U |\vec{x}\rangle\langle\vec{x}| U^\dagger,
\label{eq:concordant_state_unitary}
\end{equation}
where $U = U^{(1)} \otimes \cdots \otimes U^{(N)}$ is a local unitary. Throughout, $d$ denotes the local Hilbert-space dimension of each subsystem ($d = 2$ for qubits); all statements hold for qudits unless otherwise noted. A concordant computation is one in which the state remains concordant at every step.

\subsection{Structure of Concordance-Preserving Gates and Basis Ambiguity}
The basis-identification problem originates from the structure of concordance-preserving gates. The following proposition characterises the most general form of a gate that maps one concordant state to another. It builds on Eastin's observation that such a gate acts on the state as a change of product eigenbasis together with a permutation of the eigenvalue labels [\cite{eastin2010simulating}]; the block-diagonal factor is made explicit here, and we give the argument in the notation used throughout this chapter, for completeness.

\begin{proposition}\label{prop:concordance_preserving}
Let
\begin{equation}
\rho^{t-1} = \sum_{\vec{i}} p_{\vec{i}} \Pi^{t-1}_{\vec{i}}
\end{equation}
be a concordant state, where
\begin{equation}
\Pi^{t-1}_{\vec{i}} = U_{t-1} |\vec{i}\rangle\langle\vec{i}| U_{t-1}^\dagger
\end{equation}
are rank-one product projectors defining the local basis. Suppose a gate $G_t$ acts such that
\begin{equation}
\rho^{t} = G_t \rho^{t-1} G_t^\dagger
\end{equation}
remains concordant. Then
\begin{equation}
G_t = U_t P_t B_t U_{t-1}^\dagger,
\label{eq:gate_degenerate}
\end{equation}
where $U_t$ is a local unitary, $P_t$ is a permutation matrix, and $B_t$ is block-diagonal with respect to the eigenspaces of $\rho^{t-1}$. In particular:
\begin{enumerate}
\item If the spectrum of $\rho^{t-1}$ is non-degenerate, every block is one-dimensional and $B_t$ reduces to a diagonal phase matrix $D_t$ in the basis $\{\Pi^{t-1}_{\vec{i}}\}$, so that
\begin{equation}
G_t = U_t P_t D_t U_{t-1}^\dagger .
\label{eq:gate_nondegenerate}
\end{equation}
The factor $D_t$ acts trivially on $\rho^{t-1}$ but is not in general the identity operator, and cannot in general be absorbed into $U_t$, since a diagonal unitary in a product basis need not factorise as a tensor product of local unitaries.
\item If $\rho^{t-1}$ possesses degenerate eigenspaces, the corresponding blocks of $B_t$ have dimension greater than one and $B_t$ may act as an arbitrary unitary within them.
\end{enumerate}
\end{proposition}

\begin{proof}
Since $\rho^{t}$ is concordant and unitarily equivalent to $\rho^{t-1}$, there exist a local basis $U_t$ and a permutation $P_t$ of the labels such that
\begin{equation}
\rho^{t} = \sum_{\vec{i}} p_{\vec{i}} \Pi^{t}_{P_t(\vec{i})},
\qquad
\Pi^{t}_{\vec{i}} = U_t |\vec{i}\rangle\langle\vec{i}| U_t^\dagger .
\end{equation}
Unitary evolution preserves the spectrum of the density matrix. Consequently, $G_t$ can only rearrange eigenspaces corresponding to the eigenvalues $\{p_{\vec{i}}\}$. If the spectrum is non-degenerate, every eigenspace is one-dimensional. Therefore each projector $\Pi^{t-1}_{\vec{i}}$ must be mapped onto a unique projector $\Pi^{t}_{P_t(\vec{i})}$ carrying the same eigenvalue:
\begin{equation}
G_t \Pi^{t-1}_{\vec{i}} G_t^\dagger = \Pi^{t}_{P_t(\vec{i})}.
\label{eq:projector_map}
\end{equation}
Equation~\eqref{eq:projector_map} determines the action of $G_t$ on each one-dimensional eigenspace only up to a phase, since $\Pi^{t}_{P_t(\vec{i})}$ is invariant under multiplication of the corresponding eigenvector by a phase. Collecting these phases into a diagonal matrix $D_t$ gives Eq.~\eqref{eq:gate_nondegenerate}. (That the phase freedom cannot be dropped is seen from the controlled-$Z$ gate, which is diagonal in the computational basis and therefore concordance-preserving, yet, acting on a non-degenerate state diagonal in the computational basis (so that $U_{t-1}=\mathbb{I}$), is not of the form  $U_t P_t$ for any local  $U_t$ and any permutation $P_t$. Without fixing $U_{t-1}$ no such statement holds, since $\mathrm{CZ}=(\mathbb{I}\otimes H)\,\mathrm{CNOT}\,(\mathbb{I}\otimes H)$ and CNOT is a permutation.)

If the spectrum contains degeneracies, several projectors correspond to the same eigenvalue. In this case, the eigenspace associated with that eigenvalue is invariant under arbitrary unitary rotations. Let $B_t$ denote a unitary acting within each eigenspace. Since such an operation leaves the density matrix unchanged, the most general concordance-preserving transformation consists of a permutation of eigenspaces together with an arbitrary block-diagonal unitary acting inside them, giving Eq.~\eqref{eq:gate_degenerate}.
\end{proof}

The distinction between the two cases in Proposition~\ref{prop:concordance_preserving} is fundamental. In the non-degenerate case the local basis is uniquely determined by the state, the residual freedom in $D_t$ being physically inert. In the presence of degeneracy, however, the additional freedom represented by $B_t$ means that the state fixes neither its eigenbasis inside a degenerate sector nor the decomposition of the gate: admissible gates with different $B_t$ act identically on the state and differently on its basis vectors. The state therefore no longer determines a unique decomposition  (Fig.~\ref{fig:concordant_graphics}). This freedom is what we call basis ambiguity, here and in Chapter~6. It is not the same as non-uniqueness of the local product basis in which the state is concordant: that basis fails to be unique only when two basis vectors of a single subsystem are degenerate for every value of the remaining labels, as for a maximally mixed qubit. In the example of Appendix~\ref{LBF_failure} the product basis is unique before and after the gate (for $p_{00}\neq p_{01}$), and the gate nevertheless defeats the Local Basis Finder.

\paragraph{Degeneracy relative to the gate support.} A clarification of the notion of degeneracy is needed here, because it will be used at two different levels in this chapter and the next. When the gate acts on the entire register, the branches of the state are labelled by their probabilities alone, and two branches are degenerate in the relevant sense exactly when those probabilities coincide---ordinary spectral degeneracy. When the gate has support $b$ on only part of the register, with remainder $a$, the state may be written as
\begin{equation}
\rho = \sum_{\vec{x}} \tilde{\rho}^{(a)}_{\vec{x}} \otimes \Pi^{(b)}_{\vec{x}},
\qquad
\tilde{\rho}^{(a)}_{\vec{x}} = p_{\vec{x}}\, \rho^{(a)}_{|\vec{x}},
\label{eq:conditional_form}
\end{equation}
and the role played by the eigenvalue of a branch is taken over by the unnormalised conditional operator $\tilde{\rho}^{(a)}_{\vec{x}}$ on the remainder. Two branches are then degenerate in the relevant sense when these operators coincide; we refer to this as \emph{generalised}, or subspace, degeneracy, and it reduces to ordinary spectral degeneracy when $b$ is the whole register. Coincidence of the conditional operators implies equality of the corresponding probabilities, since $p_{\vec{x}} = \operatorname{tr} \tilde{\rho}^{(a)}_{\vec{x}}$, but the converse does not hold: branches of equal weight whose conditional operators differ confer no freedom on the basis of $b$. Throughout this chapter we speak of degeneracy in this generalised sense, and Chapter~6 makes it quantitative.

This basis ambiguity lies at the heart of concordant simulation. Although the probabilities associated with degenerate basis states are identical, the simulator must still determine which basis states belong to the same degenerate sector before constructing the decomposition of the gate. The identification of these degenerate sectors forms the central basis-tracking problem addressed by Eastin's simulation algorithm.

\subsection{The Simulation Requirement}
\label{sec:simulation_requirement}
Eastin's classical simulation strategy [\cite{eastin2010simulating}] rests on the following observation. Since eigenvalues are preserved under unitary conjugation, the effect of any gate $G_t$ on a concordant state is equivalent to two operations: a change of the local product eigenbasis from $U_{t-1}$ to $U_t$ and a permutation $P_t$ of the eigenvalues, as in Eq.~\eqref{eq:gate_nondegenerate}. The simulation then proceeds by Monte Carlo sampling: draw an initial basis state $|\vec{i}\rangle$ with probability $p^0_{\vec{i}}$, apply the accumulated permutation $P = P_T \cdots P_1$ to obtain $\vec{j}$, and measure in the final basis $U_T$. This is efficient provided the decomposition can be found at each step.

In the degenerate case of Eq.~\eqref{eq:gate_degenerate}, the block-diagonal factor $B_t$ does not alter the sampled distribution---degenerate basis states carry equal probabilities, so \emph{any} choice of basis within a degenerate eigenspace yields the correct output statistics.  Since $B_t$  commutes with $\rho^{t-1}$, the gate $G_t$ and $U_tP_tU_{t-1}^\dagger$ act identically on $\rho^{t-1}$, so the algorithm may proceed as if $B_t$ were absent. What the algorithm cannot avoid is determining \emph{which} basis states span a common degenerate eigenspace, since without this knowledge no valid decomposition of $G_t$ can be constructed at all.

The essential bottleneck is therefore not the probability evolution but the basis tracking: finding $U_t$ such that $V = U_t^\dagger G_t U_{t-1}$ is a permutation matrix up to an admissible block-diagonal factor, $V=P_tB_t$ (a diagonal phase matrix, $B_t=D_t$, when there is no degeneracy).

\subsection{The Degeneracy Check and Its Complexity}
\label{sec:degeneracy_check}
The degeneracy check is equivalent to asking: does the permutation $Q$ (swapping two candidate basis states) commute with $\rho^0$, given the accumulated circuit history? Specifically, with accumulated permutation $P = P_{t-1}\cdots P_1$ and $A := P^\dagger Q P$, which satisfies $A^2 = \mathbb{I}$ and hence $A^\dagger = A$,
\begin{equation}
\rho^0 = A\, \rho^0 A .
\label{eq:degeneracy_check}
\end{equation}
The complexity of this check depends critically on the structure of $A = P^\dagger Q P$.

\begin{theorem}[~\cite{eastin2010simulating}]\label{thm:eastin}
For concordant circuits composed of gates acting on one or two qubits, the accumulated permutation $P^\dagger Q P$ is an affine involution on binary vectors. By Lemma~4 of [\cite{eastin2010simulating}], the check~\eqref{eq:degeneracy_check} reduces to $O(n)$ evaluations on standard basis vectors and is therefore efficient.
\end{theorem}

\begin{remark}[Hardness for larger gate support]\label{rem:hardness}
For gates acting on three or more qubits, $P^\dagger QP$ need not be affine: the accumulated permutation can implement arbitrary Boolean functions on binary vectors. Eastin shows that a general means of testing Eq.~\eqref{eq:degeneracy_check} would imply the ability to solve 3-SAT by choosing $P$ to implement a Boolean formula, $Q$ to copy the result onto an ancillary qubit, and $\rho_0$ to consist of unbiased input qubits together with maximally biased ancillas, so that the check fails precisely when the formula is satisfiable~[\cite{eastin2010simulating}].
The check is therefore NP-hard (under Turing reductions; since it fails exactly on the satisfiable instances, deciding that it passes is, more precisely, coNP-hard). We note the attribution carefully: the breakdown of the
affine structure for gates of support three or more, and the resulting intractability of
the check, are observed by Eastin [\cite{eastin2010simulating}]; the reduction as
formulated here in terms of Eq.~\eqref{eq:degeneracy_check} is our restatement of that
observation. Consequently, no efficient extension of Eastin's simulation to gates of
\emph{arbitrary} support is known, although, as noted in Section~\ref{sec:contribution},
restricted extensions are known.
\end{remark}

The key insight is that the hardness is \emph{not} in choosing among valid $U_t$ once the degenerate subspace is known---any choice within the degenerate subspace gives a valid permutation and the correct output distribution, since degenerate states have equal probabilities. The hardness is entirely in \emph{identifying} the degenerate subspace from the accumulated circuit history encoded in $P$.

This observation provides a unified perspective on both Eastin's algorithm [\cite{eastin2010simulating}] and the Local Basis Finder (LBF) framework of Cable and Browne [\cite{Cable_2015}]. Eastin's method is fundamentally predicated on identifying the degeneracy in the pre-gate state $\rho^{t-1}$ to eventually determine the final basis $U_t$ and the permutation $P_t$. As shown above, finding this degeneracy structure from the accumulated circuit history becomes computationally intractable.

Conversely, Cable and Browne approached the problem from a complementary direction by focusing entirely on the gate itself. The LBF framework does not explicitly check for degeneracy in the pre-gate state; instead, it attempts to directly reconstruct the decomposition of the gate $G_t$ by tracking how computational basis projectors evolve. This reformulation is powerful: building on Eastin's work, Cable and Browne develop a framework in which a strictly larger class of concordant computations is shown to admit efficient simulation, including extensions to gates of larger support and to qudits, provide alternative proofs of Eastin's main results with an emphasis on the exactness of the simulation, and analyse in detail the arithmetic complexity of solving the resulting equations. However, in the presence of the block-diagonal unitary $B_t$---which, according to Eq.~\eqref{eq:gate_degenerate}, is physically allowed precisely when the pre-gate state possesses degeneracy---the direct decomposition of $G_t$ also becomes inefficient and generally fails to yield a unique solution.

Deep down, both approaches are searching for the exact same artifact: the final local basis $U_t$ in which the state remains concordant. This search becomes computationally hard due to the exact same underlying physical phenomenon. For Eastin, it manifests as the algorithmic hardness of identifying the degenerate subspaces of the pre-gate state; for Cable and Browne, it manifests as the unresolvable ambiguity introduced by $B_t$ in the gate decomposition. In both paradigms, it is the continuous basis freedom within degenerate subspaces that derails efficient classical simulability.

\subsection{Relation to Prior Work and the Contribution of This Chapter}
\label{sec:contribution}

It is worth stating explicitly at this point what is taken from prior work and what is contributed here, since the distinction is easily blurred by the fact that all three treatments concern the same algorithmic object.

\paragraph{What prior work contributed:} Eastin [\cite{eastin2010simulating}] shows that concordant computations in a conventional form, composed of gates of support at most two, are efficiently simulable, that the bottleneck is the identification of the degeneracy structure, and that a crucial component of the argument does not extend to gates of larger support. Cable and Browne [\cite{Cable_2015}] recast the problem in terms of the gate rather than the state, extend efficient simulation to a larger class of concordant computations---including larger gates and qudits---under restrictions on the admissible states, and delimit where their approach fails. In both cases the obstruction is characterised \emph{operationally}: it is a statement about what a particular algorithm can and cannot compute.

\paragraph{Contribution of this thesis:} This thesis  proposes a candidate for the resource that the obstruction is the absence of, and does so from first principles rather than from the structure of either algorithm. Three steps are involved.
\begin{enumerate}
\item Both algorithms are searching for the same artifact, a uniquely identifiable local product basis $U_t$. The reason such a basis may fail to exist is not a limitation of either method but a property of quantum state space: the continuous freedom that Hardy's continuity axiom grants within a degenerate subspace (Section~\ref{sec:hardy}). The  basis ambiguity is therefore theory-level, not algorithm-level, and  is absent in any theory whose state space is a simplex; whether it makes classical simulation hard is direction~(ii) of Conjecture~\ref{conj:main}.
\item The missing ingredient can be named and characterised. We call it \emph{basis objectivity} (Definition~\ref{def:basis_objectivity}), and show that it decomposes into two parts living on two different axes: the record classes supplied by an SBS environment, which is a property of the state, and the interaction map supplied by $H_{SE}$, which is a property of the dynamics (Section~\ref{sec:prior_notions}). Neither alone suffices. To our knowledge this state-level layer of objectivity has not previously been isolated in the Darwinism literature.
\item If that information is supplied, basis tracking is efficient. In the oracle model of Section~\ref{sec:oraclemodel}, Proposition~\ref{prop:darwinres} shows that the degenerate-sector partition on the gate support is all that the simulator lacks: given it, each update costs a number of operations independent of $n$ and $T$.
\end{enumerate}

\paragraph{What is not claimed.} The identification above is sufficient rather than necessary: we show that possessing basis objectivity resolves the obstruction, and we do not show that lacking it makes every classical simulation strategy fail. That statement is direction~(ii) of Conjecture~\ref{conj:main} and remains open; Section~\ref{sec:converse} sets out the evidence for it and what a proof would require. Nor is the resolution of Proposition~\ref{prop:darwinres} a solution of Eastin's open problem in the standard model, since it presupposes physical access to the environmental record. The contribution is thus a first-principles identification of \emph{what} information resolves the basis-selection problem, together with a quantitative account of how little of it suffices; Chapter~6 turns the identification into a measure.

 \begin{figure}[htbp]
    \centering
    \includegraphics[width=.99\linewidth]{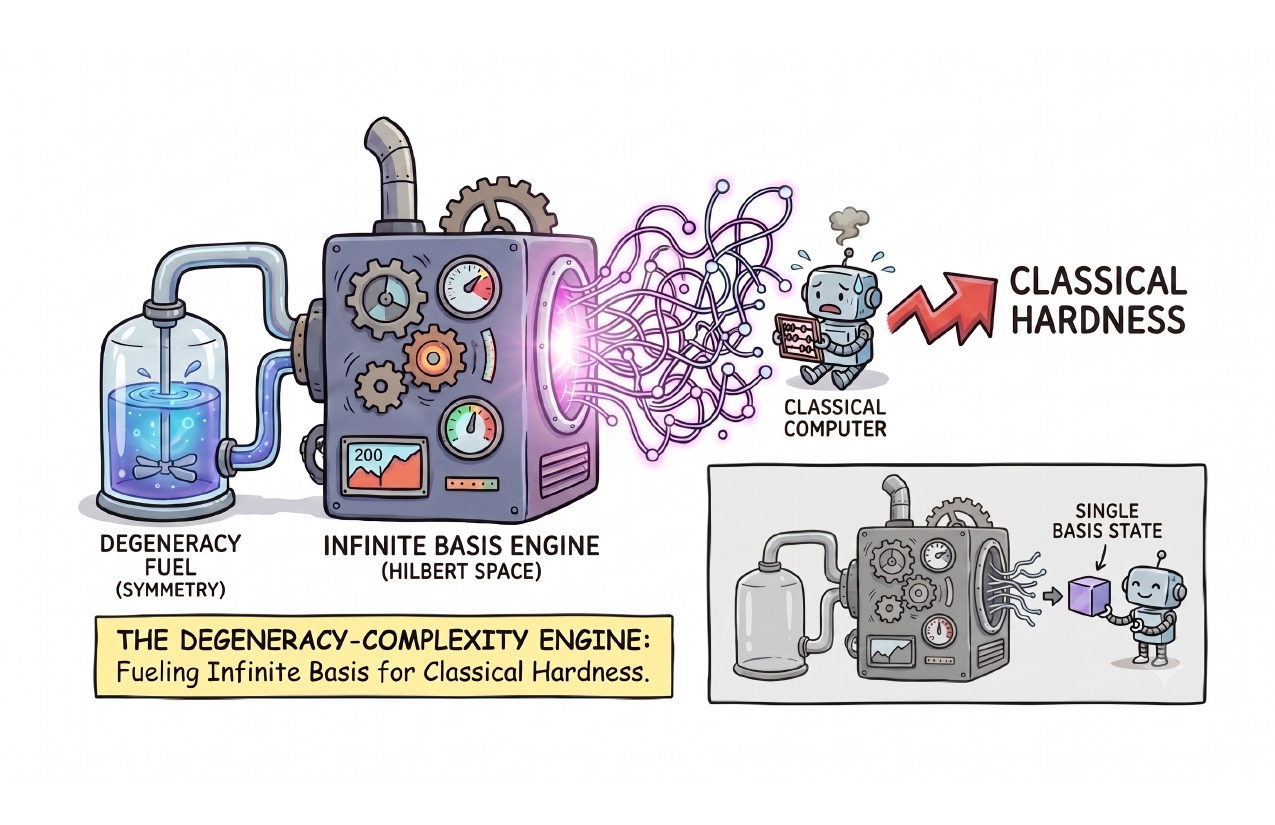}
    \caption{Schematic of the central idea of this chapter. Degeneracy of the state on a
gate support is what permits a concordance-preserving gate to carry a
non-trivial block-diagonal factor, so that the decomposition of the gate is no longer fixed by
the state alone: the admissible gate factors form a continuous manifold. The classical simulator is then faced with a basis-selection problem, as
it must identify which basis labels share a degenerate sector before the gate can be
decomposed, and no efficient general method for doing so is known. When the degeneracy
is absent, or has been resolved, a single basis is singled out (inset), and the step is
efficiently simulable by basis tracking. Degeneracy is therefore the source of the
residual quantum character of concordant computation, even though such states carry
neither entanglement nor discord. Whether it is resolved --- in physical terms, whether
Darwinian records of the basis exist --- is what the remainder of this chapter analyses,
and Chapter~6 turns the amount of freedom left in the basis into a measure.
(This graphical representation was generated using Gemini AI.)}
    \label{fig:concordant_graphics}
\end{figure}

\section{Hardy's Axioms and the Origin of Basis Ambiguity}
\label{sec:hardy}

The basis ambiguity described above is not an accident. It is a direct consequence of the structure of quantum theory as distinguished from classical probability theory by Hardy's axioms [\cite{hardy2001quantum}].

Hardy showed that the only difference between quantum and classical physics, when viewed as theories of probability over pure states, is that quantum theory permits continuous reversible transformations between pure states while classical theory does not. In classical probability theory, pure states form a discrete perfectly distinguishable set---the vertices of a simplex---and any mixed state admits a unique decomposition into pure states. In quantum theory, the state space is not a simplex, and degenerate mixed states admit continuously many equivalent decompositions.

\begin{remark}[Distinguishability of classical pure states]\label{lem:classical_pure}
In classical probability theory, any two distinct pure states are perfectly distinguishable in a single shot. A pure state in classical theory represents a complete specification of the system, so two distinct pure states must be perfectly distinguishable; pure states that were not would imply a nonzero probability of confusing two complete specifications of the system. Formally, this is the statement that the state space of a classical system is a simplex whose vertices are the pure states, in the framework of generalised probabilistic theories [\cite{PhysRevA.75.032304}]; in Hilbert-space language, perfect single-shot distinguishability is precisely orthogonality. We record this as a remark rather than a lemma, since we use it only as the defining property of the classical case.
\end{remark}

\begin{corollary}[of Remark~\ref{lem:classical_pure}]\label{cor:classical_basis}
In classical probability theory, the pure-state decomposition of any state---and hence the analogue of the product basis underlying a concordant state---is unique.
\end{corollary}

\begin{proof}
In the framework of generalised probabilistic theories [\cite{PhysRevA.75.032304}], a classical system is represented by a simplex whose vertices are the pure states of Remark~\ref{lem:classical_pure}. A point in a simplex has a unique convex decomposition into vertices; hence any classical mixed state determines its pure-state decomposition uniquely, and there is no freedom in the choice of ``basis.''
\end{proof}

In the framework of Generalised Probabilistic Theories [\cite{PhysRevA.75.032304}], classical systems are represented by simplices whose vertices are mutually distinguishable pure states. Any mixed state admits a unique decomposition into these vertices. Quantum state spaces are not simplices: non-orthogonal pure states exist within degenerate subspaces, and a degenerate mixed state admits infinitely many equivalent decompositions related by continuous unitaries acting within the degenerate subspace.

The basis freedom within degenerate sectors, which is what obstructs Eastin's simulation, is therefore a direct consequence of Hardy's continuity axiom. Dropping that axiom---restricting to a discrete classical world---eliminates this freedom (degeneracy in the sense of equal probabilities remains, but is then harmless) and makes the product basis unique.  This connection to Hardy's axioms is developed quantitatively in Chapter~6.

\section{Quantum Darwinism, Spectrum Broadcast Structure, and the Basis-Selection Oracle}
\label{sec:darwinism}

\subsection{The Preferred-Basis Problem and Decoherence}
The preferred-basis problem has a long history in quantum foundations. A density matrix may admit many equivalent diagonal representations. Decoherence theory addresses this by showing how the system--environment interaction selects certain states---the pointer states---that are stable under environmental monitoring [\cite{Zurek1981_pointer,Zurek1982,zurek2003}]. The interaction Hamiltonian $H_{SE}$ determines which system observables commute with, or are least perturbed by, the environmental interaction. These observables define the pointer basis.

However, decoherence alone selects the pointer states at the level of the system. It does not explain why multiple independent observers, each accessing different parts of the environment, all agree on the same basis.

\subsection{Quantum Darwinism and Spectrum Broadcast Structure: Definitions and Conventions}
\label{sec:definitions}

Because several inequivalent formalisations of objectivity coexist in the literature, we now
fix our conventions precisely. Let $S$ be the system and let the environment
$E = E_1 \otimes \cdots \otimes E_M$ be partitioned into fragments; write $F \subseteq E$ for a
fragment comprising a fraction $f$ of the environment.

Quantum Darwinism [\cite{Zurek2009,Zurek2014}] holds, with error $\delta$ and redundancy
$R_\delta$, when the quantum mutual information between the system and a typical fragment
satisfies
\begin{equation}
I(S{:}F) \geq (1-\delta) H(S) \qquad \text{for typical fragments of size } f_\delta,
\label{eq:qd_condition}
\end{equation}
where $H(S)$ is the system's von Neumann entropy and $R_\delta = 1/f_\delta$ counts the number
of disjoint fragments from which nearly complete classical information about the pointer
observable can be extracted independently
[\cite{Zurek2009,BlumeKohoutZurek2008,Brandao2015}]. The characteristic signature is the
``classical plateau'' of $I(S{:}F)$ at $H(S)$ over a wide range of fragment sizes.

A strictly
stronger, structural notion is the spectrum broadcast structure (SBS) of Korbicz, Horodecki,
and Horodecki [\cite{korbicz2013objectivitystatebroadcastingorigins}], in which the joint
system--environment state, after tracing out any unobserved part of the environment, takes the
form
\begin{equation}
\rho_{S E_1 \cdots E_M} = \sum_i p_i |i\rangle\langle i|_S \otimes \rho^{(i)}_{E_1} \otimes \cdots \otimes \rho^{(i)}_{E_M}, \qquad \rho^{(i)}_{E_k} \perp \rho^{(j)}_{E_k} \text{ for } i \neq j,
\label{eq:sbs_condition}
\end{equation}
where $\{|i\rangle\}$ is the pointer basis and $\perp$ denotes mutually orthogonal supports.
Orthogonality of the conditional fragment states means that each observer, measuring their own
fragment, can determine the pointer label $i$ perfectly and independently, without disturbing
the system.

Between these two conditions lies strong Quantum Darwinism. The mutual information in
Eq.~\eqref{eq:qd_condition} decomposes into a classically accessible part and a genuinely
quantum part,
\begin{equation}
I(S{:}F) = \chi(S{:}F) + D(S|F),
\label{eq:mi_decomposition}
\end{equation}
where $\chi(S{:}F)$ is the Holevo quantity of the ensemble that the fragment holds about the
pointer observable --- the classical information actually extractable from $F$ by measurement
--- and $D(S|F)$ is the quantum discord. The plateau condition \eqref{eq:qd_condition}
constrains only the sum, and can therefore be satisfied even when a large part of $I(S{:}F)$ is
discord [\cite{PhysRevA.98.032103}], in which case observers cannot actually read the pointer
label from their fragments. Strong Quantum Darwinism [\cite{Le2019-ww}] closes this loophole by
requiring the plateau to be entirely classical,
\begin{equation}
\chi(S{:}F) = H(S), \qquad D(S|F) = 0 ,
\label{eq:strong_qd}
\end{equation}
and adding \emph{strong independence} --- conditional independence of the environment fragments
given the pointer label, so that they share no correlations beyond their common information
about $S$ --- recovers SBS, the two being equivalent by a theorem of Le and Olaya-Castro
[\cite{Le2019-ww}]. The three conditions therefore stand in the strict hierarchy
\begin{equation}
\text{SBS} \subsetneq \text{strong QD} \subsetneq \text{QD},
\label{eq:hierarchy}
\end{equation}
the second inclusion being strict because states exhibiting the mutual-information plateau need
not have broadcast structure; see [\cite{Korbicz2021roadstoobjectivity}] for a review. We note
for later use that all three are properties of the joint state $\rho_{SE}$ alone; in the
terminology introduced below, each delivers at most label objectivity.

\paragraph{Convention for this chapter.}
All results below assume SBS, Eq.~\eqref{eq:sbs_condition}---not merely the redundancy condition~\eqref{eq:qd_condition}. When we speak of a ``Darwinian interaction'' or ``Darwinian objectivity'' we mean, precisely, a system--environment dynamics whose output satisfies SBS with respect to the concordant basis at each computational step. This is the natural setting for our purposes: it is the orthogonality structure of the fragment states in Eq.~\eqref{eq:sbs_condition}, not the mutual-information plateau alone, that a simulator can exploit.

\paragraph{Degeneracy and the broadcast state.}
Equation~\eqref{eq:sbs_condition} deserves a comment in the presence of degeneracy, which is the situation of interest in this chapter. Note first that Eq.~\eqref{eq:sbs_condition} is a statement about \emph{mixed} states and therefore directly applicable to concordant dynamics; the familiar pure branching form
\begin{equation}
|i\rangle |E_0\rangle \longrightarrow |i\rangle |E^{(1)}_i\rangle |E^{(2)}_i\rangle \cdots |E^{(M)}_i\rangle
\label{eq:pure_branching}
\end{equation}
is the special case from which Eq.~\eqref{eq:sbs_condition} arises upon decoherence of the branches. Second, whether two pointer labels $i \neq j$ with \emph{accidentally equal} probabilities $p_i = p_j$ are recorded distinguishably in the environment is a property of the interaction Hamiltonian $H_{SE}$, not of the spectrum of $\rho_S$. Standard SBS, Eq.~\eqref{eq:sbs_condition}, requires orthogonal fragment states for \emph{all} distinct pointer labels. If, instead, $H_{SE}$ fails to resolve a degenerate eigenspace, the corresponding conditional fragment states coincide, $\rho^{(i)}_{E_k} = \rho^{(j)}_{E_k}$, and the environment carries a record only of the eigenspace, not of any basis within it. Both situations can occur physically; in the second, Eq.~\eqref{eq:sbs_condition} holds with the orthogonality condition imposed between record classes and not between individual labels, and we continue to speak of SBS. Which labels the environment resolves is fixed by $H_{SE}$, whereas which labels are degenerate is fixed by the state. The record is informative for the simulator only when the two structures agree, and this agreement is a hypothesis of Proposition~\ref{prop:darwinres} (Section~\ref{sec:oracle_resolution}), not a consequence of SBS.

\paragraph{What SBS broadcasts --- labels, not states.}
It is essential to be precise about \emph{what} Eq.~\eqref{eq:sbs_condition} makes objective. An observer holding a fragment $F$ can, by measurements on her own fragment alone, resolve the orthogonal family $\{\rho^{(i)}_F\}$ and thereby determine the index $i$ in every run and, over an ensemble, the probabilities $p_i$ --- that is, the \emph{spectrum}. The terminology ``spectrum broadcast'' is exact on this point: what the environment redundantly records is precisely the spectrum, namely (label, probability) pairs together with the coincidence structure among labels. What the fragment does \emph{not} contain is the correspondence $i \mapsto |i\rangle \in \mathcal{H}_S$. The fragment data are invariant under any relabelling of the system side: the outcome ``$i=3$'' is equally consistent with the system occupying  $|3\rangle$ or $U|3\rangle$ for any local unitary $U$. That correspondence resides in the interaction Hamiltonian $H_{SE}$ (equivalently, in the branching channel) --- that is, in the \emph{dynamics} --- and is not itself redundantly recorded in the state. A word on what ``the state'' means here and below. Regarded as a mathematical object, the joint state $\rho_{SE}$ of Eq.~\eqref{eq:sbs_condition} of course contains the projectors $|i\rangle\langle i|_S$. What is at issue is what observers who hold only fragments of the environment can learn. Their data are the reduced states of the fragments and the correlations among them, and these are unchanged if $|i\rangle$ is replaced by $U|i\rangle$ throughout. When we say that a condition on the state delivers at most label objectivity, we mean the state as it is available to such observers, that is, the environmental records; a complete description of $\rho_{SE}$ would already amount to knowing the interaction map.

We shall say that SBS delivers \emph{label objectivity}: all observers agree on the index, on the probabilities, and on which labels are (un)resolved, and each observer can predict every other observer's outcome. The strictly stronger condition in which observers can identify the basis vectors themselves --- \emph{state objectivity} --- requires, in addition, knowledge of the interaction map. The distinction matters computationally: a simulator needs $U_t$ as an explicit matrix, and labels alone do not provide it.

\paragraph{Summary of terminology.}
Four related notions are in play in this chapter and the next, and it is convenient to collect them. \emph{Label objectivity} is what the environmental records alone can deliver: the index, the probabilities, and the coincidence structure among labels. \emph{State objectivity} additionally supplies the correspondence $i \mapsto |i\rangle$ and is therefore a condition on the pair (state, dynamics). \emph{Basis objectivity} (Definition~\ref{def:basis_objectivity}) is state objectivity for the concordant product basis, and is the computational resource of this chapter. Its quantitative counterpart in Chapter~6 is the \emph{Basis Ambiguity Measure} $\beta$, which measures the freedom remaining when basis objectivity is absent.

\subsection{Relation to Prior Notions of Objectivity}
\label{sec:prior_notions}
The label/state distinction refines, but does not contradict, the notions of objectivity already present in the literature; it is useful to locate it precisely. Brand\~ao, Piani, and Horodecki [\cite{Brandao2015}] distinguish \emph{objectivity of outcomes} (observers agree on results) from \emph{objectivity of observables}: different observers probing fragments of the environment can only learn information extractable from a single observable of the system, which --- although possibly non-unique --- is independent of which fragment is probed. Their theorem, extended to infinite dimensions by Knott \emph{et al.} [\cite{PhysRevLett.121.160401}] and strengthened by Qi and Ranard [\cite{Qi2021emergent}], shows that any system-to-fragments channel is, on most fragments, close to a measure-and-prepare channel with one fixed measurement. This is the closest existing notion to basis objectivity, but on inspection it is an \emph{existence} statement at the label level: all observers are dynamically locked onto a common observable, and they can verify the mutual consistency of their records, yet the identification of that observable's eigenvectors in $\mathcal{H}_S$ is defined relative to the channel and is not recoverable from the fragment data alone. Similarly, the intersubjectivity results of Horodecki, Korbicz, and Horodecki [\cite{Horodecki2015-rt}] and the SBS equivalence theorems [\cite{Le2019-ww,Korbicz2021roadstoobjectivity}] operate at the level of agreement on outcomes.

Two consequences follow. First, the hierarchy of Eq.~\eqref{eq:hierarchy} (with the caveat that the bare mutual-information plateau can be sustained largely by discord rather than by accessible classical information [\cite{PhysRevA.98.032103}]) is one-dimensional: all three conditions are properties of the joint state $\rho_{SE}$, and what such a condition makes available to observers of the environment is at most label objectivity. State objectivity is therefore not a further rung in this chain but a condition on the \emph{pair} (state, dynamics). The resulting picture is two-dimensional (Fig.~\ref{fig:twoaxes}): agreement strength along one axis (QD $\to$ strong QD $\to$ SBS) and epistemic content along the other (label objectivity $\to$ state objectivity). The computational resource of this chapter sits at the corner of the two: SBS supplies the record classes, the interaction map supplies $U_t$, and neither alone suffices (Section~\ref{sec:oracle_resolution}).

Second, the need for side information to identify a basis connects naturally to the theory of quantum reference frames [\cite{RevModPhys.79.555}]: specifying a basis of $\mathcal{H}_S$ is reference-frame information that must be physically shared between parties and cannot be conveyed by the relabelling-invariant record structure alone. To our knowledge, the isolation of this state-level layer of objectivity --- the question of where it physically resides and what its computational significance is --- has not previously been made explicit in the Darwinism literature.

 \begin{figure}[htbp]
\centering
\resizebox{\textwidth}{!}{%
\begin{tikzpicture}[>={Stealth[length=2.4mm]}, font=\small]
\fill[gray!13] (-0.4,-0.65) rectangle (13.3,1.10);
\fill[blue!8]  (-0.4,2.32) rectangle (13.3,3.77);
\node[anchor=west, gray!45!black] at (-0.15,0.88)
  {\scriptsize \textbf{label objectivity}: index $i$, spectrum $\{p_i\}$,
   coincidence structure --- reachable from the environmental records alone};
\node[anchor=west, blue!55!black] at (-0.15,3.49)
  {\scriptsize \textbf{state objectivity}: basis vectors
   $|i\rangle \in \mathcal{H}_S$ --- requires the dynamics};
\draw[dashed, thick, gray!60!black] (-0.4,1.62) -- (13.3,1.62);
\node[anchor=west, gray!45!black] at (0.5,1.92)
  {\scriptsize no record held in the environment alone crosses this line};
\draw[->, thick] (-0.4,-1.25) -- (13.5,-1.25);
\draw[->, thick] (-0.4,-1.25) -- (-0.4,4.10);
\node[below] at (6.1,-1.35)
  {agreement strength \; (conditions on the joint state $\rho_{SE}$)};
\node[rotate=90] at (-0.95,1.35) {epistemic content};
\node[circle, fill=black, inner sep=1.7pt, label=below:{QD}]
  (qd) at (1.6,0.05) {};
\node[circle, fill=black, inner sep=1.7pt, label=below:{strong QD}]
  (sqd) at (5.4,0.05) {};
\node[circle, fill=black, inner sep=1.7pt, label=below:{SBS}]
  (sbs) at (9.2,0.05) {};
\draw[->] (qd) -- node[above=1pt]{\scriptsize $D(S|F)\to 0$} (sqd);
\draw[->] (sqd) -- node[above=1pt]{\scriptsize $+$ strong independence} (sbs);
\node[star, star points=5, star point ratio=2.2, fill=blue!65,
      inner sep=2.1pt] (corner) at (9.2,2.92) {};
\node[anchor=east, align=right, blue!55!black] at (8.8,2.92)
  {\scriptsize \textbf{basis objectivity} (Def.~\ref{def:basis_objectivity})\\
   \scriptsize $=$ the computational resource of this chapter
   (Prop.~\ref{prop:darwinres})};
\draw[->, thick, blue!65]
  (sbs) -- node[right=3pt, align=left]
  {\scriptsize $+$ interaction map $i \mapsto |i\rangle$\\
   \scriptsize (a property of $H_{SE}$)} (corner);
\end{tikzpicture}%
}
\caption{The two-axis structure of objectivity. Horizontal axis: agreement
strength, ordered by the hierarchy
$\mathrm{QD} \supsetneq \mathrm{strong\ QD} \supsetneq \mathrm{SBS}$;
every condition on this axis is a property of the joint state $\rho_{SE}$
and therefore delivers at most label objectivity (lower band). Vertical
axis: epistemic content. Crossing from label to state objectivity (upper
band) requires the interaction map $i \mapsto |i\rangle$, which resides in
the dynamics $H_{SE}$ and is not redundantly recorded in the state. The
corner---SBS combined with the interaction map---is basis objectivity
(Def.~\ref{def:basis_objectivity}), the resource that resolves the concordant-simulation
obstruction (Prop.~\ref{prop:darwinres}): the record classes come from the horizontal
axis, $U_t$ from the vertical one, and neither alone suffices.(This graphical representation is generated with the help of Claude AI.)}
\label{fig:twoaxes}
\end{figure}
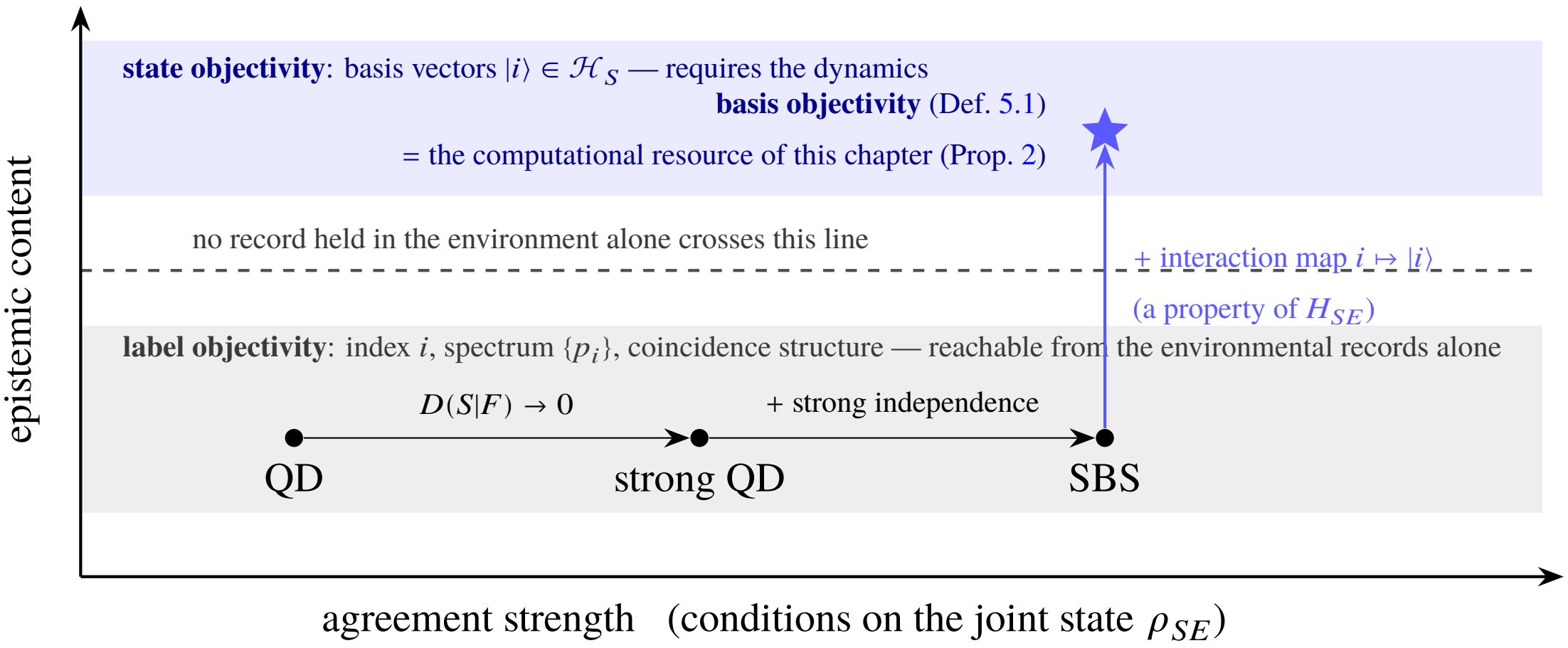

\subsection{The Oracle Access Model}
\label{sec:oraclemodel}
Before stating what the Darwinian record provides to a simulator, we must be precise about the computational model, since it differs from the setting of Eastin's original problem. In the standard setting, the simulator receives only a classical description of the circuit $(U_0, G_1, \ldots, G_T)$ and the initial distribution, and must sample from the output distribution in time polynomial in $n$ and $T$. The hardness described in Section~\ref{sec:degeneracy_check} lives in this model.

We consider instead \emph{simulation with a Darwinian oracle}. At each step $t$, in addition to the circuit description, the simulator may query an oracle that returns the conditional fragment states $\{\rho^{(i)}_F\}$ of Eq.~\eqref{eq:sbs_condition} restricted to the support of the upcoming gate $G_t$, for a single fragment $F$ of bounded dimension $D_F$, \emph{together with the identification of the record labels $i$ with the simulator's basis labels in the $U_{t-1}$ frame} --- equivalently, the interaction map determined by $H_{SE}$ is known. In the terminology of Section~\ref{sec:definitions}, the oracle grants state objectivity, not merely label objectivity. (The record certifies the basis at the time of imprinting; if the system evolves after decoupling from the environment, the correspondence $i \mapsto |i\rangle$ goes stale. In our setting this is handled by querying the oracle afresh at every gate step.)

Physically, this models an observer with access to a small piece of the environment of a Darwinian process that monitors the register in the concordant basis, \emph{and} who knows the monitoring interaction. We emphasise that this changes the computational task: if the environment itself had to be simulated classically from first principles, computing the fragment states could be as hard as the original degeneracy check, and nothing would be gained. The content of the results below is therefore a statement about \emph{what information the physical environment holds and how little of it suffices}, not a resolution of Eastin's open problem in the standard model. Section~\ref{sec:converse} returns to this point.

\subsection{What the Darwinian Record Provides to the Simulator}
\label{sec:oracle_resolution}
The connection to concordant simulation is now direct. The simulator requires the degenerate subspace (or, more precisely, a valid local basis) at each gate step. The SBS record provides this through two ingredients:
\begin{enumerate}
\item \emph{The record structure.} Within an SBS state, Eq.~\eqref{eq:sbs_condition}, pairwise comparison of the conditional fragment states sorts the basis labels on the gate support into \emph{record classes}: labels whose fragment states are mutually orthogonal are distinguished by the environment, while labels whose fragment states coincide are not. As shown in Proposition~\ref{prop:darwinres} below, either verdict resolves the simulator's problem---orthogonal records single out a basis, while coincident records certify a genuine degeneracy within which any basis choice is valid.
\item \emph{The interaction map.} The Hamiltonian $H_{SE}$ provides the correspondence between record-class labels and physical system states. This is the information that converts the abstract record structure into a physically meaningful identification of $U_t$.
\end{enumerate}

We formalise this as a proposition. (We deliberately do not call it a theorem: its proof is elementary once the access model of Section~\ref{sec:oraclemodel} is granted, and the substantive content lies in the model itself.)

\begin{proposition}[Darwinian resolution of the degeneracy check]
\label{prop:darwinres}
Let $k = |G_t|$ denote the support size of the gate $G_t$, let $d$ be the local Hilbert-space dimension, and suppose the system--environment state at step $t$ satisfies SBS, Eq.~\eqref{eq:sbs_condition}, with respect to the concordant basis, with fragment dimension $D_F$, and that the fragment records of two labels coincide if and only if the labels lie in a common generalised-degenerate sector of $\rho^{t-1}$ on the support. Suppose further that the oracle query returns the conditional fragment states together with the identification of record labels with the simulator's basis labels (Section~\ref{sec:oraclemodel}). Then a single oracle query followed by classical post-processing suffices to construct a valid decomposition $G_t = U_t P_t U_{t-1}^\dagger$ ( valid in the sense that it acts on $\rho^{t-1}$ as $G_t$ does), at classical cost
\begin{equation}
O\left( d^{2k} \cdot \mathrm{poly}(D_F) \right) {}+ \mathrm{poly}(d^{k}),
\end{equation}
independent of the number of qubits $n$, the circuit depth $T$, and the accumulated permutation $P$. In particular, for fixed gate support $k$ and bounded fragment dimension $D_F$, the cost per gate is $O(1)$, and the intractable check of Eq.~\eqref{eq:degeneracy_check} is bypassed entirely.
\end{proposition}

\begin{proof}
The oracle returns the $d^{k}$ conditional fragment states $\{\rho^{(i)}_F\}$ on the gate support. The simulator performs pairwise comparisons: for each of the $\binom{d^{k}}{2} = O(d^{2k})$ pairs $(i,j)$ it tests whether $\rho^{(i)}_F \perp \rho^{(j)}_F$ or $\rho^{(i)}_F = \rho^{(j)}_F$; under SBS these are the only two possibilities. Each test is a fixed linear-algebra computation on $D_F \times D_F$ matrices (e.g., computing $\operatorname{tr}[\rho^{(i)}_F \rho^{(j)}_F]$ and $|\rho^{(i)}_F - \rho^{(j)}_F|$), at cost $\mathrm{poly}(D_F)$; note that the comparison cost is governed by the \emph{fragment} dimension, not by $d^{k}$. This partitions the labels into record classes at total cost $O(d^{2k}\cdot \mathrm{poly}(D_F))$. We stress that the labelled correspondence assumed in the statement is essential here: without it, the comparisons yield only an \emph{unlabeled} partition of abstract record indices, which cannot be pulled back to the simulator's basis states in the $U_{t-1}$ frame and therefore fixes nothing --- this is the label/state gap of Section~\ref{sec:definitions} in computational form.

Two cases arise for each class. If a class is a singleton (all its fragment states orthogonal to the rest), then by hypothesis the label is non-degenerate on the support, every admissible block-diagonal factor acts on it as a phase, and $G_t$ carries its projector to a product projector of the new basis. The hypothesis has to be two-sided for this step: if the environment resolved two labels of a common degenerate sector, the simulator would not learn of the degeneracy, and a gate with a non-trivial block on that sector, such as that of Appendix~\ref{LBF_failure}, could not be decomposed. If a class contains several labels with coincident fragment states, the environment certifies that $H_{SE}$ does not resolve that subspace; since, by hypothesis, coincident records occur only within  generalised-degenerate sectors of $\rho^{t-1}$, the corresponding probabilities are equal and \emph{any} basis choice within the class yields the correct output distribution (Section~\ref{sec:simulation_requirement}).

It remains to exhibit $U_t$. The record classes, pulled back through the labelled correspondence, give the simulator a partition of the $d^k$ basis labels on the support into environmentally distinguished singletons and unresolved sectors. The simulator applies $G_t$ to the projector onto each class. Because the classes are the degenerate sectors, the block-diagonal factor $B_t$ commutes with these projectors, so their images are mutually orthogonal projectors, each diagonal in the post-gate product basis. A local product basis in which all of them are diagonal is obtained, without search, by the simultaneous diagonalisation described in Appendix~\ref{LBF_unknown_basis}, applied to these projectors jointly, at a cost polynomial in $d^k$. Any such basis may be taken as $U_t$ on the support; the remaining freedom lies within sectors, where it does not affect the output distribution. $P_t$ is any permutation of the labels that realises the induced map between classes. Every operation in this construction is confined to the $d^k$-dimensional support. At no point is the accumulated permutation $P$ evaluated, and no quantity in the procedure depends on $n$ or $T$.
\end{proof}

From the perspective of the simulation algorithm, the SBS environmental record acts as a basis-selection oracle: given the current state and gate, it returns the record-class structure needed to complete the decomposition. While the reduced density matrix $\rho^{t-1}$ alone cannot provide this information---recovering it from the circuit history requires the intractable check---the environmental record encodes it directly. Formally, the Darwinian mechanism defines a map
\begin{equation}
(\rho^{t-1}, G_t, H_{SE}) \longrightarrow \mathcal{D}_t,
\end{equation}
where $\mathcal{D}_t$ is the record-class partition (and hence the unresolved degenerate subspace) of $\rho^{t-1}$ on the support of $G_t$. Under the hypothesis of Proposition~\ref{prop:darwinres}, this partition is the information whose absence obstructs Eastin's simulation for general gate sets.

\paragraph{How much the oracle supplies.} In the usual Darwinian picture the oracle supplies more than $\mathcal{D}_t$: the record read together with the known coupling supplies the pointer basis itself, since an observer who reads a fragment and knows the monitoring interaction learns which pointer state the register is in. For a register monitored in its concordant basis, the record of the state produced by $G_t$ therefore hands the simulator $U_t$ on the gate support directly (up to rotations within unresolved sectors, which do not affect the output distribution), and $P_t$ follows from $U_{t-1}$, $G_t$ and $U_t$ by a computation confined to the support. In this form the oracle is close to being handed the answer. Proposition~\ref{prop:darwinres} needs less: only the partition $\mathcal{D}_t$ of the $d^k$ labels on the support into record classes, that is, the degeneracy structure of $\rho^{t-1}$ on the support in the frame $U_{t-1}$ that the simulator already holds, from which $U_t$ and $P_t$ are computed on the support. Even this partition, however, is exactly the information that the check of Eq.~\eqref{eq:degeneracy_check} would compute, and it is this information that is hard to obtain from the circuit description. In either form, Proposition~\ref{prop:darwinres} states efficiency relative to an oracle that supplies the pointer basis, or at least its degeneracy structure; it is not a reduction in computational difficulty, but the statement that this information is held by the physical environment in a form that can be read locally, at a cost independent of $n$ and $T$. The identification of record labels with basis labels requires that the system--environment coupling be known and diagonal in the concordant basis of the register, as for a register whose qubits are each monitored through a calibrated pointer coupling, for example by dephasing through scattered light. Since the concordant frame changes from gate to gate, the monitored observable must follow it, and this is a strong assumption. A second is the two-sided hypothesis of Proposition~\ref{prop:darwinres}: the coupling must fail to resolve exactly those labels that the state leaves degenerate, and nothing in the Darwinian mechanism enforces this. Correspondingly, direction~(i) of Conjecture~\ref{conj:main} holds only in this oracle model and is only as strong as the assumption: it shows that the obstruction disappears when the record is physically available, not that the record can be generated efficiently.
\section{Basis Objectivity as a Computational Resource}
\label{sec:basis_objectivity}

\subsection{Definition}
The preceding discussion motivates the following definition.

\begin{definition}[Basis objectivity]\label{def:basis_objectivity}
A local product basis $\mathcal{B}$ of a concordant state $\rho$ is \emph{objective} if there exist redundant, independently accessible physical records---readable by multiple observers without access to, or disturbance of, the system---that single out $\mathcal{B}$ (up to arbitrary rotations within subspaces of exactly equal probability, which do not affect any observable statistics). \emph{Basis non-objectivity} is present when multiple inequivalent basis descriptions remain admissible and no record accessible to observers selects among them.
\end{definition}

The definition is deliberately mechanism-independent: it refers only to the existence and accessibility of records. Quantum Darwinism---specifically, an interaction producing SBS, Eq.~\eqref{eq:sbs_condition}---is the physical mechanism by which such records arise, but the definition does not presuppose it. In the terminology of Section~\ref{sec:definitions}, basis objectivity is \emph{state} objectivity: the records single out the basis itself, not merely a labelling of outcomes. Generic SBS guarantees only the weaker label objectivity; basis objectivity is therefore a genuinely stronger condition than SBS alone---and it is the computationally operative one, since the simulator requires $U_t$ as an explicit matrix. Chapter~6 supplies the quantitative counterpart of this discussion in the form of the Basis Ambiguity Measure $\beta$: the vanishing of $\beta$ is the statement that no basis freedom is present, so that a unique basis exists and nothing needs to be selected, while Definition~\ref{def:basis_objectivity} specifies the physical mechanism by which a basis is singled out when freedom would otherwise remain.

Basis objectivity is a stronger condition than the mere existence of a preferred basis. A basis may be selected by decoherence (at the level of the system) while remaining ambiguous to external observers. Objectivity requires that the basis information be actively broadcast to the environment in a redundant and accessible form.

\subsection{Basis Non-Objectivity as a Resource}
The complementary notion, basis non-objectivity, has a direct computational interpretation. When basis objectivity is absent, the degenerate subspace cannot be identified from environmental records, and the simulator must evaluate the intractable check from the circuit history. No efficient method for this is known for general gate sets.

Basis non-objectivity therefore acts as an obstruction to efficient basis tracking. It has no analogue in classical probability theory: by Corollary~\ref{cor:classical_basis}, classical pure states form a unique decomposition, and degeneracy ambiguity cannot arise. Basis non-objectivity is a distinctively quantum  obstruction to the known basis-tracking methods, arising not from correlations but from the continuous geometry of quantum state space.

Unlike entanglement, basis non-objectivity is present even in zero-discord states. Unlike discord, it is not a measure of correlations but of the accessibility of basis information. It represents a  candidate axis of quantum advantage, orthogonal to the resources identified in prior work on pure-state and mixed-state computation.

\subsection{The Resource-Theoretic Hierarchy}
\label{sec:hierarchy}
The discussion above motivates the following hierarchy of computational models:
\begin{center}
Basis Objectivity $\longrightarrow$ Efficient Basis Tracking $\longrightarrow$ Classical Simulability,
\end{center}
and conversely:
\begin{center}
Basis Non-Objectivity $\longrightarrow$ Degenerate Subspace Unidentifiable $\longrightarrow$ Simulation Obstructed.
\end{center}
Only the first chain is established, and only in the oracle model: there basis objectivity is sufficient for efficient basis tracking. The last arrow of the second chain, from an unidentifiable degenerate subspace to an obstructed simulation, is direction~(ii) of Conjecture~\ref{conj:main}. Chapter~6 attaches an index, the Basis Ambiguity Measure $\beta$, to the degeneracy involved.

\subsection{Main Conjecture}
The observations above motivate the following conjecture. It is a statement about two computational models at once, and we flag this explicitly: direction~(i) concerns the oracle model of Section~\ref{sec:oraclemodel}, in which the environmental record is physically given, while direction~(ii) concerns the standard model of Section~\ref{sec:oraclemodel}, in which it is not. The content of the conjecture is precisely that the two models are separated by the physical presence or absence of the record. Read strictly, the ``if and only if'' is therefore not a biconditional within one model. Part~(i) is a proposition, already proved in the oracle model; the conjectural content lies entirely in part~(ii), which in the standard model amounts to a negative answer to Eastin's open problem. (The conjecture carries the number~\ref{conj:main} because it shares a counter with Propositions~\ref{prop:concordance_preserving} and~\ref{prop:darwinres}.)

\begin{conjecture}\label{conj:main}
Assume  that the polynomial hierarchy does not collapse. Efficient classical simulation of concordant quantum dynamics is possible if and only if the degenerate-subspace structure of the state on each gate support is efficiently identifiable at every step of the evolution. Specifically:
\begin{enumerate}
\item[(i)] (``if,'' oracle model) When basis objectivity is present---i.e., when SBS records of the concordant basis exist and are accessible---the identification is efficient and Eastin's simulation extends to arbitrary fixed gate support. This direction is established, in the oracle model of Section~\ref{sec:oraclemodel}, by Proposition~\ref{prop:darwinres}.
\item[(ii)] (``only if,'' standard model) In the absence of any efficiently accessible record of the degeneracy structure, no classical algorithm can simulate general concordant circuits efficiently. Equivalently, basis non-objectivity is an obstruction that cannot be circumvented. A resolution of this direction would in particular resolve Eastin's open problem [\cite{eastin2010simulating}]; it remains open. (The simulation considered here is weak simulation, i.e., sampling from the output distribution. Hardness results for sampling problems are usually conditional on the non-collapse of the polynomial hierarchy, which is why we take this as our complexity assumption; the assumption $\mathrm{P}\neq\mathrm{NP}$ would be the natural one for strong simulation, in which the output probabilities themselves are computed.)
\end{enumerate}
\end{conjecture}

\subsection{Evidence and Obstacles for the Converse Direction}
\label{sec:converse}
Since direction (ii) of Conjecture~\ref{conj:main} carries the main conceptual weight of this chapter, we record what is known, what a counterexample would require, and why we believe the conjecture.

First, what is established. The specific \emph{route} through the degeneracy check is provably hard: deciding Eq.~\eqref{eq:degeneracy_check} for gates of support three or more is NP-hard (Remark~\ref{rem:hardness}). What is not established is that every simulation strategy must pass through this check. Conceivably, an algorithm could sample from the correct output distribution without ever identifying a diagonal basis---the situation familiar from weak simulation, which is sometimes easier than strong simulation. We note also that Cable and Browne [\cite{Cable_2015}] do extend efficient simulation to a larger class of concordant computations by exploiting additional structure, so direction~(ii) is to be read as a statement about the general problem and not about every circuit with degeneracy.

Second, what a counterexample would look like. A refutation of (ii) would be an efficient classical sampler for concordant circuits with three-qubit gates that works for worst-case instances, including those whose accumulated permutations encode hard boolean formulas. Any such sampler would have to extract the output distribution from the circuit description while remaining insensitive to the degeneracy structure that determines which gate decompositions are valid. We regard this as implausible for the following reason: the output distribution itself depends on the permutation $P_t$, and by Proposition~\ref{prop:concordance_preserving} the decomposition of $G_t$ into $U_t P_t B_t U_{t-1}^\dagger$ is not unique precisely when degeneracy is present. Distinct admissible decompositions agree on the output distribution only \emph{because} the ambiguity is confined to equal-probability subspaces---so any correct sampler implicitly certifies which subspaces those are, which is the hard problem. Turning this heuristic into a proof would require showing that sampling itself embeds a hard decision problem, a step that would place concordant sampling alongside other hardness-of-sampling results and which we leave as the central open problem of this chapter.

Third, the gap between the models. Direction (i) holds in the oracle model, where the environment's records are physically given; direction (ii) is a statement about the standard model, where they are not. The conjecture as a whole therefore asserts that the \emph{physical} presence or absence of Darwinian records tracks the \emph{computational} boundary exactly. It is this correspondence---not either direction in isolation---that we propose as the content of ``basis objectivity as a resource.''

\section{Discussion and Conclusion}
\label{sec:conclusion}
This chapter has developed a connection between two problems that have previously been studied independently: the basis-selection problem in concordant quantum simulation, and the preferred-basis problem resolved by Quantum Darwinism.

The central argument is as follows. Eastin's simulation algorithm fails for gates on three or more qubits not because of quantum correlations but because identifying the degenerate subspace requires evaluating a boolean check on the accumulated circuit history that is at least as hard as 3-SAT. In the oracle model, an SBS-structured environment whose record classes coincide with the degenerate sectors resolves this by providing the record-class structure directly: pairwise comparison of conditional fragment states identifies the non-degenerate labels (orthogonal records) and the degenerate sectors (coincident records), within which the residual freedom is harmless. The intractable circuit-history check is replaced by a polynomial-time pairwise comparison of fragment states, at cost $O(d^{2k}\cdot \mathrm{poly}(D_F))$ per gate step, independent of the circuit depth and register size.

An important precision is required, and it is here that the label/state distinction of Section~\ref{sec:definitions} does real work rather than serving as a caveat. The Darwinian mechanism resolves the obstruction through two ingredients that live on two different axes. The SBS environmental record is a property of the \emph{state}: it supplies label objectivity---the record classes, identified through orthogonality and coincidence of fragment states. The interaction map is a property of the \emph{dynamics}: it upgrades label objectivity to state objectivity by converting record labels into physical system states. Neither ingredient alone is sufficient: the record without the map yields only an unlabeled partition with no physical meaning, and the map without the record provides no redundant accessibility to observers. Full Darwinian objectivity---and with it the resolution of the simulation obstruction---is exactly the conjunction of the two: the corner of the two-dimensional hierarchy of Section~\ref{sec:prior_notions}, where agreement strength (QD $\to$ strong QD $\to$ SBS) meets epistemic content (label $\to$ state). Equally important is the delimitation of the claim: the resolution holds in the oracle model of Section~\ref{sec:oraclemodel}, in which the environment is physically given rather than classically simulated. The chapter's results should be read as identifying \emph{which} information resolves the obstruction and how little of it suffices, not as a solution of Eastin's open problem in the standard model.

The connection drawn in this chapter is an analogy with a precise core. Concordant simulation and the preferred-basis problem both turn on a basis that the density matrix alone does not fix. In the oracle model, supplying the degenerate-sector partition removes the obstruction to the known simulation methods. Whether that obstruction reflects computational hardness is direction~(ii) of Conjecture~\ref{conj:main}.
      \chapter{Basis Ambiguity as a Resource in Concordant Quantum Computation }
\label{chap:bam}

\begin{center}
\textit{``Not only is the Universe stranger than we think, it is stranger than we can think.''}\\[1ex]
--- \textit{Werner Heisenberg}
\end{center}

\section{Introduction}

In Chapter~5 we argued that the obstruction to efficient classical simulation of
concordant circuits is not a shortage of quantum correlations --- concordant states
have none --- but the absence of a uniquely identifiable local product basis, and we
identified the physical mechanism that supplies such a basis when it exists: the
redundant environmental record of Quantum Darwinism, in its spectrum broadcast form,
together with the interaction map that converts record labels into system states. That
analysis was qualitative on two counts. It did not say \emph{how much} basis freedom a
given concordant state possesses, and it did not say whether the freedom has any operational use. The present chapter
addresses the first and examines the second (Section~\ref{sec:ce_hlb_full}).

\subsection{The state of the problem}

It is worth setting out precisely where the difficulty sits, because the shape of the
obstruction is unusual and it is what motivates introducing a measure at all.

Eastin [\cite{eastin2010simulating}] showed that a conventional concordant computation
built from gates of support at most two qubits can be simulated efficiently. The
algorithm tracks a probability distribution and a local basis, updating the basis at
each gate. Its one expensive step is diagnosing which computational basis labels lie
in a common degenerate sector of the current state --- information the simulator does
not hold directly, and must reconstruct from the accumulated circuit history. For gates
of support one or two the accumulated permutation is affine and the diagnosis reduces
to $O(n)$ evaluations. For support three or more it does not: the permutation can
implement an arbitrary boolean formula, and Eastin shows that a general means of performing the test would solve 3-SAT, so that the test is NP-hard. He is careful to note that this rules
out a direct extension of his method rather than all methods.

Cable and Browne [\cite{Cable_2015}] circumvent that bottleneck by changing what the
algorithm reads. Their Local Basis Finder (LBF) works from the \emph{gate} rather than
the state, so the NP-hard state-symmetry test never arises, and they extend efficient
simulation to a strictly larger class including larger gates and qudits. But the cost
reappears elsewhere. The LBF must sweep every computational basis projector on the gate
support, of every rank, and there are $2^{d_b}-1$ of these, where $d_b = d^{\,k}$ is the
dimension of a support of $k$ subsystems. The overhead is therefore \emph{doubly}
exponential in the number of subsystems the gate touches, and their efficiency
statements are correspondingly made at fixed maximum gate size. They also exhibit gates
for which the algorithm returns mutually incompatible answers and halts.

The anomaly is sharpest when this is set beside the pure-state case. In a pure-state
computation that generates no entanglement the register stays in a product state, so a
gate on $k$ qubits is applied to the $k$ factors it touches and the result is factorised
again, at a cost polynomial in $2^{k}$, the size of the gate matrix. (A gate that
entangles no input at all is a product of single-qubit unitaries and a permutation of the
factors, and costs only $O(k)$; but the computation requires only that the gate not
entangle the state it meets.) Beyond this, the simulation cost is governed by the
entanglement rather than by the support. Jozsa and Linden [\cite{Jozsa_Linden}] showed
that computations whose correlations remain confined to bounded blocks are efficiently
simulable, and Vidal [\cite{PhysRevLett.91.147902}] sharpened this to a graded
statement: with Schmidt rank $\chi$ across every cut, the cost is
$\mathrm{poly}(n)\cdot\mathrm{poly}(\chi)$, so a computation whose entanglement
$E_\chi = \log\chi$ grows only logarithmically remains efficiently simulable. Gate
support enters only through the size of the gate matrix. In the concordant sector it enters far more strongly: the LBF
pays $\approx 2^{d^{k}}$, exponentially worse than writing the gate down.

The motivation of Eastin's paper was to establish discord as the mixed-state analogue
of entanglement --- to show that a quantum computation generating no discord can always
be simulated classically, so that discord is necessary for advantage. What he proved is
strictly narrower, and he is careful about the scope: it is a concordant computation
\emph{of conventional form and built from gates of support at most two} that must
generate discord in order to solve a classically hard problem. For larger gate support
the claim is not established, and his own analysis shows why --- the degeneracy
diagnosis becomes NP-hard, and he notes that a direct extension of the method is ruled
out while some other method may exist. He is equally explicit that concordance is a very
stringent condition, corresponding to vanishing quantum correlations under many
measures, so that his result is far from the last word.

The consequence is worth stating plainly, because it is what this chapter is for. If
concordant computation with gates of larger support turns out not to be efficiently
simulable, then quantum advantage is available with no entanglement, no discord, and no
quantum correlation of any kind --- and discord cannot be the resource responsible.
Something else must be, and nothing in the literature names it. Eastin's own
methodological remark supplies the criterion: if computations lacking a property can be
simulated efficiently, then that property is a necessary resource. What is missing is a
property to put in that slot, and a graded measure of it playing the role that $E_\chi$
plays for pure states. 
Cable and Browne exhibit gates for which the Local Basis Finder returns mutually incompatible bases and halts, attribute the difficulty of concordant simulation to degeneracy, and leave the characterisation of such gates open. This chapter shows that, at a single step, such a gate exists on a support exactly when the state is degenerate there, and indexes that degeneracy by a number.

\subsection{Contributions}

First, we introduce the Basis Ambiguity Measure $\beta \in [0,1]$
(Definition~\ref{def:BAM}), the normalised total multiplicity of the degenerate sectors
of a concordant state on a gate support, and prove an equivalence: on supports of two or more subsystems, $\beta = 0$ if
and only if \emph{no} concordance-preserving gate on that support can defeat the LBF
(Theorems~\ref{thm:beta_zero} and \ref{thm:beta_pos}). Both directions are constructive.
Second, we  prove that in a theory with a finite-dimensional compact convex state space on which the reversible transformations act affinely, in which a reversible transformation exists between any two pure states, and in which every state has a
 unique decomposition into perfectly distinguishable pure states, the pure states are finite in number and mutually distinguishable, so that the state space is a simplex and the theory lacks the continuity content of Hardy's fifth axiom
(Theorem~\ref{thm:hardy_collapse}). We call the regime of objectively available basis
information \emph{Darwinism of the Basis} (DOB).

We are explicit throughout about the logical status of the claim. Following Eastin's own
framing --- if computations lacking a property can be simulated efficiently, that
property is a \emph{necessary} resource --- $\beta > 0$ is necessary for the known
simulation strategies to fail, and is not claimed to be sufficient for hardness. That
stronger claim is Conjecture~3(ii) of Chapter~5 and remains open. We also record, in
Section~\ref{sec:nonmono}, that the \emph{frequency} with which the LBF actually fails
behaves non-monotonically in $\beta$; since that behaviour is a property of one
particular algorithm, we draw no conclusion from it and state the scaling of simulation
cost with $\beta$ as an open problem.

The chapter is organised as follows. Section~\ref{sec:bam_background} recalls the
necessary background. Section~\ref{sec:bam_measure} defines $\beta$, proves the
equivalence, and works through examples. Section~\ref{sec:bam_resource}  discusses the invariance properties of $\beta$. Section~\ref{sec:ce_hlb_full}  explains why we do not make any cryptographic claim.
Section~\ref{sec:dob} introduces DOB and Section~\ref{sec:axiomatic_collapse} proves the
axiomatic collapse theorem. Section~\ref{sec:bam_discussion} concludes.

\section{Background and Notation}
\label{sec:bam_background}

We recall the key definitions from Chapter~5, retaining its notation. A state $\rho$ on
$N$ qudit subsystems of local dimension $d$ is \emph{concordant} if
\begin{equation}
\rho = \sum_{k_1,\ldots,k_N} p(k_1,\ldots,k_N)\,
       \Pi_{k_1}^{(1)} \otimes \cdots \otimes \Pi_{k_N}^{(N)},
\label{eq:concordant_def}
\end{equation}
where $\{\Pi_{k_j}^{(j)}\}$ are orthogonal rank-one projectors for each subsystem $j$.
Such states have zero quantum discord across every bipartition.

By Proposition~1 of Chapter~5, a gate $G_t$ carrying a concordant state to a concordant
state admits the decomposition
\begin{equation}
G_t = U_t P_t B_t U_{t-1}^\dagger,
\label{eq:gate_decomp_recap}
\end{equation}
with $U_t, U_{t-1}$ local unitaries, $P_t$ a permutation of the product basis labels,
and $B_t$ block-diagonal on the degenerate sectors of $\rho_{t-1}$ --- equivalently,
$[B_t,\rho_{t-1}]=0$. Two consequences are used repeatedly. First, $B_t$ leaves the
state invariant; when the sectors are one-dimensional it reduces to a diagonal phase
matrix, which acts trivially on $\rho_{t-1}$ but is not the identity operator. Second,
the decomposition is therefore not unique whenever degeneracy is present, and it is this
non-uniqueness that obstructs basis tracking. The structure of
\eqref{eq:gate_decomp_recap} is due to Eastin [\cite{eastin2010simulating}]; the
formulation below follows Cable and Browne [\cite{Cable_2015}].

\paragraph{The Local Basis Finder.} The LBF recovers $U_t$ from the gate alone. For
each computational basis projector $X_k$ on the support, of any rank, it forms
$\tilde{X}_k = G_t U_{t-1} X_k U_{t-1}^\dagger G_t^\dagger$ and, for each subsystem $j$
of the support, solves
\begin{equation}
\bigl[\,\mathbb{I}^{(b\setminus j)} \otimes \Pi^{(j)},\ \tilde{X}_k \,\bigr] = 0
\label{eq:commutator}
\end{equation}
for rank-one $\Pi^{(j)}$. Three outcomes are possible for a given $X_k$: no complete
local basis exists, because $\tilde X_k$ is entangled, and $X_k$ is discarded; a unique
local basis is determined; or a local basis exists but is not unique, in which case only
the constraints common to all solutions are retained, so that an uninformative $X_k$
contributes nothing. The algorithm halts with failure only when two retained constraints
are mutually \emph{incompatible} --- when a projector demanded by one $X_k$ fails to
commute with $\tilde X_{k'}$ for another. Non-uniqueness for an individual $X_k$ is
anticipated and harmless; incompatibility across different $X_k$ is the failure
condition. We refer to a gate producing incompatibility as \emph{defeating} the LBF. The term refers to this one algorithm at this one step: the LBF is known to be incomplete, and a defeating gate does not by itself make the simulation fail (Remark~\ref{rem:not_claimed}). The next section shows that whether such a gate exists at all is controlled entirely by the degeneracy structure of the state on the support.

\section{The Basis Ambiguity Measure}
\label{sec:bam_measure}

\subsection{Degenerate sectors on the gate support}
\label{sec:sectors}

Let $G_t$ have support $b$ consisting of $k=|b|$ subsystems of local dimension $d$, so
$d_b = d^{\,k}$, and let $a$ denote the remainder of the register. Because $G_t$ acts
only on $b$, the basis on $a$ is untouched at this step and the entire question of which
bases remain admissible is settled by the structure of $\rho$ relative to the cut
$a|b$. At the next step the support changes and the cut is redrawn; the promise of the
computation is that the register is concordant throughout.

Writing $\vec{x}$ for the product basis label on $b$ and
$\Pi^{(b)}_{\vec{x}} = \bigotimes_{j\in b}\Pi^{(j)}_{x_j}$, concordance gives
\begin{equation}
\rho = \sum_{\vec{x}} \tilde{\rho}^{(a)}_{\vec{x}} \otimes \Pi^{(b)}_{\vec{x}},
\qquad
\tilde{\rho}^{(a)}_{\vec{x}} = p_{\vec{x}}\,\rho^{(a)}_{|\vec{x}} .
\label{eq:state_bipartite}
\end{equation}
The unnormalised conditional state $\tilde{\rho}^{(a)}_{\vec{x}}$ plays the role an
eigenvalue plays when $b$ is the whole register. Eastin calls two labels
\emph{degenerate on part $b$} when these operators coincide
[\cite{eastin2010simulating}, Def.~1]; Cable and Browne call
$\tilde{\rho}^{(a)}_{\vec{x}}$ the subsystem operator-valued eigenvalue
[\cite{Cable_2015}]. Grouping labels by their conditional state partitions the $d_b$
labels into \emph{degenerate sectors}
\begin{equation}
S_i = \bigl\{\vec{x} : \tilde{\rho}^{(a)}_{\vec{x}} = \sigma_i\bigr\},
\qquad
\Pi_i = \sum_{\vec{x}\in S_i}\Pi^{(b)}_{\vec{x}},
\qquad
m_i = |S_i| ,
\label{eq:sectors}
\end{equation}
where the $\sigma_i$ are the distinct conditional states and $\sum_i m_i = d_b$. The
$\Pi_i$ are the full-rank subsystem eigenprojectors of [\cite{Cable_2015}] and the
decomposition is unique. A block-diagonal $B_t$ in \eqref{eq:gate_decomp_recap} is
admissible precisely when $[B_t,\Pi_i]=0$ for every $i$, so the sector sizes $m_i$
control exactly how much freedom the state grants the gate.

\subsection{Basis Ambiguity Measure}
\label{sec:beta_def}

Removing physically irrelevant phases, the unitaries acting within the $i$-th sector and
leaving $\rho$ invariant form the flag manifold $U(m_i)/U(1)^{m_i}$, of real dimension
$m_i(m_i-1)$. Summing over sectors gives the dimension of the manifold of admissible
$B_t$, and the maximum, $d_b(d_b-1)$, is attained by a single sector.

\begin{definition}[Basis Ambiguity Measure]
\label{def:BAM}
The \emph{Basis Ambiguity Measure} of a concordant state $\rho$ with respect to a gate
support $b$ of dimension $d_b$ is
\begin{equation}
\beta(\rho,b) \;=\; \frac{\mathcal{A}(\rho,b)}{d_b(d_b-1)},
\qquad
\mathcal{A}(\rho,b) \;=\; \sum_i m_i(m_i-1),
\label{eq:BAM}
\end{equation}
where $\{m_i\}$ are the sizes of the degenerate sectors \eqref{eq:sectors}. By
construction $\beta \in [0,1]$, with $\beta = 0$ exactly when every sector is a
singleton and $\beta = 1$ exactly when a single sector spans the support.
\end{definition}
We write $\beta$ for $\beta(\rho,b)$ wherever the state and the support are clear from
context.

The quantity $\mathcal{A}$ is the real dimension of the manifold of concordance-preserving
gate factors the state admits, and $\beta$ its normalised version. Note that $\beta$ is
a property of the pair $(\rho, b)$ and not of $\rho$ alone: the same state can carry
different ambiguity relative to different gate supports, which is as it should be, since
the gate is what will exploit it.

\subsection{What \texorpdfstring{$\beta$}{beta} characterises}
\label{sec:equivalence}

The measure earns its name through the following pair of results, which together give an equivalence.

\begin{theorem}[$\beta=0$ is safe]
\label{thm:beta_zero}
If $\beta(\rho,b) = 0$ then every admissible concordance-preserving gate on $b$ leaves
the LBF successful, and the returned local basis is the correct $U_t$.
\end{theorem}

\begin{proof}
$\beta = 0$ makes every sector a singleton, so each $\Pi_i$ is a rank-one product
projector and $[B_t,\Pi_i]=0$ for all $i$ forces $B_t$ to be diagonal in the basis
$\{\Pi^{(b)}_{\vec x}\}$. A diagonal $B_t$ commutes with every computational basis
projector $X_k$ on the support, so
\begin{equation}
G_t U_{t-1} X_k U_{t-1}^\dagger G_t^\dagger
= U_t P_t B_t X_k B_t^\dagger P_t^\dagger U_t^\dagger
= U_t \bigl(P_t X_k P_t^\dagger\bigr) U_t^\dagger .
\end{equation}
Every transformed projector is therefore a local-unitary conjugate of a computational
basis projector. The basis of $U_t$ on subsystem $j$ is therefore a solution of the commutator condition~\eqref{eq:commutator} for every $X_k$. A constraint retained by the algorithm is common to all solutions for its $X_k$, so it is satisfied by that basis, and no two retained constraints can be incompatible. (A transformed projector of rank greater than one may commute with other rank-one projectors on $j$ as well; such an $X_k$ contributes a weaker constraint, or none.) The rank-one projectors fix the basis completely: for $X_k=\ket{\vec x}\!\bra{\vec x}$ the transformed projector is a rank-one product projector, a rank-one projector on $j$ commutes with it only if it is equal or orthogonal to its $j$-th factor, and as $\vec x$ runs over all labels these factors run over the whole basis of $U_t$ on $j$. The basis returned is therefore that of $U_t$.
\end{proof}

The converse is the more useful direction, and it is fully constructive: whenever the
state carries any degeneracy at all on the support, one can \emph{always} write down a
gate that preserves concordance and yet defeats the LBF. The construction is explicit
and requires nothing beyond the identity of two labels in a common sector.

\begin{theorem}[$\beta > 0$ always admits a defeating gate]
\label{thm:beta_pos}
Let  the support $b$ contain at least two subsystems, $|b|\geq 2$. If $\beta(\rho,b) > 0$ then there exists an admissible
concordance-preserving gate on $b$ that defeats the LBF. Explicitly, it may be taken to
be $G = P B$, where
\begin{enumerate}
\onehalfspacing
\item $\vec{x} \neq \vec{y}$ are any two labels lying in a common degenerate sector;
\item $P$ is any permutation of the product basis labels for which $P(\vec{x})$ and
$P(\vec{y})$ differ in exactly one subsystem index;
\item $B$ is the rotation by $\theta \notin \tfrac{\pi}{2}\mathbb{Z}$ inside
$\mathrm{span}\{\ket{\vec{x}},\ket{\vec{y}}\}$, acting as the identity on every other
label.
\end{enumerate}
\end{theorem}

\begin{proof}
Since $\beta > 0$ some sector $S_i$ has $m_i \geq 2$; pick distinct
$\vec{x},\vec{y}\in S_i$. Choose a permutation $P$ of the product basis labels such that
$P(\vec{x})$ and $P(\vec{y})$ differ in exactly one subsystem index $j$; such a $P$
exists because the permutation group acts transitively on ordered pairs of distinct
labels. Let $B$ act as the rotation
\begin{equation}
B\ket{\vec{x}} = \cos\theta\,\ket{\vec{x}} + \sin\theta\,\ket{\vec{y}},
\qquad
B\ket{\vec{y}} = -\sin\theta\,\ket{\vec{x}} + \cos\theta\,\ket{\vec{y}},
\end{equation}
with $\theta \notin \tfrac{\pi}{2}\mathbb{Z}$, and as the identity on all other labels.
Because $\vec{x}$ and $\vec{y}$ lie in a common sector, $B$ commutes with $\rho$, so
$B$ is an admissible block-diagonal factor and $G = PB$ is concordance-preserving, with
$\rho_t = P\rho P^\dagger$ diagonal in the computational product basis. Take
$U_{t-1}=\mathbb{I}$.

Now apply the LBF to $G$. For $X = \ket{\vec{x}}\!\bra{\vec{x}}$,
\begin{equation}
G X G^\dagger = \ket{\varphi}\!\bra{\varphi},
\qquad
\ket{\varphi} = \cos\theta\,\ket{P(\vec{x})} + \sin\theta\,\ket{P(\vec{y})} ,
\end{equation}
and since $P(\vec{x})$ and $P(\vec{y})$ differ in the single index $j$, $\ket{\varphi}$
is a product vector whose $j$-th factor is $\cos\theta\ket{P(\vec{x})_j} +
\sin\theta\ket{P(\vec{y})_j}$ and whose other factors are computational. This $X$ is
retained and forces the rotated basis on subsystem $j$.  Since $|b|\geq 2$, there is another index $i\neq j$ in the support. Let $\vec z$ be the label such that $P(\vec z)$ agrees with $P(\vec x)$ in every index except $i$, where it takes a different value. Then $\vec z\notin\{\vec x,\vec y\}$, and
$G\ket{\vec z}\!\bra{\vec z}G^\dagger = \ket{P(\vec z)}\!\bra{P(\vec z)}$ is a
computational product projector  whose $j$-th factor is $\ket{P(\vec x)_j}\!\bra{P(\vec x)_j}$. This projector is retained by the LBF, and it requires $\ket{P(\vec x)_j}$ to be one of the basis vectors on subsystem $j$. Since
$\theta \notin \tfrac{\pi}{2}\mathbb{Z}$, the vector $\cos\theta\ket{P(\vec x)_j}+\sin\theta\ket{P(\vec y)_j}$ is neither equal nor orthogonal to $\ket{P(\vec x)_j}$, and hence no single basis on subsystem $j$  can contain both of them.
The two constraints are therefore incompatible, and the LBF halts. We remark that the hypothesis $|b|\geq2$ cannot be dropped: on a support consisting of a single qudit, any family of mutually orthogonal projectors can be diagonalised simultaneously, so the LBF never halts, irrespective of the degeneracy.
\end{proof}

\begin{corollary}[Existence criterion]
\label{cor:threshold}
For  $|b|\geq 2$, an admissible concordance-preserving gate defeating the LBF exists if
and only if $\beta(\rho,b) > 0$.
\end{corollary}

The two theorems tie the existence of a defeating gate to sector degeneracy, and Theorem~\ref{thm:beta_zero} is the Local-Basis-Finder counterpart of Eastin's Theorem~2, which
establishes efficient simulation for generic (non-degenerate) product inputs at
\emph{arbitrary} gate support [\cite{eastin2010simulating}]. In the contrapositive
direction, Corollary~\ref{cor:threshold} says that $\beta > 0$ is \emph{necessary} for
either known route to concordant simulation to encounter difficulty at that step.

\begin{remark}[What is not claimed]
\label{rem:not_claimed}
Corollary~\ref{cor:threshold} concerns the existence of a gate defeating a particular
algorithm. It does not assert that $\beta > 0$ makes classical simulation hard. The free
directions inside a sector carry equal weight, so a simulator that knows the sector
structure may choose arbitrarily among the admissible bases and still reproduce the
correct output statistics (Chapter~5, Section~5.2.3); and Cable and Browne show that
some ambiguities are resolved by applying the LBF to extended gate sequences, with
efficiency preserved when the ambiguous stretch is logarithmic in the circuit size
[\cite{Cable_2015}]. Following Eastin's framing, $\beta$ is offered as a necessary
resource, in the same logical position that entanglement occupies for pure-state
computation, where the Gottesman--Knill theorem shows that necessity does not imply
sufficiency.
\end{remark}

\begin{remark}[Genericity, and where $\beta>0$ arises]
\label{rem:genericity}
For a state chosen at random, sector degeneracy is non-generic: coincidences of the conditional operators $\tilde{\rho}^{(a)}_{\vec{x}}$ occur on a set of measure zero, so that $\beta=0$ with probability one. Degeneracy is nevertheless the usual situation for the inputs on which mixed-state computation is built. A register of maximally mixed qubits, as are all but one of the qubits in the DQC1 model~[\mbox{%
\cite{PhysRevLett.81.5672}}\hskip0pt%
], has a single sector on every support, so that $\beta=1$. More generally, qubits prepared with identical biases, for example identical qubits in the same thermal state, assign equal probabilities to all labels of equal Hamming weight, so that $\beta>0$ on any support of two or more such qubits. Since the gates are unitary, the spectrum of the state is preserved along the circuit, and a degeneracy present in the input is carried through every step; whether it appears as a sector degeneracy on a particular gate support depends on the circuit. These are the settings in which the results of this section apply.
\end{remark}
\subsection{Worked examples}
\label{sec:worked_examples}

We take two qubits with $b$ the whole register, so $a$ is empty, the conditional states
reduce to probabilities, $d_b = 4$ and $\beta = \mathcal{A}/12$. A four-qubit example
with a three-qubit support follows.

Case 1: No degeneracy:
\label{ex:nondeg}
$\rho = \mathrm{diag}(0.4,0.3,0.2,0.1)$. Four singleton sectors, $\mathcal{A}=0$,
$\beta = 0$. Every admissible $B_t$ is a diagonal phase matrix; by
Theorem~\ref{thm:beta_zero} no gate can defeat the LBF, whatever the support size.

Case 2: One degenerate pair:
\label{ex:onepair}
$\rho = \mathrm{diag}(0.4,0.3,0.15,0.15)$. Sectors $\{00\},\{01\},\{10,11\}$, so
$\mathcal{A} = 2$ and $\beta = 1/6$. The construction of Theorem~\ref{thm:beta_pos}
applies directly with $P = \mathbb{I}$, since $10$ and $11$ already differ in one index:
the gate rotating qubit~2 inside $\mathrm{span}\{\ket{10},\ket{11}\}$ makes
$\ket{00}\!\bra{00}$ demand the computational basis on qubit~2 while
$\ket{10}\!\bra{10}$ demands the rotated one. This is the controlled-unitary family of
[\cite{Cable_2015}] and the two-qubit instance of Appendix~B.2 of Chapter~5.

Case 3: Degenerate pairs at Hamming distance two:
\label{ex:dist2}
$\rho = \mathrm{diag}(0.3,0.2,0.2,0.3)$. Sectors $\{00,11\}$ and $\{01,10\}$, so
$\mathcal{A}=4$ and $\beta = 1/3$. Here the labels within each sector differ in
\emph{both} indices, so a rotation inside a sector produces entangled vectors, which the
LBF discards; the naive gate therefore does not defeat it. The permutation in
Theorem~\ref{thm:beta_pos} is what supplies the defeating gate: choosing $P$ to exchange
the labels $01$ and $11$ sends $\cos\theta\ket{00}+\sin\theta\ket{11}$ to
$\cos\theta\ket{00}+\sin\theta\ket{01}$, a product vector, and the incompatibility
follows. The example shows why the theorem is stated over all admissible gates rather
than over a naive family.

The same value $\beta = 1/3$ arises for $\rho = \mathrm{diag}(0.3,0.3,0.2,0.2)$, whose
sectors $\{00,01\}$ and $\{10,11\}$ also have sizes $(2,2)$. There the labels within each
sector differ in a single index, so the construction applies with $P = \mathbb{I}$ and no
permutation is needed. The two states show that $\beta$ fixes the amount of freedom but
not how it is distributed over the labels.

Case 4: Maximal ambiguity:
\label{ex:maxmix}
$\rho = \mathbb{I}/4$. A single sector spanning all four labels, $\mathcal{A}=12$,
$\beta = 1$. Every unitary on the support is an admissible $B_t$. In particular the gate
carrying the computational basis to the Bell basis, which Cable and Browne exhibit as a
special case [\cite{Cable_2015}], is admissible here and defeats the LBF, as does the
elementary construction of Theorem~\ref{thm:beta_pos}. Maximal degeneracy is the regime
in which the state constrains the gate least, and therefore the regime in which a
defeating gate is easiest to find.

Case 5: Four qubits, three-qubit gate support:
\label{ex:fourqubit}
Let the register be four qubits with $b = \{1,2,3\}$ carrying the gate and $a=\{4\}$ a
spectator, so $k=3$, $d_b = 8$, and $\beta = \mathcal{A}/56$. Assign to the eight labels
$\vec{x}\in\{0,1\}^{3}$ conditional states on qubit~4 that are pairwise distinct except
for $\vec x = 110$ and $\vec x = 111$, which coincide. The sectors are six singletons
together with $S = \{110,111\}$, so $\mathcal{A}=2$ and $\beta = 1/28$. The gate applying
a rotation to qubit~3 within $S$, embedded as $G\otimes\mathbb{I}$ on the spectator, is
unitary, commutes with $\rho$ in its $B$ factor, preserves concordance, and drives the
LBF to incompatible solutions. Two features of the general setting are visible here. The
spectator qubit never enters the LBF's computation, which is carried out entirely on the
eight-dimensional support; it enters only in determining, through its conditional states,
which $B_t$ are admissible. And the sector structure is a property of the cut $a|b$, so
the same four-qubit state carries a different $\beta$ when the gate acts on a different
triple.

\subsection{Cost is not monotonic in \texorpdfstring{$\beta$}{beta}}
\label{sec:nonmono}

Corollary~\ref{cor:threshold} locates the threshold exactly, but says nothing about how
\emph{often} the LBF fails once past it, and the two questions have different answers.
Sampling admissible gates $G = U_t P_t B_t$ uniformly --- Haar-random local $U_t$,
uniform $P_t$, Haar-random $B_t$ on each sector --- for the two-qubit states of
Section~\ref{sec:worked_examples} gives a failure frequency that first rises and then
collapses.
For $\mathrm{diag}(0.4,0.3,0.15,0.15)$, with a single degenerate pair and
$\beta = 1/6$, a clear majority of sampled gates defeat the algorithm, and the same
is true, with the same frequency, of the two states with $\beta = 1/3$. In all three cases
the frequency is $2/3$, as a count shows. A Haar-random $B_t$ turns the two labels of a
degenerate pair into superpositions of one another. Their images under $P_t$ are product
vectors, which the LBF retains, exactly when $P_t$ sends the pair to two labels that
differ in a single index, and this is so for $16$ of the $24$ permutations of the four
labels. The retained images then demand a rotated basis on one qubit, while the images of
the other two labels demand a different basis on the same qubit (they are unrotated if
those labels are non-degenerate, and independently rotated if they form a second pair).
For the remaining $8$ permutations the images are entangled and are discarded, and no
conflict arises. But for
$\mathrm{diag}(0.4,0.2,0.2,0.2)$, whose single sector has three labels and
$\beta = 1/2$, and for $\mathbb{I}/4$ with $\beta = 1$, essentially no sampled gate
defeats it at all.

The mechanism is transparent, and it is a property of the algorithm rather than of the
state. On a sector of size greater than two a Haar-random $B_t$ generically maps
rank-one product projectors to entangled projectors, and the LBF discards these rather
than treating them as constraints; with nothing retained there is nothing to conflict.
The typical gate is therefore harmless precisely where the state is most degenerate,
even though by Theorem~\ref{thm:beta_pos} a structured gate defeating the algorithm
exists in every one of these cases. For $\mathbb{I}/4$, for instance, every unitary on
the support is an admissible $B_t$, so the gate carrying the computational basis to the
Bell basis is available, and it defeats the LBF; so does the elementary two-label
rotation of Theorem~\ref{thm:beta_pos}. What the sampling measures is how easy such
gates are to hit at random, not whether they exist.

Note that $\beta$ tells us how much freedom the state gives to the gate; it does not
tell us how often that freedom is used. This behaviour should not be read as a property of the resource. What is measured here is
the sensitivity of one particular algorithm to one particular distribution over gates.
The LBF is moreover known to be incomplete: it may halt on gates for which other strategies
succeed, and Cable and Browne leave the characterisation of such gates open. We therefore
record the behaviour of the simulation cost as a function of $\beta$ as an open problem
rather than as a result. This includes the question of whether the cost is monotone under
any natural algorithm, and the question of what the correct analogue of Vidal's
$\mathrm{poly}(n)\cdot\mathrm{poly}(\chi)$ bound should be.

One limiting case shows that $\beta$ cannot by itself measure hardness. When
$\beta(\rho,b)=1$ a single sector spans the support, so $\rho=\sigma_1\otimes\mathbb{I}^{(b)}$
and every unitary on $b$ leaves the state unchanged: the simulator may skip the gate, and the
state with the largest basis ambiguity is, at that step, the easiest to simulate. Since $B_t$
never changes the state (Chapter~5, Section~\ref{sec:simulation_requirement}), whatever
difficulty basis ambiguity causes lies in identifying the sectors from the circuit history,
not in their size; $\beta$ measures the freedom the state leaves to the gate, not a cost.

\begin{remark}[Analogy with Vidal's theorem, and its limits]
\label{rem:vidal}
Vidal [\cite{PhysRevLett.91.147902}] showed that the classical simulation cost of a
pure-state circuit is $\mathrm{poly}(n)\cdot\mathrm{poly}(\chi)$ with $\chi$ the Schmidt
rank, so that logarithmic entanglement $E_\chi = \log\chi$ still permits efficient
simulation. In concordant computation $E_\chi = 0$ and discord vanishes, yet the
manifold of admissible gate factors has dimension $\mathcal{A}(\rho,b) = \beta\,
d_b(d_b-1)$, which is the natural candidate for the graded parameter. A bound of the
form $\mathrm{Cost} = f\bigl(n, \mathcal{A}\bigr)$, with $f$ polynomial in $n$ at fixed
$\mathcal{A}$, would be the mixed-state counterpart of Vidal's theorem. We emphasise that
we have not established such a bound, and that Section~\ref{sec:nonmono} shows the
naive expectation of monotone growth is not supported by the one algorithm currently
available. At $\beta=1$ the step costs nothing (Section~\ref{sec:nonmono}), so $f$
cannot simply increase with $\mathcal{A}$.
\end{remark}

\section{Invariance Properties of the Basis Ambiguity  Measure}
\label{sec:bam_resource}

 In this section we identify the operations under which $\beta$  remains invariant, and also those under which it does not. We use the language of free states and free operations from the resource theory literature [\cite{chitambar2019quantum}]  for convenience. However, we do not claim that $\beta$ is a resource monotone, or that the discussion below constitutes a resource theory in the strict sense. The measure $\beta$ is invariant  under a subgroup of operations (Theorem~\ref{thm:beta_invariance}), but it is not  monotonic under general concordance-preserving operations (see Remark~\ref{rem:non_invariance} and the remark on convexity below). Whether a genuine monotone exists remains an open question (Section~\ref{sec:bam_discussion}).

\subsection{Free States and Free Operations}

\textbf{Free states.} The free states are those whose sectors are all singletons:
\begin{equation}
\mathcal{F}_b = \{\rho \mid \beta(\rho,b) = 0\} .
\label{eq:free_states}
\end{equation}
By Theorem~\ref{thm:beta_zero} these are exactly the states on which no admissible gate
can defeat basis tracking.

\textbf{Free operations.} The free operations are those preserving the sector structure,
 \begin{equation}
\begin{split}
\mathcal{O}_b = \Bigl\{\, W_a \otimes \bigl(\textstyle\bigotimes_{j\in b} V_j\bigr)
\cdot \sigma_b \;\Big|\;& W_a \in U(d_a),\ V_j \in U(d),\\
&\sigma_b \text{ a product of within-subsystem relabellings} \Bigr\},
\end{split}
\label{eq:free_ops}
\end{equation}together with any $B_t$ commuting with the state. Theorem~\ref{thm:beta_invariance} below establishes invariance on a larger class than $\mathcal{O}_b$: every concordance-preserving unitary supported within $b$, including permutations of the product labels on $b$ that are not within-subsystem relabellings.

\subsection{Invariance and faithfulness}

\begin{theorem}[Invariance and faithfulness]
\label{thm:beta_invariance}
Fix a cut $a|b$. Then $\beta(\rho,b)$ is invariant under every concordance-preserving
unitary supported entirely within $b$, and under every unitary supported entirely
within $a$. Moreover $\beta(\rho,b) = 0$ if and only if $\rho \in \mathcal{F}_b$.
\end{theorem}

\begin{proof}
Faithfulness is \eqref{eq:free_states}. A unitary supported within $a$ acts as
$\tilde\rho^{(a)}_{\vec x} \mapsto W_a \tilde\rho^{(a)}_{\vec x} W_a^\dagger$ with the
same $W_a$ for every $\vec x$. Since conjugation by a fixed unitary is injective on
operators, two labels share a conditional state after the map exactly when they did
before, so the sectors and their sizes $m_i$ are unchanged. A unitary supported within
$b$ has the form $U_b P_b B_b$. The local factor $U_b$ replaces each
$\Pi^{(j)}_{x_j}$ by $U_j \Pi^{(j)}_{x_j} U_j^\dagger$ without altering which
conditional state belongs to which label; the permutation $P_b$ relabels the sectors
without changing their sizes; and $B_b$ commutes with $\rho$ and so leaves it
unchanged. In both cases $\sum_i m_i(m_i-1)$ is preserved.
\end{proof}

\begin{remark}[The cut is part of the resource]
\label{rem:non_invariance}
A gate that straddles the cut, acting on some subsystems of $a$ and some of $b$, is not
covered by Theorem~\ref{thm:beta_invariance}, and it can change $\beta(\rho,b)$ in
either direction. Such a gate rearranges which probability is attached to which pair of
labels, and so can make two conditional states coincide that were previously distinct,
or separate two that agreed. Only the value on the full register is invariant under
every concordance-preserving unitary, since there the conditional states are the
eigenvalues themselves and no unitary changes the spectrum.

This is not a defect of the measure but the normal behaviour of any quantity defined
relative to a bipartition. The Schmidt rank $\chi$ of Vidal's construction behaves the
same way: it is fixed for a given cut and is altered by gates acting across it. In a
concordant circuit the cut at step $t$ is defined by the gate itself, since $b_t$ is
the gate's support. The value that matters at that step, $\beta(\rho_{t-1}, b_t)$, is
therefore invariant under the very gate that would exploit it, and the resource
available at the next step is fixed by what earlier gates on other supports have done.

Non-unitary operations change $\beta$ on any support. A measurement collapses the sector
structure, and classical mixing can cause distinct conditional states to coincide,
merging sectors and raising $\beta$. Whether a genuine monotone exists for a class of
operations that includes the non-unitary ones is an open question, and the natural next
step in the resource-theoretic development.
\end{remark}

\begin{remark}[Convexity]
Convexity, the requirement that mixing free states cannot create a resourceful one,
fails here, but mixing is not among the free operations \eqref{eq:free_ops}. The failure
is a physically correct reflection of the fact that classical mixing generates ambiguity.
\end{remark}

\subsection{Inter-theory unification: the GPT boundary}

For a Generalised Probabilistic Theory $\mathcal{G}$ with transformation group
$\Gamma_{\mathcal{G}}$ [\cite{PhysRevA.75.032304}], let
$\mathcal{V}_{\mathcal{G}}(\rho,b)$ be the set of reversible transformations on the support that leave the state unchanged, the analogue of the admissible gate factors $B_t$ of Section~\ref{sec:sectors}, and
extend the measure as its normalised dimension. If $\Gamma_{\mathcal{G}}$ is a discrete
group --- as for the polygon GPTs, whose transformation groups are finite
[\cite{Janotta_2011, PhysRevA.75.032304}] --- then $\mathcal{V}_{\mathcal{G}}$ is a finite set of
isolated points, of real topological dimension zero, so $\beta_{\mathcal{G}} = 0$ for
every state. Such theories contain no continuous basis ambiguity at all: there is no
manifold of admissible gate factors, and the obstruction identified in this thesis is
simply absent. This is a statement about the structure of the ambiguity and not by itself
a claim of efficient simulability, since a finite set of admissible transformations may still be
large. The parameter $\beta_{\mathcal{G}}$ therefore vanishes identically in theories with a discrete transformation group. This extension is heuristic: concordant states and concordance-preserving gates have not been defined here for a general theory.

\section{ On the Cryptographic Use of Basis Ambiguity}
\label{sec:ce_hlb_full}
 In this thesis we do not make any cryptographic claim. One may ask whether the hidden
local frames of a degenerate concordant computation could be used as a shared secret
key. Throughout this section the receiver and the  adversary are taken to be classical: each can measure single qubits of the register it receives and process the outcomes on a classical computer, but cannot apply quantum gates. We show below that this cannot be done in any straightforward manner, by means of
two observations which follow from the structure established in
Sections~\ref{sec:bam_background}--\ref{sec:bam_measure}.

 \paragraph{The announced gates add no information beyond one frame.} Suppose that Alice evolves a
concordant state  $\rho_{\rm in}$, which is diagonal in  a secret local product basis
$U_0$, by the gates $G_i = U_iP_iU_{i-1}^\dagger$ ($i=1,\dots,t$), and that she publicly
announces the scrambled versions $G_i' = U_iP_iB_iU_{i-1}^\dagger$, where each $B_i$ is
block-diagonal on the degenerate sectors of the state on which it acts. Since each
$B_i$ commutes with the state it acts on, the announced gates act on $\rho_{\rm in}$ in
exactly the same way as the actual gates, and  their product telescopes:
\begin{equation}
  T \;\equiv\; G_t'\cdots G_1' \;=\; U_t\,Q\,U_0^\dagger,
  \qquad Q = P_tB_t\cdots P_1B_1,
  \qquad T\rho_{\rm in}T^\dagger = \rho_t .
  \label{eq:telescoping}
\end{equation}Writing $\rho_{\rm in}=U_0\,\mathrm{diag}(\mathbf m)\,U_0^\dagger$, where $\mathbf m$ is the message distribution, an eigenbasis of $\rho_t$ is $\{TU_0\ket{\vec x}\}$. All the intermediate frames $U_1,\dots,U_{t-1}$ and the factors $B_i$  cancel from $T$, so the transcript together with the  single frame $U_0$ determines how the message is encoded in $\rho_t$,  and the  sequence of gates adds no information to the secret beyond one local product frame. An adversary who is able to apply the announced gates to the state therefore decodes outright: applying $T^\dagger$ to $\rho_t$  returns $\rho_{\rm in}$, whose frame $U_0$, and with  it the message, then follow from local tomography of a few qubits at a time. For the classical parties considered in this section, the  identity is a statement about what the transcript determines, and not an efficient attack. A classical party cannot apply $T$ or $T^\dagger$ to the state, and knows $T$ only through the $t$ announced gates; multiplying them out into a $2^n\times 2^n$ matrix is in general not efficient. Even with $U_0$, a classical party that decodes from the transcript in the known way has to track the frame through the announced gates, which is the  basis-tracking problem of Chapter~5. No efficient classical method for this is  known for general gate sets, but its hardness is not established either (Conjecture~3(ii) of Chapter~5). Any secrecy that the sequence of gates adds against a classical adversary is therefore at most computational, and rests on an unproven assumption. The second observation concerns the frame itself, and whether it can be kept hidden from a classical adversary who holds copies of $\rho_t$, which is diagonal in the final frame $U_t$.

 \paragraph{The final frame can be found by local tomography.} For an adversary who is
restricted to single-qubit measurements, the  obstruction is of a different kind. The
final state has the form $\rho_t = U_t\,\mathrm{diag}(\mathbf m_t)\,U_t^\dagger$ with
$U_t$ a local unitary, where $\mathbf m_t$, the distribution of outcomes when $\rho_t$ is measured in its own frame, is the message distribution relabelled by the accumulated permutation $P_t\cdots P_1$, so its reduced state on any set $S$ of qubits is
$U_t^{S}\,\mathrm{diag}(\mathbf m_S)\,U_t^{S\dagger}$, where $\mathbf m_S$ denotes the
marginal of $\mathbf m_t$ on $S$. This reduced state can be obtained by
local tomography on the $|S|$ qubits, which  needs none of the gates: only copies of $\rho_t$, which the adversary can take from those sent to the receiver, single-qubit measurements and classical post-processing, at a cost of $\mathrm{poly}(2^{|S|})$ copies, and
whenever $\mathbf m_S$ is not uniform, its eigenvectors reveal the frame $U_t^{S}$. In
order to hide the frame on every small set of qubits, it is therefore necessary that
every $|S|$-qubit marginal of $\mathbf m_t$ be uniform, for all $|S|$ up to
the largest size $w$ that the adversary can afford to tomograph. However, a distribution
on bit strings whose $w$-qubit marginals are all uniform must have a support of size at
least $2^w$. If the message distribution has polynomial support, which is the case in
which the receiver can estimate it by sampling, this requires $w=O(\log n)$, which is
exactly the range that the adversary can tomograph with polynomially many copies. There
do exist distributions with exponentially large support whose low-order marginals are
uniform (for example, the uniform distribution on a linear code with large dual
distance), but in that case the receiver can decode only by making use of this
structure, and the same structure is available to the adversary. Finding the final frame does not, however, give the adversary the message. Measuring in $U_t$ yields the same outcome statistics $\mathbf m_t$ that the receiver obtains, and turning $\mathbf m_t$ into $\mathbf m$ requires undoing the relabelling by the accumulated permutation, that is, tracking the frame back through the announced gates on a classical computer, since neither party can apply them to the state. A receiver who holds the intermediate frames as part of the key can do this gate by gate. For an adversary who holds only the transcript and $U_t$, it is the basis-tracking problem on which Eastin's algorithm and the Local Basis Finder fail, run backwards from $U_t$,  and its hardness in general is Conjecture~3(ii) of Chapter~5. That conjecture, however, assumes that no record of the degeneracy structure is accessible, whereas here the adversary also holds the outcome statistics $\mathbf m_t$. When the message has polynomial support, the  degeneracy structure at each step can in principle be read off $\mathbf m_t$, and this is the  information which, in Proposition~2 of Chapter~5, makes the tracking efficient; the conjecture therefore does not by itself make this step hard. Generating instances in which this step is easy for the receiver but hard for every efficient classical adversary, and thereby turning this structure into a communication protocol that is secure against a classical adversary, remains open and is a topic for future research.

Neither of these observations affects the computational results of this chapter, which
are concerned with the cost of classical simulation and not with secrecy. 
\section{Darwinism of the Basis as the Quantum--Classical Computational Boundary}
\label{sec:dob}

Section~\ref{sec:bam_measure} established that $\beta(\rho,b) = 0$ is exactly the
condition under which no admissible gate can defeat basis tracking on $b$. We now
interpret this through the lens of Quantum Darwinism.

In standard Quantum Darwinism (Chapter~5), a system acquires objective classical reality
when information about its pointer state is redundantly proliferated into many
environmental fragments, so that multiple observers can independently access consistent
facts without disturbing it. We propose a computational analogue.

\begin{definition}[Darwinism of the Basis]
A concordant circuit achieves \emph{Darwinism of the Basis} (DOB) when the diagonalising
basis at every computational step is objectively available --- known, broadcast, and
unambiguous --- so that any classical simulator can access it without exponential search.
\end{definition}
DOB is thus the per-step form of the basis objectivity of Chapter~5. There, basis objectivity was found to require both ingredients at once, the record classes supplied by an SBS environment, which is a property of the state, and the interaction map supplied by $H_{SE}$, which is a property of the dynamics, with neither alone sufficient. DOB is the demand that this conjunction hold at every gate of the circuit.

By Corollary~\ref{cor:threshold} we then have, for gates acting on two or more subsystems,
\begin{equation}
\text{no admissible gate can defeat basis tracking}
\iff \beta(\rho_t,b_t) = 0 \ \text{ for all } t ,
\label{eq:dob_iff}
\end{equation}
which includes the generic product inputs for which Eastin's Theorem~2 already guarantees efficient simulation
at arbitrary gate support [\cite{eastin2010simulating}]. When the condition fails, Chapter~5 identifies, in an oracle model, what the simulator then lacks --- the partition of the labels on the support into degenerate sectors, which a record in spectrum broadcast form supplies when its classes coincide with those sectors --- and Proposition~2 of that chapter bounds the cost of using it.

Conversely, when DOB fails, a gate exists that leaves the basis undetermined by the
transcript. We do not overstate what follows. Equation~\eqref{eq:dob_iff} concerns basis
tracking, not classical simulability as such; the caveats of
Remark~\ref{rem:not_claimed} and the non-monotonic behaviour of
Section~\ref{sec:nonmono} both apply. The claim that basis non-objectivity obstructs
\emph{every} efficient classical strategy is Conjecture~3(ii) of Chapter~5 and remains
open; it is that conjecture, and not \eqref{eq:dob_iff}, that would place the
quantum--classical computational divide exactly at the onset of DOB.

\begin{figure}[h]
    \centering
    \includegraphics[scale=0.4]{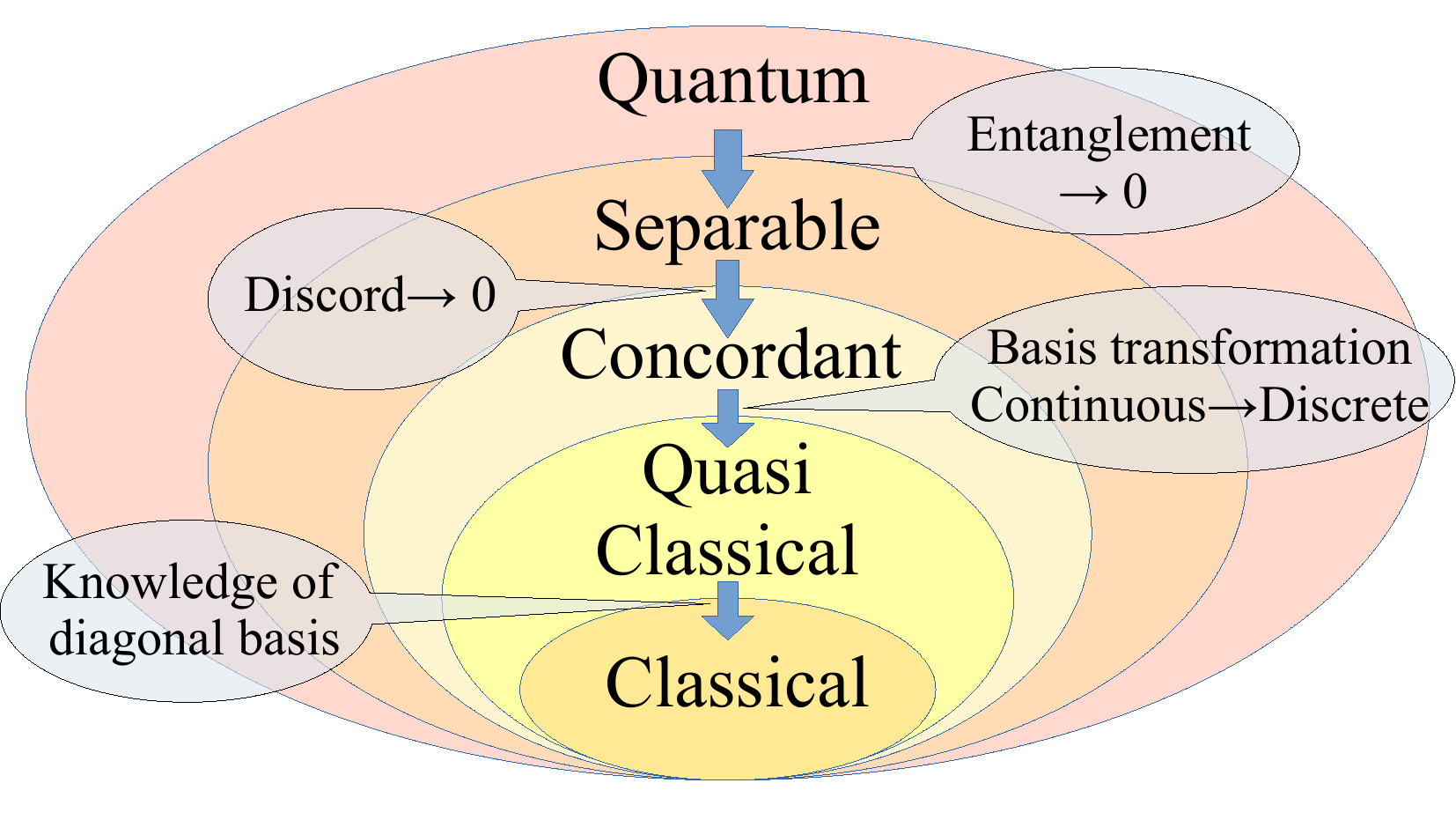}
    \caption{Hierarchy of computational models illustrating the transition from fully
    quantum to classical computation, annotated by the ambiguity dimension $\mathcal{A}$
    and its normalised measure $\beta$ introduced in Section~\ref{sec:bam_measure}.
    Quantum computations with an advantage over classical models occupy the topmost
    regime (to which $\beta$, being defined for concordant states only, does not apply), enabled by entanglement and discord as genuine
    quantum resources. In the concordant sublayer, entanglement and discord vanish but
    $\beta>0$ still admits gates that obstruct direct basis tracking. The third arrow
    (top to bottom) marks the transition to discrete-group theories (Quasi-Classical
    layer); the fourth marks $\beta = 0$, where no basis ambiguity remains. This diagram makes quantitative the resource-theoretic hierarchy
    described in Chapter~5, Section~5.5.3.}
    \label{fig:ch6_hierarchy}
\end{figure}

\section{Axiomatic Collapse: Unique Bases Imply Classical Probability Theory}
\label{sec:axiomatic_collapse}

The DOB condition and the inter-theory measure point to the same axiomatic boundary.

\begin{theorem}[Axiomatic collapse under universally unique bases]
\label{thm:hardy_collapse}
Suppose  that the theory has, as in Hardy's framework [\mbox{%
\cite{hardy2001quantum}}\hskip0pt%
], a finite-dimensional compact convex state space on which the reversible transformations act affinely, and that it satisfies Hardy's Axiom~5 with the continuity requirement weakened to the requirement that some reversible transformation exists between any two pure states, and suppose further that every state has a unique decomposition into perfectly distinguishable pure states, so that basis tracking  always succeeds without prior knowledge of the initial basis. Then the  theory has only finitely many pure states, which are mutually perfectly distinguishable, the state space is a classical simplex, and there is no continuous reversible transformation between distinct pure states. In other words, the continuity requirement of Hardy's fifth axiom fails.
\end{theorem}

\begin{proof}
 The reversible transformations of the theory form a compact group $\Gamma$ which acts affinely on the compact convex state space [\mbox{%
\cite{hardy2001quantum}}\hskip0pt%
]. (With continuity weakened, $\Gamma$ need not be closed. In that case we replace it by its closure in the group of affine automorphisms of the state space, which is compact; a state invariant under the closure is invariant under $\Gamma$.) Averaging any state over $\Gamma$ therefore gives an invariant state $\omega$, satisfying $T\omega=\omega$ for all $T\in\Gamma$. By hypothesis, $\omega$ has a unique decomposition $\omega=\sum_{i=1}^{N}\lambda_i s_i$ into perfectly distinguishable pure states $\{s_i\}$. Now, a reversible transformation maps pure states to pure states, and it maps a perfectly distinguishable set to another perfectly distinguishable set, since the set $\{Ts_i\}$ can be distinguished by first applying $T^{-1}$ and then performing the measurement that distinguishes $\{s_i\}$. Hence, for every $T\in\Gamma$, the set $\{Ts_i\}$ provides another decomposition of $T\omega=\omega$ into perfectly distinguishable pure states. By the uniqueness of the decomposition, we must have $T\{s_i\}=\{s_i\}$ as sets, i.e., every $T$ permutes the finite set $\{s_1,\dots,s_N\}$. By the weakened form of Axiom~5, the group $\Gamma$ acts transitively on the pure states, so every pure state belongs to the orbit of $s_1$, which is contained in $\{s_i\}$. It follows that the pure states of the theory are exactly $s_1,\dots,s_N$, and that they are mutually perfectly distinguishable. Perfectly distinguishable states are affinely independent (if two convex combinations of them coincide, applying the distinguishing measurement shows that their coefficients coincide), so the state space, which is their convex hull, is an $(N-1)$-simplex. Finally, a continuous one-parameter family of reversible transformations connecting two distinct pure states would have to move $s_1$ continuously within a  finite set, which is impossible. Therefore no continuous reversible transformation between distinct pure states exists, and the theory is classical probability theory in the sense of Hardy [ \cite{hardy2001quantum}] .

In quantum theory, the hypothesis of the theorem fails only because of degenerate states. A state with a non-degenerate spectrum has a unique decomposition into perfectly distinguishable (orthogonal) pure states, namely its spectral decomposition, whereas a degenerate state admits a continuous family of such decompositions, generated by the block-diagonal unitaries $B_t$ of Section~\ref{sec:sectors}. The theorem shows that this failure is not accidental, since any theory in which it does not occur is necessarily classical.
\end{proof}

\begin{remark}[Scope of the hypothesis]
\label{rem:collapse_scope}
The hypothesis is stated for all states of the theory rather than for concordant states
alone. This is deliberate: a hypothesis restricted to concordant states constrains only a
subset of the state space and does not by itself force the whole state space to be a
simplex, since coherent and correlated states would remain. The theorem identifies what
a theory in which basis ambiguity is universally absent must look like. The converse
direction --- that a theory without continuous reversible transformations between pure
states admits no \emph{continuous} basis ambiguity --- is what Section~\ref{sec:bam_resource}
records for the discrete GPTs ($\beta_{\mathcal G}=0$). Such a theory may still admit finitely
many decompositions: in the square state space of the gbit, whose symmetry group is discrete
and transitive, the maximally mixed state is an equal mixture of either pair of opposite
vertices. Within Hardy's axioms, however, dropping continuity leaves classical probability
theory~[\cite{hardy2001quantum}], in which every decomposition is unique (Chapter~5,
Corollary~\ref{cor:classical_basis}). The proof of Theorem~\ref{thm:hardy_collapse} uses
only the convex structure of the state space and the transitivity of the reversible
transformations. Hardy's simplicity axiom is not assumed: with it, dropping continuity
already leaves classical probability theory, and the hypothesis of unique decompositions
would be redundant. The content of the theorem is that this hypothesis forces the simplex
without that axiom.
\end{remark}

\begin{remark}[What the theorem does not show]
\label{cor:NP_hardness_axiomatic}
Theorem~\ref{thm:hardy_collapse} shows that, in any non-classical theory whose reversible transformations connect all pure states, some state lacks a unique decomposition into perfectly distinguishable pure states. In quantum theory these are the degenerate states, and the degenerate sectors that permit a concordance-preserving gate to halt the Local Basis Finder are instances of this non-uniqueness. The theorem does not bear on the computational cost of identifying them. When continuity holds, the argument of the proof gives slightly more. Let a system have more than one pure state, and suppose that a state $\omega$ invariant under all reversible transformations has a decomposition into perfectly distinguishable pure states $\{s_i\}$. Each $\{Ts_i\}$, $T\in\Gamma$, is then another, and these sets cannot all coincide: otherwise the pure states would be exactly the finite set $\{s_i\}$, and no continuous reversible transformation could connect two of them. In a theory satisfying Hardy's fifth axiom the invariant state therefore has either no such decomposition or more than one. In quantum theory it is the maximally mixed state, which has one in every orthonormal basis.
\end{remark}

\section{Discussion and Conclusions}
\label{sec:bam_discussion}

Hardy [\cite{hardy2001quantum}] showed that the sole axiomatic difference between quantum
theory and classical probability is that the former allows continuous reversible
transformations between pure states. Theorem~\ref{thm:hardy_collapse} shows that a theory with this feature cannot give every state a unique decomposition into perfectly distinguishable pure states. Chapter~5 argued that a Darwinian record is one way in which a basis is singled out among the alternatives; this chapter has indexed the degeneracy that leaves the choice open.

The central results are:
\begin{enumerate}
\onehalfspacing
\item $\beta \in [0,1]$ is the normalised total multiplicity of the degenerate sectors of
a concordant state on a gate support --- the dimension of the manifold of
concordance-preserving gate factors the state admits. The sectors are the operator-valued
eigenvalue coincidences identified by Eastin and by Cable and Browne; what is new is that they are assigned an index, of which only the vanishing has a demonstrated meaning.

\item The criterion is an equivalence: on supports of two or more subsystems, an admissible gate defeating the Local Basis Finder exists
if and only if $\beta > 0$ (Theorems~\ref{thm:beta_zero} and \ref{thm:beta_pos},
Corollary~\ref{cor:threshold}). Both directions are constructive, and the $\beta = 0$
direction is the Local-Basis-Finder counterpart of Eastin's efficient-simulation theorem for
generic inputs at arbitrary gate support.

\item The measure is invariant under the basis-structure-preserving operations
$\mathcal{O}_b$ and faithful on them (Theorem~\ref{thm:beta_invariance}), and  and it can change under gates that straddle the cut (Remark~\ref{rem:non_invariance}) and under
non-unitary operations such as measurement and mixing.

\item  We do not make any cryptographic claim. Section~\ref{sec:ce_hlb_full} describes two obstructions to using the hidden frames as a shared key: the announced concordant gates compose to a single unitary in which all the intermediate frames cancel, so that they add no information to the secret beyond one local product frame (for a classical receiver and adversary, who cannot apply this unitary, any further secrecy would be computational and would rest on the open basis-tracking problem), and the final frame can be recovered from the low-order reduced states by local tomography whenever the receiver is able to decode.

\item A theory in which basis ambiguity is universally absent, and in which any two pure states are connected by a reversible transformation, has a simplex state space
and lacks the continuity content of Hardy's fifth axiom
(Theorem~\ref{thm:hardy_collapse}).
\end{enumerate}

\paragraph{The status of the claim.} We follow Eastin's own criterion: if computations
lacking a property can be simulated efficiently, that property is a \emph{necessary}
resource for advantage. Theorem~\ref{thm:beta_zero} establishes exactly this for $\beta$,
and we claim no more.

It should be emphasised what this does and does not say about discord. Eastin
established the necessity of discord only for concordant computations of conventional
form built from gates of support at most two; for larger support the question is open,
and it is precisely in that regime that the present measure operates. Should concordant
computation with larger gates prove not to be efficiently simulable, the consequence is
that quantum advantage exists in the total absence of entanglement and discord, and
discord is then not the resource. The purpose of $\beta$ is to name what would be doing the work instead.

The pure-state literature is the appropriate comparison: entanglement is necessary for
exponential speedup, and the Gottesman--Knill theorem shows it is not sufficient. There is
a further asymmetry worth stating plainly. For pure states a graded sufficient-side
statement exists --- Vidal's bound guarantees efficiency whenever the entanglement is
logarithmic --- and no comparable statement is available here. Establishing one, and
thereby determining whether concordant computation can exceed probabilistic reversible
classical computation at all, remains the central question in this area; Cable and Browne
raise it in the same terms.

\paragraph{Open problems.} Four open problems stand out. The first concerns whether
basis ambiguity obstructs every efficient classical strategy, or only the basis-tracking
ones. Corollary~\ref{cor:threshold} establishes the existence of a gate that defeats one
particular algorithm. It remains open whether $\beta > 0$ implies hardness in any
stronger sense. The second problem concerns the scaling of the simulation cost with
$\beta$. As shown in Section~\ref{sec:nonmono}, the failure frequency of the Local Basis
Finder is not monotone in $\beta$. It first rises and then falls as the sectors grow.
However, this is a property of one incomplete algorithm under one distribution over
gates, and we therefore draw no conclusion from it. The correct analogue of Vidal's
$\mathrm{poly}(n)\cdot\mathrm{poly}(\chi)$ bound, and the question of whether the cost is
monotone in $\beta$ under any natural algorithm, both remain open. The third problem is
whether a genuine monotone exists for a class of operations that includes the
non-unitary ones, or gates whose support exceeds $b$ (Remark~\ref{rem:non_invariance}).
The fourth problem  is whether, for a purely classical receiver and adversary, the tracking step of Section~\ref{sec:ce_hlb_full} can be made easy for the receiver and hard for every efficient adversary, which would turn basis ambiguity into a communication protocol that is secure against a classical adversary.

Finally, the reliance on a preferred and hidden basis suggests a parallel with
contextuality as a computational resource [\cite{Howard2014-tb}]. By hiding the preferred
basis, we prevent a non-contextual classical simulation from tracking the state
evolution, in the same way that magic states prevent efficient simulation by stabilizer
methods. Whether basis ambiguity implies contextuality, or instead admits an independent
characterisation, is a natural direction for future work.
      \chapter{Conclusions and Future Outlook}

\begin{quote}
\centering
{\em ``Reality is, after all, too big for our frail understanding to fully comprehend. Nevertheless, we have to build our life on the theory which contains the maximum truth."}
\begin{flushright}
--- Netaji Subhas Chandra Bose
\end{flushright}
\end{quote}
\section{Summary of Thesis}

This thesis has explored three central and interconnected themes in quantum information science: the characterisation of quantum communication channels under physical constraints—specifically, minimum output energy requirements—the mechanisms underlying the emergence of classicality from quantum dynamics through path integrals, measurement, and environmental effects, and  a conjecture on the resource that underlies mixed-state quantum computation in the absence of quantum correlations.

In quantum communication, the work [\cite{PhysRevA.111.012609}] extends beyond the traditional focus on input constraints, such as average energy or photon number, to consider output constraints motivated by practical applications like energy-harvesting receivers, wireless power transfer, and hybrid systems that require simultaneous delivery of information and energy. The introduction and analysis of the capacity-power function, which quantifies the maximum reliable information rate given a minimum output energy threshold, represent a significant advancement.  The thesis establishes that this function is concave in the energy threshold for every channel, and that it is additive over channel uses for product-state inputs, for arbitrary inputs on entanglement-breaking channels, and, in the case of private communication, for degradable channels. When the optimisation is restricted to finitely many fixed sets of signal states, one obtains a lower bound which is only piecewise concave, and this is the behaviour displayed by the numerical curves.

Numerical simulations corroborate the analytical findings, revealing shifts in optimal strategies as output constraints vary.  For the noiseless channel the capacity-power function is given in closed form by a Gibbs distribution over the energy eigenstates. Random matrix theory and the concept of typicality  give, in addition, the typical value of the information rate for randomly chosen ensembles, as an asymptotic expression for large dimension; this typical value is a lower bound on the capacity-power function and differs from it by a term of order one, which is negligible compared with $\ln N$ for large dimension $N$. This enables tractable approximations in high-dimensional settings. This probabilistic approach paves the way for scalable and efficient estimation techniques in channel capacity evaluation, particularly when dealing with complex systems involving multiple constraints or multiple parties. The thesis also discusses the potential for generalising these results to constraints involving several Hermitian observables and for extending capacity evaluation algorithms, such as the Blahut-Arimoto method, to accommodate such generalisations.

The second major contribution addresses the quantum-to-classical transition using a path integral framework enhanced by explicit modeling of weak, continuous measurements and environmental scattering [\cite{arora2025quantumtoclassicaltransitionemergencequantum}]. Three essential conditions for the emergence of classicality are identified: the macroscopic scale of the system, weak and continuous observation, and a mechanism for information dispersal into the environment. Under these conditions, quantum interference is suppressed, and pointer states emerge as classical-like outcomes. This is examined through both decoherence theory and complementary perspectives, such as phase randomisation (as discussed in [\cite{Stern,TanWalls}]) and Quantum Darwinism, where redundant environmental records enforce objectivity.

The  present results concern a single continuously monitored degree of freedom. Extending the analysis to composite systems, such as  spin--oscillator pairs in which internal entanglement competes with the continuous measurement [\mbox{%
\cite{sghose}}\hskip0pt%
], is left for future work.

In addition to the results on constrained communication and the emergence of classicality, this thesis also incorporates insights from the study of Quantum Darwinism and its role in  quantum computation [\cite{das2025absencequantumdarwinismresource}]. In particular, in the third and final part of this work, we investigated the operational significance of the absence of Quantum Darwinism as a resource in  concordant quantum computation. Quantum Darwinism describes the redundant imprinting of system information into the environment, giving rise to objective classical reality. We have  argued that the absence of this objectivity has consequences for the boundary between quantum and classical information processing. By considering mixed-state quantum computation constrained to concordant states—states diagonal in some product basis with zero quantum discord—we  showed that Darwinistic objectivity suffices to restore efficient basis tracking, in an oracle model, and conjecture that it is necessary for efficient classical simulation. Chapter~5 locates the obstruction precisely: both Eastin's algorithm and the Local Basis Finder of Cable and Browne are searching for the same artifact, a uniquely identifiable local product basis, and the reason such a basis may fail to exist is not a limitation of either method but a property of quantum state space itself. We identify the missing ingredient as \emph{basis objectivity}, and show that it decomposes into two parts residing on different axes—the record classes supplied by a spectrum broadcast environment, which is a property of the state, and the interaction map supplied by the system--environment Hamiltonian, which is a property of the dynamics. Neither alone suffices, and in an oracle model in which both are physically available and the record classes coincide with the degenerate sectors, the intractable circuit-history check is replaced by a constant number of pairwise comparisons of fragment states per gate. In the absence of such information, the existing methods are not known to be efficient .

Chapter~6 indexes this candidate resource. We introduce the Basis Ambiguity Measure $\beta \in [0,1]$, the normalised total multiplicity of the degenerate sectors of a concordant state on a gate support---the sectors being the coincidences of operator-valued eigenvalues identified by Eastin and by Cable and Browne, to which no measure had previously been attached. The criterion is an equivalence and both directions are constructive: when $\beta = 0$, every admissible block-diagonal gate factor is forced to be a diagonal phase matrix and no concordance-preserving gate can defeat the Local Basis Finder, a regime that includes the generic inputs for which Eastin's simulation already succeeds at arbitrary gate support; and when $\beta > 0$ and the support contains at least two subsystems, a defeating gate can always be exhibited, built from any two labels sharing a sector.  Such a gate halts one particular algorithm at one step; since the Local Basis Finder is incomplete, and some of these ambiguities are resolved by longer gate sequences, this does not by itself make the simulation hard. We also prove that a theory in which any two pure states are connected by a reversible transformation and every state possesses a  unique decomposition into perfectly distinguishable pure states has  only finitely many pure states, which are mutually distinguishable, so that its state space is a simplex and lacks the continuity content of Hardy's fifth axiom. A theory satisfying Hardy's fifth axiom therefore cannot give every state a unique such decomposition; conversely, within Hardy's axioms, dropping continuity leaves classical probability theory, in which there is none. Should concordant computation at larger gate support prove not to be efficiently simulable, quantum advantage would exist with no entanglement and no discord, and the resource responsible would have to be of this kind. Whether basis ambiguity obstructs every efficient classical simulation strategy, and not merely the strategies currently known, is left open. These results advance our understanding of the quantum-classical boundary from both informational and computational perspectives, and unify themes from constrained communication and classical emergence by showing how environmental encoding and the structure of correlations influence  classical simulability.

In summary, the results presented in this thesis offer practical frameworks for constrained quantum communication and deeper conceptual insights into the emergence of classicality, enriching the understanding of quantum systems from both applied and foundational perspectives.

\section{Future Directions}

The findings of this thesis open several promising avenues for future research. One immediate extension is the study of multiparty quantum communication protocols under simultaneous output constraints. For example, in quantum broadcast or multiple-access channels, different receivers may require different minimum energy thresholds, resulting in complex and potentially non-convex capacity regions. Understanding the geometry and tradeoffs within these regions will be crucial for designing efficient and equitable quantum networks.

Another direction involves generalising physical constraints beyond energy to include other conserved quantities such as momentum, spin, or particle number, which would impose multi-dimensional constraints on the optimisation landscape. Studying how these additional constraints affect classical and private capacities will deepen our understanding of information flow in physically constrained quantum systems.

Refinement of optimisation algorithms for constrained channel capacities is also a key challenge. The Blahut-Arimoto algorithm and its quantum variants can be extended or re-engineered to operate under multiple constraints, and incorporating variational methods, convex relaxation, or machine learning-based optimisers may significantly accelerate numerical convergence in high-dimensional quantum systems.

From a foundational standpoint, the results motivate deeper investigation into decoherence, environmental encoding, and information redundancy in complex quantum systems. Simulating such environments using many-body quantum simulators could enable controlled experiments that probe the thresholds for classicality and the robustness of information under perturbations. There is also an opportunity to study the emergence of classical chaos from quantum many-body dynamics, as connections between entanglement entropy, operator spreading, and classical indicators such as Lyapunov exponents or Kolmogorov–Sinai entropy are beginning to crystallise.

On the applied side, combining insights from constrained communication and decoherence could inspire the design of protocols that are robust to environmental noise or that exploit environmental correlations. For instance, encoding information in pointer states that are naturally stabilised by decoherence may yield passive, error-resilient communication schemes.

Quantum Darwinism explains the emergence of objective classical reality through the redundant proliferation of information about a quantum system into its environment. Most existing studies employ spin baths or abstract collision models, leaving open the question of how objectivity emerges in realistic quantum optical systems. How would Quantum Darwinism manifest in atom–light interactions  extending it from a single atom to a collective atomic ensemble?
The central hypothesis is that different optical modes play fundamentally different informational roles. Collective symmetric modes of the electromagnetic field are expected to preserve quantum coherence and store non-local quantum information, while nonsymmetric scattered modes act as environmental fragments that redundantly encode classical information about the atomic system. This suggests a dynamical separation between coherence-preserving and redundancy-generating sectors of the environment.
Using a coarse-grained paraxial decomposition of the radiation field, one can model the interaction of a cloud of atoms with propagating optical modes. In the many-atom regime, the system naturally connects to Dicke superradiance and collective emission phenomena. It will be interesting to investigate whether superradiant amplification corresponds to a Darwinistic amplification of information, whereby environmental fragments acquire redundant records of collective atomic observables.

The work on concordant computation leaves behind a set of open problems that we regard as the most consequential raised by this thesis. Foremost among them is the converse direction of the main conjecture of Chapter~5: whether basis non-objectivity obstructs \emph{every} efficient classical simulation strategy, or only the basis-tracking strategies presently known. A proof would have to show that sampling from the output distribution itself embeds a hard decision problem, placing concordant sampling alongside other hardness-of-sampling results; a refutation would require an efficient sampler that remains insensitive to the degeneracy structure determining which gate decompositions are valid. The question has a sharp dichotomous form. Either basis ambiguity does computational work, or the single property distinguishing concordant computation from probabilistic reversible classical computation has no computational signature at all—and it is worth recalling that no concordant computation exceeding classical probabilistic computation is currently known, a challenge also noted by Cable and Browne.

A second problem is quantitative, and we regard it as the most important from the point of view of developing algorithms demonstrating quantum advantage. By analogy with Vidal's cost theorem one would expect the cost of basis-tracking simulation to grow with the dimension of the manifold of admissible gate factors. Chapter~6 shows this expectation is not borne out by the one algorithm available: the rate at which the Local Basis Finder fails rises and then collapses as the degenerate sectors grow, because on large sectors a typical admissible gate produces transformed projectors the algorithm discards rather than treating as constraints. Since that reflects the sensitivity of one incomplete algorithm rather than a property of the resource, no conclusion can yet be drawn. Establishing the correct analogue of Vidal's $\mathrm{poly}(n)\cdot\mathrm{poly}(\chi)$ bound, and determining whether cost is monotone in $\beta$ under any natural algorithm, would supply the mixed-state counterpart of a result that has organised the pure-state literature for two decades.

Third, the resource-theoretic structure is incomplete. The Basis Ambiguity Measure is invariant under local unitaries and within-subsystem relabellings, but is created and destroyed by concordance-preserving gates that redistribute correlation across the cut, and by non-unitary operations such as measurement and mixing. Whether a genuine monotone, non-increasing under the full concordance-preserving group rather than merely invariant under a subgroup, exists is the natural next step in the resource-theoretic development.

 Whether basis ambiguity can be used for cryptographic purposes remains open. As discussed in Chapter~6, the sequence of concordant gates announced by such a scheme adds no information to the secret beyond a single local frame, because the announced gates compose to $U_tQU_0^\dagger$, Eq.~\eqref{eq:telescoping}, so that all the intermediate frames cancel; for a classical receiver and adversary, who cannot apply the gates to the state, any further secrecy would be computational and would rest on the open basis-tracking problem of Chapter~5; moreover, the local frames of a generic concordant state can be recovered from its low-order reduced states by local tomography. Any future proposal would therefore have to keep the message hidden from an adversary who knows the final frame and the announced gates; whether this is possible against a purely classical adversary is open and is a topic for future research.
Finally, investigating how different subsystems in a large quantum system can individually or collectively exhibit classical behavior invites a rethinking of classical limits. This includes exploring how relative macroscopicity, subsystem correlations, and entanglement profiles influence observable classicality, with implications for quantum simulation, metrology, and control.

In conclusion, this thesis provides a theoretical and numerical foundation upon which richer models of quantum communication and classical emergence can be constructed. It invites further interdisciplinary research at the intersection of quantum information theory, statistical physics, and open quantum systems, advancing both the conceptual and technological frontiers of quantum science.

      \appendix
      \chapter{Appendix for chapter 4}
\section{Derivation of the $t^3$ back-action law}
\label{app:backaction}
Here we derive Eq.~\eqref{BA_wander}. The recoil kicks act as a white-noise force on the system momentum, so the momentum performs a random walk with diffusion coefficient $D_p$ of Eq.~\eqref{Dp_diffusion},
\begin{equation}
\langle\Delta p^2(t)\rangle=2D_p\,t,\qquad
\langle\Delta p(t')\,\Delta p(t'')\rangle=2D_p\,\min(t',t'') .
\label{eq:pdiff}
\end{equation}
For an inertial (free) coordinate the velocity is $\dot{\mathbf x}=\mathbf p/m$, so the centroid displacement is the time integral of this diffusing momentum, $\Delta x_{BA}(t)=\tfrac{1}{m}\int_0^t\Delta p(t')\,dt'$. Squaring and averaging with Eq.~\eqref{eq:pdiff},
\begin{align}
\langle\Delta x_{BA}^2(t)\rangle
&=\frac{1}{m^2}\int_0^t\!\!\int_0^t\langle\Delta p(t')\,\Delta p(t'')\rangle\,dt'\,dt''
\nonumber\\
&=\frac{2D_p}{m^2}\int_0^t\!\!\int_0^t\min(t',t'')\,dt'\,dt'' .
\label{eq:xba-double}
\end{align}
The double integral over the square $[0,t]^2$ is
\begin{equation}
\int_0^t\!\!\int_0^t\min(t',t'')\,dt'\,dt''
=2\int_0^t\!dt'\int_0^{t'}\!t''\,dt''
=\frac{t^3}{3},
\label{eq:mintt}
\end{equation}
which gives $\langle\Delta x_{BA}^2(t)\rangle=\tfrac{2D_p}{3m^2}\,t^3$, and substituting the fluctuation--dissipation relation  $D_p=\hbar^2/(\tau_D\Delta x^2)$ of Eq.~\eqref{FDT_relation} yields the second form in Eq.~\eqref{BA_wander}. The cubic power in time---rather than the linear law of a directly diffusing coordinate---is the signature of integrating a diffusing \emph{momentum} into position, and is the same law that governs photon-recoil heating of a free levitated particle [\cite{Jain2016}]. The result assumes a constant $D_p$ and white momentum noise uncorrelated with the localisation; relaxing these  changes only the $O(1)$ prefactor,  so that Eq.~\eqref{BA_wander}  should be read as holding up to a factor of order one. For a harmonically trapped coordinate, the same momentum diffusion instead  increases the oscillator energy linearly in time, giving $\langle\Delta x_{BA}^2(t)\rangle=D_p t/m^2\omega^2$; we do not consider this case in the present thesis.

      \chapter{Appendix for chapter 5}
\section{Local Basis Finder Algorithm}
\label{LBF}

We have provided a simple explanation of the LBF protocol, as presented in [\cite{Cable_2015}] and a scenario in which it fails. Let $b \subseteq \{1, \dots, n\}$ be the set of qubits on which a gate $G_t$ acts nontrivially, and let $X_k$ denote computational basis projectors of arbitrary rank acting on these qubits. Assume that $L_{t-1}$ is the local basis  at time step $t-1$ (initially the identity). Define the transformed operator:
\[
\tilde{X}_k = G_t L_{t-1} X_k L_{t-1}^\dagger G_t^\dagger.
\]

The Local Basis Finder (LBF) attempts to identify product of local rank-one projectors that diagonalizes each $\tilde{X}_k$ via the following steps:

\paragraph{Step 1: Solve the Commutator Condition}

For each $\tilde{X}_k$, and for each qubit $j \in b$, find all rank-one projectors $\rho^{(j)}$ satisfying:
\[
[\mathbb{I}^{(b/j)} \otimes \rho^{(j)}, \tilde{X}_k] = 0.
\]
These projectors form the set of candidate local basis elements on qubit $j$ compatible with $\tilde{X}_k$.

\paragraph{Step 2: Determine the $X_k$-Unique Local Basis}

Let $LB_k$ be the collection of local rank-one projectors (on each qubit in $b$) that are common to all solutions of the commutator condition for the given $\tilde{X}_k$.

That is,
\[
LB_k^{(j)} = \bigcap \left\{ \text{local basis solutions of } [\mathbb{I}^{(b/j)} \otimes \rho^{(j)}, \tilde{X}_k] = 0 \right\},
\]
for each $j \in b$. Retaining only the projectors common to all solutions means that an $\tilde{X}_k$ whose solution is not unique contributes no constraint, rather than a spurious one.

\paragraph{Step 3: Select the Set $\chi$}

Define the subset $\chi \subseteq \{X_k\}$ of projectors for which a complete local basis solution $LB_k$ exists on every qubit of $b$. Projectors for which no such solution exists---because $\tilde{X}_k$ is entangled---are discarded.

\paragraph{Step 4: Compute the Compatible Local Basis}

If such a set $\chi$ exists, collect, for each qubit $j \in b$, the projectors retained from all $X_k \in \chi$:
\[
\mathcal{C}_t^{(j)} = \bigcup_{X_k \in \chi} LB_k^{(j)} .
\]%
If, on every qubit, the collected projectors are mutually compatible (any two of them are equal or orthogonal) and make up a complete orthonormal basis of rank-one projectors, then the LBF succeeds and they define the new local basis $L_t$.

\paragraph{Step 5: Failure Condition}

The LBF fails when the retained constraints are mutually \emph{incompatible}: when some projector $\rho_u^{(j)} \in LB_k$ fails to commute with $\tilde{X}_{k'}$ for another $X_{k'} \in \chi$, so that two different projectors demand different local bases on the same qubit. In particular, this is the case whenever some $\mathcal{C}_t^{(j)}$ contains two projectors that are neither equal nor orthogonal. An $X_k$ whose solution is not unique at all, such as the identity on the support, has an empty $LB_k$ and contributes nothing; this is why Step~4 forms the union of the $LB_k$ and not their intersection.

Note that non-uniqueness of the solution for an individual $\tilde{X}_k$ is anticipated by Step~2 and is harmless; it is incompatibility \emph{across} different projectors that halts the algorithm.

\paragraph{Conclusion}

When the LBF succeeds, it yields a product of local rank-one projectors that define a local basis at time $t$ in which the state remains concordant. When it fails, the gate does not determine such a basis. As shown in Chapter~6, this  can happen only when the pre-gate state carries degeneracy on the gate support (Theorem~\ref{thm:beta_zero}), which is what makes a non-trivial block-diagonal factor $B_t$ admissible in the first place; when there is such degeneracy and the support contains at least two subsystems, some admissible gate makes the LBF fail (Theorem~\ref{thm:beta_pos}), although whether a randomly chosen admissible gate does so depends on the sizes of the sectors (Section~\ref{sec:nonmono}).

\section{Explicit Example of LBF Failure for a Two-Qubit Gate}
\label{LBF_failure}
In this appendix, we provide a concrete example of a two-qubit gate of the form $G = VPB$ for which the Local Basis Finder (LBF) algorithm fails. This failure arises due to basis ambiguity on one qubit: no single orthonormal basis diagonalizes the reduced states resulting from all transformed projectors.

\paragraph{Gate Construction.}
We define each component of the gate as follows:
\begin{itemize}
    \item $B = \text{block-diagonal unitary}$ acting nontrivially on the subspace $\text{span}\{|10\rangle, |11\rangle\}$:
    \[
    B = \begin{bmatrix}
    1 & 0 & 0 & 0 \\
    0 & 1 & 0 & 0 \\
    0 & 0 & \cos\theta & -\sin\theta \\
    0 & 0 & \sin\theta & \cos\theta
    \end{bmatrix}, \quad \theta = \frac{\pi}{4}
    \]
    \item $P$ is the classical permutation that swaps $|10\rangle \leftrightarrow |11\rangle$,
    \item $V = R_z(\pi/4) \otimes H$, where
    \[
    R_z(\phi) = \begin{bmatrix} e^{-i\phi/2} & 0 \\ 0 & e^{i\phi/2} \end{bmatrix}, \quad
    H = \frac{1}{\sqrt{2}} \begin{bmatrix} 1 & 1 \\ 1 & -1 \end{bmatrix}
    \]
\end{itemize}
The total gate is then $G = VPB$, with $L_{t-1} = I_4$.

\paragraph{Admissibility.}
Since $B$ acts within $\text{span}\{|10\rangle, |11\rangle\}$, the gate is concordance-preserving on any pre-gate state diagonal in the computational basis whose two branches $|10\rangle$ and $|11\rangle$ carry equal weight, i.e.\ $\rho_0 = \mathrm{diag}(p_{00}, p_{01}, q, q)$. This is exactly the condition under which such a $B$ is admissible in the decomposition $G_t = L_t P_t B_t L_{t-1}^\dagger$: the degenerate sector $\{10, 11\}$ is what permits a non-trivial $B$. In the notation of Chapter~6 this state has one sector of size two and $\beta = 1/6$; the example is the two-qubit instance discussed there.

\paragraph{Procedure.}
We compute the transformed projectors $\tilde{X}_k = G X_k G^\dagger$ for computational-basis projectors $X_k$ of ranks $1$ to $4$ (15 in total). For each transformed projector, we compute the reduced density matrix on qubit $B$, denoted $\rho_B^{(k)}$, and extract its eigenbasis. The LBF is said to fail if there is no common orthonormal basis in which all $\rho_B^{(k)}$ are diagonal. As shown below, the rank-one projectors alone already produce incompatible demands, so the higher-rank cases need not be examined.

\paragraph{Results for Rank-1 Projectors.}

\begin{itemize}
    \item $X_1 = |00\rangle\langle 00| \Rightarrow \rho_B^{(1)} = |+\rangle\langle +|$ \ (diagonal in $X$-basis),
    \item $X_2 = |01\rangle\langle 01| \Rightarrow \rho_B^{(2)} = |-\rangle\langle -|$ \ (diagonal in $X$-basis),
    \item $X_3 = |10\rangle\langle 10| \Rightarrow \rho_B^{(3)} = |0\rangle\langle 0|$ \ (diagonal in $Z$-basis),
    \item $X_4 = |11\rangle\langle 11| \Rightarrow \rho_B^{(4)} = |1\rangle\langle 1|$ \ (diagonal in $Z$-basis).
\end{itemize}

These projectors yield reduced density matrices that are diagonal in \emph{different and incompatible bases} (e.g., $X$ vs $Z$ basis), already demonstrating basis ambiguity.

\paragraph{Conclusion.}
There is no single orthonormal basis on qubit $B$ in which all $\rho_B^{(k)}$ are diagonal. The projectors drawn from outside the degenerate sector demand the $X$ basis, while those drawn from inside it demand the $Z$ basis, and the two cannot be reconciled. The LBF therefore halts, even though the gate is concordance-preserving on the states for which it is admissible.

\paragraph{Remark.}
If the block-diagonal unitary $B$ is removed (i.e., $B = I$), then all reduced states $\rho_B^{(k)}$ become diagonal in a common basis---the $X$-basis in this example---and the LBF algorithm successfully identifies the local basis. The degeneracy of the pre-gate state is what makes a non-trivial $B$ admissible; it is the presence of that $B$ in the gate presented to the algorithm that then defeats it.

\section{ The Local Basis Finder with an Unknown Initial Basis}
\label{LBF_unknown_basis}

The Local Basis Finder (LBF) algorithm developed by Cable and Browne provides a classical simulation method for quantum circuits acting on concordant states—states that are diagonal in a local product basis. A crucial assumption in this simulation framework is that the initial local basis $L_0$ is known. This knowledge is used to track how the local basis changes under each gate in the circuit.

In this appendix, we show that when the initial basis $L_0$ is \textit{not known}, the LBF cannot be initialized, and that, unless the few-qubit reduced states of $\rho_0$ determine it, no efficient method for recovering $L_0$ from $\rho_0$ alone is known (efficient, here and below, meaning polynomial in the number of qubits).

\subsection*{LBF Requires the Initial Basis}

At each time step $t$, for a gate $G_t$ acting on a set of qubits $b$, the LBF attempts to decompose the gate as
\[
G_t = L_t^{(b)} P_t B_t L_{t-1}^{(b)\dagger},
\]
where:
\begin{itemize}
  \item $L_{t-1}^{(b)}$ is the local basis before the gate (assumed known),
  \item $L_t^{(b)}$ is the updated basis after the gate,
  \item $P_t$ is a classical reversible permutation in the local basis,
  \item $B_t$ is a block-diagonal unitary that preserves concordance.
\end{itemize}

This decomposition is constructed by conjugating computational basis projectors $X_k$ with $G_t L_{t-1}$ and checking whether the resulting operators
\[
\tilde{X}_k = G_t L_{t-1} X_k L_{t-1}^\dagger G_t^\dagger
\]
can be written as products of local, rank-one projectors. The consistency of the resulting bases then defines $L_t$. This entire procedure critically depends on the knowledge of $L_{t-1}$, and therefore on the initial basis $L_0$. 

\subsection*{Unknown Initial Basis: the Recovery Problem}

Suppose that the simulation begins with a known concordant density matrix $\rho_0$, but the basis $L_0$ in which it is diagonal is not given. Then, the first task is to recover $L_0$ from $\rho_0$, i.e., to find a local product basis $\{|\ell_j\rangle\}$ such that:
\[
\rho_0 = \sum_j p_j \, |\ell_j\rangle \langle \ell_j|, \quad \text{with each } |\ell_j\rangle = \bigotimes_{i} |\ell_j^{(i)}\rangle.
\]

When $\rho_0$ is given explicitly as a matrix, this recovery is not hard. Fix a subsystem $i$ and expand $\rho_0=\sum_{\mu,\nu}|\mu\rangle\langle\nu|\otimes O^{(i)}_{\mu\nu}$ in any basis $\{|\mu\rangle\}$ of the remaining subsystems. For a concordant state every $O^{(i)}_{\mu\nu}$ is diagonal in the local basis of subsystem $i$, so these operators are normal and commute with one another, and any basis of $i$ that diagonalises all of them simultaneously may be used; doing this for each subsystem gives a product basis in which $\rho_0$ is diagonal, at a cost polynomial in the dimension of the Hilbert space. Huang's NP-completeness result [\cite{Huang_2014}] concerns the \emph{computation} of quantum discord, which is an optimisation over measurements, and does not bear on a state that is promised to be concordant. The cost is nevertheless exponential in the number of qubits, since for an $n$-qubit register the explicit matrix already has $4^n$ entries. The question of efficiency therefore arises only when $\rho_0$ is specified by a $\mathrm{poly}(n)$-size description, and the hardness relevant there is that of the circuit-history check of Section~\ref{sec:degeneracy_check}.

 Without the explicit matrix, the recovery is still easy for many concordant states. The reduced state of $\rho_0$ on a single qubit $i$ is diagonal in the basis $\{|\ell^{(i)}\rangle\}$ of that qubit, and whenever this reduced state is not maximally mixed its eigenvectors determine that basis; more generally, the reduced state on a small set of qubits is diagonal in the product basis on that set. The local basis of a generic concordant state can therefore be read off from its few-qubit reduced states (Chapter~6, Section~\ref{sec:ce_hlb_full}). The recovery problem remains open only when these reduced states do not determine the local bases, for example when the low-order reduced states are maximally mixed, or when the state is specified only through a circuit description. The remainder of this appendix concerns these cases.

In these cases the difficulty is one of access rather than of search: the explicit matrix, on which the procedure above operates, is not available at a cost polynomial in $n$; the few-qubit reduced states, which are available, carry no information about the local bases when they are maximally mixed; and extracting the degeneracy structure from a circuit description is the check of Section~\ref{sec:degeneracy_check}.

Hence, in these cases, the moment the initial basis $L_0$ is unknown, the LBF cannot be initialized.

\subsection*{Quantum-Theoretic Perspective}

This difficulty has a fundamental quantum origin. In quantum mechanics, diagonalization of a density matrix does not determine a unique local product basis unless the eigenbasis is itself a product basis. The mere knowledge that a state is diagonal in \textit{some} product basis does not reveal which one. This is in contrast to classical probability distributions, where the basis (i.e., the sample space) is part of the structure.

This structural non-uniqueness is a manifestation of a specific feature of quantum theory: within a degenerate eigenspace, any orthonormal basis diagonalizes the state equally well, and the theory places no restriction on which one is chosen. Thus, the identity of the product basis underlying a concordant state is hidden unless it is externally specified---which, as argued in Chapter~5, is precisely what a Darwinian environmental record supplies.

\subsection*{Consequences for Simulation}

The implications of an unknown initial basis are severe. Even with a promise that the state is concordant and the circuit preserves concordance at every step:
\begin{itemize}
  \item The LBF cannot simulate the first gate without $L_0$.
  \item  When the few-qubit reduced states of $\rho_0$ do not determine it, no method of reconstructing $L_0$ from $\rho_0$ at a cost polynomial in the number of qubits is known.
  \item Therefore this route to classical simulation is blocked at the outset.
\end{itemize}

\subsection{Summary}

The LBF algorithm provides an efficient classical simulation method for concordant computation, provided that the initial local basis is known. If this basis is not known and cannot be read off from the few-qubit reduced states, the simulation problem becomes an inverse problem---identifying the product structure of a concordant state---for which no method efficient in the number of qubits is known, highlighting a connection between classical intractability and the structural freedom of basis representations in quantum theory.

\begin{center}
 \begin{tabular}{|p{0.42\textwidth}|p{0.45\textwidth}|}
\hline
\textbf{Scenario} & \textbf{Complexity of Simulation} \\
\hline
Known initial basis $L_0$ & Efficient (polynomial time for fixed gate size) \\
Unknown  $L_0$, not fixed by marginals & \leavevmode No method efficient in $n$ known; polynomial in the dimension $2^n$ when $\rho_0$ is given explicitly \\
\hline
\end{tabular}
\end{center}
      \chapter{Other works}

In addition to the primary research presented in this thesis, the author has contributed to collaborative works on quantum chaos and information scrambling, which are not part of the main results of this thesis. The first quantifies operator spreading and chaos within Krylov subspaces using quantum state reconstruction [\cite{PhysRevB.108.224306}], and is reproduced in full in Appendix~\ref{app:krylov}. The second is a review article on information acquisition, scrambling, and sensitivity to errors in quantum chaos [\cite{sreeram2025information}], and is reproduced in full in Appendix~\ref{app:quantum_chaos}.
      \chapter{Quantifying operator spreading and chaos in Krylov subspaces with quantum state reconstruction}
\label{app:krylov}

\newcommand{\supket}[1]{\left|#1\right)}
\newcommand{\supbra}[1]{\left(#1\right|}
\newcommand{\supbraket}[2]{\left(#1| #2\right)}

This appendix is the article [\cite{PhysRevB.108.224306}], written jointly by Abinash Sahu, Naga Dileep Varikuti, Bishal Kumar Das and Vaibhav Madhok, and published in \textit{Physical Review B}. Its notation is self-contained and independent of that of the main chapters.

\section*{Abstract}
We study operator spreading in many-body quantum systems by its potential to generate an informationally complete measurement record in quantum tomography. We adopt continuous weak measurement tomography for this purpose. We generate the measurement record as a series of expectation values of an observable evolving under the desired dynamics, which can show a transition from integrability to complete chaos. We find that the amount of operator spreading, as quantified by the fidelity in quantum tomography, increases with the degree of chaos in the system. We also observe a remarkable increase in information gain when the dynamics transitions from integrable to nonintegrable. We find our approach in quantifying operator spreading is a more consistent indicator of quantum chaos than Krylov complexity as the latter may correlate/anti-correlate or show no explicit behavior with the level of chaos in the dynamics. We support our argument through various metrics of information gain for two models: the Ising spin chain with a tilted magnetic field and the Heisenberg XXZ spin chain with an integrability-breaking field. Our study gives an operational interpretation for operator spreading in quantum chaos.

\section{Introduction}

Operator spreading characterizes a process in which the Heisenberg evolution of a local operator under the dynamics of a many-body Hamiltonian extends over the entire system [\cite{ope1}]. The operator spreading also serves as a probe for scrambling of quantum information that is inaccessible to local measurements. {Once the information is scrambled, the information is now delocalized over the entire operator space in complex observables.} Thus, operator spreading is also connected to the understanding of the questions of chaos, nonintegrability, and thermalization in many-body quantum systems [\cite{deutsch1991quantum, srednicki1994chaos, tasaki1998quantum, Rigol2008, rigol2010quantum, torres2013effects}]. Intense research has been directed towards the study of operator spreading in various fields such as black hole physics [\cite{hayden2007black, sekino2008fast, pawan, shenker2, mcginley2022quantifying}], holography [\cite{bhattacharyya2022quantum}], integrable systems [\cite{xu2020does, rozenbaum2020early, pilatowsky2020positive}], random unitary circuits [\cite{nahum2018dynamics, ope2, ope4, ope5}], quantum field theories [\cite{roberts2015diagnosing, stanford2016many, chowdhury2017onset, patel2017quantum}], and chaotic spin-chains [\cite{luitz2017information, heyl2018detecting, lin2018out, geller2022quantum}].

Quantum chaos is the study of signatures of classical chaos in quantum systems whose classical counterpart is chaotic. For many quantum systems, operator spreading is a reliable indicator of chaos in the dynamics [\cite{moudgalya2019operator, omanakuttan2023scrambling}]. One can quantify the spreading of the operator through out-of-time-ordered correlators (OTOCs) [\cite{chaos1, unscrambling, seshadri2018tripartite, prakash2020scrambling, xu2020accessing, PG_2021, varikuti2022out}], operator entanglement [\cite{nie2019signature, wang2019barrier, alba2019operator, styliaris2021information}], memory matrix formalism [\cite{mcculloch2022operator}] or Krylov complexity [\cite{parker2019universal, yates2021strong, rabinovici2021operator, noh2021operator, dymarsky2021krylov, caputa2022geometry, rabinovici2022krylov, avdoshkin2022krylov, rabinovici2022k, bhattacharya2022operator, bhattacharya2023krylov, suchsland2023krylov}]. OTOCs, which measure the incompatibility between a stationary operator and another operator evolving with time in the Heisenberg picture, have been studied extensively to witness operator growth. However, measuring OTOCs in the lab is challenging even with state-of-the-art experimental techniques, which require backward evolution in time, that is, the ability to completely reverse the Hamiltonian [\cite{nmr, green2022experimental, garttner, meas2, swingle, meas3, meas1, bohrdt2017scrambling, tsuji2017exact, nie2020experimental, dressel2018strengthening, joshi2020quantum, asban2021interferometric}]. {Recently, certain protocols have been discussed where one can avoid the problem of backward time evolution [\cite{vermersch2019probing, blocher2022measuring, sundar2022proposal}].}
{Furthermore, the Krylov complexity, another quantifier of operator spreading, is computed when the operator at a given time is expressed in an orthonormal sequence of operators generated from the Lanczos algorithm. The Liouvillian superoperator of a time-independent Hamiltonian is repeatedly applied on the initial operator to construct the Krylov basis. In Appendix~\ref{kr:krylovsubspace}, we have detailed the procedure for obtaining Krylov subspace in the Lanczos algorithm and quantifying Krylov complexity. Nevertheless, the saturation value of the Krylov complexity depends on the choice of initial observable. Also, the initial growth of Krylov complexity has been observed to be exponential for certain non-chaotic dynamics [\cite{dymarsky2021krylov, avdoshkin2022krylov}]. Thus, the Krylov complexity does not serve as an unambiguous indicator of chaos.}

 \begin{figure}[htbp]
  	\centering
    \includegraphics[width=\linewidth]{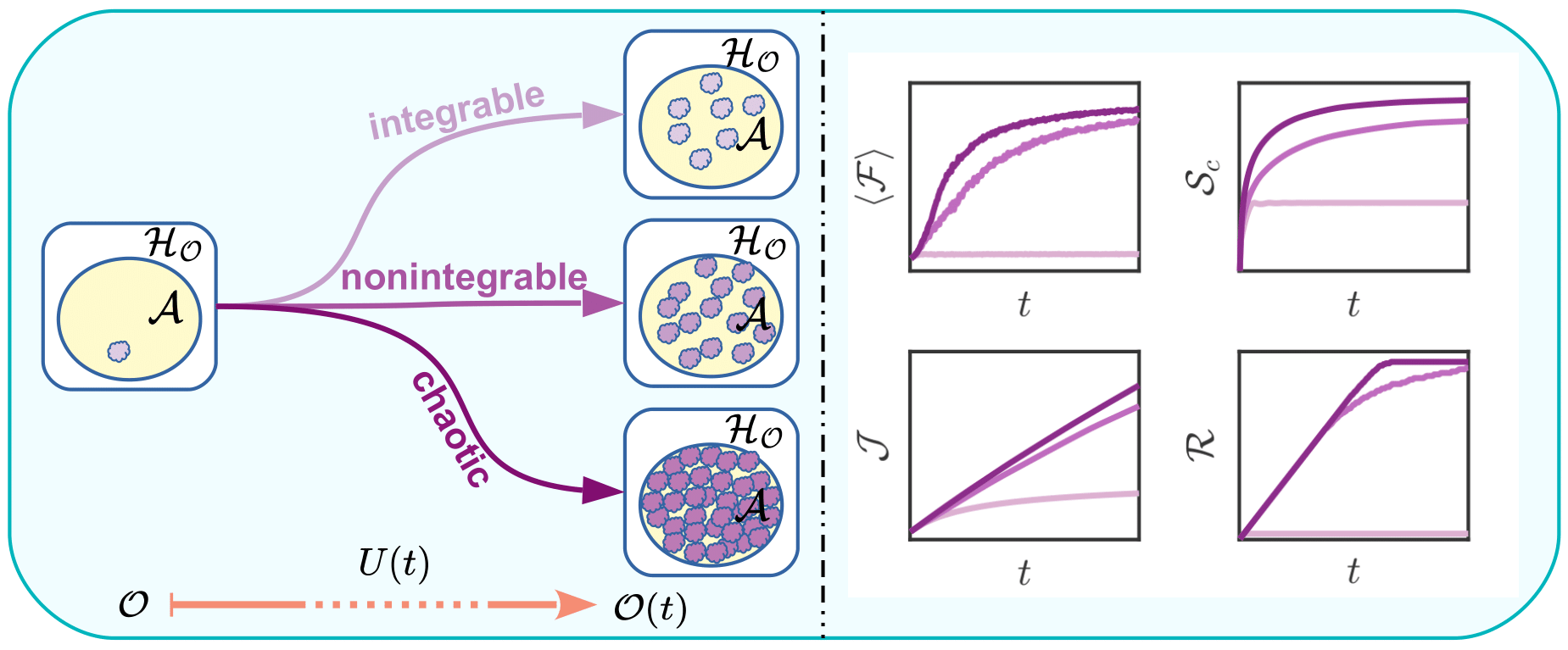}

  	\caption {An illustration of operator spreading in the Hilbert space of operators $\mathcal{H}_{\mathcal{O}}$. {The initial operator $\mathcal{O}$ evolves under the system dynamics and generates a set of operators that spans the subspace $\mathcal{A}$.} The dimension of the subspace is more as the dynamics becomes nonintegrable and finally chaotic. However, fully chaotic dynamics helps to span the largest subspace possible with $\mathrm{dim}(\mathcal{A})=d^2-d+1$. In this article, we quantify the operator spreading through the rate of information gain in quantum tomography with certain information-theoretic quantifiers like average reconstruction fidelity $\langle\mathcal{F}\rangle$, Shannon entropy $\mathcal{S}_c$, Fisher information $\mathcal{J}$, and rank of covariance matrix $\mathcal{R}$. }
  	\label{kr:fig:graphical}
  \end{figure}

In this work, we take an alternate route and quantify operator spreading through the performance of a concrete quantum information processing task quantum tomography.
How does the system dynamics drive operator complexity, which affects the information gain in quantum tomography?
We answer the above question by quantifying operator spreading in integrable, nonintegrable, and chaotic many-body systems via their ability to generate an optimal measurement record for quantum tomography. Intuitively, an evolution of a fiducial operator with a single random unitary will lead to maximal operator spreading over the entire operator space [\cite{merkel2010random, PhysRevA.104.032404}].
{Krylov subspace for operators is generated by repeated application of a map to an initial operator. Thus, such a random unitary evolution will also saturate the maximum possible dimension of the Krylov subspace. In our study, the operators of Krylov subspace obtained from an initial operator upon time evolution have a simple interpretation. These are elements in the operator Hilbert space that will be measured in tomography.} How many of these directions and with what signal-to-noise ratio they are measured as the dynamics becomes nonintegrable and increasingly chaotic will give an operational and physically motivated way to quantify operator spreading as illustrated in Fig. \ref{kr:fig:graphical}.

The Lyapunov exponents quantify the rapid divergence rate of neighboring trajectories in a classically chaotic system. The quantum counterpart of these diverging trajectories is the growth of incompatibility of operators as quantified by the OTOCs which give the ``quantum Lyapunov exponents" of the dynamics. Therefore, we unify the connections between information gain, scrambling, and chaos through an actual physical process.

 A connection between tomography which is about information gain of an unknown state and chaos, which represents unpredictability, seems to be at odds with each other.
However, a deeper analysis reveals fundamental connections.
Classically chaotic systems show exponential sensitivity to perturbations of the initial conditions, as measured by the Kolmogorov-Sinai (KS) entropy [\cite{pesin1977characteristic}] which is equal to the sum of positive Lyapunov exponents of the system. On the flip side, KS entropy also measures the rate at which successive measurements on a classically chaotic system provide information about the initial condition. The missing information in deterministic chaos is the initial condition. A time history of a trajectory at discrete times is an archive of information about the initial conditions given perfect knowledge about the dynamics. Moreover, if the dynamics is chaotic the rate at which we learn information increases is given by the KS entropy. This is precisely analogous to quantum tomography where the missing information is the unknown initial state of the quantum system.

In this work, we consider the dynamics of the 1D Ising model with a tilted magnetic field [\cite{prosen2007chaos, pineda2007universal, chaos2, karthik2007entanglement, prosen2007efficiency}], and the 1D anisotropic Heisenberg XXZ model with an integrability-breaking field [\cite{santos2004integrability, santos2004entanglement, barivsic2009incoherent, rigol2010quantum, santos2011domain, santos2012chaos, gubin2012quantum, brenes2018high, brenes2020low, pandey2020adiabatic}] to study the growth of operator spreading and its connection to chaos in quantum tomography. They manifest a range of behavior from integrable to fully chaotic. The Hamiltonian of the Ising model with either a time-independent tilted field or a time-dependent delta-kicked tilted field shows integrable to chaos transition, and we explore both models for our tomography process.

This work is organized as follows. Sec. \ref{kr:Background} briefly reviews the continuous measurement tomography protocol. We then describe both the models we have considered in this work: the Ising model with a tilted magnetic field and the Heisenberg XXZ model with an integrability-breaking field. In Sec. \ref{kr:results}, the heart of the manuscript, we quantify the operator spreading using various information-theoretic quantifiers by connecting it to the rate of information gain in tomography for both models. We also show that our quantifiers for operator spreading are independent of the choice of the initial operator and act as an unambiguous way of measuring chaos, unlike Krylov complexity. We conclude in Sec. \ref{kr:conclusion} with a summary and some final remarks.

\section{Background}
\label{kr:Background}

\subsection{Continuous weak measurement tomography}
Quantum state tomography uses the statistics of measurement records on an ensemble of identical systems to best estimate an unknown quantum state $\rho_0$ [\cite{paris2004quantum, d2003quantum}]. {Strong projective measurements
 of an informationally complete set of observables have traditionally been used to extract information for state reconstruction. It is a time-consuming and tedious procedure when applied to systems of large dimensions. Also, one needs to reprepare the ensemble and reconfigure the measurement apparatus after each measurement in certain experimental settings [\cite{PhysRevLett.97.180403}]. On the other hand, weak measurements help in reducing the amount of resources required for the reconstruction process as they cause
minimal disturbance to the state.  In this article, we are interested in continuous weak measurement tomography~[\cite{PhysRevLett.95.030402, PhysRevLett.97.180403, riofrio2011quantum, smith2013quantum, merkel2010random, madhok2014information, madhok2016characterizing, PhysRevA.104.032404, PhysRevE.106.024209, sahu2022quantum}]. Over a period of time, one can generate an informationally complete set of measurement records by continuously probing an ensemble of identically prepared, collectively and coherently evolved systems.}

A time series of operators is generated by evolving a physical observable under the dynamics of a many-body system in the Heisenberg picture. We exploit this choice of dynamics for time-evolution and explore operator spreading across the entire system or in the Hilbert space of operators. {An ensemble of $N_{s}$ identical systems undergo separable time evolution by a unitary $U(t)$ where all the systems of the ensemble evolve independently under the chosen dynamics. In our work, we consider an ensemble of systems consisting of $N_s$ number of identical tilted field Ising spin chains or Heisenberg XXZ models.
The collective observable $\sum_{j}^{N_s}\mathcal{O}^{(j)}$ is a sum of single system operators, which is being evolved under the collective dynamics and probed. We use $\mathcal{O}$, a single system operator, for all our calculations since all the systems evolve independently under the chosen dynamics. We generate the measurement record from weak continuous measurement of an observable $\mathcal{O}$ through a probe coupled to the ensemble of identical systems.} For sufficiently weak coupling, the randomness of the measurement outcomes is dominated by the quantum noise (shot noise) in the probe rather than the quantum fluctuations of measurement outcomes intrinsic to the state (known as projection noise). In such a case, the backaction on the quantum state is negligible throughout the measurement, and the state of the ensemble remains approximately separable. We can write the measurement record as
\begin{equation}
 M(t)=X(t)/{N_{s}}=Tr[\mathcal{O}(t)\rho_0]+W(t),
 \label{kr:tom_noise}
\end{equation}
where $W(t)$ is a Gaussian white noise with spread $\sigma/N_{s}$, and $\mathcal{O}(t)=U^{\dag}(t)\mathcal{O}U(t)$ is the time evolved operator in Heisenberg picture.

A generalized Bloch vector $\mathbf{r}$ describes any arbitrary density matrix of Hilbert-space dimension $\mathrm{dim}(\mathcal{H})=d$, when expressed in an orthonormal basis of $d^2-1$ traceless Hermitian operators $\{E_\alpha\}$ as $\rho_0=I/d+\Sigma^{d^2-1}_{\alpha=1}\ r_\alpha E_\alpha$.  We consider the measurement record at discrete times as $M_n=M(t_n)=Tr(\mathcal{O}_n\rho_0)+W_n$, that allows one to express the measurement history as
  \begin{equation}
  \mathbf{M}=\tilde{\mathcal{O}}\mathbf{r}+\mathbf{W},
  \label{kr:ms}
  \end{equation}
  where $\tilde{\mathcal{O}}_{n\alpha}=\mathrm{Tr}(\mathcal{O}_{n}E_\alpha)$. {In the negligible backaction limit, the probability distribution associated with measurement history $\mathbf{M}$ for a given state vector $\mathbf{r}$ is Gaussian with spread $\sigma$ [\cite{PhysRevLett.95.030402, PhysRevLett.97.180403}]
\begin{equation}
\begin{split}
p(\mathbf{M}|\mathbf{r}) & \varpropto \mathrm{exp}\ \Big\{-\frac {N_{s}^2}{2\sigma^2}\sum_{i}[M_i-\sum_{\alpha}\tilde{\mathcal{O}}_{i\alpha}r_\alpha]^2\Big\}
\\
& \varpropto \mathrm{exp}\ \Big\{-{\frac {N_{s}^2}{2\sigma^2}\sum_{\alpha,\beta}(\mathbf{r}-\mathbf{r}_{\mathrm{ML}})_\alpha\ C^{-1}_{\alpha\beta}\ (\mathbf{r}-\mathbf{r}_{\mathrm{ML}})_\beta\Big\}},
\label{kr:likelihood}
\end{split}
\end{equation}
where $\mathbf{C}^{-1}=(\tilde{\mathcal{O}}^T\tilde{\mathcal{O}})$ is the inverse of the covariance matrix and the inverse is Moore-Penrose pseudo inverse~[\cite{ben2003generalized}] in general. The peak of the distribution is the maximum likelihood estimate $\mathbf{r}_{\mathrm{ML}}$ of the unknown Bloch vector parameters $\{r_{\alpha}\}$ which is equal to the least-square fit as given by
  \begin{equation}
  \mathbf{r}_{\mathrm{ML}}=\mathbf{C}\tilde{\mathcal{O}}^{T}\mathbf{M}.
  \label{kr:rml1}
  \end{equation}}

 In the presence of measurement noise, or when the measurement record is incomplete, the estimated Bloch vector $\mathbf{r}_{\mathrm{ML}}$ may represent an unphysical density matrix $\rho_{ML}$ with negative eigenvalues. Therefore, we impose the positivity constraint on the reconstructed density matrix and obtain the physical state closest to the maximum likelihood estimate, which is the most consistent with our measured data. We employ a convex optimization procedure~[\cite{vandenberghe1996semidefinite}], a semidefinite program to obtain the final estimate of the Bloch vector $\bar{\mathbf{r}}$ by minimizing the argument
  \begin{equation}
  \|\mathbf{r}_{\mathrm{ML}}-\bar{\mathbf{r}}\|^2=(\mathbf{r}_{\mathrm{ML}}-\bar{\mathbf{r}})^T\mathbf{C}^{-1}(\mathbf{r}_{\mathrm{ML}}-\bar{\mathbf{r}})
  \end{equation}
  subject to the constraint \[I/d+\Sigma^{d^2-1}_{\alpha=1}\ \bar{r}_\alpha E_\alpha\geq0.\]
  The performance of the quantum state tomography protocol is quantified by the fidelity of the reconstructed state $\bar{\rho}$ relative to the actual state $\ket{\psi_0},$ $\mathcal{F}=\bra{\psi_0}\bar{\rho}\ket{\psi_0}$ as a function of time. The reconstruction fidelity $\mathcal{F}$ depends on the informational completeness of the measurement record [\cite{merkel2010random, madhok2014information, PhysRevA.104.032404}], the choice of observables and quantum states [\cite{PhysRevE.106.024209}] as well as the presence of noise in the measurement outcomes [\cite{sahu2022quantum}].

\subsection{Models}
\label{kr:model}
\begin{figure}[htbp]
\centering
\includegraphics[width=0.8\linewidth]{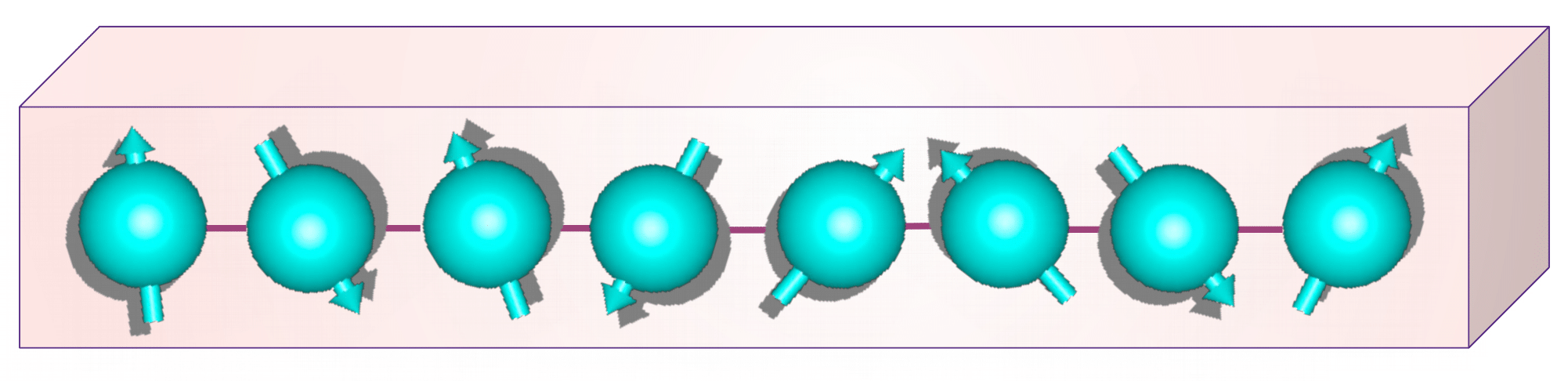}
\caption{Many-body system of spins with nearest-neighbor interaction. One can drive the system from integrable to fully chaotic by tailoring the strength of integrability-breaking fields applied at suitable sites in certain directions.}
\end{figure}
\subsubsection{Ising spin chain with a tilted magnetic field}
The Hamiltonian of the tilted field Kicked Ising model consists of the nearest neighbor Ising interaction term, and the system is periodically kicked with a spatially homogenous but arbitrarily oriented magnetic field [\cite{prosen2007chaos, pineda2007universal, chaos2}]. The Hamiltonian for tilted field kicked Ising model for $L$ spins  is given by
\begin{equation}
 H_{TKI}=\sum_{j=1}^L\big\{J\sigma_{j}^{z}\sigma_{j+1}^{z}+
\big(h_z\sigma_{j}^{z}+h_x\sigma_{j}^{x}\big)\sum_{n}\delta(t-n)\big\},
\end{equation}
where $\sigma_j^{\alpha}$ are the Pauli spin matrices with $\alpha=x, y, z$. This Hamiltonian has three parameters: the Ising coupling $J$, the transverse magnetic field strength $h_x$, and the longitudinal magnetic field strength $h_z$. The Floquet map for the tilted field kicked Ising model for a time period of $\tau=1$ is
\begin{equation}
 U_{TKI}=e^{-iJ\sum_{j}\sigma_{j}^{z}\sigma_{j+1}^{z}}\ e^{-i\sum_{j}
(h_z\sigma_{j}^{z}+h_x\sigma_{j}^{x})}.
\label{kr:tkising}
\end{equation}

We consider the free boundary condition for the model. {The model is integrable when either $h_x$ or $h_z$ is zero.} The Hamiltonian $H_{TKI}$ is integrable for $h_z=0$ because of the Jordan-Wigner transformation. There is another non-trivial completely integrable regime found in the tilted field kicked Ising model when the magnitude of the magnetic field is an integer multiple of $\pi/2$, i.e. $h=\sqrt{h_x^2+h_z^2}=n\pi/2, n\in\mathbb{Z}$ [\cite{prosen2007chaos}]. Nevertheless, the model is nonintegrable in a general case of a tilted magnetic field when both the components $h_x$ and $h_z$ are non-vanishing, and $2h/\pi$ is non-integer. We fix the Ising coupling strength $J=1$, the transverse magnetic field strength $h_x=1.4$, and vary the longitudinal magnetic field strength $h_z$ to tune the nonintegrability of the dynamics. As we increase the value of $h_z$, the system becomes nonintegrable. Thus, for $h_z=0.4$, the system is weakly nonintegrable, and it will become strongly nonintegrable for $h_z=1.4$, i.e., when the strengths of longitudinal and transverse fields become comparable.

Interestingly, time dependence is not necessary for making the dynamics nonintegrable. {The tilted field Ising model is nonintegrable for non-zero values of $h_z$ even though there are no delta kicks [\cite{prosen2007efficiency}]. Here, the system is strongly nonintegrable for a small value of $h_z$ even when $h_z$ and $h_x$ are not of comparable strength [\cite{karthik2007entanglement}]. Thus, we choose $h_z=0.1$ for the system to be weakly nonintegrable, and for a higher value of $h_z$, it will obey the random matrix theory predictions.} The Hamiltonian for the tilted field Ising model without delta kicks can be expressed as
\begin{equation}
 H_{TI}=\sum_{j=1}^L\big\{J\sigma_{j}^{z}\sigma_{j+1}^{z}+
h_z\sigma_{j}^{z}+h_x\sigma_{j}^{x}\big\}.
\end{equation}
$H_{TI}$ is a time-independent Hamiltonian, so the time evolution unitary operator for this model for time $t$ is given by
\begin{equation}
 U_{TI}(t)=e^{-it\sum_j\{J\sigma_{j}^{z}\sigma_{j+1}^{z}+
h_z\sigma_{j}^{z}+h_x\sigma_{j}^{x}\}}.
\label{kr:tising}
\end{equation}
{For our current work, we explore time-dependent and time-independent models to relate the information gain in tomography to the operator spreading and compare them with random matrix theory.}

\subsubsection{Heisenberg XXZ spin chain with an integrability-breaking field}

The 1D anisotropic Heisenberg XXZ spin chain is an integrable model with nearest-neighbor interaction, which can be proved by Bethe ansatz [\cite{shastry1990twisted, cazalilla2011one}]. The Hamiltonian for the Heisenberg XXZ spin chain is
\begin{equation}
    H_{XXZ}=\sum_{j=1}^L \frac{J_{xy}}{4} \big\{ \sigma_{j}^{x}\sigma_{j+1}^{x} + \sigma_{j}^{y}\sigma_{j+1}^{y} \big\} + \frac{J_{zz}}{4} \sigma_{j}^{z}\sigma_{j+1}^{z},
\end{equation}
where $s_j^{\alpha}=1/2 \sigma_j^{\alpha}$.
There are various ways in which we can make the XXZ model nonintegrable. One can introduce a single magnetic impurity at one of the sites [\cite{santos2004integrability, santos2011domain, barivsic2009incoherent, brenes2020low, pandey2020adiabatic, rabinovici2022k}], a global staggered transverse field [\cite{brenes2018high}] or next-to-nearest-neighbour interaction [\cite{santos2012chaos, gubin2012quantum, rabinovici2022k}] to make the dynamics nonintegrable. In this work, we consider the single magnetic impurity at one of the sites and explore the operator spreading with an increase in the integrability-breaking field strength. The Hamiltonian for this nonintegrable Heisenberg model is
\begin{equation}
    H_{HNI}=H_{XXZ}+\frac{g}{2} H_{si},
\end{equation}
where the integrability-breaking field with strength $g$ is $H_{si}=\sigma_l^z$, for site $j=l$. For our analysis, we consider $J_{xy}=1$, $J_{zz}=1.1$, and vary the strength of the integrability-breaking field $g$ as the chaoticity parameter. While changing the value of $g$ from 0 to 1, the fully integrable XXZ model becomes chaotic, which is clear from the level statistics and other properties [\cite{santos2004integrability, rabinovici2022k}]. The time evolution unitary for time $t$ for this nonintegrable time-independent Hamiltonian is
\begin{equation}
    U_{HNI}=e^{-it(H_{XXZ}+{g/2}H_{si})}.
\end{equation}

{The XXZ model with periodic boundary condition respects many symmetries, including translation symmetry in the space because of conservation of linear momentum [\cite{joel2013introduction}], and we can find many degenerate states [\cite{santos2004integrability}].} Thus, we choose the free boundary condition for the XXZ model. {For a spin chain with a very large number of spins, the boundary conditions have no effects, but for numerical calculations, we have to take a finite number of spins. However, even in the deep quantum regime,  we can still witness integrability to chaos transition.} The Hamiltonian has a reflection symmetry about the center of the chain if a single impurity is placed at the center of the chain. {The Hamiltonian $H_{HNI}$ commutes with the total spin along $z$ direction $S_z=\frac{1}{2}\sum_{j=1}^L\sigma_j^{z}$ which makes the system invariant under rotation around the $z-$ axis [\cite{joel2013introduction}].}

\section{Information gain as a paradigm: operator complexity, nonintegrability, and chaos}
\label{kr:results}
In this section, we come to the central question we ask. What are the consequences of operator spreading in quantum information theory? We use continuous weak measurement tomography as a paradigm to study the operator spreading. The measurement record is acquired as expectation values of operators generated by the Heisenberg evolution of a chosen dynamics. We exploit the freedom of choosing the dynamics to explore and explain the effect of chaos in the operator spreading. For our analysis, we consider both time-dependent delta kicked and time-independent 1D tilted field Ising model dynamics and the dynamics of 1D anisotropic Heisenberg XXZ spin chain with an integrability-breaking field to investigate the operator complexity through various information-theoretic metrics. We also relate our information-theoretic way of quantifying operator complexity to the Krylov complexity.

{Krylov subspace is generated by repeated application of a map $\mathcal{M}_K$ on an initial operator $\mathcal{O}$ as $\mathcal{A}=\mathrm{span}\{\mathcal{O},\ \mathcal{M}_K(\mathcal{O}),\ \mathcal{M}^2_K(\mathcal{O}),\ \mathcal{M}^3_K(\mathcal{O}), ...\}$. Here, we are interested in studying the Krylov subspace of linear operators for the Hilbert space $\mathcal{H}$. We have outlined the Lanczos algorithm for constructing Krylov subspace in the Appendix \ref{kr:krylovsubspace}. The dimension of the operator Hilbert space is $\mathrm{dim}(\mathcal{H}_{\mathcal{O}})=d^2-1$.} {However, the maximum dimension of Krylov subspace is $d^2-d+1$, which leaves out a subspace of dimension at least $d-2$ from $\mathcal{H}_{\mathcal{O}}$  [see Appendix \ref{kr:krylov_dim} for proof as given in Ref. [\cite{merkel2010random}] also Ref. [\cite{rabinovici2021operator, rabinovici2022krylov}] for an alternate proof]. In this work, we use a unitary map for certain dynamical systems to generate the Krylov subspace that helps to quantify operator spreading due to the desired dynamics.} We apply a single parameter unitary map $U$ repeatedly to get the time evolved operator after $n$ time steps
\begin{equation}
 \mathcal{O}_n=U^{\dagger n}\mathcal{O}U^n.
 \label{kr:unievol}
\end{equation}
In the superoperator picture, one can write the operator $\mathcal{O}_n$ as
\begin{equation}
 \supket{\mathcal{O}_n}=\mathcal{U}^n_K\supket{\mathcal{O}},
 \label{kr:supOP}
\end{equation}
where $\mathcal{U}_K=U^{\dagger}\otimes U^T$. Thus, we get the Krylov subspace, which is $\mathrm{span}\{\supket{\mathcal{O}_n}\}$, and quantify the operator spreading through various metrics.

We choose $L$ qubit random states with Hilbert space dimension $d=2^L$ for state reconstruction. We evolve an initial local operator $\mathcal{O}$ and get the archive of operators that help in state reconstruction. In the beginning, the observable $\mathcal{O}$ can be a local observable with access to the spin at site $j$; hence, it does not gain any information about other sites. However, we need an informationally complete set of global observables to reconstruct any arbitrary random pure states. We notice that the reconstruction fidelity increases with time, which implies the growth or spread of the initial local operator across the spin chain as a complex operator. Thus, the average reconstruction fidelity serves as a quantifier for the operator complexity. The average is taken over an ensemble of $80$ random pure states sampled from the Haar measure on SU$(d)$, where the Hilbert space dimension $d=2^L$.

To further quantify the operator complexity, we study certain information-theoretic metrics. The covariance matrix of the joint probability distribution Eq. (\ref{kr:likelihood}) determines the information gain in the continuous measurement tomography protocol. We have the inverse of the covariance matrix as $\mathbf{C}^{-1}=\tilde{\mathcal{O}}^T\tilde{\mathcal{O}}$. Thus, in the superoperator picture, we can write
\begin{equation}
 \mathbf{C}^{-1}=\sum_{n=1}^N{\supket{\mathcal{O}_n}\supbra{\mathcal{O}_n}},
\end{equation}
where $\supket{\mathcal{O}_n}$ are produced by repeated application of the Floquet map as given in Eq. (\ref{kr:supOP}) or by applying the time evolution unitary of a time-independent Hamiltonian for time $t=n$. Each eigenvector of $\mathbf{C}^{-1}$ represents an orthogonal direction in the operator space we have measured until the final time $t=N$. The eigenvalues of $\mathbf{C}^{-1}$ give us the signal-to-noise ratio in that orthogonal direction. {Given a finite time, the operator dynamics needs to be unbiased to get equal information in all the directions of the operator space, which requires the eigenvalues of $\mathbf{C}^{-1}$ to be equal. Thus, the information gain in tomography for random states is maximum when all the eigenvalues are equal in magnitude [\cite{madhok2014information}] [refer to Appendix \ref{kr:MI_Shannon} for details].} One can normalize the eigenvalues to get a probability distribution from the eigenvalue spectrum. Shannon entropy quantifies the bias of this distribution as
\begin{equation}
 \mathcal{S}_c=-\sum_i{\lambda_i}\ln\lambda_i,
 \label{kr:shn_ent}
\end{equation}
\begin{figure}[htbp]
\centering
 \includegraphics[width=\linewidth]{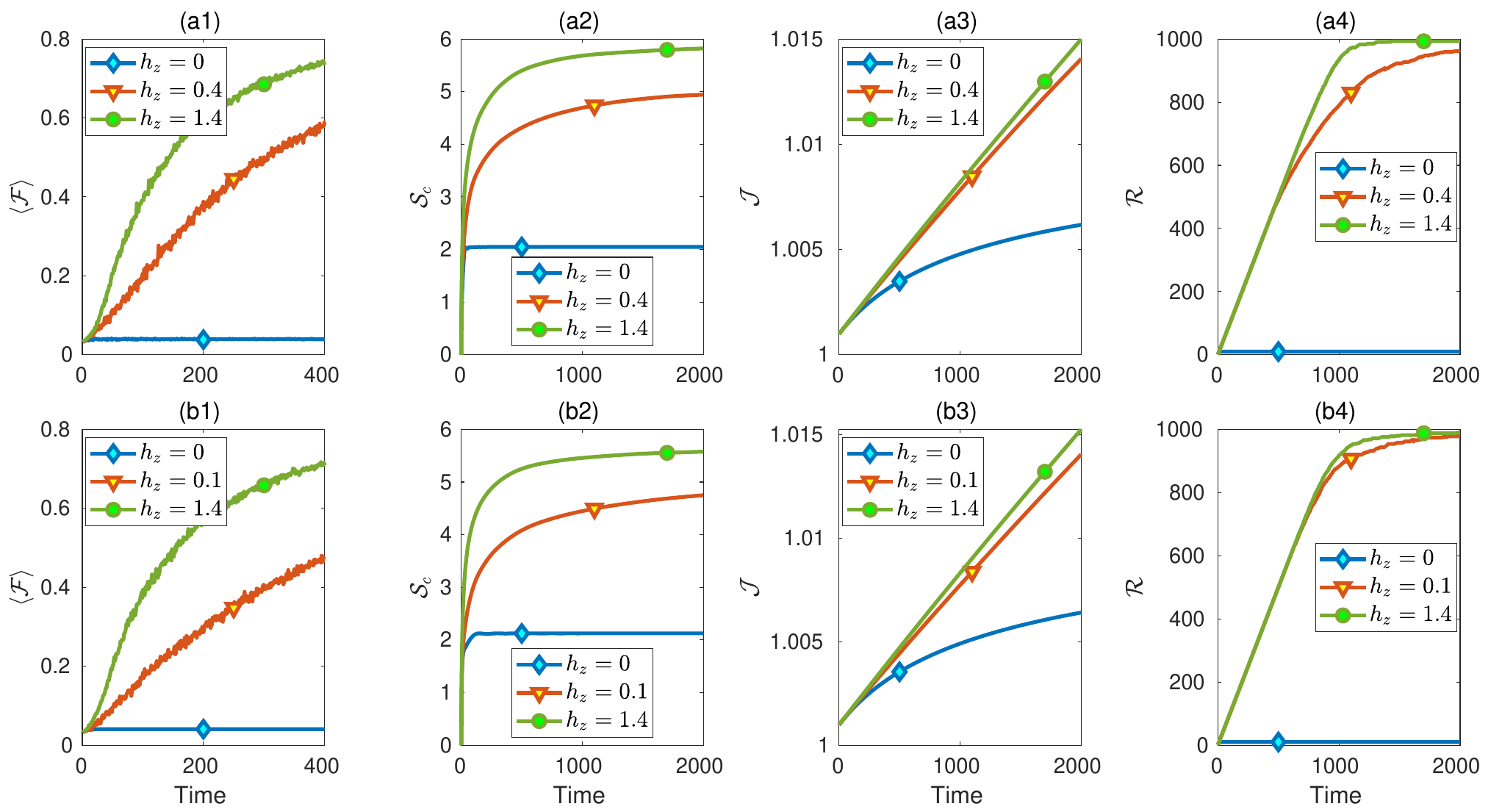}
 \caption{Quantifying operator spreading through various information-theoretic metrics as a function of time with an increase in the extent of chaos. The time series of operators are generated by repeated application of the Floquet map of the time-dependent tilted field kicked Ising model  $U_{TKI}$ as shown in Eq. (\ref{kr:tkising}) for plots (a1)-(a4). The unitary for time-independent tilted field Ising model Eq. (\ref{kr:tising}) generates the time evolved operators for plots (b1)-(b4). All numerical simulations are carried out for the Ising model of $L=5$ spins with $J=1$, $h_x=1.4$, and the initial observable $s_1^{y}$. (a1 and b1) Average reconstruction fidelity $\langle\mathcal{F}\rangle$ as a function of time. (a2 and b2) The Shannon entropy $\mathcal{S}_c$ of the normalized eigenvalues of the inverse of the covariance matrix of the likelihood function. (a3 and b3) The Fisher information $\mathcal{J}$ for parameter (Bloch vector components) estimation. (a4 and b4) Rank $\mathcal{R}$ of the covariance matrix. In all cases, the values of the quantifiers are higher for higher nonintegrability parameter $h_z$. }
 \label{kr:IsingTomo5}
\end{figure}
where $\{\lambda_i\}$ is the normalized eigenvalue spectrum of $\mathbf{C}^{-1}$ [\cite{madhok2014information, PhysRevA.104.032404}]. The Shannon entropy is maximum when the eigenvalues are uniformly distributed. The Shannon entropy increases with time and saturates at a higher value. The saturation value of Shannon entropy is higher when the dynamics is fully nonintegrable, and the saturation value increases with an increase in the degree of chaos. As the dynamics becomes chaotic, the operators spread uniformly in the operator space because of the ergodicity. Thus, Shannon entropy $\mathcal{S}_c$ of the spectrum $\{\lambda_i\}$ can be used as a quantifier for operator complexity.
Krylov entropy $\mathcal{S}_K$ as quantified in Eq. (\ref{kr:kent}) [see Appendix \ref{kr:krylovsubspace} for the details], measures the complexity of the time-evolved operator in the Krylov basis generated from the Lanczos algorithm. In contrast, Shannon entropy $\mathcal{S}_c$ determines the spreading of the operators along the orthogonal directions in the operator space measured till time $t=N$. Shannon entropy $\mathcal{S}_c$ is a very good quantifier of operator complexity that comes naturally while doing a quantum information processing task, the quantum tomography.

During the reconstruction process, the average Hilbert-Schmidt distance between the true and estimated state in quantum tomography is equal to the  total uncertainty in the Bloch vector components [\cite{hradil02}]
\begin{equation}
 \mathcal{D}_{HS} =\langle \mathrm{Tr}[(\rho_0 - \bar{\rho})^2]\rangle = \sum_\alpha\langle (\Delta r_\alpha)^2 \rangle,
\end{equation}
where $\Delta r_\alpha=r_\alpha- \bar{r}_{\alpha}$.
The Cramer-Rao inequlaity, $\langle (\Delta r_\alpha)^2 \rangle \ge \left[ \mathbf{F}^{-1} \right]_{\alpha \alpha}$, relates these uncertainties to the   the Fisher information matrix, $\mathbf{F}$, associated with the conditional probability distribution, Eq. (\ref{kr:likelihood}), and thus $\mathcal{D}_{HS} \ge \mathrm{Tr}[\mathbf{F}^{-1}]$.  Our probability distribution is a multivariate Gaussian regardless of the state, which helps the bound to saturate in the limit of negligible backaction. In that case, the Fisher information matrix equals the inverse of the covariance matrix, $\mathbf{F} = \mathbf{C}^{-1}$, in units of $N_{s}^2/\sigma^2, $  {  where  $\mathbf{C}^{-1}=\mathcal{\tilde{O}}^T \mathcal{\tilde{O}},$ and $\mathcal{\tilde{O}}_{n\alpha}= \mathrm{Tr}[\mathcal{O}_n E_\alpha]$} [\cite{madhok2014information}]. Thus, a metric for the total information gained in tomography is the inverse of this uncertainty,
\begin{equation}
\mathcal{J} = \frac{1}{\mathrm{Tr}[\mathbf{C}]}
\end{equation}
which measures the total Fisher information. The inverse covariance matrix is never full rank in this protocol. We regularize $\mathbf{C}^{-1}$ by adding to it a small fraction of the identity matrix (see, e.g., [\cite{boyd2004convex}]). For pure states,  the average Hilbert-Schmidt distance $\mathcal{D}_{HS} =1/\mathcal{J}= 1-\langle \mathrm{Tr}\,\bar{\rho}^2\rangle -2 \langle \mathcal{F} \rangle$ [\cite{hradil02}]. Fisher information is related to the average reconstruction fidelity; hence, it can be used as a quantifier for the efficiency of the tomography protocol.

\begin{figure}[htbp]
\centering
 \includegraphics[width=\linewidth]{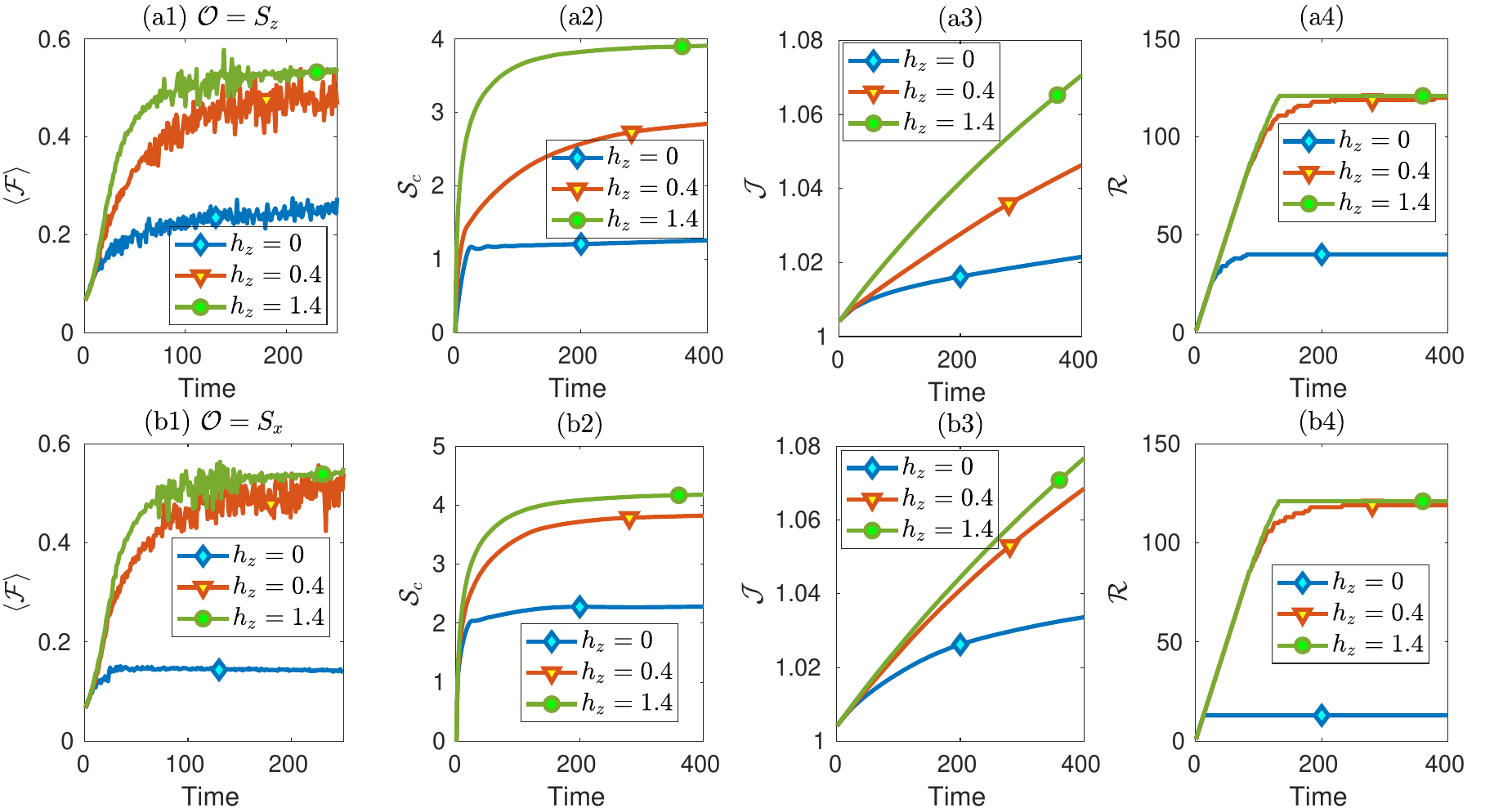}
 \caption{Quantifying operator spreading through various information-theoretic metrics as a function of time with an increase in the strength of the nonintegrability field. The time series of operators are generated by repeated application of the Floquet map of the time-dependent tilted field kicked Ising model  $U_{TKI}$ as visible in Eq. (\ref{kr:tkising}) for all plots. All numerical simulations are carried out for the Ising model of $L=4$ spins with $J=1$, $h_x=1.4$. Plots (a1 - a4) are for the initial observable $S_z$, and plots (b1 - b4) are for the initial observable $S_x$. (a1 and b1) Average reconstruction fidelity $\langle\mathcal{F}\rangle$ as a function of time. (a2 and b2) The Shannon entropy $\mathcal{S}_c$ of the normalized eigenvalues of the inverse of the covariance matrix of the likelihood function. (a3 and b3) The Fisher information $\mathcal{J}$ for parameter (Bloch vector components) estimation. (a4 and b4) Rank $\mathcal{R}$ of the covariance matrix. In all cases, the values of the quantifiers are higher for higher nonintegrability parameter $h_z$. }
 \label{kr:plotIsing4xz}
\end{figure}

To further elucidate the operator spreading, we calculate the rank of the covariance matrix $\mathcal{R}$. The rank of the covariance matrix determines the dimension of the operator space spanned under the evolution of the system dynamics. Repeated application of a single parameter unitary can generate $K\le d^2-d+1$ number of linearly independent operators [\cite{merkel2010random}]. Therefore, the rank of the covariance matrix is $\mathcal{R}\le d^2-d+1$, and the maximum rank of the covariance matrix increases with an increase in the extent of chaos, and we can adopt it as a measure of operator spreading. {Our quantifiers work very well for various models irrespective of the choice of initial observables. Here, we have shown the results for certain generic observables. However, these results are valid for other observables as well. In Fig. \ref{kr:plotRMT_ising} of Appendix \ref{kr:app_RMT_Ising}, we have illustrated our findings even for a local random initial observable. We have examined various local and global observables; however, they are not presented in this article.}

\begin{figure}[htbp]
	\centering
	\includegraphics[width=\linewidth]{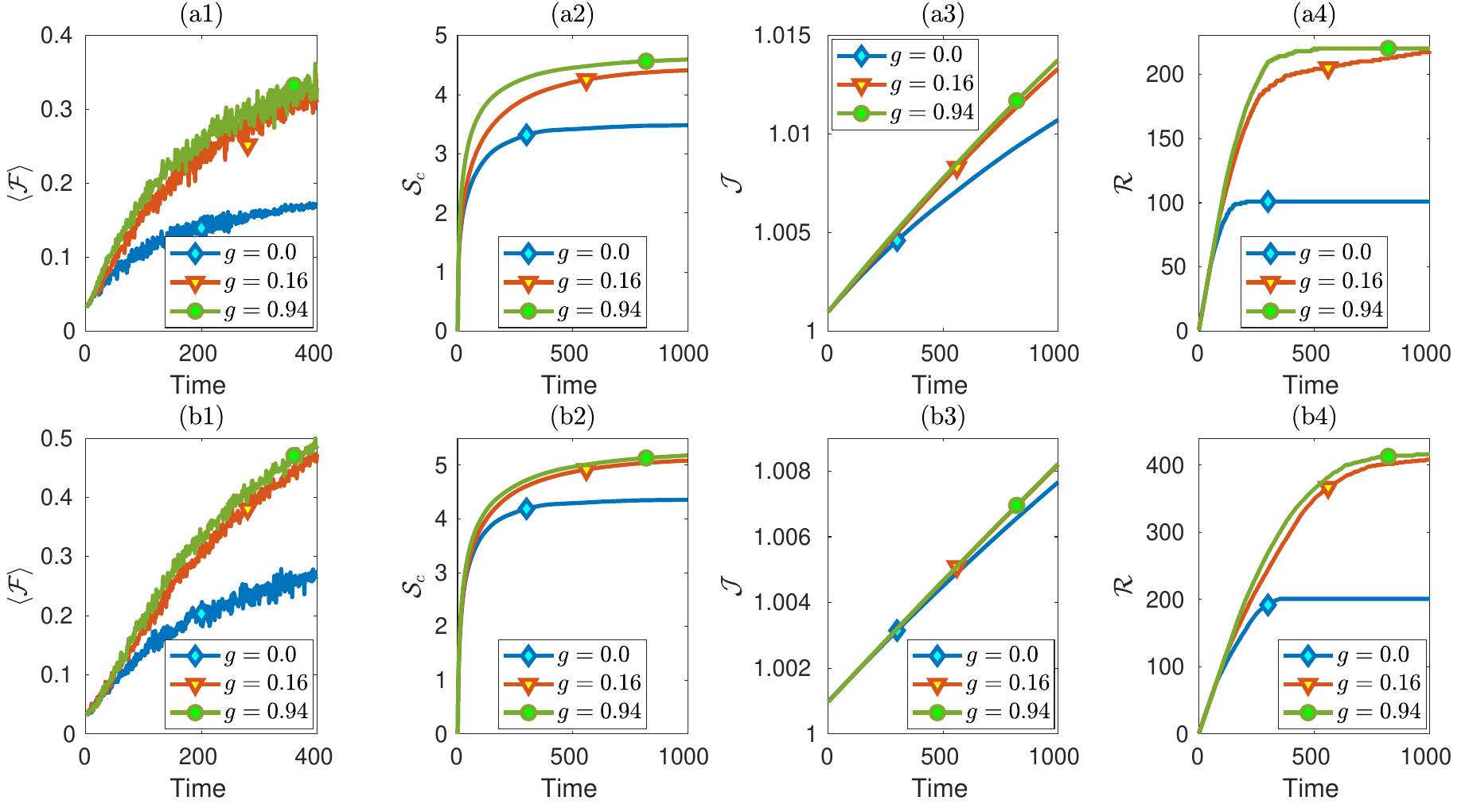}
	\caption{Operator spreading through various information-theoretic metrics as a function of time with an increase in the degree of chaos for Heisenberg XXZ spin chain with an integrability-breaking field $H_{si}=s^y_3$. All numerical simulations are carried out for the Hamiltonian $H_{HNI}$ of $L=5$ spins with $J_{xy}=1$, $J_{zz}=1.1$. Plots (a1 - a4) are for the initial local observable $\mathcal{O}=s^{y}_2+s^y_4$, and plots (b1 - b4) are for the initial observable $\mathcal{O}=s^y_2$. (a1 and b1) Average reconstruction fidelity $\langle\mathcal{F}\rangle$ as a function of time. (a2 and b2) The Shannon entropy $\mathcal{S}_c$ of the normalized eigenvalues of the inverse of the covariance matrix of the likelihood function. (a3 and b3) The Fisher information $\mathcal{J}$ for parameter (Bloch vector components) estimation. (a4 and b4) Rank $\mathcal{R}$ of the covariance matrix. In all cases, the values of the quantifiers are higher for higher integrability-breaking parameter $g$ value.}
	\label{kr:plotHeisenXXZ}
\end{figure}

\subsection{Results for Ising spin chain with a tilted magnetic field}

We have considered an ensemble of systems consisting of $N_s$ number of identical tilted field Ising spin chains with $L$ number of spins. Thus, $\mathcal{O}$ acts on the site $j$ of each of the systems for collective evolution and measurement. We evolve an initial local operator $\mathcal{O}=s_1^y$ to generate the measurement record. In the beginning, the observable $\mathcal{O}=s_1^y$ has access to the spin at site $j=1$; hence, it does not gain any information about other sites. We notice that the reconstruction fidelity increases with time, as it is apparent in Fig. \ref{kr:IsingTomo5} (a1) for the time-dependent tilted field kicked Ising model and Fig. \ref{kr:IsingTomo5} (b1) for time-independent tilted field Ising model. Thus, the average reconstruction fidelity serves as a quantifier for the operator spreading. {For the kicked Ising model we use the parameters $h_z=\{0.0, 0.4, 1.4\}$, and for the time-independent Ising model we consider the parameter set $h_z=\{0.0, 0.1, 1.4\}$ since the later becomes strongly nonintegrable for a small value of $h_z$ even when $h_z$ and $h_x$ are not of comparable strength [\cite{karthik2007entanglement}].} It is evident from Fig. \ref{kr:IsingTomo5} (a2) and (b2) that the saturation value of Shannon entropy is more when the dynamics is fully nonintegrable, and the saturation value increases with an increase in the degree of chaos. Figures \ref{kr:IsingTomo5} (a3) and \ref{kr:IsingTomo5} (b3) display the Fisher information for random states as a function of time with an increase in the level of chaos. We can observe how the rise in Fisher information is correlated with the chaos in the dynamics, making it fit as a quantifier for operator complexity. It is pretty clear from Fig. \ref{kr:IsingTomo5} (a4) and (b4) that the rank is more when the dynamics is chaotic as opposed to when it is integrable. The dimension of the Krylov subspace $K$ also matches with the maximal $\mathcal{R}$ when the dynamics is fully chaotic [see Fig. \ref{kr:Lanczos} of Appendix \ref{kr:FOalgorithm}, and Fig. \ref{kr:IsingTomo234} of Appendix \ref{kr:appnd_Ising} for this]. Thus, rank $R$ represents a natural measure for operator spreading. {In Fig. \ref{kr:plotRMT_ising} of Appendix \ref{kr:app_RMT_Ising}, we show the values of our information-theoretic quantifiers in the fully chaotic regime are consistent with random matrix theory.}

Operator spreading measured from the saturation value of Krylov complexity $\mathcal{C}_K$ as quantified in Eq. (\ref{kr:kcomplexity}) depends on the choice of initial observable (see ref [\cite{espanol2023assessing}]). Previously it is demonstrated that the late-time saturation value of Krylov complexity correlates with the level of chaos for some operators like the collective spin operator $S_x=\frac{1}{2}\sum_{j=1}^L\sigma_j^{x}$, and anti-correlates with some other operators like $S_z=\frac{1}{2}\sum_{j=1}^L\sigma_j^{z}$ [see Fig. \ref{kr:complexity_plot} in Appendix \ref{kr:krylovsubspace}]. Also, there are operators for which the Krylov complexity does not exhibit any systematic behavior with the level of chaos. Remarkably, the information-theoretic measures we use here give us unambiguous signatures of chaos, as is evident in Fig. \ref{kr:plotIsing4xz}. We have shown the behavior of the information-theoretic quantifiers for the collective spin operators $S_x$ and $S_z$. The rate of information gain in tomography for random states increases with an increase in the level of chaos in the dynamics, which is valid for any initial physical observable. We have not desymmetrized the Hamiltonian in this work or considered any symmetric subspace for our calculations. { Here, the collective spin operators respect the reflection symmetry of the tilted field Ising model. The set of operators from the time evolution of $S_x$ or $S_z$ will not generate the informationally complete set of operators as the operators will be restricted to respective symmetric subspaces. Thus, one can not achieve informationally completeness of the measurement record, which leads to a lower value of reconstruction fidelity, and the saturation value of $\mathcal{R}$ is less than the maximum value.} One has to study the effects of symmetry on the reconstruction closely to have a better understanding. Nevertheless, the Shannon entropy $\mathcal{S}_c$, the Fisher information $\mathcal{J}$, and the rank of the covariance matrix $\mathcal{R}$ serve as natural measures for operator complexity through a concrete physical task.

\subsection{Results for Heisenberg XXZ spin chain with an integrability-breaking field}
Here, we illustrate the operator spreading for the Heisenberg XXZ model for $L=5$ number of spins with an integrability-breaking field. The single impurity $H_{si}=s^z_3$ is placed at the center of the spin chain, and the strength of the field $g$ is varied to drive the dynamics from integrable to chaotic. {We choose the parameter set $g=\{0.0, 0.16, 0.94\}$, where the dynamics is fully chaotic and level statistics follow random matrix predictions for $g=0.94$ [\cite{rabinovici2022krylov}].} We have considered two initial observables $\mathcal{O}=s^y_2+s^y_4$, and $\mathcal{O}=s^y_2$. The observable $\mathcal{O}=s^y_2+s^y_4$ respects the reflection symmetry about the center of the spin chain, whereas the operator $\mathcal{O}=s^y_2$ does not respect the reflection symmetry. However, both the initial observables do not have support over the full spin chain. In Fig. \ref{kr:plotHeisenXXZ}, we have shown the average reconstruction fidelity $\langle\mathcal{F}\rangle$, the Shannon entropy $\mathcal{S}_c$, the Fisher information $\mathcal{J}$ and the rank of covariance matrix $\mathcal{R}$ for both the initial observables. We notice that the operator spreading is more when the dynamics becomes more chaotic irrespective of the choice of initial observable. {We can see the effects of symmetries in the saturation value of all the quantities other than the Fisher information, which does not saturate. Fisher information, which is highly sensitive to vanishingly small eigenvalues associated with the covariance matrix, is not very sensitive to the chaoticity parameter, unlike the Shannon entropy. While we observe that the Fisher information computed for the fully chaotic and weakly nonintegrable dynamics can be close to each other, it certainly does preserve the correlation with the degree of chaos.}

\section{Discussion}
\label{kr:conclusion}

Characterizing chaos in the quantum world and its manifestations in quantum information processing is currently being vigorously pursued. In this work, we explore quantum chaos and its connections to operator spreading in many-body quantum systems. We connect the operator spreading to the rate of information gain in quantum tomography - a protocol at the heart of quantum information processing. Our work gives an operational interpretation of operator spreading and relates/contrasts to the Krylov complexity in the study of quantum chaos.

The operator, which is initially localized, will evolve under the chaotic dynamics and spread in the operator space as a more complex operator.
Interestingly, various information-theoretic measures like Shannon entropy, Fisher information, and rank of the covariance matrix not only quantify the information gain but also support us in assessing the operator complexity. We show an unambiguous way of measuring operator complexity and operator scrambling as the dynamics becomes chaotic for the 1D Ising model with a tilted magnetic field and the 1D anisotropic Heisenberg XXZ spin chain with an integrability-breaking field. The rate of operator scrambling is positively correlated with the rate of information gain for random states, which increases with an increase in the level of chaos in the dynamics. Our information-theoretic quantifiers are suitable for both time-independent as well as time-dependent Hamiltonians.

The idea of operator spreading in the operator space can be compared to the exploration of the classical trajectory in the classical phase space. Kolmogorov-Sinai (KS) entropy is known to quantify the rate of exploration in the classical phase space, which is equal to the sum of positive Lyapunov exponents. Here, we can easily relate the rate of the operator spreading to the degree of chaos in the dynamics through our information-theoretic metrics. Thus, the information gain in quantum tomography is connected to the operator spreading in the operator space and the KS entropy.

Simulating quantum chaos on a quantum computer [\cite{lysne2020small, munoz2020simulating, krithika2023nmr, maurya2022control}] and exploring its information-theoretic signatures like operator scrambling is an exciting avenue being vigorously pursued.
Our work, connecting continuous measurement tomography and information scrambling, paves the way to realize and interpret such experiments in the laboratory [\cite{PhysRevLett.97.180403, Chaudhary}].

\section*{Acknowledgments}
We are grateful to Arul Lakshminarayan for useful discussions. We thank Sreeram PG for the helpful discussions. We acknowledge the anonymous referees for their valuable feedback. We thank HPCE, IIT Madras, for providing the computational facility for numerical simulations. This work was supported in part by grant  DST/ICPS/QusT/Theme-3/2019/Q69 and new faculty Seed Grant from IIT Madras. The authors were supported, in part, by a grant from Mphasis to the Centre for Quantum Information, Communication, and Computing (CQuICC) at IIT Madras.

\section{Krylov subspace from Lanczos algorithm and operator complexity}
\label{kr:krylovsubspace}
Generally, Krylov subspace for operators is generated by repeated application of a map to an initial operator, and its span helps to quantify operator spreading due to the dynamics.
Here, we outline the method to generate the Krylov basis through the Lanczos algorithm. In the Lanczos scheme, the generator of the Krylov basis is a Hermitian operator (a Hamiltonian $H$) [\cite{viswanath2008recursion}].
The time evolution of an operator $\mathcal{O}$ is given by
\begin{equation}
 \mathcal{O}(t)=e^{iHt}\mathcal{O}e^{-iHt}=e^{i\mathcal{L}t}\mathcal{O},
 \label{kr:Hevol}
\end{equation}
where the Liouvillian operator is defined as $\mathcal{L}=[H,.].$ In the superoperator notation the operator $\mathcal{O}$ is written as $\supket{\mathcal{O}}$, which allows us to write the Eq. (\ref{kr:Hevol}) as
\begin{equation}
 \supket{\mathcal{O}(t)}= \sum_{k=0}^{\infty} \frac{(it)^k}{k!}\mathcal{L}^k\supket{\mathcal{O}}.
\end{equation}
Now, one can orthonormalize the operators $\{\mathcal{L}^k\supket{\mathcal{O}}\}_{k=0}^{\infty}$ using Gram-Schmidt orthogonalization procedure to get the Krylov basis $\mathcal{A}_L=\{\supket{\mathcal{Q}_k}\}_{k=0}^{K-1}$, where $K$ is the dimension of Krylov subspace and $K\le d^2-d+1$ [\cite{rabinovici2021operator, rabinovici2022krylov}]. This is an iterative process to get the orthonormal basis known as Lanczos algorithm for a well-defined Hilbert-Schmidt inner product $\supbraket{\mathcal{Q}_k}{\mathcal{Q}_l}=\mathrm{Tr}(\mathcal{Q}_k^{\dagger}\mathcal{Q}_l)=\delta_{kl}$. In this process the first two basis operators are $\supket{\mathcal{Q}_0}=\supket{\mathcal{O}}/\supbraket{\mathcal{O}}{\mathcal{O}}^{1/2}$ and $\supket{\mathcal{Q}_1}=b_1^{-1}\mathcal{L}\supket{\mathcal{Q}_0}$, where $b_1=\sqrt{|\mathcal{L}\supket{\mathcal{Q}_0}|^2}$. Following the Lanczos algorithm, we can get the other basis operators $\supket{\mathcal{Q}_k}$ in a recursive method as
\begin{equation}
\supket{\mathcal{Q}_k}=b_k^{-1}\big(\mathcal{L}\supket{\mathcal{Q}_{k-1}}-b_{k-1}\supket{\mathcal{Q}_{k-2}}\big),
 \label{kr:Liouvillian}
\end{equation}
where $b_k=\sqrt{|\mathcal{L}\supket{\mathcal{Q}_{k-1}}-b_{k-1}\supket{\mathcal{Q}_{k-2}}|^2}$ are called the Lanczos coefficients.

The Liouvillian operator is a tridiagonal matrix in the Krylov basis, as it is apparent from Eq. (\ref{kr:Liouvillian}). Thus, we can express the time-evolved operator in the Krylov basis as
\begin{equation}
 \supket{\mathcal{O}(t)}=\sum_k^{K-1}{i^k\varphi_k(t)\supket{\mathcal{Q}_k}},
\end{equation}
where $\varphi_k=i^{-k}\supbraket{\mathcal{Q}_k}{\mathcal{O}(t)}$ are the time-dependent real probability amplitudes that describe the distribution of the time-evolved operator over the Krylov basis. Recently, specific features of this probability distribution have been explored to quantify nonintegrability and chaos in the dynamics [\cite{parker2019universal, rabinovici2021operator, noh2021operator, caputa2022geometry, rabinovici2022krylov, rabinovici2022k, bhattacharya2022operator, bhattacharya2023krylov, espanol2023assessing}]. Krylov complexity is a measure of the average position of the operator distribution on the ordered Krylov basis, which is defined as
\begin{equation}
 \mathcal{C}_K(t)=\sum_{k=0}^{K-1}k|\varphi_k(t)|^2.
 \label{kr:kcomplexity}
\end{equation}
In the thermodynamic limit, the Krylov complexity $\mathcal{C}_K$ grows exponentially with time initially, and the Lanczos coefficients grow linearly as $b_k\propto k$ when the dynamics is chaotic [\cite{parker2019universal, caputa2022geometry}]. For finite-dimensional systems, the long-time saturation value of the Krylov complexity is higher when the dynamics is chaotic, which is identified as a signature of chaos [\cite{rabinovici2022k}]. However, these signatures depend highly on the choice of initial observable [\cite{espanol2023assessing}] as shown in Fig. \ref{kr:complexity_plot}. Another measure known as Krylov entropy quantifies how evenly the operator is distributed over the Krylov subspace
\begin{equation}
 \mathcal{S}_K(t)=-\sum_{k=0}^{K-1}|\varphi_k(t)|^2 \log |\varphi_k(t)|^2.
 \label{kr:kent}
\end{equation}
\begin{figure}[htbp]
\centering
 \includegraphics[width=0.85\linewidth]{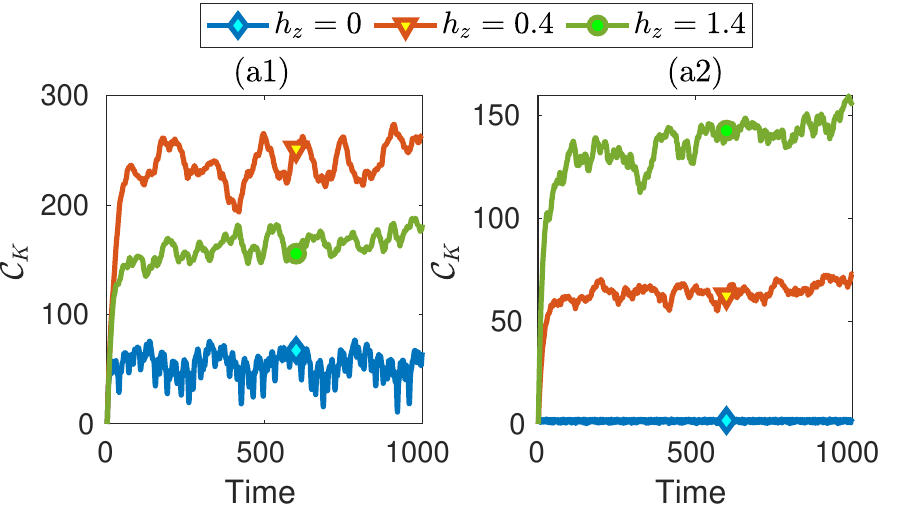}
 \caption{Krylov complexity $\mathcal{C}_K$ as a function of time for the dynamics of 1D Ising model with a tilted magnetic field for an increase in the field strength $h_z$. We have considered $L=5$ spins with $J=1$ and $h_x=1.4$ for the numerical simulations. Two different initial observables (a1) $\mathcal{O}=S_z$ and (a2) $\mathcal{O}=S_x$. For generating this plot, we have not desymmetrized the Hamiltonian.}
 \label{kr:complexity_plot}
\end{figure}

Lanczos algorithm is suitable for analytical calculations of the orthogonal operators $\supket{\mathcal{Q}_k}$ and the Lanczos coefficients $b_k$. Unfortunately, it is numerically not feasible to generate the Krylov basis and the coefficients because of the unavoidable errors accumulated from floating-point rounding in the Hilbert-Schmidt inner products. Thus, it is required to use alternative methods to address this issue. Full orthogonalization method [\cite{parlett1998thesym}] is such a method that performs a brute-force re-orthogonalization of the newly constructed Krylov element with respect to the previous ones at every iteration of the Lanczos algorithm. In this article, we also present the full orthogonalization method to compute the Lanczos coefficients numerically [see Appendix \ref{kr:FOalgorithm} for the detailed algorithm].

\section{Full orthogonalization algorithm}
\label{kr:FOalgorithm}
Lanczos algorithm, which makes use of the two previous operators in the construction of each Krylov element, encounters numerical instabilities because of the accumulation of errors from the finite precision arithmetic, and the orthogonality of the Krylov basis is lost in a few steps. Residual overlaps between the Krylov elements increase with the number of iterations $k$, giving rise to unreliable Lanczos coefficients $b_k$. The full orthogonalization method [\cite{parlett1998thesym}] performs a brute-force re-orthogonalization of the newly constructed Krylov element with respect to the previous ones at every iteration of the Lanczos algorithm that ensures the orthonormality of the Krylov basis up to machine precision $\epsilon$.
Full orthogonalization performs Gram-Schmidt orthogonalization at every iteration in the Lanczos algorithm to ensure orthogonality up to the machine precision $\epsilon$. For optimality, it is better to adopt Gram-Schmidt twice every time. The algorithm reads as follows:
\begin{figure}[htbp]
\centering
 \includegraphics[width=0.8\linewidth]{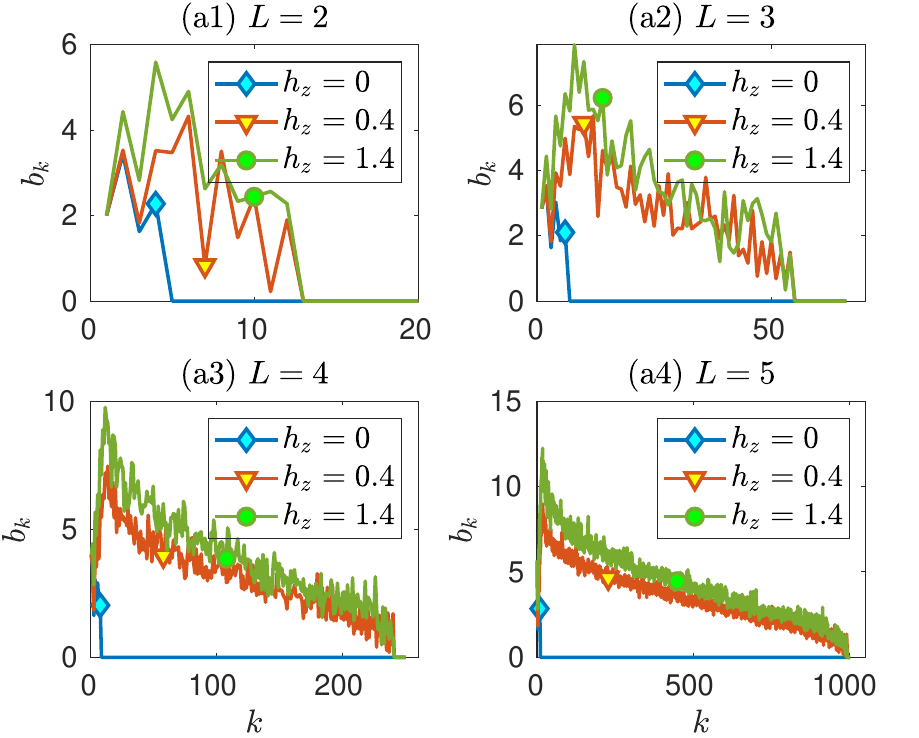}
 \caption{Lanczos coefficients sequence as a function of $k$. The Krylov subspace is obtained for initial observable $s_1^{y}$ using tilted field Ising model Hamiltonian Eq. (\ref{kr:tising}) with $J=1$, and $h_z=1.4$. We vary $h_x$ as the nonintegrability parameter. The Lanczos sequence is plotted for different numbers of spins $L$. $K$ is the dimension of the Krylov subspace when the dynamics is fully nonintegrable. (a1) $L=2$, $K=13$. (a2) $L=3$, $K=57$. (a3) $L=4$, $K=241$. (a4) $L=5$, $K=993$.}
 \label{kr:Lanczos}
\end{figure}
\begin{itemize}
 \item[1.] $\supket{\mathcal{Q}_0}=\supket{\mathcal{O}}/\supbraket{\mathcal{O}}{\mathcal{O}}^{1/2}.$

 \item[2.] For $k\ge1$: compute $\supket{\mathcal{B}_k}=\mathcal{L}\supket{\mathcal{Q}_{k-1}}$.
 \item[3.] Re-orthogonalize $\supket{\mathcal{B}_k}$ explicitly with respect to all previous Krylov elements: \[\supket{\mathcal{B}_k}\longmapsto \supket{\mathcal{B}_k}-\sum_{m=0}^{k-1}\supket{\mathcal{Q}_m}\supbraket{\mathcal{Q}_m}{\mathcal{B}_k}.\]
 \item[4.] Repeat step $3$.
 \item[5.] Set $b_k=\sqrt{\supbraket{\mathcal{B}_k}{\mathcal{B}_k}}$.
 \item[6.] If $b_k=0$ stop; otherwise set $\supket{\mathcal{Q}_k}=b_k^{-1}\supket{\mathcal{B}_k}$, and go to step $2$.
\end{itemize}
We can find that the values of Lanczos coefficients $b_k$ initially grow as a function of $k$, then drop slowly and become zero at $k=K$, after which the Lanczos algorithm can not generate any more orthogonal operators.
Figure \ref{kr:Lanczos} illustrates the Lanczos sequence for initial observable $\sigma_1^y$ different number of spins of the tilted field Ising model Hamiltonian Eq.(\ref{kr:tising}).

\section{Dimension of Krylov subspace generated from repeated application of a unitary}
\label{kr:krylov_dim}
Here, we delineate the proof of how the repeated application of a single unitary can generate $K\le d^2-d+1$ number of orthogonal operators as demonstrated by Merkel et al. in Ref. [\cite{merkel2010random}]. The Krylov subspace of operators is obtained as a time series of operators $\mathcal{O}_n=U^{\dagger n}\mathcal{O}U^n$, where $\mathcal{O}$ is a Hermitian operator and $U$ is a fixed unitary. We can determine the dimension of the Krylov subspace of orthogonal operators $\mathcal{A}_A\equiv \mathrm{span}\{\mathcal{O}_n\}$. Let us consider the subspace of operators that are preserved under unitary conjugation by $U$, $\mathcal{G}\equiv \{ \mathrm{g}\in \mathfrak{su}(d)|U\mathrm{g}U^{\dagger}=\mathrm{g}\}$. Let us define $\mathcal{C} \equiv \{ \mathrm{g} \in \mathcal{G}| \mathrm{Tr}(\mathrm{g} \mathcal{O})=0\}$. The subspace whose elements are orthogonal to the elements of the Krylov subspace $\mathcal{A}_A$ is $\mathcal{A}_{\perp}$, and operators in this set are not included in the time series of operators. Thus it is clear that $\mathcal{C}\subseteq\mathcal{A}_{\perp}$ since $\forall \mathrm{g} \in \mathcal{C}$
\begin{equation}
    \mathrm{Tr}(\mathcal{O}_n \mathrm{g})=\mathrm{Tr}[U^{\dagger n}\mathcal{O}U^n \mathrm{g}]=\mathrm{Tr}(\mathcal{O}\mathrm{g})=0.
\end{equation}
Now $\mathrm{dim} (\mathcal{A}_A)+\mathrm{dim} (\mathcal{C})\le \mathrm{dim}[\mathfrak{su}(d)]=d^2-1$ as  the two spaces are orthogonal. Thus, for $U$ having non-degenerate eigenvalues $\mathcal{G}$ will be isomorphic to the Cartan subalgebra of $\mathfrak{su}(d)$ which is the largest commuting subalgebra. However, if the eigenspectrum of $U$ has degeneracy, $\mathcal{G}$ will have some additional elements. The dimension of Cartan subalgebra is $d-1$ and hence $\mathrm{dim}(\mathcal{G})\ge d-1$. By definition, $\mathcal{C}$ is obtained from $\mathcal{G}$ by projecting out one direction in operator space and thus $\mathrm{dim}(\mathcal{C})=\mathrm{dim}(\mathcal{G})-1\ge d-2$. Therefore,
\begin{equation}
    \mathrm{dim}(\mathcal{A}_A)\le \mathrm{dim}[\mathfrak{su}(d)]-\mathrm{dim}(\mathcal{C})\le d^2-d+1.
\end{equation}

\begin{figure}[htbp]
\centering
 \includegraphics[width=\linewidth]{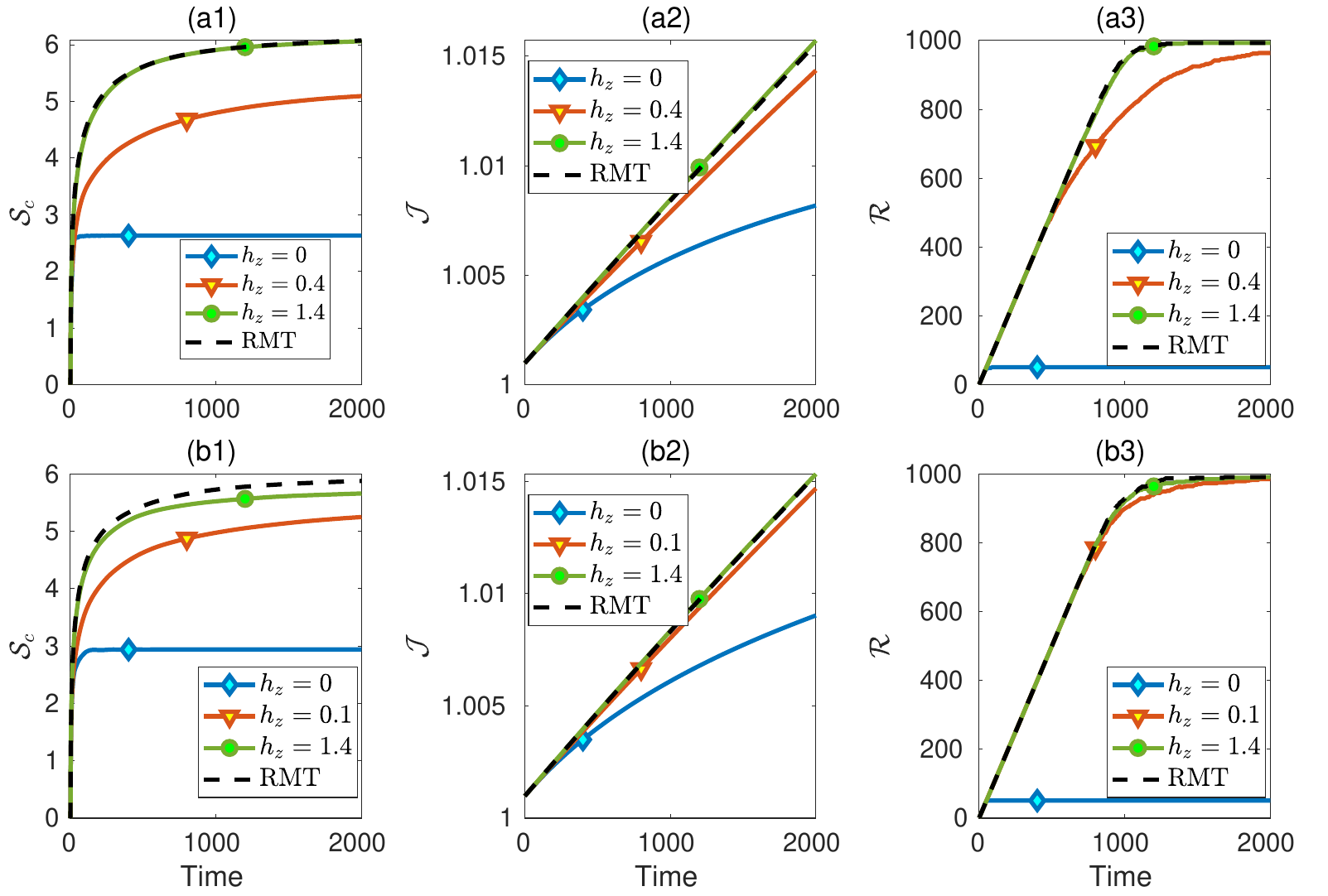}
 \caption{Quantifying operator spreading through various information-theoretic metrics as a function of time with an increase in the extent of chaos. The time series of operators are generated by repeated application of the Floquet map of the time-dependent tilted field kicked Ising model  $U_{TKI}$ as shown in Eq. (\ref{kr:tkising}) for plots (a1)-(a3). The unitary for time-independent tilted field Ising model Eq. (\ref{kr:tising}) generates the time evolved operators for plots (b1)-(b3). All numerical simulations are carried out for the Ising model of $L=5$ spins with $J=1$, $h_x=1.4$, and for an initial random local observable $u_r^{\dagger}s_1^{y}u_r$, where $u_r$ is a single-qubit Haar random unitary. (a1 and b1) The Shannon entropy $\mathcal{S}_c$ of the normalized eigenvalues of the inverse of the covariance matrix of the likelihood function. (a2 and b2) The Fisher information $\mathcal{J}$ for parameter (Bloch vector components) estimation. (a3 and b3) Rank $\mathcal{R}$ of the covariance matrix. In all cases, the values of the quantifiers are higher for higher nonintegrability parameter $h_z$. In the fully chaotic regime, $h_z=1.4$, the results are well predicted by values obtained with a measurement record generated by a Haar-random matrix picked from an appropriate ensemble and are plotted as the dashed line in all plots.}
 \label{kr:plotRMT_ising}
\end{figure}

\section{Mutual information and Shannon entropy of the measurement record}
\label{kr:MI_Shannon}
The information obtained about the Bloch vector $\mathbf{r}$ from the measurement record $\mathbf{M}$ is the mutual information [\cite{cover2006elements}]
\begin{equation}
    \mathcal{I}[\textbf{r};\textbf{M}]=\mathcal{S}(\textbf{M})-\mathcal{S}(\textbf{M}|\textbf{r}),
\end{equation}
where $\mathcal{S}$ is the Shannon entropy for the given probability distribution. The entropy of the measurement record, $\mathcal{S}(\textbf{M})$, is entirely due to the shot noise of the probe. Thus, it is a constant irrespective of the state, assuming we have perfect knowledge of the dynamics. One can neglect irrelevant constants to get the mutual information between the Bloch vector and a given measurement record to be specified by the entropy of the conditional probability distribution, Eq. (\ref{kr:likelihood})
\begin{equation}
    \mathcal{I}[\textbf{r};\textbf{M}]=-\mathcal{S}(\textbf{M}|\textbf{r}) = -\frac{1}{2}\log(\det(\textbf{C})) = \log(\frac{1}{V}).
\end{equation}
Here, V is the volume of the error ellipsoid whose semimajor axes are defined by the covariance matrix.
The dynamics that maximizes $1/V=\sqrt{\det(\textbf{C}^{-1})}$ also maximizes the information gain. An important constraint is that after time $t=n$ [\cite{madhok2014information}],
\begin{equation}
    \mathrm{Tr}(\textbf{C}^{-1})=\sum_{i,\alpha}\tilde{\mathcal{O}}_{i\alpha}^2=n\|\mathcal{O}\|^2,
    \label{kr:tr_const}
\end{equation}
where $\|\mathcal{O}\|^2=\sum_{\alpha}\mathrm{Tr}(\mathcal{O}E_{\alpha})^2$ is the Euclidean square norm, with initial observable $\mathcal{O}$. The Eq. (\ref{kr:tr_const}) is independent of the choice of dynamics, and the quantity $\mathrm{Tr}(\textbf{C}^{-1})$ increases linearly with time. The inequality of arithmetic and geometric means gives us
\begin{equation}
    \det(\textbf{C}^{-1})\le \left(\frac{1}{d^2-1}\mathrm{Tr}(\textbf{C}^{-1}) \right)^{d^2-1}= \left(\frac{n}{d^2-1}\|\mathcal{O}\|^2 \right)^{d^2-1},
\end{equation}
where the rank of the regularized covariance matrix is $d^2-1$. The maximum possible value of mutual information is attained when all eigenvalues are equal, and the above inequality is saturated, making the error ellipsoid a hypersphere. At a given time step, the largest mutual information is achieved when the dynamics mixes the eigenvalues most evenly. We quantify this by Shannon entropy $\mathcal{S}_c$ of the normalized eigenvalue spectrum of $\textbf{C}^{-1}$ as given in Eq. (\ref{kr:shn_ent}). One can extract the maximum information about a random state by measuring all components of the Bloch vector with maximum precision. Given finite time, we can obtain the best estimate by dividing equally between operators in all directions of the operator space.

\section{Random matrix predictions for information-theoretic quantifiers}
\label{kr:app_RMT_Ising}
The tilted field Ising model has a discrete symmetry which makes the spin chain invariant under reflection (also known as "bit-reversal") about the centre of the spin chain [\cite{karthik2007entanglement}]. Thus, the Floquet map for the kicked Ising model with a tilted magnetic field and the Hamiltonian for the time-independent tilted field Ising model are block diagonal in the eigenbasis of the reflection operator. The model is also invariant under time-reversal operation [\cite{zhou2017operator, pal2018entangling}]. We generate some random matrices from circular orthogonal ensemble (COE) for the Floquet map and Gaussian orthogonal ensemble (GOE) for time-independent Hamiltonian, which are block diagonal in the basis of the reflection operator.

\begin{figure}[htbp]
\centering
 \includegraphics[width=\linewidth]{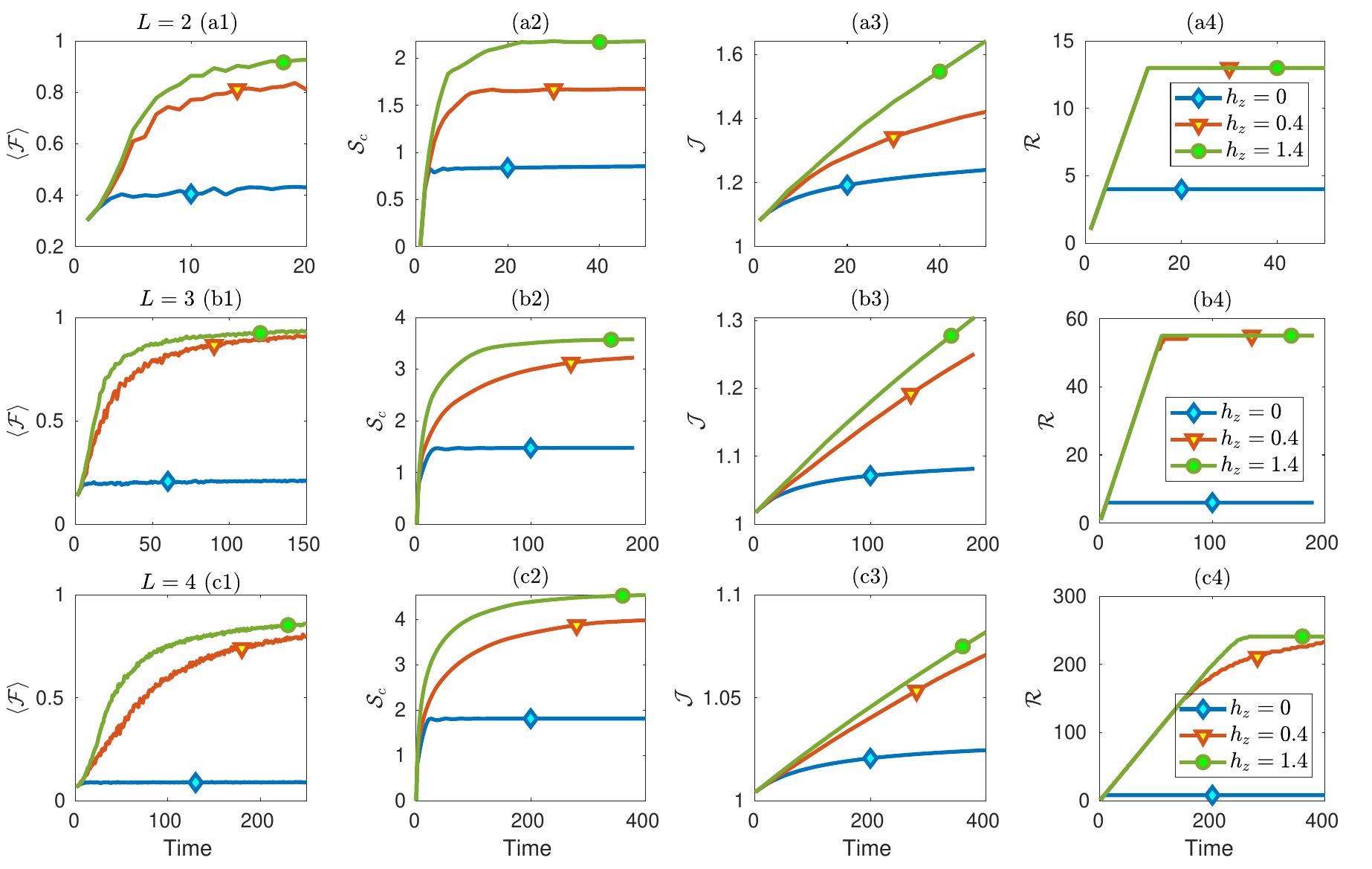}
 \caption{Quantifying operator spreading through various information-theoretic metrics as a function of time with an increase in the extent of chaos [The legends are same for all the plots; $h_z=0$ (diamond), $h_z=0.4$ (triangle) $h_z=1.4$ (circle)]. The time series of operators are generated by repeated application of the Floquet map of the time-dependent tilted field kicked Ising model  $U_{TKI}$ as shown in Eq. (\ref{kr:tkising}) for all plots. The numerical simulations are carried out for the Ising model with $J=1$, $h_x=1.4$, and the initial observable $s_1^{y}$. The number of spins for the plots (a1 - a4) $L=2$, (b1 - b4) $L=3$, and (c1 - c4) $L=4$. (a1, b1, and c1) Average reconstruction fidelity $\langle\mathcal{F}\rangle$ as a function of time. (a2, b2, and c2) The Shannon entropy $\mathcal{S}_c$ of the normalized eigenvalues of the inverse of the covariance matrix of the likelihood function. (a3, b3, and c3) The Fisher information $\mathcal{J}$ for parameter (Bloch vector components) estimation. (a4, b4, and c4) Rank $\mathcal{R}$ of the covariance matrix. In all cases, the values of the quantifiers are more for a higher value of parameter $h_z$. }
 \label{kr:IsingTomo234}
\end{figure}
We consider a random local observable $\mathcal{O}=u_r^{\dagger}s_1^{y}u_r$, where $u_r$ is a single-qubit random unitary chosen from Haar measure. The measurement record is generated by a time-dependent and time-independent tilted field Ising model to evaluate the Shannon entropy, Fisher information, and rank of the covariance matrix. Also, we generate the time series of observables by the random unitary evolution picked from COE and random Hamiltonian time evolution picked from GOE having the block diagonal structure described above. Figure \ref{kr:plotRMT_ising} shows the behavior of the information-theoretic quantifiers for both the models and the random matrix theory. We see excellent agreement between our predictions from random matrix theory and the calculation for the evolution by both time-dependent and time-independent models in the completely chaotic regime.

\section{Operator spreading for different numbers of spins in the Ising model with a tilted magnetic field}
\label{kr:appnd_Ising}
We find the initial growth and the saturation value of average fidelity $\mathcal{F}$, Shannon entropy $\mathcal{S}_c$, Fisher information $\mathcal{J}$, and rank $\mathcal{R}$ of the covariance matrix are correlated with the degree of chaos in the dynamics. Thus, all these information-theoretic quantifiers are able to quantify operator spreading. The rank saturates at $\mathcal{R}=d^2-d+1$ for fully chaotic. The rank $\mathcal{R}$ for different numbers of spins is illustrated in Fig. \ref{kr:IsingTomo234} (a4) $L=2$, $\mathcal{R}=13$ (b4) $L=3$, $\mathcal{R}=57$, and (c4) $L=4$, $\mathcal{R}=241$. For all these figures, the initial observable is $\mathcal{O}=s^y_1$, which does not respect the reflection symmetry about the centre of the tilted field Ising spin chain. It is interesting that even in the deep quantum regime, for $L=2$ and $L=3$, we can see the quantum signatures of chaos in the information-theoretic measures.

      \chapter{Information acquisition, scrambling, and sensitivity to errors in quantum chaos}
\label{app:quantum_chaos}

This appendix is the review article [\cite{sreeram2025information}], written jointly by Sreeram PG, Abinash Sahu, Naga Dileep Varikuti, Bishal Kumar Das, Sourav Manna and Vaibhav Madhok, and published in the \textit{Journal of the Indian Institute of Science}. Its notation is self-contained and independent of that of the main chapters.

\section*{Abstract}
Quantum chaos is the study of footprints of classical chaos in the quantum world. 
The quantum signatures
of chaos can be understood by studying quantum systems whose classical counterpart is chaotic. However, the concepts of integrability, non-integrability and chaos extend to systems without a classical analogue.
Here, we first review the classical route from order into chaos. Since nature is fundamentally quantum, we discuss how chaos manifests in the quantum domain. We briefly describe semi-classical methods, 
 and discuss the consequences of chaos in quantum information processing. 
 We review the quantum version of Lyapunov exponents, as quantified by the out-of-time ordered correlators (OTOC), Kolmogorov-Sinai (KS) entropy and sensitivity to errors. We then review the study of signatures of quantum chaos using quantum tomography. 
Classically, if we know the dynamics exactly,  as we maintain a constant coarse-grained tracking of the trajectory, we gain exponentially fine-grained information about the initial condition. In the quantum setting, as we track the measurement record with fixed signal-to-noise, we gain increasing information about the initial condition. In the process, we have given a new quantification of operator spreading in Krylov subspaces with quantum state reconstruction.
 The study of these signatures is not only of theoretical interest but also of practical importance.

\section{Introduction}
The popular view of chaos, often nothing short of mesmerizing, tells us that even a small flap of butterfly wings can bring unexpected changes like storms a large distance away. One can start by asking the question, what is chaos? In classical physics, a bounded dynamical system exhibiting exponential sensitivity to initial conditions is said to be chaotic [\cite{ott2002chaos, strogatz2018nonlinear, devaney2018introduction}].
This means two nearby phase space trajectories separate exponentially
at a rate given by the characteristic Lyapunov exponent (LE) of the system. As a result, small disturbances in the initial conditions of a perfectly deterministic system may lead to completely different trajectories in the phase space as the system evolves over a sufficient length of time. This is what is popularly known as the ``butterfly effect" --- the flap of wings of a butterfly in Brazil can cause a tornado in China [\cite{lorenz1963deterministic}]. Therefore, the system loses its long-term predictability even though the equations describing its dynamics are completely deterministic. In such a scenario, the trajectories typically do not settle on fixed points, periodic orbits, or limit cycles [\cite{ott2002chaos, strogatz2018nonlinear, devaney2018introduction}]. Despite extensive study of chaos in dynamical systems, no universally accepted mathematical definition exists. According to  Devaney's popular text on chaos [\cite{devaney2018introduction}], a system can be considered chaotic if it meets any two of the following three criteria: (i) sensitive dependence on initial conditions, (ii) Topological transitivity and (iii) existence of a dense set of periodic orbits. Infact, meeting any two of the above automatically implies the third one [\cite{banks1992devaney}].

While classical physics can explain the macroscopic world, quantum mechanics is essential for a completely accurate description of the world at the atomic scale. The double slit experiment, quantum tunneling, photon statistics, and electron diffraction are a few phenomena that have no classical explanations [\cite{scully1997quantum, Shankar:102017}]. Then, a natural pivotal question to ask is the presence of chaos at the atomic level.
This question has been a much-debated issue due to the fact that the unitary evolution of quantum mechanics preserves the inner product between two initial state vectors. Therefore, the initial disturbance doesn't increase exponentially. Instead, it stays constant throughout the evolution. However, suppose one describes classical mechanics in terms of the evolution of probability densities. In that case, one can show
that even classical dynamics preserve the overlap of initial probability densities throughout evolution [\cite{koopman_pnas.17.5.315, von_neuman_1932, jordan1961lie}]. This seems reasonable as the analogue of a wave function in quantum mechanics is a probability density in classical phase space. Chaos, as characterized by the sensitivity to initial conditions, refers to the exponential departure of nearby \textit{trajectories} and not \textit{probabilities}. Although this explanation motivates one to look beyond the overlap of state vectors in quantum mechanics, this does not answer several pertinent questions: How far does our classical understanding of chaos lead us into the quantum world? Are there ways to characterize chaos in quantum systems the way Lyapunov exponent does for classically chaotic systems? How does chaos emerge from the underlying quantum dynamics in the classical world? If there exists a notion of quantum chaos, what is the route of chaos starting from an integrable system? Classically, this problem has been extensively studied in the last century, starting from Poincaré and culminating in the celebrated Kolmogorov-Arnold-Moser (KAM) theorem [\cite{arnold2009proof, kolmogorov1954conservation, moser1962invariant, moser1967convergent, dumas2014kam, Moser+2001, poschel2009lecture}].

It must be emphasized here that searching for a proper characterization of quantum chaos is not simply fixing a ``definition". There are profound consequences in the macroscopic world that are intimately tied to quantum chaos. Ehrenfest correspondence principle (also known as classical-quantum correspondence) tells us the length of time till which quantum expectation values of observables are going to follow classical equations of motion. The characteristic ``break-time" when these two depart is exponentially small if the underlying dynamics of the system in the classical limit are chaotic as opposed to regular [\cite{berman1978condition, toda1987quantal, gu1990evidences}].  Therefore, understanding the dynamics of quantum wave packets as they stretch and fold, causing the interference effects to become significant for the expectation values to depart from classical trajectories, has profound dynamical consequences. This line of thought was picked up by Zurek, who reached provocative conclusions by suggesting that Hyperion, one of the moons of Saturn, should deviate from its trajectory within 20 years [\cite{zurek1998decoherence}]! His solution to why this has not happened was the role played by environmental decoherence, which suppresses the quantum effects responsible for the breakdown of Ehrenfest correspondence. The role of chaos in the rate of decoherence was studied by Zurek and Juan Pablo Paz, who showed that Lyapunov exponents should determine how rapidly the system decoheres [\cite{paz2002environment}]. Furthermore, the connections of non-linear dynamics, chaos, and thermalization are at the cornerstone of statistical mechanics. How rapidly and under what conditions an isolated quantum system thermalizes is connected to the underlying chaos in the system dynamics.

{The study of quantum signatures of classical chaos involves a broad spectrum of overlapping research directions. One studies Hamiltonian systems whose classical analogues are chaotic to unravel the correspondence between quantum and classical theories. One way to see the signatures of chaos is to look at the statistical properties of the Hamiltonian spectra. The distribution of the difference between nearest eigenvalues (level spacing distributions) behaves differently for chaotic and integrable dynamics. If the classical analogue of the quantum system is chaotic, then the level spacing distribution follows that of a suitable random matrix ensemble [\cite{bohigas1984characterization}]. On the other hand, if classical dynamics is integrable, the level spacings follow a Poissonian distribution [\cite{Berry375}]}.
{Random matrix theory has been used to characterize and quantify some properties of chaos in quantum systems. Eugene Wigner pioneered the use of random matrices to model large nuclei [\cite{wigner55}]. He found that such heavy nuclei are so complicated that their Hamiltonians act like  random matrices. Some spectral properties of the system simply follow from the random matrix. This  carries over to the chaotic Hamiltonians too.}

The study of level statistics, semiclassical approximations of the spectrum, and connections to the periodic orbit theory have been of focus traditionally [\cite{Berry375, bohigas1971spacing, haake1991quantum, delande1986quantum, atas2013joint, bhosale2018scaling, tekur2018exact, tekur2018higher}].
{Studying the properties of eigenstates of the Hamiltonian (level statistics) and their localization can tell us a great deal about the system. However, the dynamics reveals interesting physics, like environment assisted decoherence and scrambling of information. Traditionally, there has been a stress on the ``energy domain" since the experimental toolkit to control quantum systems was missing. Hence, one could not perform an experiment in which the system was prepared in a pure state and then monitored with precision. With recent developments in atomic, molecular, and optical physics, and progress towards quantum simulators with superconducting qubits, this is now indeed possible.
	The study of quantum systems is propelled by experiments where focus is on the ability to control quantum systems [\cite{Chaudhary, poggi2020quantifying}], thermalization in closed quantum systems [\cite{Neill16}] and quantum simulations of chaotic and non-integrable Hamiltonians [\cite{sieberer2019digital, nmr}].}

	{Signatures of  chaos
	based on statistical spectral properties, such as
	nearest-neighbor spacing statistics [\cite{haake1991quantum}], may not work for systems with small Hilbert spaces, since statistical analysis may result in misleading conclusions for small sample sizes. Alternatively, one can study the dynamics of correlation functions in the system.  Ehrenfest correspondence gives us a time scale upto which quantum expectation values of observables agrees with their classical counterparts.
 It depends on the the effective Planck constant $h_{\text{eff}}$ of the systems and is inversely proportional to the size of the Hilbert space.
	For chaotic systems, the Ehrenfest correspondence time $E_f\sim \log(1/h_{\text{eff}})/\lambda_C$, where $\lambda_C$ is the classical Lyapunov exponent
	are very short. The quantum correlators have a classical correspondence only in this short period [\cite{shepelyansky1983some}].}

Quantum chaos also has a crucial role to play in quantum information processing. This is because, though quantum systems do not show sensitivity to initial states, they can show sensitivity to small changes in the Hamiltonian parameters [\cite{peres1984stability}]. This sensitivity presents challenges in simulating the quantum chaotic systems on various quantum platforms, especially in the face of hardware errors [\cite{chinni2022trotter}]. Moreover, in quantum control protocols, one has to reach a target state despite many-body chaos and unavoidable fluctuations in the control dynamics [\cite{tomsovic2023controlling}]. Therefore, the design of control protocols must consider the consequences of chaos. It is also worth noting that the sensitivity of quantum systems can be a resource in quantum parameter estimation protocols due to its relation with the quantum Fisher information.
Hence, understanding quantum chaos can lead to harnessing the properties of quantum systems to develop superior information processing devices for computation, communication, and metrology. On the other hand, quantum chaos can address several foundational questions regarding the quantum-to-classical transition, defining the quantum-classical border, and the emergence of classical chaos from the underlying quantum mechanics.

This review article aligns with the overarching context we have outlined so far. We do not attempt an exhaustive review of all the signatures of chaos listed in the quantum chaos literature. Rather, we focus on a conceptual understanding of chaos in quantum systems in Sections~\ref{qc:sec:kam} and~\ref{qc:sec:semiclassics}, starting from the mechanism of classical chaos. We give a summary of statistical signatures of chaos based on random matrix theory in section \ref{qc:sec:rmt}. We then proceed to two important dynamical quantifiers called out-of-time ordered correlators and Loschmidt echo. Sections~\ref{qc:sec:tomography}--\ref{qc:sec:noisy} are devoted to the signatures obtained from the tomography of an initially unknown state, which is relatively less popular in the literature. We review the effect of chaos in the information gain and the operator spread while performing tomography. The interplay between chaos and noisy errors in tomography is discussed in the final section before we conclude.  Since even the term ``quantum chaos'' can still confuse the uninitiated, we hope this review gives a flavour of the major research themes in the field. The relevance of understanding the effects of chaos in quantum systems is not merely of theoretical interest but of consequence in the anticipated quantum computing revolution.

\section{Classical Integrability to chaos --- via KAM theorem}\label{qc:sec:kam}
Integrability is a centuries-old concept and cornerstone of classical physics. A classical Hamiltonian system of $d$-degrees of freedom can be characterized by a $2d$-number of first-order differential equations involving pairs of canonically conjugate variables. The integrability is traditionally referred to as the exact solvability of these equations by means of standard integration techniques, thereby writing the evolution of phase space variables in terms of elementary mathematical functions of time [\cite{dumas2014kam}]. Whenever a direct integration is not feasible, the conventional approach is to seek solutions by changing variables via canonical transformations. However, whether and when such a transformation exists for the given Hamiltonian is a hard question to answer. In 1853, J. Liouville first provided a rigorous answer to this question, showing that the integrability requires at least $d$-number of independent constants of motion (COMs), which are in complete involution. The COMs are smooth functions over the phase space that do not change with time along the phase space trajectories, and the involution means that their Poisson brackets mutually vanish. It is to be noted that a system of $2d$ independent linear differential equations would require $2d-1$ COMs for complete solvability. Thanks to the symplectic structure of the Hamiltonian dynamics, only $d$-COMs are needed [\cite{babelon2003introduction, arnol2013mathematical}].
Then, the Hamiltonian can be transformed into a new set of action-angle variables, where the COMs play the role of the actions, and the angle coordinates remain cyclic. If $\{I_i\}_{i=1}^{d}$ denote the action variables and $\{\theta_i\}_{i=1}^{d}$ are the corresponding angle variables, Hamilton's equations of motion are given by
$I_i(t)=I_i(0)=\text{const}$, and $\theta_i(t)=(\omega_i t+\theta_0)\mod 1 $, where $\omega_i=\dfrac{\partial H(I_1, I_2, \cdots, I_d)}{\partial \theta_i}$ are interpreted as characteristic frequencies. Fixing each of the COM to a constant value results in a $d$-dimensional surface in the $2d$-dimensional phase space. This surface has the properties of a $d$-torus and is usually termed an invariant torus --- any trajectory set out on this torus traverses on it forever with the characteristic frequencies. These tori are said to be resonant if the trajectories always return to their initial positions after a certain time. Otherwise, if the trajectories never return to their initial conditions, such tori are called non-resonant. The corresponding trajectories are usually referred to as quasi-periodic. When the Hamiltonian is non-degenerate, meaning the characteristic frequencies are non-linear functions of the actions, resonant tori are distributed among non-resonant ones in a manner analogous to the distribution of rational numbers among irrational numbers on the real line $(\mathbb{R})$. Non-degeneracy is crucial in establishing the stability of the integrable systems against small generic perturbations. While integrable systems are generally scarce in nature, they still accurately describe much of the physical world as we know it. Notable examples of these systems include Kepler's two-body problem, the harmonic oscillator, and Euler tops [\cite{reichl2021transition}].

\subsection{Kolmogorov-Arnold-Moser stability}

In the early twentieth century, mathematicians and physicists actively investigated the robustness of integrable systems in the presence of weak perturbations. Suppose $H(I)$ denotes the initial integrable Hamiltonian in the actin-angle coordinates. Then, the perturbed Hamiltonian will take the form $H'(I, \theta)=H(I)+\varepsilon f(I, \theta, t)$, where $\varepsilon$ is the perturbation strength and $f(I, \theta, t)$ denotes the perturbation. Then, this pertinent question was asked: \textit{What happens to the conserved quantities when an integrable system is subjected to a smooth generic and weak perturbation that preserves the symplectic structure of Hamilton's equations of motion?}. This is equivalent to asking if the perturbed system admits new COMs derived from the perturbative expansion of the original system's COMs.
This problem was initially tackled by Poincaré, who observed that the presence of the resonant tori leads to the divergence of the perturbative expansion [\cite{poschel2009lecture}]. The sketch of this result involves seeking a generator $(\mathcal{\eta})$ of a symplectic transformation, which aims to convert the perturbed Hamiltonian into a new set of action-angle variables $\{(J_i, \phi_i)\}_{i=1}^{d}$ such that the final Hamiltonian remains free of $\phi_i$s up to the first order in the perturbation strength. The result further involves expanding both the generator and the perturbation in the Fourier series, subsequently leading to a relation between the Fourier coefficients of the same: $\eta_{K}(J)=-\dfrac{f_{k}(J)}{(2\pi i)(K.\hat{\omega})}$, where $K\in\mathbb{Z}^{d}-\{\hat{0}\}$ and $\hat{\omega}$ is the vector of characteristic frequencies. The Fourier coefficients diverge whenever \( K \cdot \hat{\omega} = 0 \), which is indeed the case for resonant tori. Additionally, even when the tori are not resonant, there are situations where \( K \cdot \hat{\omega} \) takes very small values, resulting in the non-convergence of the Fourier series expansion of the generator. This result became widely known as the \textit{small-devisor problem}. A naive interpretation of this result without further examination implies that integrable systems are generally unstable under perturbations and tend to become ergodic even when the perturbation is small. Moreover, it indicates that, in general, any generic system is non-integrable [\cite{genecand1993transversal, markus1974generic, zehnder1973homoclinic}]. However, this interpretation was later proven incorrect, although Poincaré's result itself was not false but rather an incomplete solution. Later advancements due to Kolmogorov, Arnold, and Moser revealed that the integrable systems, under certain conditions, are indeed stable. A definitive set of results, collectively known as the Kolmogorov-Arnold-Moser (KAM) theorem, was formulated to establish this stability, ultimately resolving the problem of the stability of integrable systems [\cite{arnold2009proof, kolmogorov1954conservation, moser1962invariant, moser1967convergent, dumas2014kam, Moser+2001, poschel2009lecture}].

The first result of the KAM theorem was due to Kolmogorov, who adopted a different approach to study the small-divisor problem. Recall that the non-resonant tori occupy the phase space with a measure of one in non-degenerate systems, while the resonant tori only constitute a measure zero set. Instead of directly examining the generator function over the entire phase space, Kolmogorov was more interested in studying the stability of individual non-resonant tori and, consequently, the quasiperiodic trajectories over them. This prompted him to study a special set of invariant tori, excluding the resonant and the near-resonant tori. This set is characterized by the frequency vectors as $\mathcal{M}\equiv\{\omega\in \mathbb{R}^{d}| |K\cdot \omega|\geq \alpha/|K|^{\tau}\text{ for all }K\in\mathbb{Z}^{d} \text{ and }K\neq \hat{0}\}$, where $|K|=|K_1|+\cdots +|K_{d}|$, $\alpha>0$, and $\tau>n-1$. It turned out that the invariant tori corresponding to this set are highly non-resonant. Then, the Fourier series expansion of the generating function converges on this set, establishing the stability of the non-resonant tori in the phase space. Under weak perturbations, these tori get slightly deformed. This indicates that the non-degenerate integrable systems generally are stable under perturbations [\cite{arnold2009proof, kolmogorov1954conservation, moser1962invariant, moser1967convergent, poschel2009lecture, reichl2021transition}].
Moreover, this set constitutes the full measure over the phase space while the complementary set with resonant and near-resonant tori constitutes measure zero in the phase space. This result was further refined and alternative proofs were provided by Arnold and Moser. The KAM theorem enables the application of perturbation theory to study the dynamics of perturbed integrable systems, which is often applicable to real-world systems.

\subsection{Routes to chaos}
\textbf{KAM route to chaos:}
When the perturbation strength is weak enough, the KAM theorem ensures the regularity of the typical (non-degenerate) near-integrable systems. As the perturbation strength increases, the resonant tori break first. The non-resonant tori follow the resonant ones as the perturbation is further increased. Larger perturbation strengths inevitably lead to the breaking of all invariant tori, rendering the system completely non-integrable. Most of the physical systems existing in nature are generally non-integrable. Examples include the famous three-body problem, double pendulum, and anharmonic oscillators. When no conserved quantities are present, these systems can exhibit ergodic properties. This means that a single phase-space trajectory can fill the entire phase-space region as it evolves indefinitely over time. However, it is important to note that the non-integrability itself is not a sufficient condition for ergodicity, and the latter is slightly a stronger condition for chaos than the former. The following hierarchy characterizes various levels of ergodicity in the dynamical systems [\cite{cornfeld2012ergodic, halmos2017lectures, sep-ergodic-hierarchy}]:
    \begin{equation*}
\text{Bernoulli}\subset\text{Kolmogorov}\subset\text{Strong mixing}\subset\text{Weak mixing}\subset\text{Ergodic}.
\end{equation*}

Recall that the sensitive dependence on the initial conditions is one of the three main characteristics of chaotic systems. Let $\hat{X}(0)$ denote an initial condition of a phase space trajectory corresponding to an arbitrary chaotic system, and $\hat{X}(t)$ be its location after $t$-time steps. Then, another trajectory with a slightly different initial condition $\hat{X}(0)+\delta \hat{X}$ shows an exponential separation from the previous trajectory as it evolves, i.e., $\delta \hat{X}(t)/\delta \hat{X}(0)\sim e^{\lambda_{C} t}$, where $\lambda_{C}$ is the maximum positive Lyapunov exponent. For chaotic systems, the maximum Lyapunov exponent is always positive. In the hierarchy, the Bernoulli and Kolmogorov systems display chaotic behavior.

\textbf{Non-KAM route to chaos:}
It is known that the generic integrable systems are KAM stable. However, the KAM theorem itself relies on a few key assumptions. For instance, the theorem assumes that the unperturbed Hamiltonian is non-degenerate. Here, non-degeneracy means that the Hamiltonian can be expressed as a nonlinear function of only the action variables. Additionally, the frequency ratios must be sufficiently irrational. If these conditions are not met, the phase space tori are likely to break at any finite perturbation, leading to structural instabilities. Near these instabilities, which are also called resonances, the system's integrability gets completely lost. Most integrable systems meet the KAM conditions. However, there exists a class of systems known as non-KAM systems that do not follow the typical KAM route to non-integrability [\cite{sankaranarayanan2001quantum, sankaranarayanan2001chaos}]. These non-KAM systems exhibit large-scale structural changes at resonances in the presence of perturbations. In the classical phase space, such resonances are often linked to the breaking of invariant tori and the creation of stable and unstable phase space manifolds. This mechanism can lead to diffusive chaos even with very small perturbations. Consequently, non-KAM systems are highly sensitive to small changes in system parameters at resonances. The harmonic oscillator Hamiltonian is degenerate and serves as an example of non-KAM integrable systems.

\section{From classical to quantum chaos via semi-classics}\label{qc:sec:semiclassics}

How does chaos manifest itself in the quantum world? Characterizing quantum chaos has been a contentious issue given the often-stated fact that classical dynamics can be nonlinear, whereas unitary quantum dynamics is linear.  A deeper analysis, nonetheless, reveals the dynamical signatures of chaos in quantum systems and raises fundamental questions regarding dynamical systems and their properties as described by quantum and {classical mechanics [\cite{haake1991quantum, Gutzwiller90}]}, which we discuss next.

The field of quantum chaos deals with some key questions:
\begin{enumerate}
\item Given a classically chaotic system, what can we say about the corresponding quantum systems, e.g. the energy level statistics, properties of eigenstates, correlation functions, and more recently, quantum correlations and operator spreading.
\item  Since the underlying reality of this universe is quantum, how does the classical chaos and the ``butterfly effect" arise out of the underlying quantum mechanics?
\item What are the consequences of chaos at the quantum level for quantum information processing and quantum simulations?

 \end{enumerate}
 These questions are closely related. However, the first question deals mainly with finding the signatures of chaos by studying the properties of the quantum Hamiltonian, while the second concerns with the dynamical behaviour of quantum states and the emergence of classically chaotic behaviour.

 One of the  first steps in addressing question (1) was taken by Gutzwiller~[\cite{gutzwiller1970energy}] by developing the trace formula.  The trace formula relates the density of states of the quantum system in the semiclassical regime to the properties of the classical periodic orbits.  Another central result of quantum chaos is the connection with the theory of random matrices [\cite{haake1991quantum}].  In the limit of large Hilbert space dimensions (small $\hbar$), for parameters such that the classical description of the dynamics shows global chaos, the eigenstates and eigenvalues of the quantum dynamics have the statistical properties of an ensemble of random matrices.  The appropriate ensemble depends on the properties of the quantum system under time-reversal [\cite{haake1991quantum}].
 {In this direction an important quantum signature of chaos was obtained by Bohigas and collaborators [\cite{bohigas1984characterization}]}, describing the spectral statistics of quantum Hamiltonians whose classical counterparts exhibit complete chaos using random matrix theory.

Semiclassical methods are powerful techniques used in quantum mechanics to analyze systems that are on the boundary between classical and quantum behavior. These methods provide approximations that combine elements of both classical and quantum mechanics, allowing researchers to understand quantum phenomena using classical concepts. Semiclassical approximations are particularly useful in the study of quantum chaos, where the underlying classical system exhibits chaotic dynamics.

In thinking about this, let us recall how classical dynamics appears in quantum formalism.
\begin{enumerate}
\item The Eikonal ansatz for the wave function, giving the WKB approximation and rigor to the ``old quantum mechanics" of Bohr, Sommerfeld, and Einstein which related the ``stationary states" to ``quantized action".
\item The Feynman path integral, which relates the quantum propagator to the integral over phase factors of ratios of the ``action to $\hbar$".
\item The Wigner-Weyl representation -- known in modern parlance as the ``coherent state" or ``phase space" representation.
\item The Gutzwiller trace formula, mentioned above, is a central result in semiclassical analysis and is particularly important for quantum chaos. It relates the density of states (quantum energy levels) of a quantum system to the sum over periodic orbits of the corresponding classical system.
This formula demonstrates how quantum mechanical quantities (like the energy spectrum) can be approximated by sums over classical trajectories, especially in systems where classical trajectories are chaotic.
\end{enumerate}
All of these are ways to see some form of the ``classical limit" of quantum mechanics.  The Eikonal ansatz shows the relationship of the phase of the wave function to Hamilton's Principle function (action integral) in the ``$\hbar \rightarrow 0$" limit, and lets us see classical trajectories as the ``ray optics" of wave mechanics (appropriate when the wavelength is short compared to the potential, so the particle nature dominates over the wave nature).  The standard argument about the Feynman path integral is, that in the semiclassical limit, where $S>>\hbar$, only the terms near the classical path survive, since variations of the action are stationary.  This is only possibly true in the large action limit.  Clearly, nonclassical dynamics like tunneling can be and is the dominant dynamics, e.g. a double well tunneling near the ground state.  From the phase-space representation, we see how the generator of dynamics (the Moyal bracket) reduces to the Poisson bracket in the $\hbar \rightarrow 0$ limit.

{Traditionally, quantum chaos   has mostly focussed on (1) and (2) [\cite{Gutzwiller90}].}  Moreover, a majority of that work is about time independent properties, like Green's functions and density of states, for systems described by a classical-like kinetic energy and potential energy. The starting point is the Van-Vleck semiclassical propagator, originally written down in 1928.  This can be derived from exact (non-relativistic) quantum mechanics using WKB or Feynman based of the approximation of ``stationary phase". Gutzwiller used the Van-Vleck formula to arrive at the semiclassical Green's function, whose trace is the density of states.  This is the trace formula which relates the density of states in the semiclassical regime to the properties of the classical periodic orbits.

The semiclassical analysis of the quantum mechanical evolution is based on the mentioned van Vleck-Gutzwiller propagator, which provides the asymptotic form of the time-evolution operator through its matrix elements,
\begin{equation}
\label{qc:eq:JD2}
\langle \psi({\rm final})|\hat{U}(t)|\psi({\rm initial})\rangle\sim \sum_{\gamma}A_{\gamma}{\rm e}^{\frac{i}{\hbar}R_{\gamma}}
\end{equation}
yielding the probability amplitude of the quantum process that takes an initial state into a final one at given time $t$, as a sum over the possible paths (histories) $\gamma$ that satisfy the classical equations of motion. Quantum mechanical aspects enter here in the fact that the propagator represents a complex amplitude (and therefore describe interference phenomena), but the quantities involved in its calculation (the prefactors $A_{\gamma}$ and the actions $R_{\gamma}$) are purely classical.

Traditional quantum mechanics has a strong focus about the time-independent Schr\"{o}dinger's equation -- things like energy spectra, eigenstates, cross-sections. Of course, all information about dynamics is encoded in the properties of the stationary states.   Similarly, studying the properties of the the stationary states (level statistics), localization of eigenstates, etc., can give us a great deal of insight, but the actual dynamics often has surprises, e.g., the idea of decoherence and coherent control. With the advent of controlling quantum systems, evolving and measuring them, semiclassical formalism have a crucial import towards dynamical aspects of many body physics and chaos.

Many body quantum systems are usually non-integrable and therefore potentially chaotic. For example, one may try and understand the collective behavior of an ensemble of interacting identical particles that, in the classical limit, can potentially exhibit chaos. There has been a major thrust trying to understand the issues involving thermalization, irreversibility, equilibration and coherent backscattering and effects of quantum interference in such systems. A major motivation currently is to simulate these systems on a quantum machine and on the related issues involving quantifying complexity of these simulations, benchmarking simulations in the presence of noise, error mitigation and exploring connections to chaos [\cite{Neill16, Eisert2015, Rigol2008, engl2016semiclassical, ThomasPrl2014, Gogolin_2016, Linden2009PRE, Engl2015PRE, Popescu2006}].

\section{Random matrix theory and universal ensembles} \label{qc:sec:rmt}
In the 1950s, while studying complex heavy nuclei, Eugene Wigner noticed that their spectral fluctuations could be modeled using the eigenvalues of random symmetric matrices with elements drawn independently from the Gaussian distribution $\sim\mathcal{N}(0, 1)$. Essentially, he suggested that the spectra of the complex nuclei share statistical features with the spectra of the random Gaussian symmetric matrices. This idea sparked a widespread development of RMT in subsequent years [\cite{mehta2004random}], which finds applications across various branches of physics including atomic and nuclear physics [\cite{weidenmuller2009random, mitchell2010random}], statistical mechanics [\cite{forrester2010log}], condensed matter physics [\cite{beenakker1997random}], and, notably, quantum chaos [\cite{haake1991quantum}] and quantum information theory [\cite{collins2016random}]. In the context of quantum chaos, this field was further advanced with the works of Dyson, who formalized the notion of Gaussian ensembles and classified them into three different ensembles, namely, Gaussian unitary ensemble (GUE), Gaussian orthogonal ensemble (GOE), and Gaussian symplectic ensemble (GSE) [\cite{porter1965statistical}]. The corresponding probability distribution functions of these ensembles are given by
\begin{equation}
  \setlength{\arraycolsep}{0pt}
  P(H) = \left\{ \begin{array}{ l l }
    &{} e^{-n\text{Tr}(H^2)/2}/\mathcal{N}_{\text{GUE}}\quad \text{($H$ is complex Hermitian)}\\
    &{} e^{-n\text{Tr}(H^2)/4}/\mathcal{N}_{\text{GOE}}\quad \text{($H$ is real symmetric)} \\
    &{} e^{-n\text{Tr}(H^2)}/\mathcal{N}_{\text{GSE}} \quad \text{($H$ is Hermitian quaternionic)}
  \end{array} \right.
\end{equation}
The probability measure over GUE is invariant under arbitrary unitary transformations, i.e., $P(H)=P(u^{\dagger}Hu)$ for any $u\in U(d)$, where $U(d)$ is the $d$-dimensional unitary group. Similarly, GOE and GSE are invariant under orthogonal and symplectic transformations, respectively. The matrices drawn from these ensembles display universal spectral characteristics. In particular, the eigenvalues of these matrices repeal each other so that the probability of finding a pair of eigenvalues close to each other is very small. This is evident from the joint distribution function of the eigenvalues, which takes the following form [\cite{mehta2004random}]:
\begin{equation}
P(\lambda_{1}, \lambda_{2}, \cdots, \lambda_{d})= \dfrac{1}{\mathcal{N}_{\beta}}\exp\left\{-\dfrac{1}{2}\sum_{i=1}^{d}\lambda^2_{i}\right\}\prod_{j<k}\left| \lambda_{j}-\lambda_{k}  \right|^{\beta} ,
\end{equation}
where
\begin{equation}
\mathcal{N}_{\beta}=(2\pi)^{d/2}\prod_{j=1}^{d} \dfrac{\Gamma(1+j\beta/2)}{\Gamma(1+\beta/2)}.
\end{equation}
and $\beta=1, 2$ and $4$ correspond to GOE, GUE and GSE. The eigenvalues in the above expression are arranged in descending order, i.e., $\lambda_1\geq \lambda_2\cdots\geq\lambda_d$. The probability of having two identical eigenvalues is clearly zero. While the original purpose of RMT was to study the properties of heavy nuclei, it was later conjectured that quantum chaotic systems display spectral properties resembling those of one of these ensembles, depending on whether the system possesses time-reversal symmetry [\cite{bohigas1984characterization}]. To be more specific, if $s$ denotes a random variable corresponding to the distance between two nearest neighbor eigenvalues of a matrix chosen randomly from the Gaussian ensembles, its probability density is given by $P(s)\propto s^{\beta}e^{-A_\beta s^2}$, where $A_\beta=\left[\dfrac{\Gamma((\beta+2)/2)}{\Gamma((\beta+1)/2)}\right]^2$. If the given Hamiltonian is not time-reversal symmetric, the spectral statistics follow that of the GUE. In contrast, the GOE ($T^2=1$) and the GSE ($T^2=-1$) admit the time-reversal symmetry, where $T$ is the time-reversal operator.

Following the above classification, Dyson further introduced three analogous unitary ensembles [\cite{dyson1962threefold}], namely circular unitary ensemble (CUE), circular orthogonal ensemble (COE), and circular symplectic ensemble (CSE) based on their properties under time-reversal operation. While the Gaussian ensembles are suitable for modeling time-independent systems, the circular ensembles are necessary for modeling time-dependent systems, particularly Floquet systems. The CUE encompasses all unitary matrices from the unitary group $U(d)$, i.e., CUE $\cong U(d)$, and hence a group. On the other hand, the COE consists of the symmetric unitaries, i.e., for any $u\in\text{COE}(d)$, we have $u^{T}=u$. it is to be noted that, unlike the CUE, the COE does not form a group. Moreover, for any $u\in \text{CUE}(d)$, $u^{T}u\in \text{COE}(d)$. The circular ensembles provide an accurate description of the chaotic time-dependent quantum systems.

RMT description of quantum chaos has been immensely successful. Besides, the systems whose classical limits give rise to regular dynamics have also been studied extensively by the quantum chaos community in RMT context. In their seminal paper, Berry and Tabor [\cite{berry1976closed}] conjectured that the eigenvalues of the quantum systems with regular classical limits show no correlations among them. They behave as if they are identical and independently distributed (\textit{iid}) random variables. If $s$ is a random variable describing the spacing distribution between two adjacent levels of the Hamiltonian, the probability density of $s$ follows $P(s)=e^{-s}$. In the case of time-dependent systems (Floquet), the eigenphases of the unitary behave as if they were drawn uniformly at random from the unit complex circle.

\section{The Many Facets of Quantum Chaos}
Quantum chaos aims to understand the emergence of chaos and unpredictability in quantum systems. As initially proposed by Michael Berry, one way to tackle this problem is to study quantum systems having chaotic classical limits [\cite{berry1989quantum}]. Quantum mechanically, the evolution of an isolated system is given by an arbitrary unitary operator. When two different quantum states evolve under the same unitary, the distance between them remains constant throughout the evolution. This renders a naive generalization of the definition of chaos \footnote{Recall that classical chaos is characterized by the rate of separation of two nearby trajectories in the phase space} to the quantum regime meaningless. Hence, searching for suitable signatures of quantum chaos through other means became necessary. Asher Peres, in his seminal paper, introduced Loschmidt echo as a diagnostic tool for chaos in quantum systems [\cite{peres1984stability}] \footnote{Note that an experimental implementation of the Loschmidt echo was done way before it found applications in quantum chaology [\cite{hahn1950spin}].}. The Loschmidt echo measures the overlap between a quantum state that evolved forward in time under a given Hamiltonian ($H$) and then evolved backward in time under a perturbed or modified Hamiltonian ($H'$), expressed as $|\langle\psi |e^{iH't}e^{-iHt} | \psi\rangle|^2$. Subsequently, this quantity has been extensively studied across various physical settings, including classical limits, to understand its behavior in both chaotic and regular systems [\cite{jalabert2001environment, jacquod2001golden, cerruti2003uniform, gorin2006dynamics, Goussev:2012, prosen2002stability}].

Around the time Asher Peres proposed the Loschmidt echo, Bohigas, Giannoni, and Schmit (BGS) conjectured that quantum systems with chaotic classical limits adhere to Wigner-Dyson statistics [\cite{bohigas1984characterization}]. on the other hand,  the level spacings follow Poisson statistics for the quantum systems with regular classical limits due to the absence of level repulsions [\cite{berry1976closed}].
Shortly afterward, a dynamic measure called spectral form factor (SFF) was studied as a probe for quantum chaos [\cite{haake1991quantum}], which complemented the BGS conjecture in examining quantum chaos. The SFF is expressed as $\langle |\text{Tr}(e^{-iH})|^2 \rangle$, where the quantity within the angular brackets is averaged over statically similar system Hamiltonians. Like the level spacing statistics, the SFF shows universal behavior for chaotic quantum systems. In addition, various other related measures, including the average level spacing ratio [\cite{atas2013distribution}], have been extensively used to investigate the onset of chaos in both single-body and many-body quantum systems, regardless of the existence of classical limits. While extremely useful in probing quantum chaos, their applicability is often limited due to the presence of symmetries and other aspects. For instance, one must ensure the system is desymmetrized while dealing with spectral statistics in systems with symmetries [\cite{tekur2020symmetry}]. On the other hand, the spectral form factor is not self-averaging [\cite{prange1997spectral}]. Hence, physicists have sought to identify various alternative probes of quantum chaos.

With the advent of quantum information theory, the focus has shifted to dynamical correlation functions, especially in the many-body context. These measures are based on the spread of quantum information during the evolution of a local operator (or state) in the Hilbert space.
A local operator in a many-body system grows in its support when it evolves under a chaotic unitary. The operator becomes delocalized and develops overlap with most of the many-body Hilbert space [\cite{ope1}]. The scrambling of quantum information is a probe to quantum
 chaos, nonintegrability, and thermalization in many-body quantum systems [\cite{deutsch1991quantum, srednicki1994chaos, tasaki1998quantum, Rigol2008, rigol2010quantum, torres2013effects}]. Operator scrambling is not accessible to local measurements, as the information is delocalized. The study of operator spreading spans over many fields, including
  black hole physics [\cite{hayden2007black, sekino2008fast, pawan, shenker2, mcginley2022quantifying}], holography [\cite{bhattacharyya2022quantum}], integrable systems [\cite{xu2020does, rozenbaum2020early, pilatowsky2020positive}], random unitary circuits [\cite{nahum2018dynamics, ope2, ope4, ope5}], quantum field theories [\cite{roberts2015diagnosing, stanford2016many, chowdhury2017onset, patel2017quantum}], and chaotic spin-chains [\cite{luitz2017information, heyl2018detecting, lin2018out, geller2022quantum}].
Operator spreading is a definitive signature of chaos in many systems [\cite{moudgalya2019operator, omanakuttan2023scrambling}].
\section{Dynamical signatures of chaos} \label{qc:sec:dynamical}
Two important tools to study dynamical signatures of chaos are the Loschmidt echo and the out-of-time-ordered correlators~(OTOCs).  Loschmidt echo captures the sensitivity of the dynamics to perturbations [\cite{hahn1950spin, peres1984stability, jalabert2001environment}], while OTOC is a measure of quantum information scrambling [\cite{unscrambling, shenker2}]. These two quantities are closely related [\cite{yan2020information}], and both employ imperfect time-reversal of the quantum system.
In quantum mechanics, time-irreversibility arises from the non-controllability of the Hamiltonian [\cite{peres1984stability}]. This contrasts with classical mechanics, where irreversibility arises because of the  mixing and coarse-graining.  No system is completely isolated from the environment. The environmental perturbations on the Hamiltonian affects a chaotic system much more than a regular one, leading to distinctive dynamics.

\subsection{Loschmidt Echo}
The fact that macroscopic systems follow an arrow of time despite the underlying physical laws being perfectly reversible caused a lot of trouble to scientists in the nineteenth century. Loschmidt thought that the reversal of dynamics should be achievable by reversing the sign of velocities. However, Boltzmann refuted it soon after, noting that it is practically impossible [\cite{stephen1966brush}]. Reversing the dynamics of a system would require perfect knowledge of its initial conditions, and it is practical only for systems with small degrees of freedom.

Let us say our system is a large number of gas molecules in a container, expanding into its environment. To reverse this dynamics, one would require the initial knowledge of all the molecules perfectly. Even a slight difference in the initial knowledge of one of the molecules will lead to the disequalization of time very quickly. Not just that, no system is truly isolated in real life. There are always interactions with the environment, which has a large number of degrees of freedom. Imperfect knowledge along with environmental interactions establish an arrow of time for the system. These imperfections can be modeled as a perturbation to the system Hamiltonian. Then the difference in the overlap between the forward evolution and the backward evolution of the system is called Loschmidt echo. It is defined as $F(\tau)=\lvert\bra{\psi_0} e^{iH'\tau/\hbar}e^{-iH\tau/\hbar}\ket{\psi_0}\rvert^2,$ where $\ket{\psi_0}$ is the state undergoing evolution for a time $\tau.$

Echo acts as a measure of sensitivity to perturbations. In the absence of perturbations, Loschmidt echo attains the maximum  value of one. The presence of imperfections leads to decay from there. This  immediately suggests that the Loschmidt echo must be closely connected with the decoherence phenomena. The coupling of quantum systems with the environment causes decoherence. It is the process by which the quantum behavior is lost from the system. The connection between echo dynamics and decoherence has been established and the former has been used to quantify the latter [\cite{zurek2001sub, cucchietti2003decoherence, cucchietti2004universality}].

Loschmidt echo is studied in various  fields of physics, including quantum chaos [\cite{Goussev:2012, gorin2006dynamics}], quantum computation [\cite{georgeot2001stable, georgeot2002quantum, frahm2004quantum, garcia2008shor}], quantum phase transition [\cite{andraschko2014dynamical, zheng2008loschmidt, vanhala2023theory}], quantum thermodynamics [\cite{chenu2018quantum, chenu2019work}], elastic waves [\cite{lobkis2003coda, gorin2006scattering}], etc. It was first implemented experimentally in NMR systems [\cite{hahn1950spin}]. The time-reversal was achieved using a radio frequency pulse. Perfect reversal is hampered by pulse imperfections and environmental interactions, which act as perturbations.

Echo decay can be used to diagnose chaos in quantum systems. The behavior of the Loschmidt echo depends on the initial state, the underlying dynamics, and the perturbation applied. For single-particle quantum systems whose classical limit is chaotic, the Loschmidt echo dynamics is well-understood [\cite{shepelyansky1983some, jalabert2001environment, jacquod2001golden, cerruti2003uniform}]. Its typical behavior with respect to time and perturbation strength are as follows. At short times, echo decays parabolically, followed by an asymptotic decay at intermediate times. The type of asymptotic decay is dependent on the perturbation strength. For small perturbations, the decay is Gaussian, whereas, for stronger perturbations, the echo slumps exponentially. The functional form of exponential decay is further dependent on whether the perturbation is global or local. This regime is followed by a saturation region at long times.

\subsection{Out-of-time ordered correlators}

Out-of-time-ordered correlators (OTOCs) are a powerful tool for understanding the scrambling of quantum information, quantum chaos, and thermalization processes in many-body quantum systems. Their role in connecting quantum information theory, statistical mechanics, and quantum gravity makes them a fascinating topic in modern theoretical physics. In classical chaos, sensitivity to initial conditions is characterized by the Lyapunov exponent, which quantifies the exponential growth of small perturbations in phase space. An analogous concept in quantum systems is the growth rate of OTOCs.

\begin{figure}[htbp]
    \centering
\includegraphics[width=0.8\linewidth]{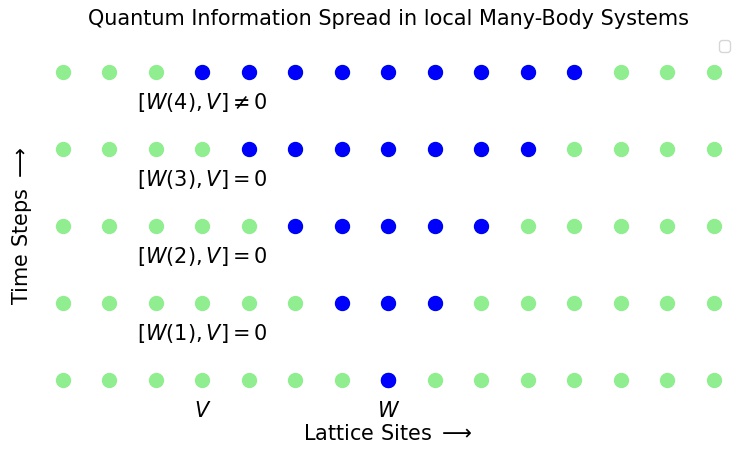}
    \caption{Schematic illustrating how information propagates in a local many-body quantum system with nearest neighbor interactions. }
    \label{qc:fig:scramb1}
\end{figure}

The OTOCs were initially introduced in the context of superconductivity [\cite{larkin}] and have recently gained renewed interest in the studies of quantum information scrambling [\cite{ope2, ope1, ope4, ope5, lin2018out, shukla2022out}], quantum chaos [\cite{chaos1, pawan, seshadri2018tripartite, lakshminarayan2019out, shenker2, moudgalya2019operator, omanakuttan2019out, manybody2, chaos2, prakash2020scrambling, prakash2019out, varikuti2022out, markovic2022detecting, PhysRevE.109.014209, martinez2023stochastic}], many-body localization [\cite{manybody3, manybody4, manybody1, huang2017out}] and holographic systems [\cite{shock1, shenker3}] due to their connections with various quantities in those respective disciplines. Given two arbitrary Hermitian and/or unitary operators $W$ and $V$, the out-of-time-ordered commutator function in an arbitrary quantum state $\rho$ can be evaluated as follows:
\begin{equation}\label{qc:commutator}
C_{\rho, \thinspace WV}(t)=\text{Tr}\left(\rho \left[W(t), V\right]^{\dagger}\left[W(t), V\right]\right),
\end{equation}
where $W(t)=\hat{U}^{\dagger}(t)W\hat{U}(t)$ denotes the Heisenberg evolution of the operator $W$ under the evolution generated the system Hamiltonain. For the numerical and the experimental perspectives, it is often convenient to consider $\rho$ to be maximally mixed, i.e., $\rho=\mathbb{I}/d$, where $d$ is the Hilbert space over which $\rho$ is supported. It is also natural to take $W$ and $V$ to be Hermitian if one is interested in seeing classical correspondence of the OTOCs with the maximum Lyapunov exponent. In this case, when expanded, the commutator function in Eq. (\ref{qc:commutator}) contains a two-point and a four-point correlator:
\begin{equation}
 C_{WV}= \dfrac{1}{d}\left[ \text{Tr}\left(W^2(t)V^2\right)-\text{Tr}\left( W(t)VW(t)V \right) \right].
\end{equation}
Note that we have omitted $\rho$ from the subscript on the left-hand side of the above expression. Due to the unusual time ordering, the four-point correlator is usually referred to as the OTOC. The behavior of $C_{WV}(t)$ depends predominantly on the four-point correlator. Therefore, the terms commutator function and OTOC are frequently used interchangeably to refer to the same quantity, $C_{WV}(t)$.

One of the primary reasons for the OTOCs to gain so much popularity is that it has a direct classical correspondence with the maximum classical Lyapunov exponent. In particular, if the given quantum system has a smooth classical limit, then for an appropriate choice of the initial operators, the OTOCs follow the correspondence principle with the maximum Lyapunov exponent. To understand this, first consider the position and the momentum operators $\hat{X}$ and $\hat{P}$. In the semiclassical limit ($\hbar\rightarrow 0$), the commutators get replaced by the Poisson brackets. One can then see that $C_{XP}(t)|_{\hbar\rightarrow 0} = \{ X(t), P \}^2=(\delta X(t)/\delta X(0))^2\sim e^{2\lambda_C t}$, where $\lambda_C$ is the maximum Lyapunov exponent of the system under consideration. If a system is chaotic, then $\lambda_C$ is positive. Then the correspondence principle implies that for an appropriate choice of the initial operators, the OTOCs of a quantum system, whose classical limit is chaotic, grow exponentially over a short time period. The time period over which the correspondence principle holds is referred to as Ehrenfest’s time $t_{\text{EF}}$. Note that $t_{\text{EF}}$ depends on the dynamics of the system [\cite{schubert2012wave, rozenbaum2020early, jalabert2018semiclassical, chen2018operator}]. It is now well known that for single particle chaotic systems, the Ehrenfest time $t_{\text{EF}}$ scales logarithmically with the effective Planck constant (or equivalently the Hilbert space dimension) and inversely with the maximum Lyapunov exponent of the corresponding classical limit --- $t_{\text{EF}}\sim \ln(1/\hbar_{\text{eff}})/\lambda_C$. For the time scales beyond $t_{\text{EF}}$ ($t>t_{\text{EF}}$), the corrections to the OTOC arising due to the finiteness of $\hbar$ become non-trivial and cause breakdown of the corresponding principle. In this regime, the OTOC saturates to a finite value depending upon the system Hilbert space dimension. Many studies have shown that the early-time exponential growth rate of OTOCs matches well with the maximum Lyapunov exponent of the classical limits. However, it is important to note that exponential growth does not always indicate true quantum as shown in recent studies [\cite{pappalardi2018scrambling, hashimoto2020exponential, pilatowsky2020positive, xu2020does, hummel2019reversible, steinhuber2023dynamical}]. This is justified as the positive Lyapunov exponent alone doesn't imply chaos even in the classical limit, as mentioned in the introduction. Only by carefully treating both the short-time and the long-time dynamics of the OTOCs can one verify whether the underlying quantum system is truly chaotic or not.

An interesting fact about OTOCs is that it has intriguing connections to various other probes of quantum chaos and several other quantum information theoretic quantities. For instance, in a bipartite system, when the initial operators are Haar unitary operators and act on disjoint subsystems, then the OTOC, averaging over all the local, boils down to the linear operator entanglement of the time evolution operator [\cite{styliaris2021information, zanardi2021information}]. To be specific, if one writes the operator Schmidt decomposition for the time evolution operator as $U(t)=\sum_{j=1}^{d}\sqrt{\lambda_{j}(t)}M^{A}_{j}(t)\otimes N^{B}_{j}(t)$, where $\{M^{A}_{j}(t)\}$ and $\{N^{B}_{j}(t)\}$ denote the set of trace orthonormal operators acting on the respective Hilbert spaces and $\{\lambda_{j}\}$s denote the Schmidt coefficients. Then, the average OTOC can be written as
\begin{equation}
 \int_{u, v\in U(d)}d\mu(u) d\mu(v) C_{uv}(t)=1-\dfrac{1}{d^2}\sum_{j=1}^{d}\lambda^2_{j}(t).
\end{equation}
This relation persists even when the Haar random unitaries are replaced with random Hermitian operators chosen at random from the Gaussian ensembles [\cite{varikuti2022out}]. Apart from this, the OTOCs further share connections with other quantum chaos probes, such as tripartite mutual information [\cite{pawan}], quantum coherence [\cite{anand2021quantum}], and Loschmidt echo [\cite{yan2020information}]. Additionally, OTOCs have been explored in the deep quantum regime, where signs of short-time exponential growth have still been observed [\cite{PG_2021}]. For a detailed comparison between OTOCs and observational entropy, a newly introduced concept for studying the thermalization of closed quantum systems, see Ref. [\cite{pg2022witnessing}] and also [\cite{vsafranek2019quantum, vsafranek2019quantum1}].

In many-body quantum systems, the growth of OTOC is connected to how an initially localized operator spreads through the different degrees of freedom in the system as the system evolves. A representative figure, depicted in Fig. \ref{qc:fig:scramb1}, demonstrates how local perturbations—resulting from the application of local unitaries in a typical many-body system with nearest-neighbor interactions—propagate throughout the entire system. Under chaotic quantum dynamics, a simple local operator becomes more complex over time, having its support over many system degrees of freedom. Resultantly, the quantum information that was initially localized becomes increasingly obscured from local measurements [\cite{pawan, hayden2007black, moudgalya2019operator, ope1}]. Thus, the OTOCs provide a perfect platform to diagnose information scrambling in many-body quantum systems.

OTOCs can be used to distinguish between different regimes of many-body systems, such as thermalized, integrable, or many-body localized phases. For example, in many-body localized systems (which do not thermalize), OTOCs may show different growth behaviors compared to chaotic systems. They provide a quantitative way to explore how quantum systems approach thermal equilibrium and how deviations from chaotic behavior manifest in different physical systems.

\section{Chaos and quantum tomography}\label{qc:sec:tomography}

Another realm where chaos manifests is in the rate of information gain during quantum state tomography, the process of estimating a given, unknown state.  Classically, chaos leads to exponential separation of trajectories starting from two nearby initial conditions, which helps in determining the starting point. Can we find its analogue in quantum state tomography? It turns out we can, as shown in~[\cite{madhok2014information}].

In quantum tomography, one makes a series of measurements on a collection of identically prepared systems to gain information about the system. An estimate of the state is obtained by inverting the statistics of measurement records. For the assessment to be a good one, the measurements have to be tomographically complete. That is, the observables measured must span all of the operator space. The straight forward method to carry out tomography is to do projective measurements and then use the Born rule to invert the spectrum. Since projective measurements also destroy the state,  only one observable can be measured after each preparation, and very many replicas of the initial state are required for its reconstruction.

One can choose to perform weak measurements instead, which prevent the state from collapsing. If the measurements are weak enough to exert minimal disturbance on the states, a good reconstruction fidelity can be achieved with a finite number of copies of the state. There is an added advantage of being able to optimize the measurements for the required fidelity in the estimate. {Silberfab} \emph{et~al.} proposed a weak collective measurement scheme on the identically prepared and collectively evolved ensemble, which will be of interest to us in this article [\cite{PhysRevLett.95.030402}]. Collective measurements are known to be much more effective and optimal than local measurements [\cite{massar2005optimal, vidal1999optimal, gisin1999spin, bagan2006separable, hou2018deterministic}]. The reason for this phenomenon is connected to the lower mutual information when measurements are performed locally [\cite{bennett1999quantum}]. In collective measurements,  the measurement apparatus interacts with the entire ensemble of states as a single quantum system rather than individually. This helps in reducing the effect of measurement induced disturbance on the system.  The measurement backaction gets distributed among the ensemble, leading to negligible effect on any individual system.

In 2006, {Greg A Smith} \textit{et al.} performed  the protocol described above of weak measurements on a cloud of Cs atoms, coupled to an off-resonant optical probe [\cite{PhysRevLett.97.180403}]. Here the Stokes vector of the optical probe gets correlated to the atomic spin. Measuring the polarization of the probe weakly measures a collective spin observable. This is a standard Von-Neumann type measurement, where one couples the system with a meter and strongly measures the latter. Information completeness is achieved by keeping the Cs cloud in a time varying magnetic field. The varying magnetic field couples with the spin system, changing the observable measured each time.

Quantum tomography is useful in estimating the correctness of various control protocols. Estimating the quantum state gives information on its dynamics and spread across the Hilbert space during evolution and helps characterize quantum chaos. State tomography is also an essential tool in estimating quantum channels in process tomography.

Suppose we are given an ensemble of $N_s$ identical systems $\rho^{\otimes N_s}_0$.    A probe is coupled to the ensemble of states that will generate the measurement record by performing weak continuous measurement of the collective observable $\mathcal{O}$. Thus, the ensemble is coherently evolved by a unitary $U(t)$ and collectively probed to give the estimate of the state in a single shot. The operator, evolving in Heisenberg fashion, is measured at time $t$ as
\begin{equation}
 \mathcal{O}(t)=U^{\dag}(t)\mathcal{O}U(t)
\end{equation}
We can exploit this choice of dynamics for time evolution and explore many properties of the quantum systems, as we will see in the subsequent sections.

The positive operator valued measurement (POVM) elements for measurement outcomes $X(t)$ at time $t$ are [\cite{PhysRevLett.95.030402, madhok2014information}]
\begin{equation}
 E_{X(t)}=\frac {1}{\sqrt{2\pi\sigma^2}}\mathrm{exp}\  \left\{-\frac{1}{2\sigma^2}[X(t)-\mathcal{O}(t)]^2 \right\}.
\end{equation}
The standard deviation $\sigma$ in $E_{X(t)}$ is because of the probe noise (shot noise).
Approximating the entire dynamics as a unitary evolution is an excellent approximation [\cite{smith2013quantum, deutsch2010quantum}].
The system and probe coupling is sufficiently weak that the entangling effect of measurement backaction is negligible, and the ensemble is well approximated by a product state at all times.
The shot noise sets the fundamental resolution of the probe. When the randomness of the measurement outcomes is dominated by the quantum noise in the probe rather than the measurement uncertainty, i.e., the projection noise, quantum backaction is negligible, and the state remains approximately separable. Thus, the measurement records can be approximated to be
\begin{equation}
 M(t)=X(t)/N_s=\mathrm{Tr}[\mathcal{O}(t)\rho_0]+W(t)
 \label{qc:BG_tom_noise}
\end{equation}
where $W(t)$ is a Gaussian white noise with spread $\sigma/N_s$.

The density matrix of any arbitrary state having Hilbert space dimension $d$ can be expressed in the orthonormal basis of $d^2-1$ traceless and Hermitian operators $\{E_\alpha\},$ and the state lies on the generalized Bloch sphere parametrized by the Bloch vector $\mathbf{r}$. Thus, the density matrix can be represented as
\begin{equation}
\rho_0=\mathbb{I}/d+\Sigma^{d^2-1}_{\alpha=1}\ r_\alpha E_\alpha,
\label{qc:dens_matrix}
\end{equation}
where \[\Sigma^{d^2-1}_{\alpha=1}\ r_\alpha^2 = 1 - 1/d.\]

We consider the measurement records at discrete times
\begin{equation}
M_n=M(t_n)=N_s\sum_{\alpha}r_\alpha \mathrm{Tr}[\mathcal{O}_{n}E_\alpha]+W_n,
\end{equation}
 where $\mathcal{O}_n=U^{\dagger n}\mathcal{O}U^{n}$. The measurement history can be re-cast in the vector form as
  \begin{equation}
  \mathbf{M}=\tilde{\mathcal{O}}\mathbf{r}+\mathbf{W},
  \label{qc:ms}
  \end{equation}
  i.e.
 \begin{equation}
 \begin{pmatrix}
M_1 \\
M_2 \\
..  \\
..  \\
M_n
\end{pmatrix}
=\begin{pmatrix}
\mathcal{\tilde{O}}_{11} & \mathcal{\tilde{O}}_{12} & .. & .. & \mathcal{\tilde{O}}_{1d^2-1}\\
\mathcal{\tilde{O}}_{21} & \mathcal{\tilde{O}}_{22} & .. & .. & \mathcal{\tilde{O}}_{2d^2-1}\\
.. & .. & .. & .. & ..\\
.. & .. & .. & .. & ..\\
\mathcal{\tilde{O}}_{n1} & \mathcal{\tilde{O}}_{n2} & .. & .. & \mathcal{\tilde{O}}_{nd^2-1}
\end{pmatrix}
\begin{pmatrix}
r_1 \\
r_2 \\
..  \\
..  \\
r_{d^2-1}
\end{pmatrix}
+
\begin{pmatrix}
W_1 \\
W_2 \\
..  \\
..  \\
W_n
\end{pmatrix}.
\end{equation}
When the backaction is insignificant, the probability distribution corresponding to measurement record $\mathbf{M}$ for a given Bloch vector $\mathbf{r}$ is
\begin{equation}
\begin{split}
p(\mathbf{M}|\mathbf{r}) & \varpropto \mathrm{exp}\  \left\{-\frac {N^2_s}{2\sigma^2}\sum_{i}[M_i-\sum_{\alpha}\tilde{\mathcal{O}}_{i\alpha}r_\alpha]^2 \right\}\\
& \varpropto \mathrm{exp}\  \left\{-\frac {N^2_s}{2\sigma^2}\sum_{\alpha,\beta}(\mathbf{r}-\mathbf{r}_{ML})_\alpha\ C^{-1}_{\alpha\beta}\ (\mathbf{r}-\mathbf{r}_{ML})_\beta \right\},
\label{qc:pdf_uniform_prior}
\end{split}
\end{equation}
where $\mathbf{C}=\left(\tilde{\mathcal{O}}^T\tilde{\mathcal{O}}\right)^{-1}$ is the covariance matrix with $\tilde{\mathcal{O}}_{n\alpha}=\mathrm{Tr}[\mathcal{O}_{n}E_\alpha]$ [\cite{PhysRevLett.95.030402, PhysRevLett.97.180403}]. Given the measurement record and the knowledge of the dynamics, one can invert this measurement record to get an estimate of the parameters characterizing the unknown quantum state in Eq. (\ref{qc:dens_matrix}).
The least-square fit of the Gaussian distribution in the parameter space is the maximum-likelihood (ML) estimation of the Bloch vector, $\mathbf{r}_{ML}=\mathbf{C}\tilde{\mathcal{O}}^{T}\mathbf{M}.$ The measurement record is informationally complete if the covariance matrix is of full rank. If the covariance matrix is not of full rank, the inverse of the covariance matrix is replaced by Moore-Penrose pseudo inverse [\cite{ben2003generalized}], inverting over the subspace where the covariance matrix has support. The eigenvalues of the $\mathbf{C}^{-1}$ determine the relative signal-to-noise ratio with which different observables have been measured. The estimated Bloch vector $\mathbf{r}_{ML}$ may not represent a physical density matrix with non-negative eigenvalues because of the noise present (having a finite signal-to-noise ratio). Therefore, we impose the constraint of positive semidefiniteness [\cite{baldwin2016strictly}]  on the reconstructed density matrix and obtain the physical state closest to the maximum likelihood estimate.

To do this ,one can employ a convex optimization [\cite{vandenberghe1996semidefinite}] procedure where the final estimate of the Bloch vector $\bar{\mathbf{r}}$ is obtained by minimizing the argument
\begin{equation}
 \|\mathbf{r}_{ML}-\bar{\mathbf{r}}\|^2=(\mathbf{r}_{ML}-\bar{\mathbf{r}})^T\mathbf{C}^{-1}(\mathbf{r}_{ML}-\bar{\mathbf{r}})
\end{equation}
subject to the constraint \[\mathbb{I}/d+\Sigma^{d^2-1}_{\alpha=1}\ \bar{r}_\alpha E_\alpha\geq0.\] {The positivity constraint  plays a crucial role in compressed sensing tomography.  Any optimization heuristic with positivity constraint is effectively a compressed sensing protocol, provided that the measurements are within the special class associated with compressed sensing [\cite{kalev2015quantum}]. }

The straightforward evaluation of the reconstruction procedure is given by the fidelity of the reconstructed state $\bar{\rho}$ relative to the actual state $\ket{\psi_0},$ $\mathcal{F}=\bra{\psi_0}\bar{\rho}\ket{\psi_0}$ as a function of time. The reconstruction fidelity $\mathcal{F}$ depends on the informational completeness of the measurement record [\cite{merkel2010random, madhok2014information, PhysRevA.104.032404}], the choice of observables and quantum states [\cite{PhysRevE.106.024209}] as well as the presence of noise in the measurement outcomes [\cite{sahu2022quantum}].

 In the next section, we document the information-theoretic quantifiers in detail. These metrics  quantify the information gain in quantum tomography and the amount of operator spreading.
\section{Signatures of chaos from tomography: The Information-theoretic quantifiers}
\label{qc:sec:info_quantifiers}

\subsection{Shannon entropy}
In information theory, the uncertainty of a random variable is quantified by entropy known as Shannon entropy in this context. This also quantifies the information one has about the random variable, drawn from a given probability distribution, when it is observed.
The Shannon entropy $\mathcal{S}$ is defined as
\begin{equation}
 \mathcal{S}= - \sum_{i} p(i) \log p(i),
 \label{qc:Eq:HKCT}
 \end{equation}
where some random variable sets the probability vector $\{p(1), p(2), ..., p(i)...\}$. While solving some tasks for information processing, Shannon entropy, which measures the amount of information, relates to the physical resources required, for example, the amount of memory needed to store that information.
Shannon's noiseless channel coding theorem gives an operational meaning to the Shannon entropy by establishing statistical limits to data compression where the source of data is an \textit{i.i.d} random variable [\cite{shannon}].

Shannon entropy of the dynamics can be obtained from the inverse covariance matrix, $\mathbf{C}^{-1}.$ As noted before, the eigenvalues of $\mathbf{C}^{-1}$ are signal-to noise ratios in orthogonal directions. A flat distribution of the eigenvalues mean a  rather uniform spreading of the initial operator. On the other hand, a skewed distribution of eigenvalues point to an uneven spreading during the evolution.
In the superoperator picture,
\begin{equation}
 \mathbf{C}^{-1}=\sum_{n=1}^N{|{\mathcal{O}_n})({\mathcal{O}_n}|},
\end{equation}
where $|{\mathcal{O}_n})$ denote the evolved operator $\mathcal{O}$ at time $t=n.$  The covariance matrix helps us to define certain information-theoretic quantifiers for information gain in continuous measurement tomography.

Mutual information quantifies the knowledge about the quantum state obtained from the measurement record $M$ [\cite{cover2006elements}]
\begin{equation}
    \mathcal{I}[\textbf{r};\textbf{M}]=\mathcal{S}(\textbf{M})-\mathcal{S}(\textbf{M}|\textbf{r}),
\end{equation}
The Shannon entropy of the measurements $\mathcal{S}(\textbf{M})$ is due to shot noise associated with the probe, which is independent of the quantum state in question.  Neglecting this, the mutual information is determined by the conditional distribution:
\begin{equation}
    \mathcal{I}[\textbf{r};\textbf{M}]=-\mathcal{S}(\textbf{M}|\textbf{r}) = -\frac{1}{2}\ln(\det(\textbf{C})) = \ln\left(\frac{1}{V}\right).
\end{equation}
Here, V is the volume of the error ellipsoid whose semimajor axes are defined by the covariance matrix. Mutual information is maximized when
 $1/V=\sqrt{\det(\mathbf{C}^{-1})}$ has the largest value.  At the same time, the trace of $\mathbf{C}^{-1}$ obeys the constraint equation  [\cite{madhok2014information}]:
\begin{equation} \mathrm{Tr}(\mathbf{C}^{-1})=\sum_{i,\alpha}\tilde{\mathcal{O}}_{i\alpha}^2=n\|\mathcal{O}\|^2,
    \label{qc:tr_const}
\end{equation}
where $n$ is the time of evolution, and $\|\mathcal{O}\|^2=\sum_{\alpha}\mathrm{Tr}(\mathcal{O}E_{\alpha})^2$ is the Euclidean square norm of $\mathcal{O}$, the initial operator. From Eq. (\ref{qc:tr_const}), it is clear that $\mathrm{Tr}(\textbf{C}^{-1})$ is independent of the nature of the dynamics, and it grows linearly in time. Invoking the relation between the geometric and the arithmetic mean, we get
\begin{equation}
    \det(\mathbf{C}^{-1})\le \left(\frac{1}{d^2-1}\mathrm{Tr}(\mathbf{C}^{-1}) \right)^{d^2-1}= \left(\frac{n}{d^2-1}\|\mathcal{O}\|^2 \right)^{d^2-1},
\end{equation}
where  $d^2-1$ is the rank of the regularized $\mathbf{C}^{-1}$. Since $\mathbf{C}^{-1}$ does not saturate the full rank $d^2-1$ in a single unitary evolution, one has to apply a Tikhonov regularization by adding a small constant times the identity matrix with $\mathbf{C}^{-1}$ to avoid an ill defined entropy [\cite{ng2004feature}]. For the above inequality to be saturated, all the eigenvalues of $\mathbf{C}^{-1}$ have to be equal to each other. That is when the operator is spread uniformly through the operator space [\cite{madhok2014information}].
 Converting the eigenvalue spectrum to a probability distribution by normalizing, we can calculate the Shannon entropy as follows:

\begin{equation}
 \mathcal{S}_c=-\sum_i{\lambda_i}\ln\lambda_i,
 \label{qc:shn_ent}
\end{equation}
where $\{\lambda_i\}$ is the normalized eigenvalues of $\mathbf{C}^{-1}$ [\cite{madhok2014information, PhysRevA.104.032404}]. The Shannon entropy raises and saturates when the operator reaches the maximum support in the Hilbert space, aided by the unitary dynamics.  The saturation value of $\mathcal{S}_c$ for a chaotic dynamics is higher than that of a regular dynamics.

\begin{figure}[htbp]
    \centering
    \includegraphics[width=\linewidth]{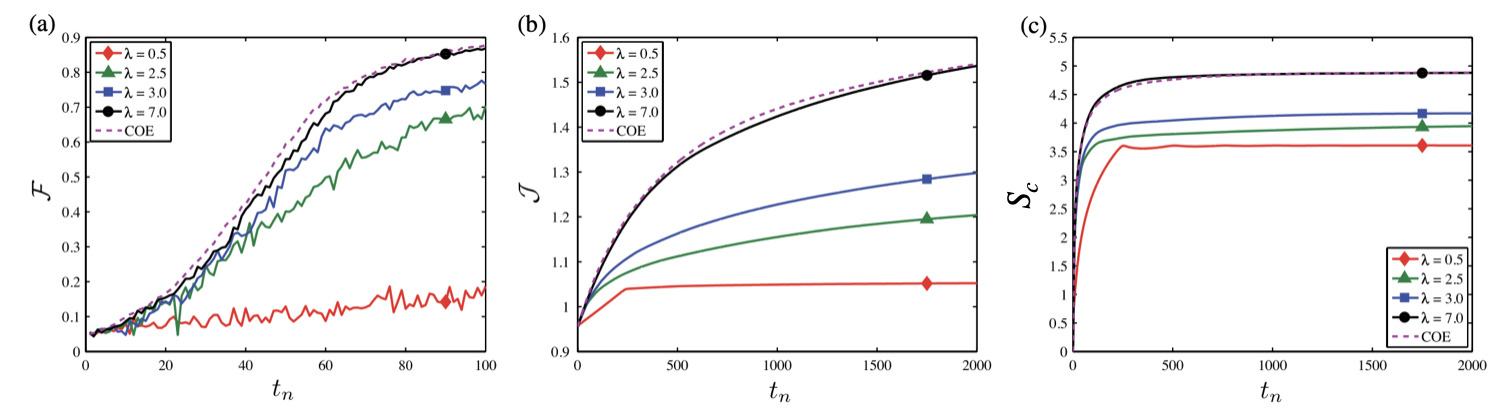}
    \caption{ A random pure quantum state is evolved with the kicked top unitary $U = \exp (-i \frac{\lambda}{2j} J_z^2 ) \exp(-i \alpha  J_x)$ and reconstruction is done using the stroboscopic measurement records at each time step. The angular momentum $j=10$, and the averages are made over 100 random initial states. The information gain is quantified using (a) Average fidelity of reconstruction (b) Fisher information and (c) Shannon entropy of the normalized eigenvalues of $\mathbf{C}^{-1}.$ All the three metrics are positively correlated with the kicking strength $\lambda.$
The COE results, averaged over 100 random pure states, are
plotted as the dashed line in (a)–(c). Figure is taken with permission from [\cite{madhok2014information}].}
    \label{qc:fig:info_metrics}
\end{figure}
\subsection{Fisher information}
 Let $X$ be a random variable, dependent on an underlying parameter $\theta.$ Then, the Fisher information captures the amount of knowledge about $\theta$ contained in a realization of the random variable $X.$ If the probability density of the realizations denoted by $f(X;\theta)$ is sharply peaked, then a small change in the parameter leads to a large change in the probability density. This means that a given outcome of the random variable contains a lot of information about the underlying parameter. On the other hand, if the density function is flat, then a particular realization of the random variable does not give much information about $\theta.$ Then, it takes a large sample of $X$ outcome data to reach a conclusion about the actual value of the parameter. This urges a quantification of the amount of information gain in terms of the variance with respect to the parameter. The formal definition of the Fisher information is given as follows [\cite{fisher1922mathematical, cover2006elements}],
 \begin{equation}
     \mathcal{J}(\theta)= \mathrm{E}\left[\left( \left.\dfrac{\partial}{\partial \theta} \mathrm{log}f(X;\theta)\right)^2\right|\theta\right].
 \end{equation}
 When there are multiple parameters $\theta=\lbrace \theta_1,\theta_2,...\theta_n \rbrace$ determining $X,$ the Fisher information becomes a matrix. An element of the matrix is given as
 \begin{equation}
      \mathcal{J}(\theta)_{i,j}= \mathrm{E}\left[\left( \left.\dfrac{\partial}{\partial \theta_i} \mathrm{log}f(X;\theta)\right) \left( \dfrac{\partial}{\partial \theta_j} \mathrm{log}f(X;\theta)\right) \right|\theta \right].
 \end{equation}
 An important relation concerning Fisher information was stated in 1946 by {Herald Cramer} and {C.R Rao}, called the Cramer-Rao bound [\cite{cramir1946mathematical, rao1992information}]. Consider $\hat{\theta}$, an unbiased estimator~(a rule/function) for calculating the estimate of $\theta$, whose expectation is equal to the true value of the parameter. Then the Cramer-Rao bound states that the inverse of the Fisher information is a lower bound for the error in the estimator,
 \begin{equation}
     \mathrm{Var}(\theta) \geq \frac{1}{\mathcal{J}(\theta)}.
 \end{equation}Thus Fisher information sets a fundamental limitation to the precision of the parameter estimation.

The variance between  the true and estimated states during tomography, quantified by the Hilbert Schmidt distance, is equal to the sum of the uncertainties in the orthogonal directions [\cite{hradil02}]
\begin{equation}
 \mathcal{D}_{HS} =\langle \mathrm{Tr}[(\rho_0 - \bar{\rho})^2]\rangle = \sum_\alpha\langle (\Delta r_\alpha)^2 \rangle,
\end{equation}
  where $\Delta r_\alpha=r_\alpha- \bar{r}_{\alpha}$. According to Cramer-Rao inequality, $\langle (\Delta r_\alpha)^2 \rangle \ge \left[ \mathbf{F}^{-1} \right]_{\alpha \alpha}$, where $\mathbf{F}$ is the Fisher information matrix. For the state estimation procedure with the  multivariate- Gaussian conditional probability in Eq. (\ref{qc:pdf_uniform_prior}), it turns out that $\mathbf{F} = \mathbf{C}^{-1}$ [\cite{madhok2014information}]. One can compute the total information-gain in the process by defining a collective Fisher information $\mathcal{J}$ as follows:

\begin{equation}
\mathcal{J} = \frac{1}{\mathrm{Tr}[\mathbf{C}]}
\end{equation}

 The inverse covariance matrix is not full rank in this protocol. One can regularize $\mathbf{C}^{-1}$ by adding to it a small fraction of the identity matrix. This is to avoid an ill-defined Fisher information.  The collective Fisher information is correlated to the average fidelity of reconstruction $\langle \mathcal{F} \rangle.$  For pure states,  the average Hilbert-Schmidt distance $\mathcal{D}_{HS} =1/\mathcal{J}= 1-\langle \mathrm{Tr}\bar{\rho}^2\rangle -2 \langle \mathcal{F} \rangle$ [\cite{hradil02}]. The collective Fisher information keeps increasing with more measurements for all dynamics. The rise is faster for a chaotic dynamics, compared to a regular one.

We described three quantities in tomography so far: fidelity, Fisher information and Shannon entropy. Figure (\ref{qc:fig:info_metrics}) illustrates how these measures diagnose chaos in the case of random state reconstruction with a kicked top evolution. Kicked top evolution is described by $U = \exp (-i \frac{\lambda}{2j} J_z^2 ) \exp(-i \alpha  J_x),$ where $\lambda$ determines the amount of chaos in the system. As $\lambda$ increases, the system transitions from regular to chaotic dynamics. Information gain about the random states is more when the unitary drive is chaotic as seen in Fig. (\ref{qc:fig:info_metrics}). Thus, depending on the value of these measures, one can determine whether the nature of the dynamics.

\section{Quantifying operator spreading and chaos in Krylov subspaces with quantum tomography}

One of the characteristics of chaos in quantum systems is operator spreading [\cite{moudgalya2019operator, omanakuttan2023scrambling}]. OTOC is a popular quantifier of operator growth. However, it is not an experimentally friendly quantity to measure, as OTOC involves time reversal. Backward evolution is imperfect in practice, and some of the recent OTOC measurement protocols have tried to get around this problem [\cite{vermersch2019probing, blocher2022measuring, sundar2022proposal}].

Some of the other candidates that capture operator spreading include Krylov complexity [\cite{parker2019universal, yates2021strong, rabinovici2021operator, noh2021operator, dymarsky2021krylov, caputa2022geometry, rabinovici2022krylov, avdoshkin2022krylov, rabinovici2022k, bhattacharya2022operator, bhattacharya2023krylov, suchsland2023krylov, hornedal2022ultimate, nandy2024quantum}], operator entanglement [\cite{nie2019signature, wang2019barrier, alba2019operator, styliaris2021information}] and memory matrix formalism [\cite{mcculloch2022operator}]. Krylov complexity, which has recently seen a flurry of interest, associates a complexity with the operator in terms of the number and probability amplitudes of basis states needed to describe it. Suppose the initial operator undergoing evolution is $|O_0),$ a $d^2$ dimensional vector in the superoperator representation. At a later time $t,$ the evolved operator can be represented by $|O_t).$ Then there exists a set of Krylov orthogonal operators $\{|K_1), |K_2)...|K_n)\},\: n<d^2$ which form the basis vectors that completely describe $|O_t)$ at any time $t.$ The Krylov complexity is given by
\begin{equation}
    \mathcal{K}_c(t)= \sum_{i=1}^n c_n|(K_i|O_t)|^2.
\end{equation}
While such a measure has an obvious dependence on the chosen basis, the complexity when the operator is expressed in Krylov basis is the global minimum over all the orthogonal bases of the Hilbert space [\cite{balasubramanian2022quantum}]. The Krylov basis is found by an iterative orthonormalization process, called the Laczos algorithm [\cite{parker2019universal, caputa2022geometry}].

\begin{figure}[htbp]
  	\centering
    \includegraphics[width=\linewidth]{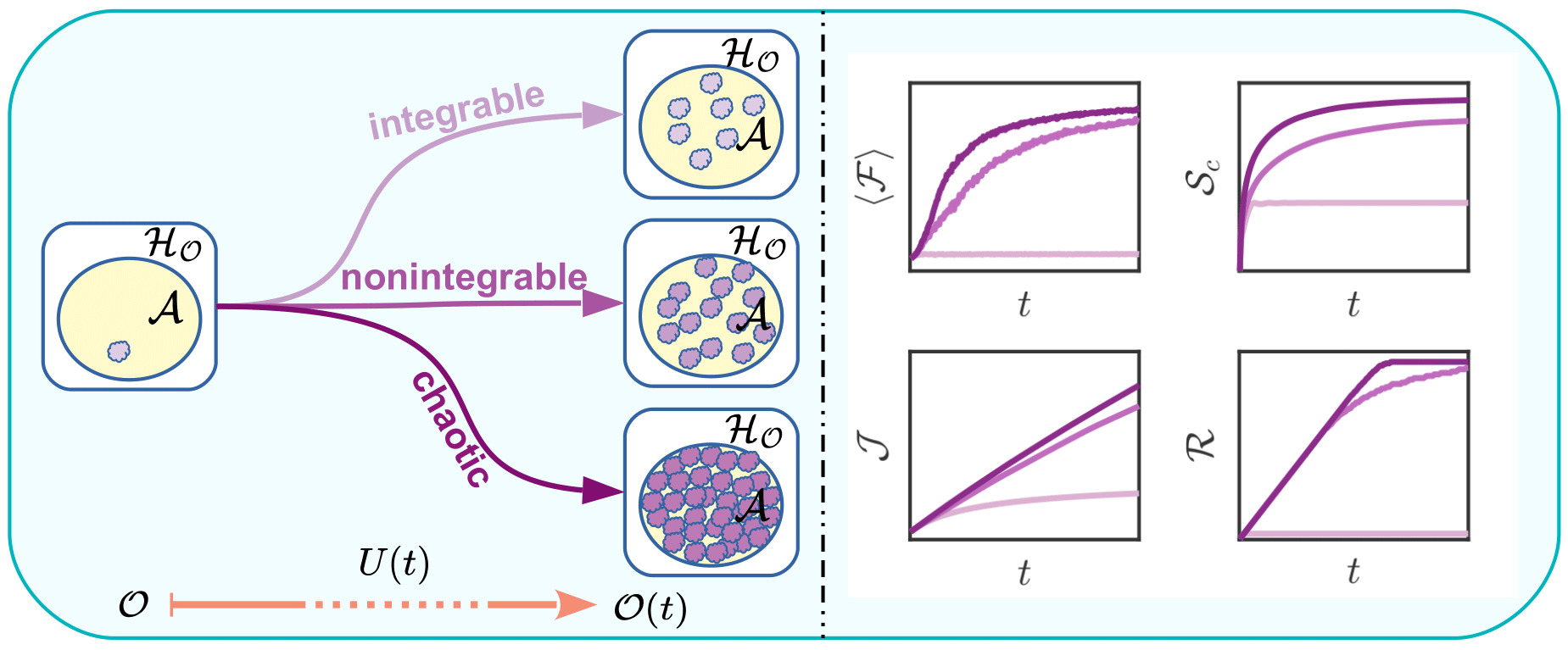}

  	\caption {A local operator $\mathcal{O}$ in the operator space $\mathcal{H}_{\mathcal{O}}$ is unitarily evolved by a unitary $U(t)$.  Let $\mathcal{A}$ denote the largest subspace $\mathcal{O}$ can evolve into.  Then $\mathrm{dim}(\mathcal{A})=d^2-d+1$. Only a fully chaotic dynamics helps to span all of $\mathcal{A}$. If the unitary is not chaotic, $\mathcal{O}(t)$ develops nonzero support over a smaller subspace. the  Operator spreading is quantified through the rate of reconstruction with certain information-theoretic quantifiers like average reconstruction fidelity $\langle\mathcal{F}\rangle$, Shannon entropy $\mathcal{S}_c$, Fisher information $\mathcal{J}$, and rank of covariance matrix $\mathcal{R}$. Figure taken from [\cite{PhysRevB.108.224306}]}
  	\label{qc:fig:OPSpread}
  \end{figure}

The drawback of Krylov complexity is that it depends on the choice of the initial operator, which leads to ambiguous conclusions about chaos. For instance, the saturation value of Krylov complexity for the integrable and chaotic regimes in the  spin chain model considered in [\cite{espanol2023assessing}] is inverted for a different initial observable. Furthermore, some of the integrable systems showed an initial exponential growth of $\mathcal{K}_c,$ which was only expected from chaotic dynamics [\cite{dymarsky2021krylov, avdoshkin2022krylov}]. All of this has dampened the enthusiasm about Krylov complexity in the quantum chaos community.

An alternate way to capture the operator spread is through the continuous weak measurement tomography process we previously considered. Chaotic and regular dynamics would lead to different levels of operator spread, which would reflect in the rate of information gain. The amount of operator spreading in the operator space is more as the dynamics becomes strongly non-integrable which is verified in different dime-dependent and time-independent spin models for local, global and local random initial observables in a recent article [\cite{PhysRevB.108.224306}]. Figure \ref{qc:fig:OPSpread} illustrates the visualization of operator spread through various information theoretic metrics.  An initially local observable in a $d^2$ dimensional operator space evolved with a chaotic unitary spans a $d^2-d+1$ dimensional subspace. If the dynamics is fully chaotic, the Krylov subspace corresponding to this initial operator would also contain $d^2-d+1$ orthogonal vectors [\cite{PhysRevB.108.224306}]. Thus, a stroboscopically generated set of evolved operators starting from the initial one, spans the Krylov subspace. The advantage of the tomographic process is that it is experimentally accessible and leads to an unambiguous quantification of chaos.

\begin{figure}[htbp]
    \centering
\includegraphics[width=0.9\linewidth]{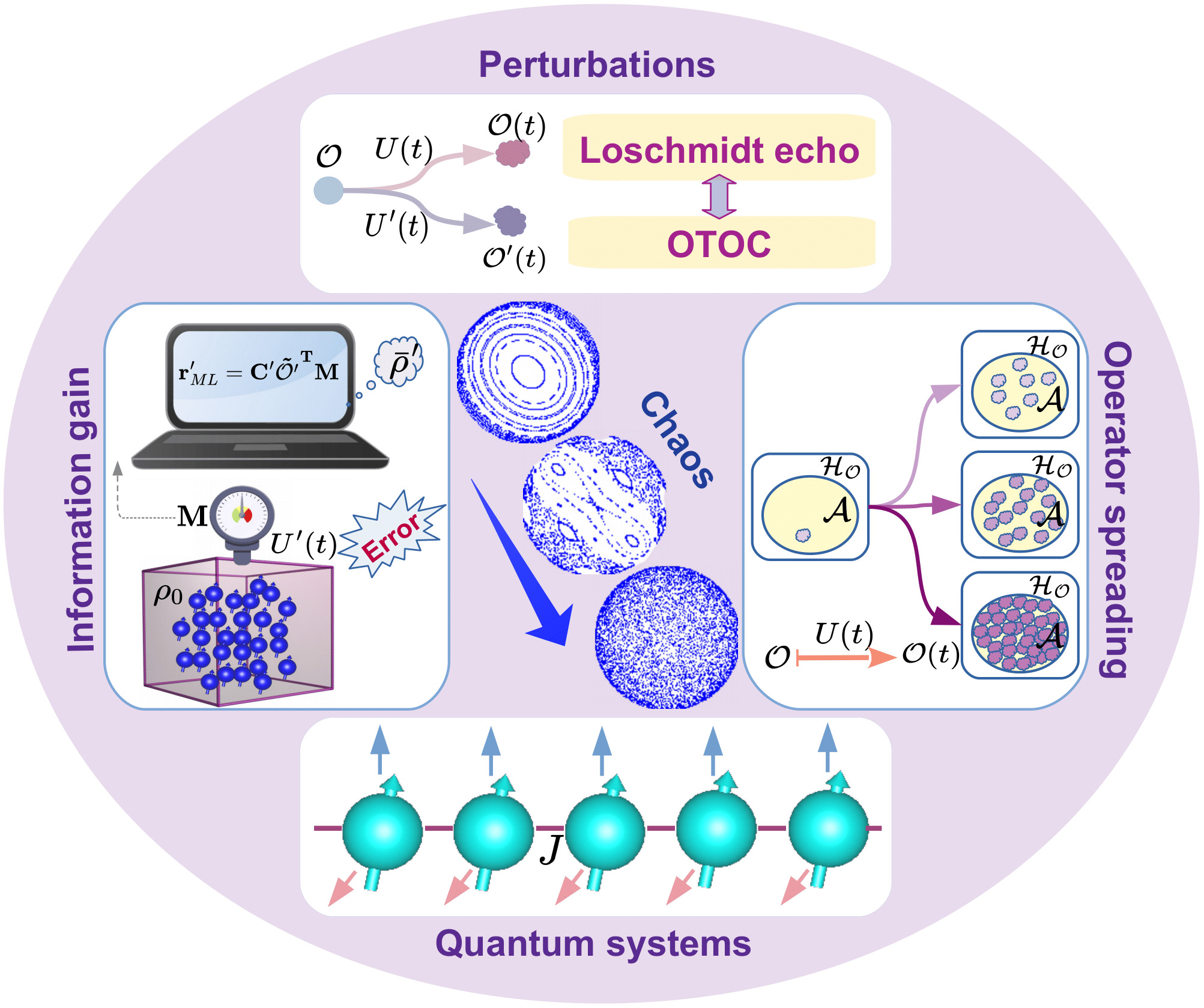}
    \caption{A graphical summary illustrating various signatures of chaos and their relationship when studied under the paradigm of quantum tomography. The continuous measurement quantum tomography helps to connect two quantifiers of chaos - OTOC and Loschmidt echo. The information gain in tomography also quantifies the operator spreading in quantum dynamical systems.}
    \label{qc:fig:scramb}
\end{figure}

Chaos, which leads to unpredictability aiding tomography could be surprising at first. However, they are two sides of the same coin. The Kolmogorov Sinai (KS) entropy quantifies the exponential divergence of nearby trajectories in a classically chaotic system [\cite{pesin1977characteristic}]. KS entropy is equal to the sum of positive Lyapunov exponents. However, the KS entropy is also the rate at which one gains information about the initial state by making measurements along the evolution. It is this effect of chaos that quantum tomography also benefits from.

\section{Noisy tomography and chaos}\label{qc:sec:noisy}

Quantum systems are sensitive to errors that naturally occur while implementing many-body Hamiltonians. It is obvious to ask a question in this regard: Can we trust our analog quantum simulators [\cite{hauke2012can, chinni2022trotter}]?
Fault tolerant digital quantum simulators are at least theoretically possible with the support of fully developed quantum error correction formalism. Howevere, an analog quantum simulator does not come with this guarantee while studying phase transitions in condensed matter systems or structural instabilities in chaotic systems [\cite{chinni2022trotter, Chaudhary}].
The imperfect dynamical evolution and the trotter errors can take the system dynamics away from the intended dynamics. The accuracy of any real physical experiment will drop as a function of time in the presence of some imperfections.

The chaotic dynamics helps in faster information gain which is quantified by the positive KS entropy. The chaos in the dynamics also makes the dynamics sensitive to errors which is captured by Loschmidt echo. Thus, in the presence of both chaos and errors in the dynamics, one can expect an interplay between the two. It is also interesting to study the interplay between the KS entropy and Loschmidt echo where the former causes a rapid information gain and the latter is associated with a rapid accumulation of errors.

Continuous weak measurement tomography is used as a paradigm to explore and explain the sensitivity to errors in the quantum simulations of chaotic Hamiltonians. In [\cite{sahu2022quantum}], the authors reconstructed random quantum states with random initial operators as priors for the evolution. They observed that the reconstruction fidelity increases initially despite errors in the dynamics regardless of the level of chaos in the dynamics.  However,  the fidelity drops later on and the drop rate in fidelity is inversely correlated with the extent of chaos in the dynamics. This behaviour gives us an operational interpretation of Loschmidt echo for operators $\mathcal{F_O}$ by connecting it to the performance of quantum tomography, where
\begin{equation}
	\mathcal{F_O}(t_n)=\frac{\mathrm{Tr}(\mathcal{O}^{\dagger}_n\mathcal{O}'_n)}{\mathrm{Tr}(\mathcal{O}^2)}.
\end{equation}
Here, $\mathcal{O}_n'$ is in the trajectory of a noisy evolution under a perturbed unitary $U'(t).$

Unlike the scrambling of information, the scrambling of error is captured by a quantity similar to an out-of-time-ordered correlator (OTOC) between two operators, where one is evolved under an \emph{effective error unitary}.
\begin{equation}
	\mathcal{I}_{\mathcal{O}}(t_n)=\frac{1}{2j^4} \mathrm{Tr}(|[\mathcal{O},\mathcal{U}^{\dagger}_n\mathcal{O}\mathcal{U}_n]|^2),
	\label{qc:error_otoc}
\end{equation}
where $\mathcal{U}_{n}=U'^{n}_{\tau}U^{\dagger n}_{\tau}$ is the effective {error unitary.}
This result illustrates a fundamental link between two different quantifiers of chaos namely, Loschmidt echo, and OTOC while having some operational consequences in quantum information processing. Figure \ref{qc:fig:scramb} gives a graphical summary of the various signatures of chaos from tomography. This study motivates further investigations in the performance of analog simulation while the system dynamics suffers from some unavoidable perturbations.

 \section{Conclusion}

The hallmark of a physical theory is its ability to predict. Classical physics, governed by Newton's laws of motion, is deterministic in nature. This means that given all the information in the present, the future course is unique. But is the future predictable? At the heart of this question lies the concept of chaos - the phenomena which makes even a deterministic system unpredictable.
Chaos is ubiquitous in nature; it is more of a rule than an exception.  Weather, simple ecological systems, EEG signals from the brain, the simple double pendulum, and the famous three-body problem inspired by Newton's Solar system studies are a small subset of examples of chaotic behaviour. Chaos is also popularly known as the ``butterfly effect" due to the extremely sensitive nature of the dynamics to small perturbations.
In classical physics, chaos refers to the sensitivity of a system to initial conditions. Even small differences in starting conditions can lead to vastly different outcomes over time, making long-term prediction impossible. This is often characterized by exponential divergence of nearby trajectories in phase space (Lyapunov exponents).

 Quantum chaos explores the behavior of quantum systems whose classical counterparts exhibit chaotic dynamics. It bridges the gap between classical chaos theory and quantum mechanics, providing insights into how chaotic behavior emerges in quantum systems and how it differs from classical chaos.
How does chaos manifest itself on the atomic scale where quantum physics instead of Newton's laws is the correct theory to describe the physics? How does one characterize chaos in the quantum world?

 In quantum systems, one way to identify chaos is by examining the statistics of energy levels. For chaotic systems, the distribution of energy level spacings often follows the Wigner-Dyson distribution, which indicates level repulsion, as opposed to the Poisson distribution typically seen in integrable (non-chaotic) systems.
 While the concept of Lyapunov exponents is well-defined in classical chaos, defining an analogous quantity in quantum mechanics is more challenging. Recent research has focused on defining quantum Lyapunov exponents that quantify the exponential growth of certain out-of-time-order correlators (OTOCs). Another manifestation of chaos is ``mixing".
A drop of dye in a glass of water completely spreads in the entire cup.

 We discussed the different pathways to chaos in classical physics, followed by a discussion on quantum signatures of chaos. Eigenvalue statistics combined with Random matrix theory was one of the first diagnostics of quantum chaos.  We then focused on dynamical signatures uncovered by popular tools such as OTOC and Loschmidt echo. The quantum information scrambling can be  considered the quantum analogue of spreading a drop of ink in water. The ``quantum drop of dye" or the quantum operators smear out and spread in the entire Hilbert space, which is analogous to the water in a cup. While studying  tomography, we ask the completely counter-intuitive and opposite question - is this unpredictability a source of useful information? At first, unpredictability and information seem to be at odds. However, a deeper analysis reveals an exact correspondence. If everything can be accurately forecasted or already known, we obtain no new information. We only acquire new information after the outcome of an event when its occurrence is not known. In other words, we learn from occurrence of an event, the posterior probabilities of the \textit{missing} information by constantly updating the priors.
 In quantum mechanics, the art of obtaining this \textit{missing} information from unpredictable outcomes is ``quantum tomography". We relate the amount of information acquired in quantum tomography
to the degree of chaos or unpredictability in the quantum system.
We give an unambiguous criterion for characterizing and quantifying the smearing of ``quantum ink," and our protocol can be experimentally realized in experiments involving trapped cold atoms and light-matter interaction between the atomic ensemble and a laser pulse. Reconstructing an unknown state with a chaotic unitary also picks up the vestiges of chaos, which becomes apparent in the fidelity as well. To unravel these effects, one can also use information theoretic measures such as Fisher information and Shannon entropy.

The origin of chaos from the quantum world is a fundamental question in physics.
 Quantum chaos helps understand the behavior of electrons in disordered systems, such as Anderson localization and metal-insulator transitions. Quantum chaos plays a role in understanding thermalization, information scrambling, and the behavior of entanglement in complex quantum systems, which is crucial for quantum computing and quantum simulation.
Furthermore, quantum chaos could determine the usability of quantum devices such as quantum computers. Therefore chaos in quantum systems warrants further understanding from a practical perspective as well.

\section*{Acknowledgments}
This work was supported in part by grant  DST/ICPS/QusT/Theme-3/2019/Q69, New faculty Seed Grant from IIT Madras, and National Science Foundation grant PHY-2112890. The authors were supported, in part, by a grant from Mphasis to the Centre for Quantum Information, Communication, and Computing (CQuICC) at IIT Madras. On behalf of all authors, the corresponding author states that there is no conflict of interest.

  \end{MainMatter}
  \begin{BackMatter}
      \printBibliographyReferences{references.bib}
      \chapter{Curriculum Vitae}
\vspace{\parskip}
\begingroup
\renewcommand*{\arraystretch}{1.5}
\begin{tabular}{@{} >{\bfseries}p{0.45\textwidth}  p{0.52\textwidth} @{}}
\MakeUppercase{Name}          & \asserttoken{dissertationAuthorName}{Firstname Lastname} \\
\addlinespace[4ex]

\MakeUppercase{Date of Birth} & \asserttoken{dissertationDateOfBirth}{09 January 1997}   \\
\addlinespace[4ex]
\MakeUppercase{Education Qualifications} &
\end{tabular}

\CVYearAndDegree{2017}{Bachelor of Science}
\begin{CVsubtab}
    & Institution    & Ramakrishna Mission \\
    &                 & Vidyamandira (Autonomous), \\
    &                 & Belur Math, Howrah, India\\
    & Specialization & Physics Honours \\
\end{CVsubtab}

\CVYearAndDegree{2019}{Master of Science}
\begin{CVsubtab}
    & Institution       & Indian Institute of Technology \\
    &                   & Madras, Chennai, India\\
    & Specialization & Physics \\
\end{CVsubtab}

\CVYearAndDegree{2026}{\the\dissertationDegree}
\begin{CVsubtab}
    & Institution       & Indian Institute of Technology \\
    &                   & Madras, Chennai, India\\
    & Specialization    & Quantum Information Theory \\
    & Registration Date & 27-July-2019 \\
\end{CVsubtab}

\endgroup

      \pagestyle{plain}\thispagestyle{plain}\chapter{\asserttoken{dissertationCommitteeName}{Committee}}
\vspace{\parskip}
\begingroup
\renewcommand*{\arraystretch}{1.25}
\begin{tabular}{@{} >{\bfseries}p{0.27\textwidth} l @{}}
    Chairperson &
        \begin{CMTsubtab}
            Prof. Arul Lakshminarayan  \\
            Professor, Department of Physics   \\
            IIT Madras, Chennai  \\
        \end{CMTsubtab} \\
    \addlinespace[0.1\textheight]
    Guide &
        \begin{CMTsubtab}
            Dr. Vaibhav Madhok  \\
            Associate Professor, Department of Physics  \\
            IIT Madras, Chennai  \\
        \end{CMTsubtab} \\
        \addlinespace[4ex]
    Member(s) &
        \begin{CMTsubtab}
            Dr. Shantanu Mukherjee  \\
            Associate Professor, Department of Physics  \\
            IIT Madras, Chennai  \\
        \end{CMTsubtab} \\
        \addlinespace[4ex]
                &
        \begin{CMTsubtab}
            Dr. Vidya Praveen Bhallamudi  \\
            Associate Professor, Department of Physics  \\
            IIT Madras, Chennai  \\
        \end{CMTsubtab} \\
        \addlinespace[4ex]
                &
        \begin{CMTsubtab}
        Prof. Pradeep Sarvepalli\\
        Professor, Department of Electrical Engineering\\
        IIT Madras\\
        \end{CMTsubtab} \\
\end{tabular}
\endgroup

  \end{BackMatter}
\end{document}